\documentclass{pas}

\usepackage{natbib}
\usepackage{multirow}
\usepackage{longtable} 
\usepackage{siunitx}
\usepackage{orcidlink}
\usepackage{chngcntr}
\usepackage{enumitem}
\usepackage{placeins}
\usepackage{subcaption} 
\renewcommand{\thetable}{\arabic{table}}
\renewcommand{\thefigure}{\arabic{figure}}

\providecommand{\dodoi}[1]{\href{https://doi.org/#1}{doi:\nolinkurl{#1}}}

\begin{document}

\lefttitle{Publications of the Astronomical Society of Australia}
\righttitle{Cassidy Mihalenko et al.}

\jnlPage{1}{4}
\jnlDoiYr{2021}
\doival{10.1017/pasa.xxxx.xx}

\articletitt{Research Paper}

\title{Distinguishing kilonova‑ and supernova‑associated gamma‑ray bursts using burst and host galaxy properties}

\author{\gn{Cassidy} \sn{Mihalenko} \orcidlink{0009-0004-0322-6299}$^{1,2}$, \gn{Karelle} \sn{Siellez} \orcidlink{0000-0002-8568-8523}$^{1}$, and \gn{Jeff} \sn{Cooke}\orcidlink{0000-0001-5703-2108}$^{2,3}$}

\affil{$^1$School of Natural Sciences, University of Tasmania, Private Bag 37, Hobart, Tasmania, 7001, Australia, $^2$ARC Centre of Excellence for Gravitational Wave Discovery (OzGrav), John St, Hawthorn, VIC 3122, Australia, and $^3$Centre for Astrophysics and Supercomputing, Swinburne University of Technology, John St, Hawthorn, VIC 3122, Australia}

\corresp{C. Mihalenko, Email: cassidy.mihalenko@utas.edu.au}


\history{(Received xx xx xxxx; revised xx xx xxxx; accepted xx xx xxxx)}

\begin{abstract}
It has been traditionally believed that kilonovae (KNe) generate short gamma‑ray bursts (SGRBs), including events with extended emission, while supernovae (SNe) are associated with long GRBs (LGRBs).
However, recent detections of KN candidates associated with LGRBs, as well as a supernova associated with an SGRB, challenge this interpretation.
As prompt‑emission duration is therefore no longer a fully reliable tracer of progenitor type, this work investigates whether host‑galaxy properties can help distinguish KN‑ and SN-GRBs.
A sample of 415 GRBs and their host properties is assembled, spanning long, short, and extended emission GRB classes, together with SN‑GRBs from the literature. 
One‑ and two‑dimensional host‑property distributions are examined across three redshift regimes (full sample, $z<1$, and $z<0.5$).
Specific star‑formation rate (sSFR) emerges as the most informative single host‑galaxy property for distinguishing KN‑GRBs from LGRB and SN‑GRB hosts, while two‑property combinations of metallicity, star‑formation rate, and stellar mass provide complementary information.
KN hosts preferentially occupy regions characterised by low sSFR and moderate stellar mass, and are largely distinct from SN‑GRB hosts while overlapping substantially with the broader SGRB population.
Finally, exploratory, in‑sample host‑property cuts are defined that may improve GRB follow‑up prioritisation by $25–60\%$ under limited observational resources.
\end{abstract}


\maketitle

\section{Introduction}
\label{sec:Intro}

Gamma-ray bursts (GRBs) are among the most luminous events in the universe, characterised by an intense burst of gamma rays followed by a multi-wavelength afterglow.
They are broadly divided into two classes based on their prompt duration and spectral hardness \citep{Kouveliotou1993_twoclasses}.
Long soft GRBs (LGRBs) have prompt emission durations of more than 2 seconds and have been associated with the collapse of massive stars \citep{Woosley1993_collapsar,MacFadyen1999_collapsar}.
Short hard GRBs (SGRBs) have prompt emission durations of less than 2 seconds and are believed to originate from mergers of compact objects such as neutron stars \citep{Eichler1989_merger,Narayan1992_merger}.
The association of LGRBs with Type Ic supernovae (SNe) has been well established \citep{Galama1998_GRB980425SN,Woosley2006_GRBSN}.
The detection of GRB~170817A coincident with the gravitational wave event GW170817 provided the first direct evidence linking SGRBs to neutron star mergers \citep{Abbott_MMobs, Goldstein_2017}.
The constrained localisation enabled detailed follow-up observations and the discovery of an optical counterpart (AT2017gfo) observed across the electromagnetic spectrum \citep[e.g.,][]{Abbott2017_PhysRevLett,Coulter2017_SwopeDiscovery,Abbott_2017}. 
This counterpart exhibited a distinctive light curve and spectral evolution consistent with a kilonova (KN), a rapidly evolving transient powered by r-process nucleosynthesis in the merger ejecta \citep[e.g.,][]{Li1998_NSmergers, Metzger2010_rprocess,Piran2013_EMmerger}.
KNe offer a unique window into the physics of compact object mergers, including the equation of state of dense matter, mass ejection mechanisms, and the formation of heavy elements \citep{Ascenzi2019_Nsconstraints,Kasen2017_heavyelements}.

In the more than 8 years since this event, AT2017gfo remains the only KN confirmed with both coincident gravitational wave and electromagnetic detections.
This result is largely because the few candidates detected afterward had further distances and large localisation uncertainty regions on the sky, making the detection of the fast-fading, relatively faint KN counterparts difficult.
As a result, KN signatures in GRB afterglows have become a primary means of identifying KN candidates.
Given the confident association of LGRBs with SNe and fits with collapsar models \citep{hjorth_very_2003}, the focus for KN searches has been primarily on SGRB follow-up.

Nevertheless, there is a growing sample of candidate KNe identified in GRBs with atypical properties, including some classified as LGRBs \citep{Rastinejad2022_211211a,Levan2024_230307a}, as well as a collapsar associated with an SGRB \citep{Ahumada2021_200826}. These events challenge the classical association between LGRBs and massive star collapse, and SGRBs and compact object mergers.
Moreover, some KN candidates have been proposed to be members of a third proposed class, short GRBs with extended emission (SGRB‑EE) \citep{Norris2002_grb,Norris2006_see,Gehrels2006_newclassification}.
This class is characterised by a short hard spike followed by a longer, softer tail, and has been suggested to arise from compact object mergers \citep{Gompertz2018_KNsearch,Rastinejad2022_211211a,Levan2024_230307a}.

Given the rapid evolution of KNe, timely follow-up is crucial, often within hours to days of the initial GRB detection \citep{Cowperthwaite2017_knfitting,Fong2017_KNsearch}.
Rapid follow-up of every GRB is not feasible due to limited resources, and methods to prioritise events for follow-up are needed.
Because some GRBs of any duration class may arise from either collapsars or mergers, prompt duration alone is not a reliable proxy for progenitor channel.
However, if collapsars and compact-object mergers prefer different host environments, then host information gathered early in the GRB evolution might help prioritise time-critical KN follow‑up.

LGRBs are typically found in star-forming galaxies with low metallicity \citep{Sokolov2001_hosts, Christensen2004_hostSFRs, Vergani2015_LongSFR1, Japelj2016_LongSFR2, Palmerio2019_LongSFR3, Perley2016_lowZhosts}.
SGRBs are found in a more diverse range of host galaxy types and properties, including both star-forming and elliptical galaxies, potentially reflecting the longer delay times associated with compact object mergers \citep{Berger2009_shorthosts,FongBerger2013,Nugent2022_SwiftII}.
Hosts of SGRBs-EE also exhibit a range of properties, with evidence suggesting they may preferentially occur in more massive and evolved galaxies compared to typical SGRBs \citep{Norris2006_see,Perley2009_080503}.
However, $\sim$20\% of LGRBs and $\sim$40\% of SGRBs lack a confirmed host galaxy \citep{Lyman2017_longhosts,Hjorth2012_longtoughI,OConnor2022_shorthosts,Fong2022_shortsI}.
These 'hostless' GRBs may occur in faint or distant galaxies below current detection limits, or may be the result of large offsets from their hosts.

However, these host galaxy studies often focus on a single GRB class, and a comprehensive comparison across all types, including those with proposed KNe, is lacking.
The two most promising LGRBs with candidate KNe, GRB~211211A and GRB~230307A, have host properties that are claimed to not be entirely consistent with typical LGRB hosts, suggesting host galaxy characteristics could be a useful discriminator for identifying potential KN hosts \citep{Rastinejad2022_211211a,Levan2024_230307a}.
Moreover, the growing number of atypical events suggests that relying solely on duration-based classifications may have led to the de-prioritisation of some KN follow-up opportunities.
The limited sample size of high-confidence KNe further complicates such analyses, motivating the inclusion of lower-confidence candidate KNe to build a statistically meaningful sample.

Recent studies have begun to move in this direction by examining the host properties of SGRBs and hybrid KN-producing GRBs \citep{Jeong_2024}, the host environments and morphologies of KN-associated GRBs \citep{skobe2026hostgalaxiesmergerenvironments}, and the possibility that some LGRBs may arise from progenitor channels distinct from the classical collapsar paradigm \citep{Dong_2025,Ristic_2026}.
These works highlight the increasing complexity of the GRB classification landscape and the growing importance of host-galaxy information in interpreting progenitor channels.

This study tests whether readily available host-galaxy properties can be used as an empirical prioritisation tool for KN follow-up.
To this end, a representative sample of GRB host galaxies spanning all major GRB classes is examined, focusing on those associated with confirmed SNe, or high- or low- confidence candidate KNe.
The dataset compiled from the literature is broad and is intended to be representative of the available GRB host population.
We explore KN-GRB and host galaxy properties in the context of the wider GRB population to identify trends and correlations that could help better understand KN environments and their progenitors.
These property relationships are then used to inform selection and prioritisation of GRB follow-up observations to increase the number of KN candidates observed with limited resources.
A lack of an apparent host galaxy can complicate follow-up observations and the interpretation of afterglow data, but for events where a host is identifiable, studying its properties lends important insight into KN environments and progenitors, and better understanding of the relationship between GRB class and progenitor channel.

The structure of this paper is as follows: Section~\ref{sec: data} describes the data selection, sourcing, and processing methods.
Section~\ref{sec: analysis} outlines the analytical techniques employed to explore host galaxy properties.
The results are presented in Section~\ref{sec: results}, followed by a discussion of their implications in Section~\ref{sec: discussion}, and finally conclusions in Section~\ref{sec: conclusions}.

\section{Data}
\label{sec: data}

\subsection{Sample}

This study assembles a broad sample of 415 GRBs with at least one of the selected host galaxy properties below, comprising 317 LGRBs, 80 SGRBs, and 18 SGRBs-EE.
The resulting dataset reflects the host galaxy properties currently available in the literature. 
No initial cuts on duration or redshift were made, with the intent to explore the full diversity of GRB environments and facilitate comparison with the growing sample of KN candidates across both long and short bursts.
The resulting sample spans the redshift range $0.009 \le z \le 8.23$.
However, where appropriate, redshift‑restricted analyses (z $<1$ and z $<0.5$) are performed to reduce redshift‑dependent completeness differences between GRB classes.
The bursts in the sample were detected between 1997 and 2023 by BATSE, Konus-Wind, BeppoSAX, HETE-2, INTEGRAL, \textit{Fermi}, and \textit{Swift}.
Finally, 38 GRBs with spectroscopically confirmed supernova counterparts (SN-GRBs) are included to provide a collapsar progenitor comparison subsample.

All data are sourced from public catalogues or repositories\footnote{ \url{https://swift.gsfc.nasa.gov/results/batgrbcat/index_tables.html} \\ 
\url{https://user-web.icecube.wisc.edu/~grbweb_public/index.html} \\
\url{https://heasarc.gsfc.nasa.gov/w3browse/swift/swiftgrb.html} \\
\url{https://heasarc.gsfc.nasa.gov/W3Browse/all/batsegrb.html} \\
\url{https://heasarc.gsfc.nasa.gov/W3Browse/fermi/fermigbrst.html} } 
and published literature (see Tables~\ref{tab:datahead_grb} and \ref{tab:datahead_host} for snippets of the data).
All classifications and values are adopted as presented in the source references.
Where multiple measurements exist, values from the largest samples are preferentially selected for consistency.
For further comments on duplicate values and discussion of consistency and comparability, see Appendix \ref{apx:model comparison}.

\begin{table*}
    \centering
    \begin{tabular}{lrrcllrrrrrr}
\toprule
GRB & $T_{90}$ & $T_{90,rc}$ & Class & Feature & Instrument & $HR_{23}$ & $HR_{14}$ & $HR_{24}$ & $HR_{34}$ & z & Reference\footnote{$[1]$ \cite{Fong2022_shortsI}, $[2]$ \cite{Nugent2022_SwiftII}, $[3]$ \cite{Yang2022_211211a}, $[4]$ \cite{Rastinejad2022_211211a}, $[5]$ \cite{Troja2022_211211a}, $[6]$ \cite{Jeong_2024}, $[7]$ \cite{Lu_2022_211227}, $[8]$ \cite{Levan2024_230307a}.} \\
\midrule

\ldots & \ldots & \ldots & \ldots & \ldots & \ldots & \ldots & \ldots & \ldots & \ldots & \ldots & \ldots \\

211106A & 1.750 & --- & S & --- & Swift & --- & --- & --- & --- & --- & [1] \\ 

211211A & 51.370 & 47.728 & L & HC KN & Swift & 1.399 & 7.458 & 4.097 & 2.927 & 0.076 & [1,2,3,4,5,6] \\ 

211227A & 84.000 & 68.403 & L & No SN & Swift & 1.365 & 6.869 & 3.856 & 2.824 & 0.228 & [6,7] \\ 

221120A & 0.640 & 0.592 & S & --- & Swift & 2.225 & 36.058 & 13.109 & 5.892 & 0.080 & [6] \\ 

230307A & 35.000 & 32.876 & L & HC KN & Fermi & --- & --- & --- & --- & 0.065 & [8] \\ 

\ldots & \ldots & \ldots & \ldots & \ldots & \ldots & \ldots & \ldots & \ldots & \ldots & \ldots & \ldots \\
\bottomrule
\end{tabular}

    \caption{Header and excerpt from the GRB property analysis data file. A machine readable version of the full data table is available here: \url{https://github.com/CassidyGM/Data_GRB_KN_SN_hosts}.}
    \label{tab:datahead_grb}
\end{table*}
\begin{table*}
    \centering
    \begin{tabular}{llllrlrlr}
\toprule
GRB & Offset & SFR & Method$_{SFR}$ & sSFR & Metal & Method$_{Z}$ & $M_* [\times10^9]$ & Reference\footnote{$[1]$ \cite{Fong2022_shortsI}, $[2]$ \cite{Nugent2022_SwiftII}, $[3]$ \cite{Yang2022_211211a}, $[4]$ \cite{Rastinejad2022_211211a}, $[5]$ \cite{Troja2022_211211a}, $[6]$ \cite{Jeong_2024}, $[7]$ \cite{Lu_2022_211227}, $[8]$ \cite{Levan2024_230307a}.}  \\
\midrule

\ldots & \ldots & \ldots & \ldots & \ldots & \ldots & \ldots & \ldots & \ldots \\

211106A & 0.790${\pm0.290}$ & --- & --- & --- & --- & --- & --- & [1] \\ 

211211A & 7.920$^{+0.029}_{-0.040}$ & 0.070${\pm0.010}$ & SED & 0.000 & 0.204$^{+0.047}_{-0.075}$ & SED & 0.692$^{+0.179}_{-0.075}$ & [1,2,3,4,5,6] \\ 

211227A & 20.470${\pm14.470}$ & --- & --- & --- & --- & --- & --- & [6,7] \\ 

221120A & --- & --- & --- & --- & --- & --- & --- & [6] \\ 

230307A & 38.900 & 0.547${\pm0.300}$ & H alpha & 23.0802 & 0.324${\pm0.144}$ & NII & 2.370$^{+0.240}_{-0.350}$ & [8] \\ 

\ldots & \ldots & \ldots & \ldots & \ldots & \ldots & \ldots & \ldots & \ldots \\
\bottomrule
\end{tabular}

    \caption{Header and excerpt from the host galaxy property analysis data file.  A machine readable version of the full data table is available here: \url{https://github.com/CassidyGM/Data_GRB_KN_SN_hosts}.}
    \label{tab:datahead_host}
\end{table*}

\subsection{Property Selection}

\begin{figure*}
    \centering
    \begin{subfigure}[b]{0.45\linewidth}
        \centering
        \includegraphics[width=\textwidth]{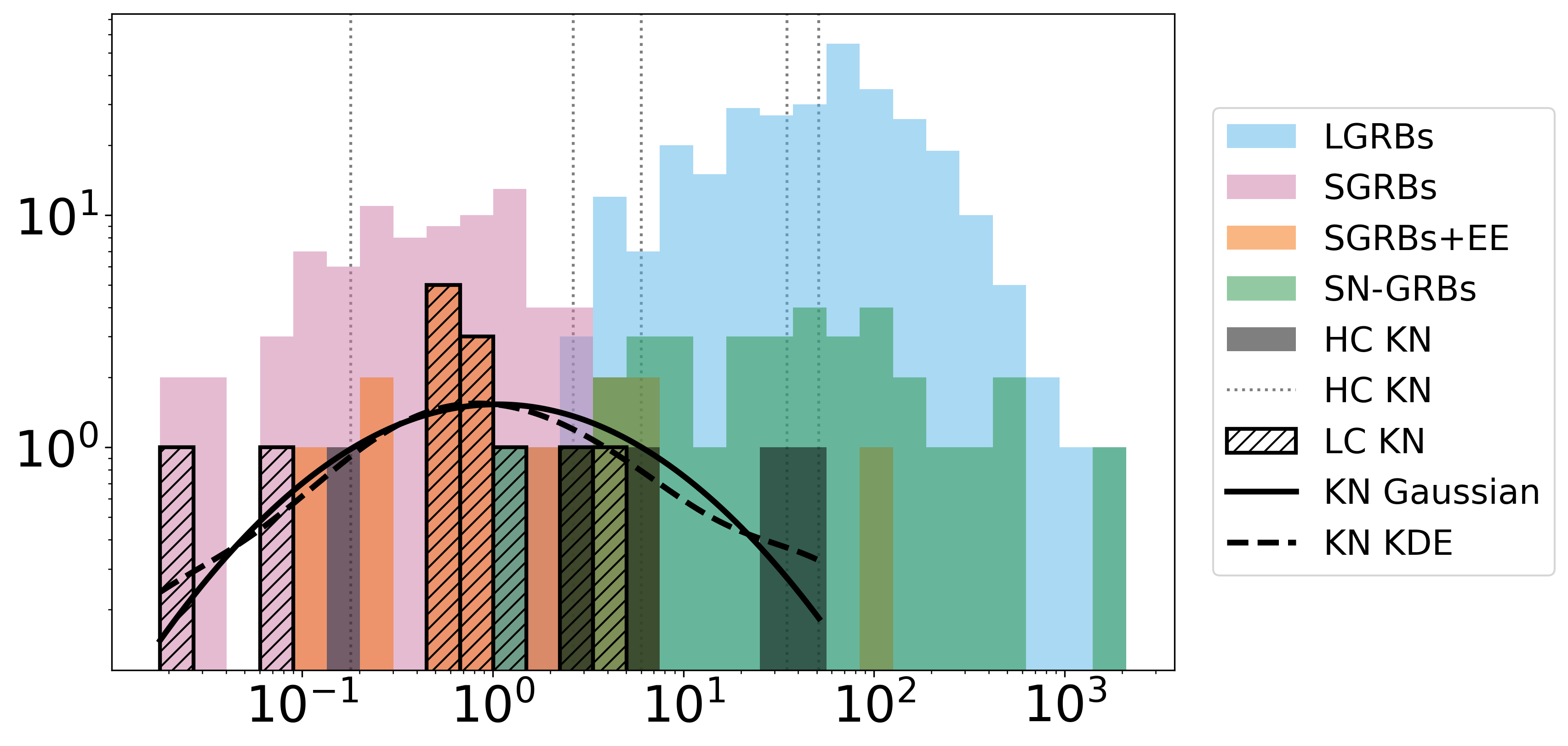}
        \caption{$T_{90}$ [s]}
        \label{fig:hist T90}
    \end{subfigure}
    \hfill
    \begin{subfigure}[b]{0.45\linewidth}
        \centering
        \includegraphics[width=\textwidth]{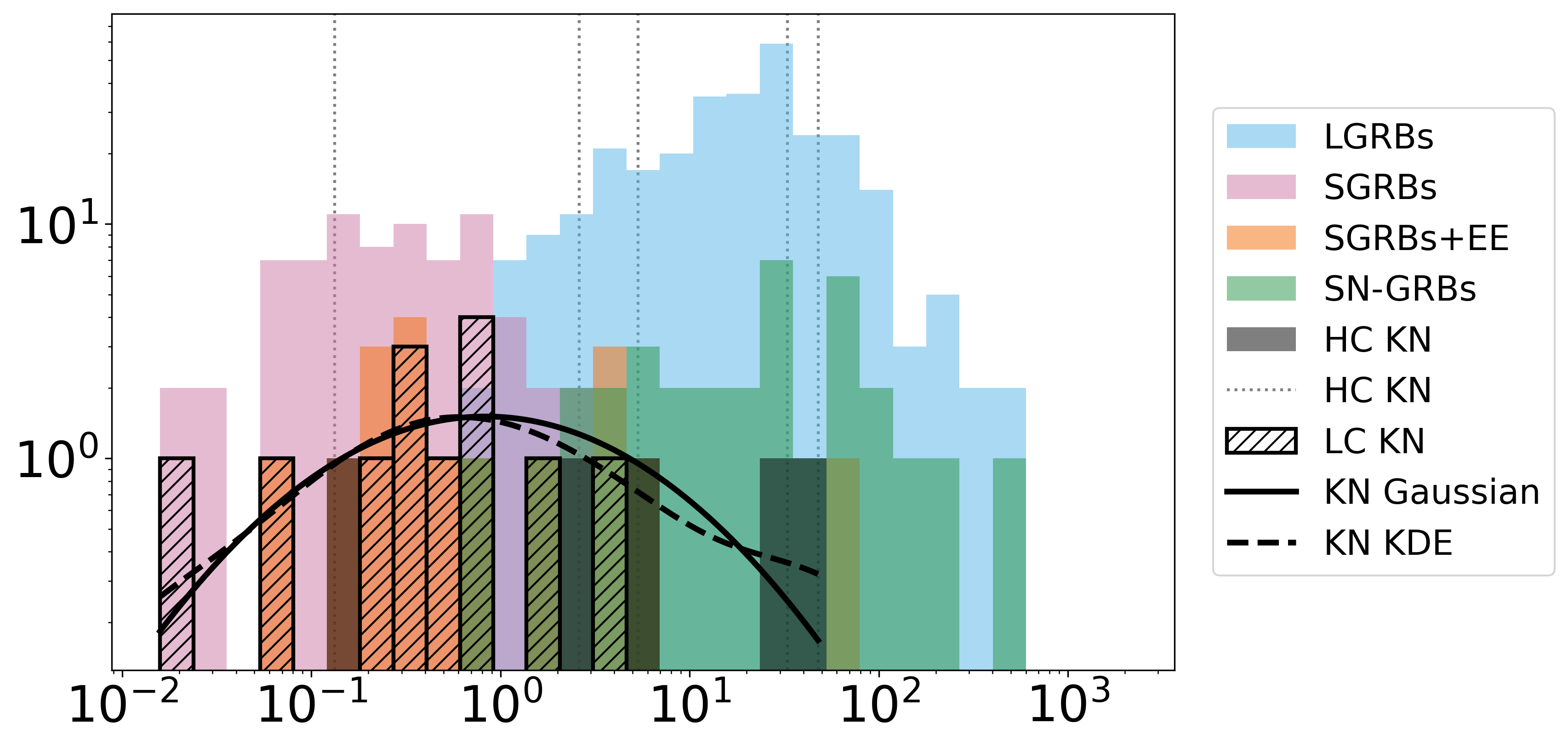}
        \caption{$T_{90}$ [s], redshift corrected}
        \label{fig:hist T90 rc}
    \end{subfigure}
    \vspace{1em}
    \begin{subfigure}[b]{0.45\linewidth}
        \centering
        \includegraphics[width=\textwidth]{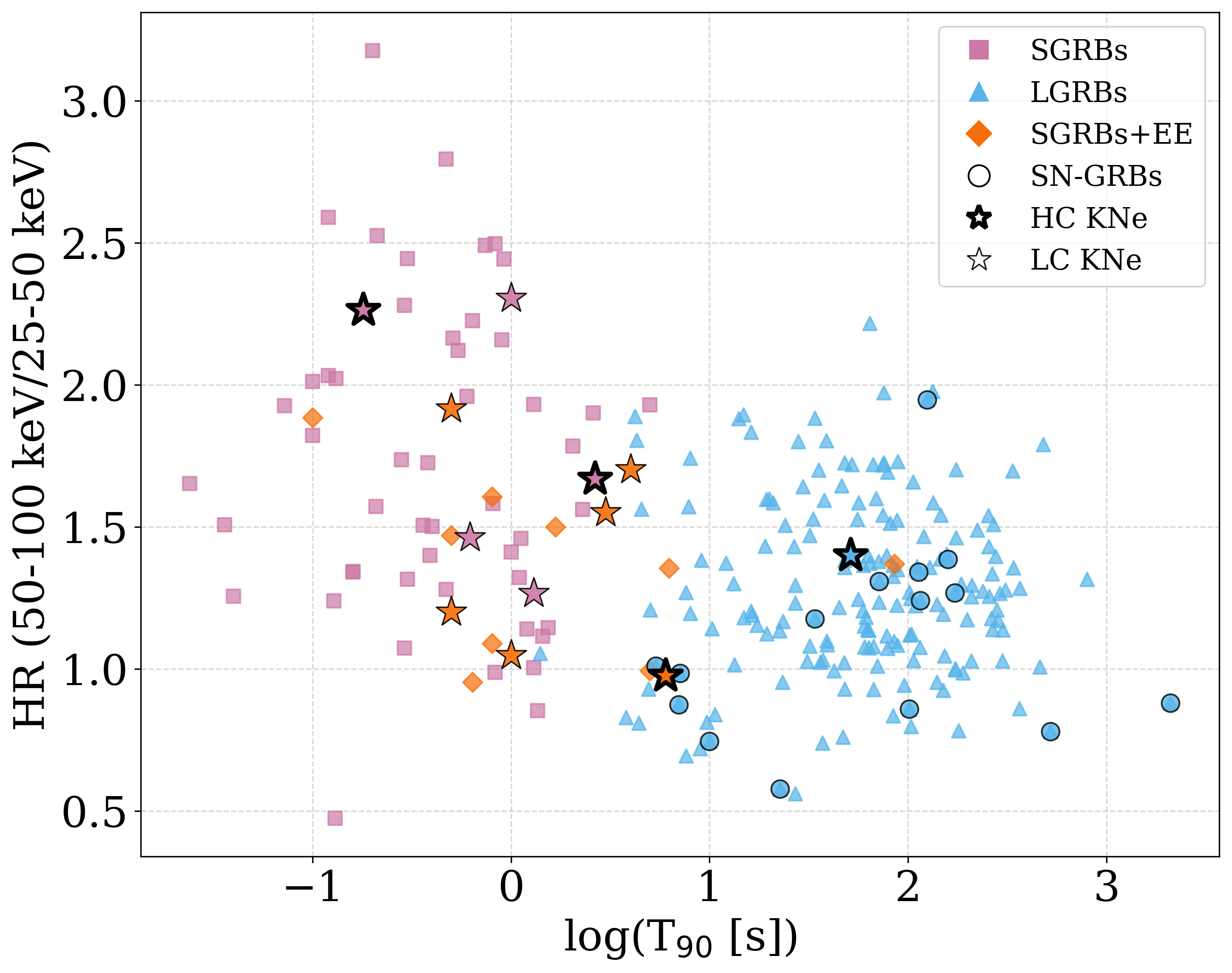}
        \caption{$T_{90}$ vs.\,{\it Swift} 50-100 and 25-50 keV hardness ratio (HR).}
        \label{fig:T90 v hr}
    \end{subfigure}
    \hfill
    \begin{subfigure}[b]{0.45\linewidth}
        \centering
        \includegraphics[width=\textwidth]{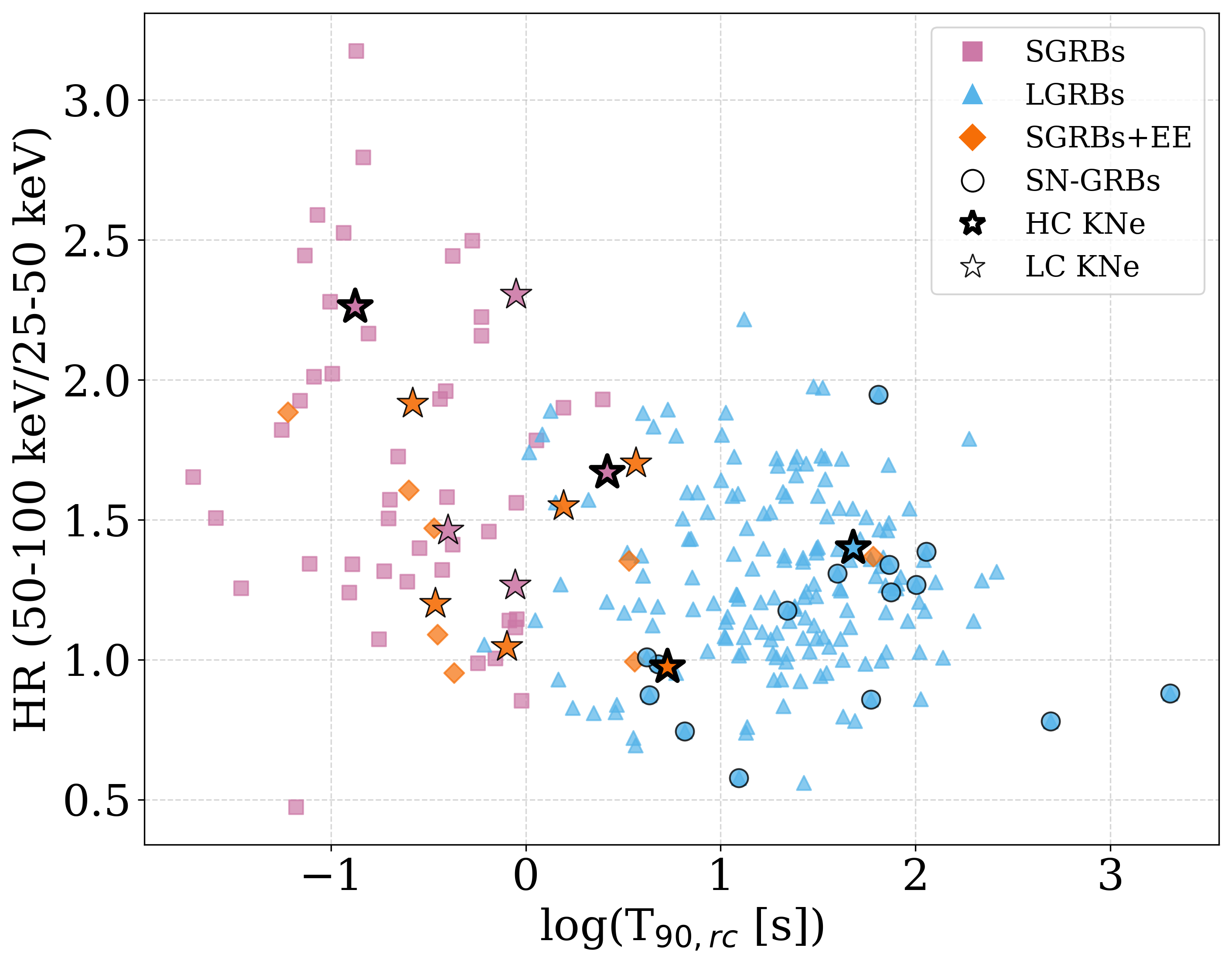}
        \caption{Similar to panel (c) but with redshift corrected $T_{90}$.}
        \label{fig:T90rc v hr}
    \end{subfigure}
    \vspace{-0.3cm}
    \caption{Observer-frame (left panels {\it (\ref{fig:hist T90} and \ref{fig:T90 v hr})}) and redshift-corrected (right panels {\it (\ref{fig:hist T90 rc} and \ref{fig:T90rc v hr})}) histograms and scatter plots for T$_{90}$ and {\it Swift} 50-100 keV and 25-50 keV band hardness ratios (HR) for our GRB sample. 
    Blue shows LGRBs, pink shows SGRBs, orange shows SGRBs-EE.
    In the histograms, green indicates SN-GRBs, hatched grey low-confidence (LC) KNe, and full shaded grey high-confidence (HC) KNe (further highlighted by dotted vertical lines). 
    Additionally, Gaussian (solid line) and KDE (dashed line) fits of the total KN sample are shown in the histograms to illustrate the distributions of the KNe.
    In the scatter plots LGRBs are shown as blue triangles, SGRBs as pink squares, and SGRB-EE as orange diamonds. KNe are shown as stars, coloured by their GRB duration class, with thick borders differentiating the HC KNe. Similarly, SN-GRBs are shown as circles and coloured by their GRB duration class.
    The T$_{90}$ values for GW170817 and the four other HC KN candidates are emphasised with vertical lines on the histograms.
    The right panels show the increased overlap in the redshift-corrected SGRB and LGRB T$_{90}$ distributions compared to the conventional observer-frame distributions (here, HRs are not modified for redshift). This work uses the reported (conventional observer-frame) values in the literature and not the redshift corrected values.}
    \label{fig:t90 v t90rc}
\end{figure*}

For each GRB, the prompt duration ($T_{90}$), class, and hardness ratios (HR) are included.
$T_{90}$ is defined as the time interval over which the burst emits from 5\% to 95\% of its total measured counts \citep{Kouveliotou1993_twoclasses}.
Burst class distinguishes between LGRBs, SGRBs, and SGRB-EE events.
For \textit{Swift}/BAT, hardness ratios are defined as fluence ratios between detector energy channels \citep{sakamoto_global_2008}. 
We use 15–25 keV, 25–50 keV, 50–100 keV, and 100–350 keV bands, yielding the $HR_{14}$, $HR_{23}$, $HR_{24}$, and $HR_{34}$ combinations.
The duration and classifications are taken either from the literature or directly from the observing instrument, while the HR values are computed from best-fit spectral models in the \textit{Swift}/BAT catalogue.
For SGRB-EE events, $T_{90}$ refers to the main prompt spike, excluding the extended tail. For GRB~170817A, hardness ratios are adopted from \citet{Goldstein_2017} and transformed to \textit{Swift} bands for consistency.
Figure~\ref{fig:t90 v t90rc} presents the T$_{90}$ and HR$_{23}$ for the full sample, both as observed and with redshift-corrected T$_{90,rc}$.
Only the reported observer-frame T$_{90}$ values are used in the analysis.

Six host galaxy properties are considered here:
(1) redshift, (2) offset, (3) SFR, (4) stellar mass, (5) sSFR, (6) metallicity.
They each have measurements available for a significant fraction of the sample considered.
These quantities are typically derived as follows:
(1) the adopted redshift ($z$), for consistency is chosen to be that of the host galaxy,
(2) the projected offset, computed as the angular separation between the afterglow and host centroid in physical kpc \citep{Bloom2002_hosts},
(3) star-formation rate (SFR), measured in $M_\odot\,\mathrm{yr}^{-1}$, tracing the current level of star formation of the galaxy and is typically derived from either spectral emission line luminosities or by fitting the spectral energy distributions (SEDs) to multi-band photometry,
(4) stellar mass ($M_*$) of the host galaxy, measured in $M_\odot$, typically calculated by SED fitting, 
(5) specific star formation rate (sSFR), defined as the ratio of SFR divided by $M_*$ and measured in $\mathrm{yr}^{-1}$, which is useful for understanding the star formation 'density' and current star formation efficiency,
(6) host metallicity ($Z$), reported in $Z_\odot$, characterising the chemical enrichment of the galaxy and is typically determined from emission line ratios, most commonly involving hydrogen and oxygen \citep{2003MNRAS.344.1000B,Kewley_metal,Conroy_sed,2012ARA&A..50..531K_sfr,walcher_sed}. Where available, the literature provided uncertainties and measurement approach is indicated.

Additional host properties were also considered for this analysis, including host‑galaxy classification and morphology such as spiral, elliptical, irregular, and interacting systems, as well as star‑formation activity, for example quiescent versus actively star‑forming classifications inferred from optical spectra.
However, these properties were excluded from this work because they are too sparsely sampled in the literature.
Nevertheless, they remain potentially informative diagnostics of progenitor environment and will be valuable to incorporate in future work as the sample of well‑characterised hosts grows.

Derived host properties (SFR, sSFR, $Z$, $M_*$) depend on the assumptions made in their calculation.
These can include choices of stellar initial mass function (e.g. Salpeter or Chabrier IMF), stellar population synthesis model, dust attenuation prescription, and star-formation history assumptions \citep{Conroy_sed,walcher_sed}.
Such choices can introduce systematic differences in the derived values, particularly for quantities such as SFR and $M_*$ \citep[e.g.,][]{Boquien2014}.
The quantities are therefore not re-derived under a uniform model.
Instead, published values are adopted to reflect the heterogeneous outputs typically available to observers in real time.
Homogenised compilations are prioritised where possible, and method-driven scatter and duplicate consistency are assessed in Appendix~\ref{apx:model comparison}.
The emphasis of this work is therefore not on individual measurements, but on ensemble-level distributional trends and their consistency across multiple redshift regimes and statistical approaches.

\subsection{Kilonova Sample}

To construct the KN sample used in this analysis, the literature was searched for any GRB flagged as potentially consistent with KN emission in the afterglow.
Each candidate was evaluated according to the number of independent supporting studies, the cadence and wavelength coverage of observations, and the robustness of model fits.
Eighteen candidate KNe were identified and divided into four confidence classes (see Table~\ref{tab:kn list}). 
These categories are intended to describe the strength of the observational evidence supporting a KN interpretation and do not necessarily reflect the underlying physical progenitor.

\begin{itemize}
    \item \textbf{Diamond}: GRB~170817A, the only KN with joint GW+EM confirmation and densely sampled multi-wavelength photometry.
    \item \textbf{Gold}: Candidates with at least two photometric bands sampled by three or more observations in each band, and whose KN interpretation has been supported by at least two independent studies.
    \item \textbf{Silver}: Candidates with observations in at least two photometric bands and KN interpretations supported by at least two independent studies, but lacking sufficient temporal cadence, multi-band coverage, or photometric sampling for Gold classification.
    \item \textbf{Bronze}: Candidates with at least one published claim of KN features, but which either lack sufficient multi-band coverage or remain subject to substantial disagreement in the literature.
\end{itemize}

\begin{table}[]
    \centering
    \begin{tabular}{c|c|c|c}
Diamond & Gold & Silver & Bronze \\
\hline
170817A & 130603B & 060614  & 050709 \\
 & 160821B & 150424A & 050724A \\
 & 211211A & 200522A & 060505 \\
 & 230307A &  & 061006 \\
 &  &  & 061201 \\
 &  &  & 070714B \\
 &  &  & 070809 \\
 &  &  & 080905A \\
 &  &  & 090510 \\
&  &  & 150101B \\
\end{tabular}

    \caption{All candidate KNe as identified in the literature included in this sample. Events are grouped into Diamond, Gold, Silver, and Bronze based on confidence of KN classification from observational data and model fitting.
    References used to assess the KN confidence of each event are provided in Table~\ref{tab:kn ref}.}
    \label{tab:kn list}
\end{table}

For this study, the diamond and gold groups are treated as high-confidence (HC) KNe, while the silver and bronze groups comprise the broader low-confidence (LC) KN sample.
All confidence groups are included in the analysis to explore whether host galaxy properties can help identify promising KN candidates, and to assess trends across confidence levels. 
By treating KNe as distinct classes rather than subsets of the GRB populations, we can directly compare their host galaxy properties against the broader GRB population and GRBs with SNe. 

GRB 080503 is also identified as a candidate KN, however it is excluded from this study as it has no associated host galaxy \citep{Gao080503,Zhou080503}.

\subsection{Biases and Systematic Uncertainties}
\label{sec:biases}

Compiling a heterogeneous dataset introduces several systematic biases:

\begin{enumerate}
\item \textit{Host association.} Host identifications are adopted directly from the literature without performing an independent associated analysis (such as recalculating probability of chance coincidence values $P_{\mathrm{cc}}$; \cite{Bloom2002_hosts, berger_short_2010}).
This is especially relevant for faint hosts or large offset GRBs. 
\item \textit{Redshift dependent completeness.} The completeness of host galaxy characterisation decreases with redshift. 
Low-$z$ hosts benefit from deeper, multi-band follow-up, leading to more complete property measurements than high-$z$ hosts.
In this dataset, approximately 50\% of SGRBs have redshifts $z < 0.6$, and approximately 75\% have redshifts $z < 1.0$. For SGRBs-EE, approximately 50\% have redshifts $z < 0.5$, and approximately 80\% have redshifts $z < 1.0$.
The KN sample is intrinsically biased to low redshift because KNe are faint and fast-evolving; in our compilation the median redshift of KN candidates is $z_{\rm median}\approx 0.16$, compared to $z_{\rm median}\approx 0.66$ for SGRBs. With current facilities, reliable KN detection is unlikely beyond $z\sim0.4$-$0.8$ \citep[e.g.,][]{Scolnic2018_howmamyKN, Guessoum2018_detectingKN}. 
For these reasons, we examine the full, z $<$ 1.0, and z $<$ 0.5 populations separately in this work.
\item \textit{Method and model heterogeneity.} Derived host properties such as SFR, sSFR, $Z$, and $M_*$ depend on the assumptions adopted during SED fitting, including the IMF, stellar population synthesis models, dust treatment, calibration, and star‑formation history.
Values deriving from similar assumptions are prioritised when possible but the focus of this work is on ensemble trends rather than absolute values.
Values are adopted as reported in the literature.
Where duplicate values are found, preference for homogenised compilations or large internally consistent studies is applied.
Where available, the method or calibration used for each measurement is noted in the sample (Table~\ref{tab:datahead_host}).
These values are also often determined for the galaxy as a whole, rather than for the local environment of the GRB, due to observational methodologies and resolution capabilities.
\item \textit{Potential missed KNe in the GRB sample.} Some GRBs may host undetected or unidentified KNe due to limited follow‑up depth or cadence. This may blur distinctions between KN and non‑KN-GRBs.
\item \textit{SN associations.} The SN-GRB sample is biased toward low redshift due to the choice for spectroscopic confirmation of the SN component, which becomes increasingly difficult at higher redshifts. This may affect comparisons between SN-GRBs and the broader GRB population, especially at higher redshifts where SN associations are less likely to be identified. The sample size of 38 is not exhaustive, and there may be additional SN-GRBs that have not been included due to the lack of spectroscopic confirmation or other factors.
\end{enumerate}

Unless explicitly stated otherwise in the source publications, the reported host properties and classifications are based on optical/near-infrared observations and analyses.

\subsection{Sample Statistics}

Table~\ref{tab:sample_stats} summarises the number of events in each GRB class, and in the $z\le1$ and $z\le0.5$ subsamples used in later analysis. 
These comprise 151 (37\% of whole sample) and 73 (18\% of whole sample) events respectively.

While incomplete for several properties, the dataset is intentionally representative rather than exhaustive, enabling population-level comparisons across GRB subclasses and the KN sample.

\begin{table}[th!]
    \centering
    \begin{tabular}{lrrrr}
        \hline
        Class & No. & \% & No. z$\le$1 & No. z$\le$0.5\\
        \hline
        Long (LGRB) & 317 & 76.4 & 81 & 31 \\
        Short (SGRB) & 80 & 19.3 & 55 & 33 \\
        Short + EE (SGRB-EE) & 18 & 4.3 & 15 & 9 \\
        \hline
        High-confidence KNe & 5 & 1 & 5 & 5 \\
        Low-confidence KNe & 13 & 3 & 12 & 10 \\
        Total KNe & 18 & 4 & 18 & 15 \\
        GRB-SNe & 38 & 9 & 33 & 14 \\
        \hline
    \end{tabular}
    \caption{Summary statistics for the analysis sample, comprising 415 GRBs with identified host galaxy properties. Events are categorised into six GRB groups: LGRB, SGRB, SGRB-EE, high-confidence KNe, low-confidence KNe, and SN-GRBs. 
    Percentage fractions are calculated relative to the total sample size.}
    \label{tab:sample_stats}
\end{table}

Table~\ref{tab:summary stats} presents the mean, standard deviation, and median values for the full sample. 
The completeness of each property within the sample is as follows:

\begin{itemize}
    \item Hardness ratios: 60\%
    \item Redshift: 96\%
    \item Offset: 47\%
    \item SFR: 69\%
    \item sSFR: 54\%
    \item Metallicity: 49\%
    \item Stellar mass: 67\%
\end{itemize}

\begin{table*}
    \centering
    \small
    \setlength{\tabcolsep}{4pt}
    \begin{tabular}{l|rrr|rrr|rrr|rrr|rrr}
\toprule
 Property & \multicolumn{3}{c|}{LGRBs} & \multicolumn{3}{c|}{SGRBs} & \multicolumn{3}{c|}{SGRB-EEs} & \multicolumn{3}{c|}{Non KN-GRBs} & \multicolumn{3}{c}{KN-GRBs}\\
\cmidrule(rrr){2-4}\cmidrule(rrr){5-7}\cmidrule(rrr){8-10}\cmidrule(rrr){11-13}\cmidrule(rrr){14-16}
 & Mean & STD & Med. & Mean & STD & Med. & Mean & STD & Med. & Mean & STD & Med. & Mean & STD & Med. \\
\cmidrule(rrr){2-4}\cmidrule(rrr){5-7}\cmidrule(rrr){8-10}\cmidrule(rrr){11-13}\cmidrule(rrr){14-16}
\hline
$T_{90}$ & 103.56 & 194.90 & 58.88 & 0.75 & 0.82 & 0.40 & 9.24 & 25.31 & 0.80 & 81.89 & 177.83 & 34.80 & 5.58 & 13.22 & 0.88 \\
$HR_{23}$ & 1.28 & 0.31 & 1.25 & 1.74 & 0.56 & 1.73 & 1.36 & 0.30 & 1.37 & 1.38 & 0.42 & 1.32 & 1.57 & 0.40 & 1.53 \\
$HR_{14}$ & 7.01 & 5.67 & 5.19 & 22.51 & 23.80 & 15.14 & 7.98 & 5.74 & 6.93 & 10.24 & 13.39 & 6.11 & 12.42 & 12.58 & 8.05 \\
$HR_{24}$ & 3.70 & 2.19 & 3.14 & 8.46 & 6.59 & 6.90 & 4.13 & 2.21 & 3.88 & 4.70 & 4.03 & 3.54 & 5.68 & 4.00 & 4.33 \\
$HR_{34}$ & 2.65 & 0.93 & 2.50 & 4.24 & 2.02 & 4.00 & 2.85 & 0.93 & 2.83 & 2.99 & 1.38 & 2.68 & 3.32 & 1.44 & 3.03 \\\
z & 2.01 & 1.34 & 1.76 & 0.82 & 0.67 & 0.66 & 0.82 & 0.56 & 0.59 & 1.78 & 1.33 & 1.51 & 0.28 & 0.27 & 0.16 \\
Offset & 2.91 & 4.11 & 1.61 & 14.59 & 18.00 & 6.76 & 16.95 & 16.28 & 12.25 & 7.74 & 13.02 & 2.60 & 14.25 & 18.74 & 7.26 \\
SFR & 20.59 & 46.84 & 5.61 & 9.53 & 15.33 & 3.33 & 4.75 & 3.70 & 2.95 & 17.75 & 41.67 & 4.79 & 2.23 & 3.77 & 1.18 \\
sSFR [1e-09] & 3.62 & 7.48 & 1.16 & 1.80 & 4.39 & 0.40 & 0.67 & 0.94 & 0.22 & 2.85 & 6.43 & 0.84 & 0.38 & 0.56 & 0.11 \\
Metallicity & 0.48 & 0.60 & 0.29 & 0.50 & 0.36 & 0.35 & 0.83 & 0.44 & 0.81 & 0.50 & 0.54 & 0.35 & 0.52 & 0.33 & 0.56 \\
$M_*$ [1e09] & 13.98 & 35.02 & 3.39 & 25.44 & 67.10 & 5.13 & 15.22 & 18.48 & 7.41 & 16.50 & 43.73 & 3.63 & 29.24 & 42.81 & 3.72 \\

\bottomrule
\end{tabular}
    \caption{The Mean, Standard Deviation (STD), and Median (Med.) for the GRBs and host galaxies. These statistics are presented for the whole sample, each GRB Class (LGRBs, SGRBS, and SGRBs-EE), and for the whole group of those with observed KN features and all others (without).}
    \label{tab:summary stats}
\end{table*}

\section{Analysis}
\label{sec: analysis}

This section describes the statistical framework used to evaluate whether host galaxy properties can distinguish KN-GRBs from the broader GRB population and, in particular from SN-GRBs.
Given the modest sample sizes, especially for the KN group, a primarily distributional and non-parametric comparison approach is adopted. This combines qualitative visualisation with statistical tests that make minimal assumptions about the underlying population shapes.
Both univariate (1D) and multivariate (2D) comparisons are performed to assess differences in distribution shapes and to identify regions of host-property space where KN associated hosts preferentially occupy.
For each comparison, all GRBs with measurements available for the relevant variable/s being investigated are included.
As a result, the effective sample size varies between analyses.
Given the small size of the KN sample in several comparisons, the results of these tests are interpreted cautiously and as indicative rather than definitive measures of population-level differences.
Future measurements of missing properties of these host galaxies, and future GRB and KN hosts, will improve these analyses.

\subsection{Univariate (1D) comparisons}

To visualise the distribution of each host property across GRB classes, histograms, simple Gaussian fits, and kernel density estimates (KDEs) are used.
The Gaussian fits provide a convenient parametric descriptor of the distribution, while the KDEs offer a non-parametric estimate that can reveal features such as multi-modality or skewness that may be obscured by histogram binning.
Together, these methods provide complementary insights into the host galaxy population and help visualise substructure across GRB classes.

The Kolmogorov–Smirnov (KS) test is used to quantify whether two samples are consistent with being drawn from the same underlying distribution \citep{kolmogorov1933sulla,smirnov1948table}.
The test is non-parametric and is sensitive to differences in both the location and shape of cumulative distribution functions (CDFs), making no assumptions about the distribution. 
The KS statistic ($D$) measures the maximum separation between CDFs, and the associated $p$-value represents the probability of observing the given $D$ statistic.
A significance threshold of $\alpha = 0.05$ is adopted, and uncertainties are deduced using 1,000 bootstrap resamples of each pairwise comparison between the KN sample and the relevant comparison population (e.g. LGRBs, SGRBs, SGRBs-EE, SN-GRBs, or non-KN GRBs) \citep{efron_bootstrap_1994}.

To evaluate the discriminatory power of individual host properties for identifying KN events, Receiver Operating Characteristic (ROC) curve analysis is performed \citep{fawcett_ROC_2006}.
The KN group is treated as the positive class, and the Area Under the Curve (AUC) provides a scalar measure of discriminatory power, where an AUC of 1.0 indicates perfect discrimination, while a value of 0.5 represents a feature with no discriminatory power, equivalent to random chance.
Because KN-like behaviour may correspond to either higher or lower values of a given property, ROC curves are constructed using both the original variable and its sign-inverted form, and the orientation yielding the larger AUC is retained.
This ensures that all reported AUC values satisfy AUC $\ge 0.5$ and allows consistent interpretation across properties \citep{hanley_rocauc_1982}.
Confidence intervals on AUC values are obtained via 1,000 bootstrap resamples.

\subsection{Multivariate (2D) comparisons}

Many physical differences between GRB host populations may manifest not in individual parameters but in correlations or combinations of properties.
To explore this parameter space, two complementary multivariate methods are used: a 2D extension of the KS test and the Maximum Mean Discrepancy (MMD) test.

The same ROC analysis described above is also applied to pairs of host properties, treating the two-dimensional space as a single feature by taking ratios of the properties.

A two-dimensional extension of the KS test first partitions the combined sample into quadrants defined by the median values of the two variables under consideration.
One–dimensional KS tests are then performed within each populated quadrant for the two samples being compared.
The resulting quadrant-level one-dimensional KS $p$–values are combined using Fisher’s method to yield an aggregate significance value for the full two-dimensional comparison \citep{fisher_statistical_1992}.
This approach provides a practical, non‑parametric extension of the KS test for small and heterogeneous samples, but is sensitive to sparsely populated quadrants. 
Given the small size of the KN sample and the sparsity of some GRB classes (notably SGRB-EE), the 2D KS test can yield inconclusive results when insufficient data populate the relevant quadrants.
To assess robustness, we bootstrap both the KN sample and the comparison population with 1,000 resamples and record the distribution of KS $D$ statistics.

The 2D KS test is complemented by an MMD test, a non-parametric method for comparing multivariate distributions \citep{MMD}.
The test operates under the null hypothesis ($H_0$) that the two samples are drawn from the same distribution and measures the distance between the means of the two distributions in a reproducing kernel Hilbert space.
We adopt a Gaussian radial basis function kernel, defined as $k(x, x') = \exp\left( -\frac{||x - x'||^2}{2\sigma^2} \right)$, where $\sigma$ is the median Euclidean distance between all points in the combined sample.
The corresponding $p$–value is defined as the fraction of permutations yielding an MMD statistic greater than or equal to the observed value.
A small p-value (less than a chosen significance level, for which we choose $\alpha=0.05$) is evidence to reject the null hypothesis and conclude that the two distributions are statistically different.

Given the limited size of the KN and SGRB–EE samples and the exploratory nature of this study, results from both the 2D KS and MMD tests are interpreted conservatively.
Rather than relying on formal significance alone, the multivariate tests are interpreted together in conjunction with visual inspection of the joint distributions and consistency across multiple property pairs.
For GRB follow-up prioritisation, we consider human‑interpretable regions that retain all or the bulk of known KN candidates (in a similar manner to high-redshift galaxy colour-colour selection, for example) and that are robust to moderate data incompleteness.

The training of supervised classifiers or machine-learning models is deliberately avoided due to the high-confidence KN sample being too small.
It would not support statistically stable decision boundaries, and the resulting models would be sensitive to class imbalance, redshift bias, and heterogeneous measurement errors.

\subsection{Redshift dependent selection effects}

Redshift strongly influences GRB detection (specifically across the duration classes) and host-property completeness.
Many host properties such as the SFR, $Z$ and $M_*$ evolve with redshift and are also subject to redshift-dependent observational completeness. 
Because KNe are intrinsically faint and the KN candidate sample is strongly biased toward low redshift, apparent separation in the full-sample distributions may be driven by selection effects rather than intrinsic physical differences.

To test the robustness of the analysis, key comparisons are repeated with the redshift-restricted subsamples at z $< 0.5$ and z $<1.0$.
The z $<0.5$ cut encompasses the majority of high-confidence KN events, approximates a practical detection regime for KN follow-up with current facilities and is where all GRB classes are largely complete.
The z $<1.0$ provides a larger comparison sample for analysis over a redshift regime that includes the bulk of the GRB populations.

\section{Results}
\label{sec: results}

In this section we present the results of our analyses of GRB host galaxy properties across GRB classes, highlighting features that distinguish KN hosts from the broader population.
Additional information and plots are provided in Appendix \ref{apx:tables} and Appendix \ref{apx:plots} respectively.
Further additional information and full statistical results, in particular for the z $<0.5$ sample, can be found in supplementary materials.

\subsection{Univariate Analysis}

\begin{figure*}[h!]
    \centering
    \begin{subfigure}[b]{0.3\linewidth}
        \centering
        \includegraphics[width=\textwidth]{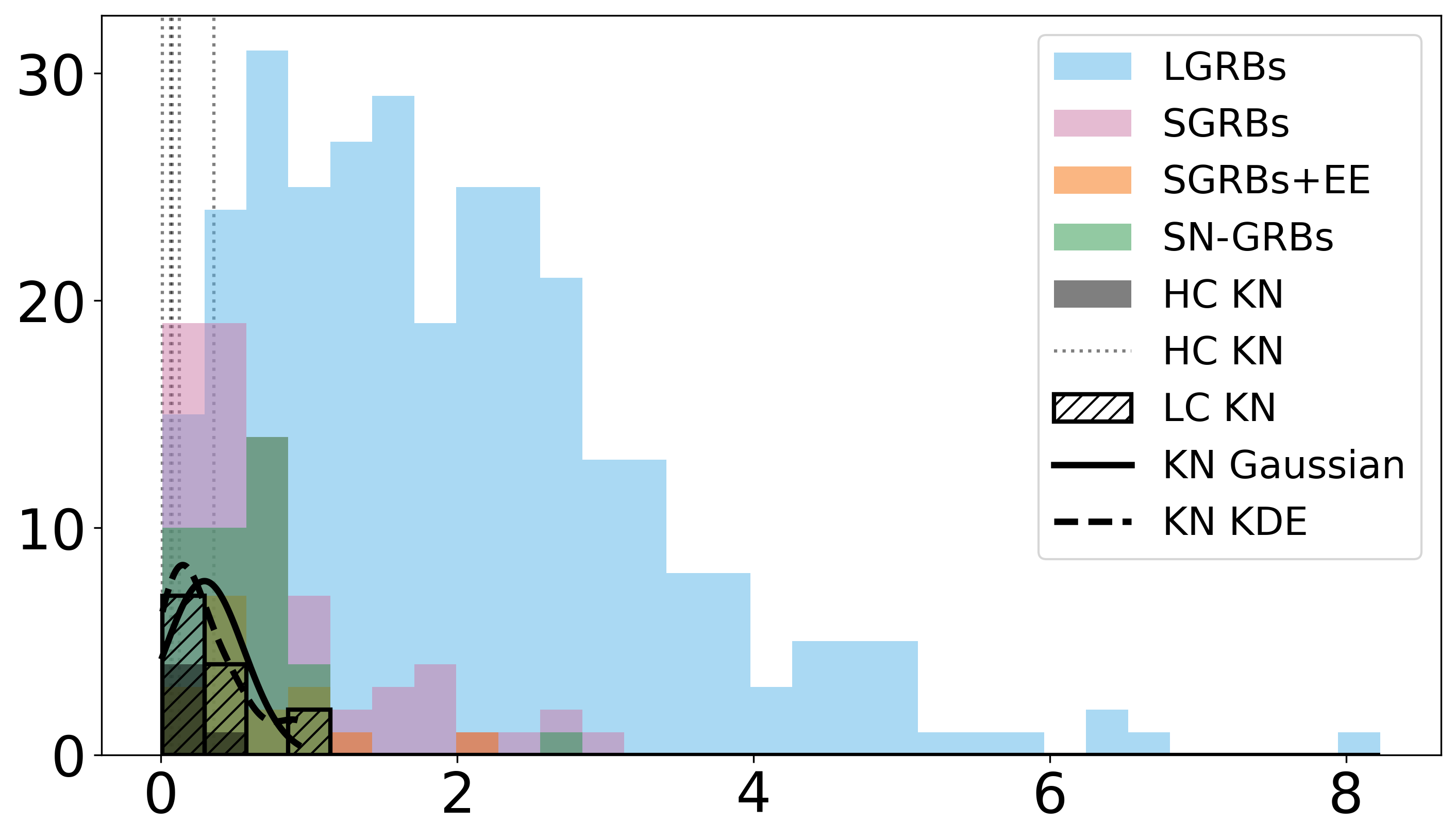}
        \caption{Redshift ($z$)}
        \label{fig: grb z hist}
    \end{subfigure}
    \hfill
    \begin{subfigure}[b]{0.3\linewidth}
        \centering
        \includegraphics[width=\textwidth]{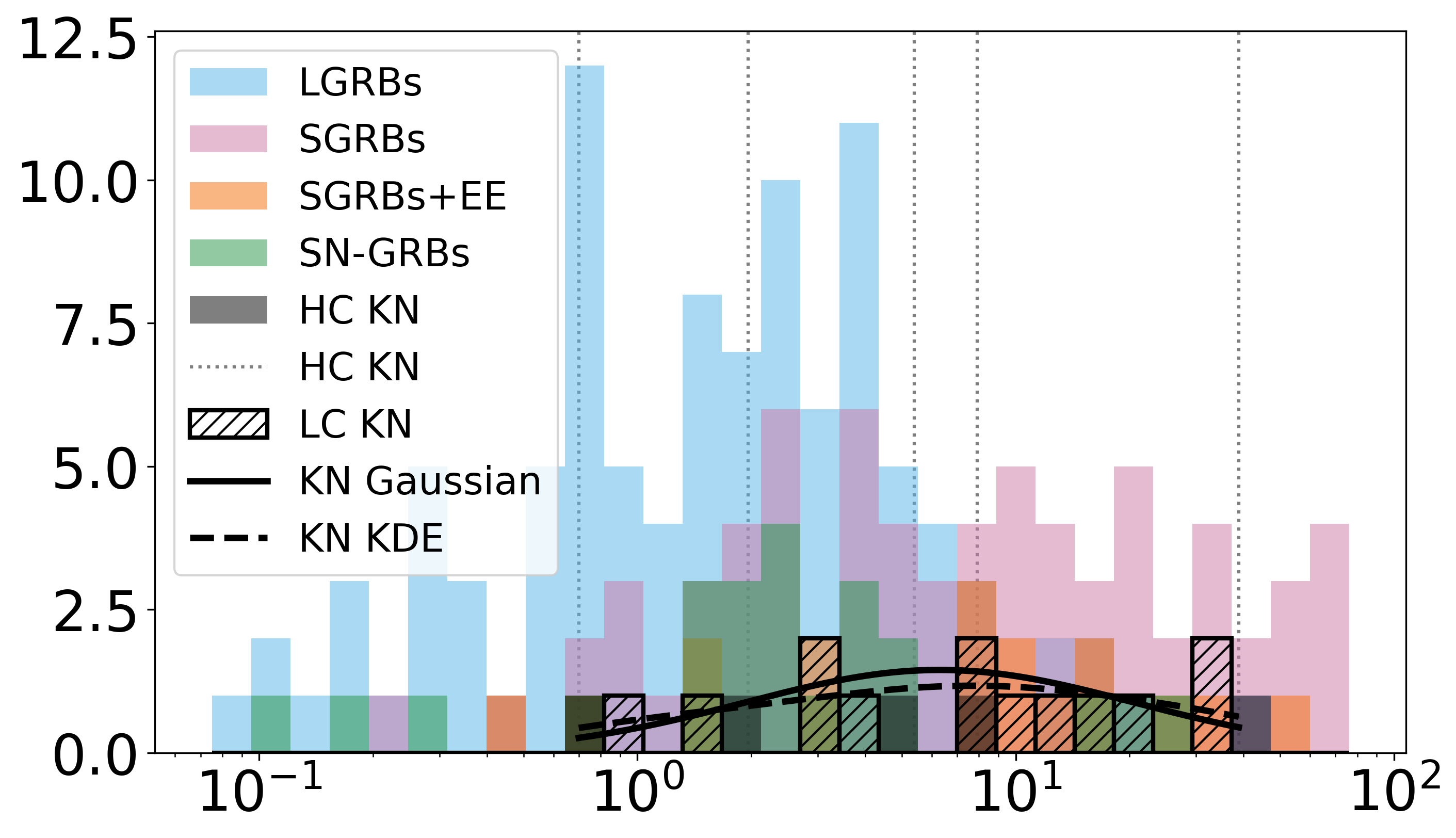}
        \caption{Projected offset [kpc]}
        \label{fig: grb offset hist}
    \end{subfigure}
    \hfill
    \begin{subfigure}[b]{0.3\linewidth}
        \centering
        \includegraphics[width=\textwidth]{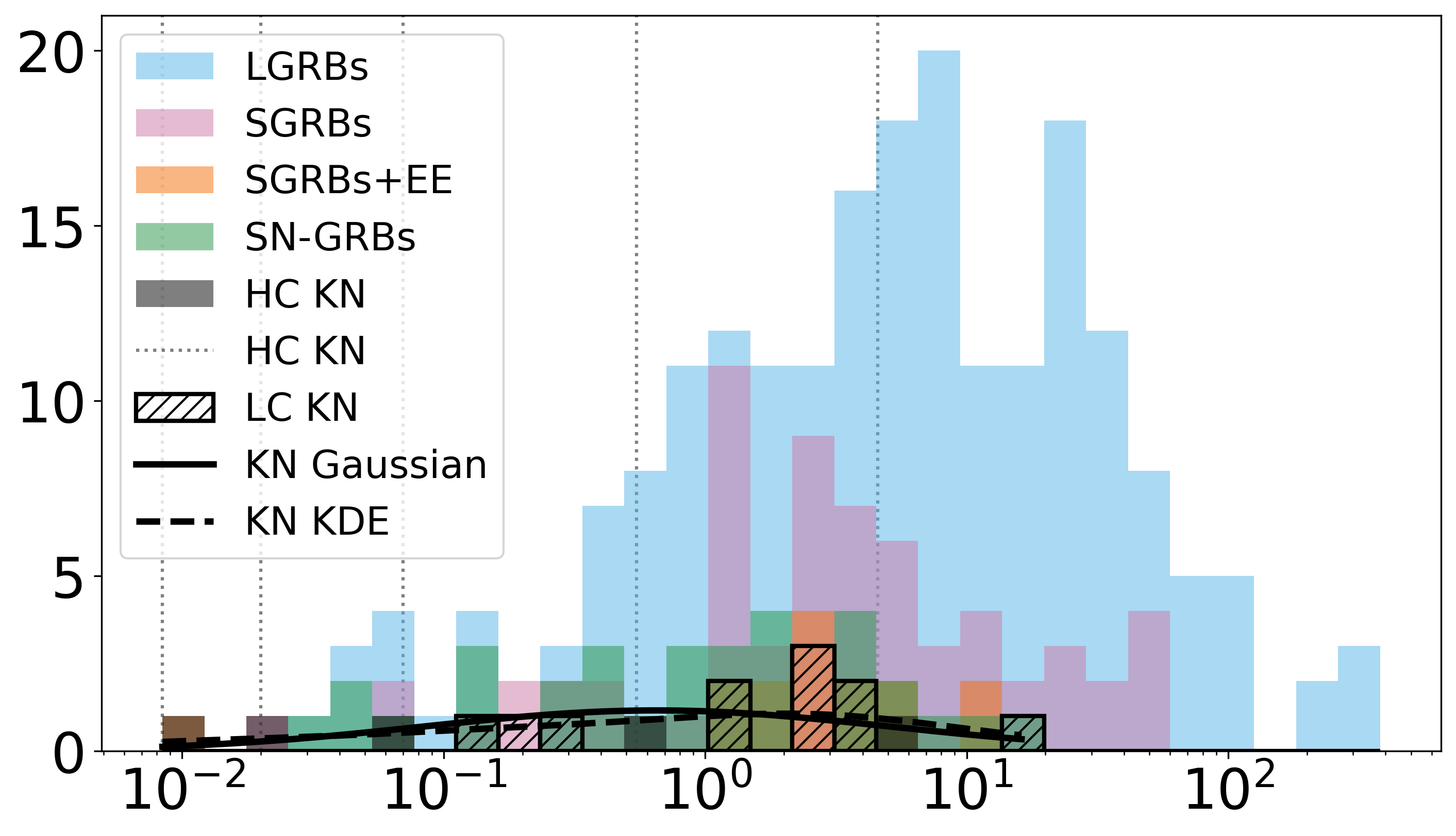}
        \caption{Star formation rate (SFR) [$M_\odot\,\mathrm{yr}^{-1}$]}
        \label{fig: grb sft hist}
    \end{subfigure}

    \vspace{1em} 

    \begin{subfigure}[b]{0.3\linewidth}
        \centering
        \includegraphics[width=\textwidth]{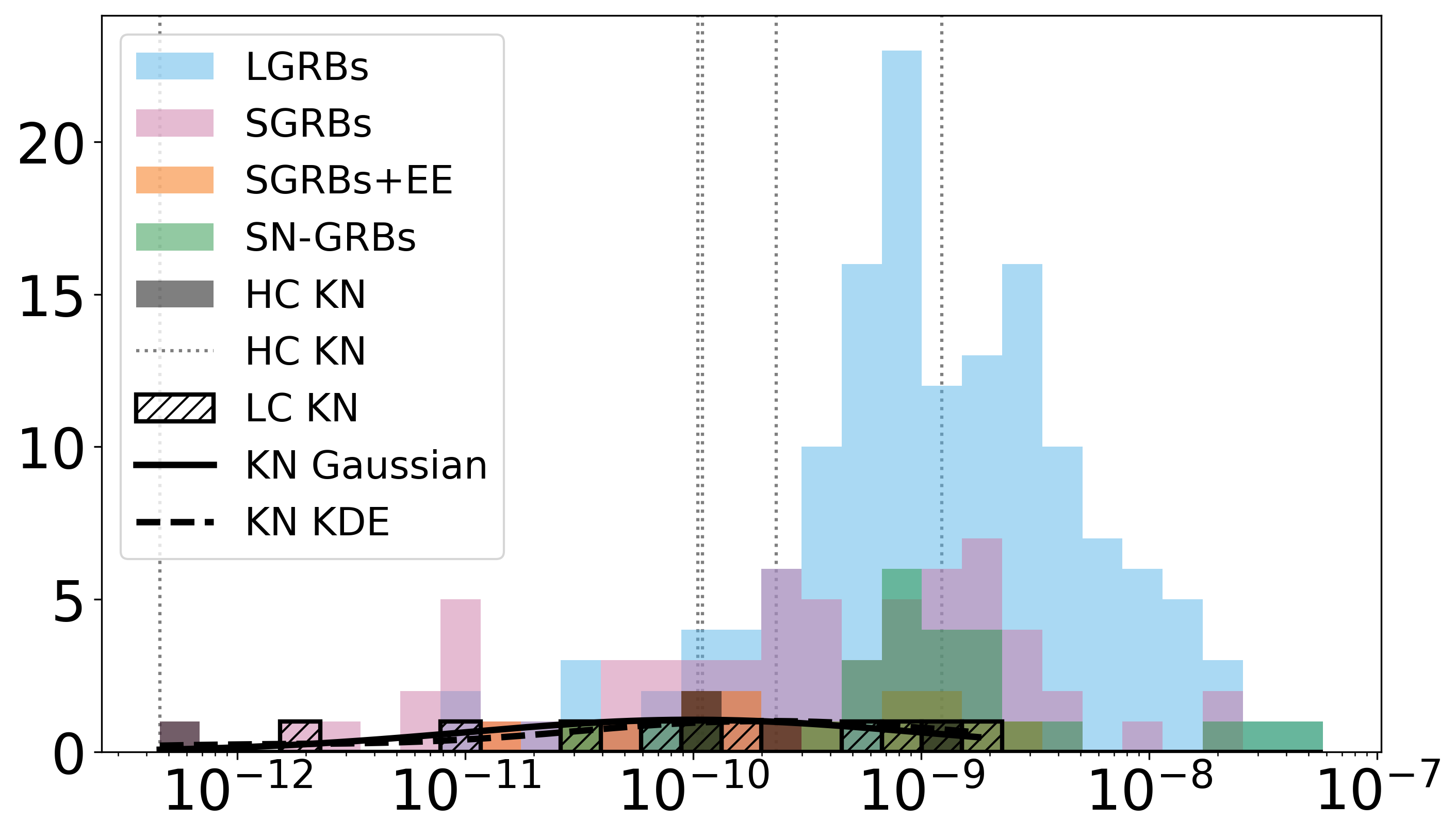}
        \caption{Specific SFR (sSFR) [$\mathrm{yr}^{-1}$]}
        \label{fig: grb ssfr hist}
    \end{subfigure}
    \hfill
    \begin{subfigure}[b]{0.3\linewidth}
        \centering
        \includegraphics[width=\textwidth]{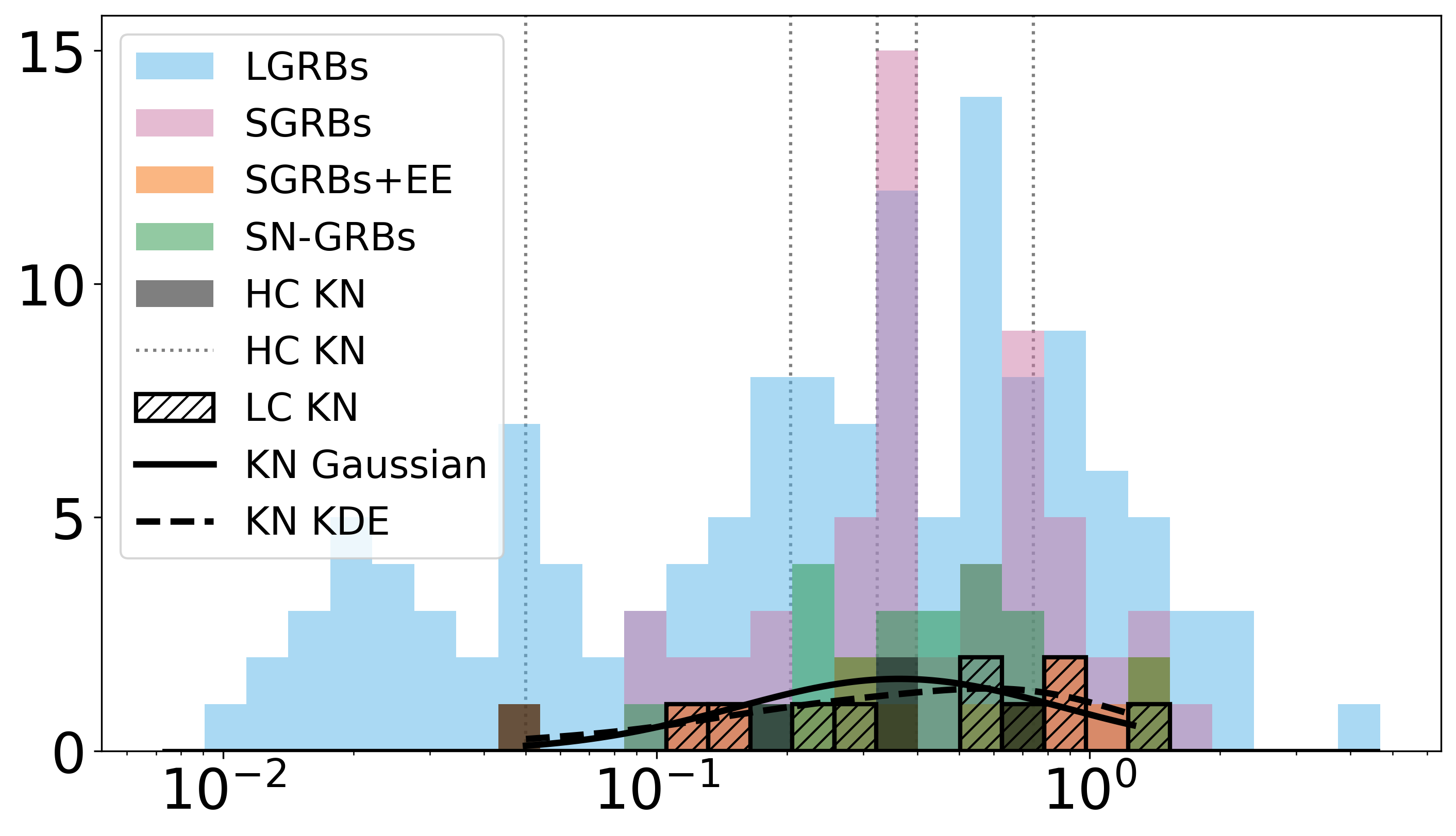}
        \caption{Metallicity ($Z$) [$Z_\odot$]}
        \label{fig: grb metal hist}
    \end{subfigure}
    \hfill
    \begin{subfigure}[b]{0.3\linewidth}
        \centering
        \includegraphics[width=\textwidth]{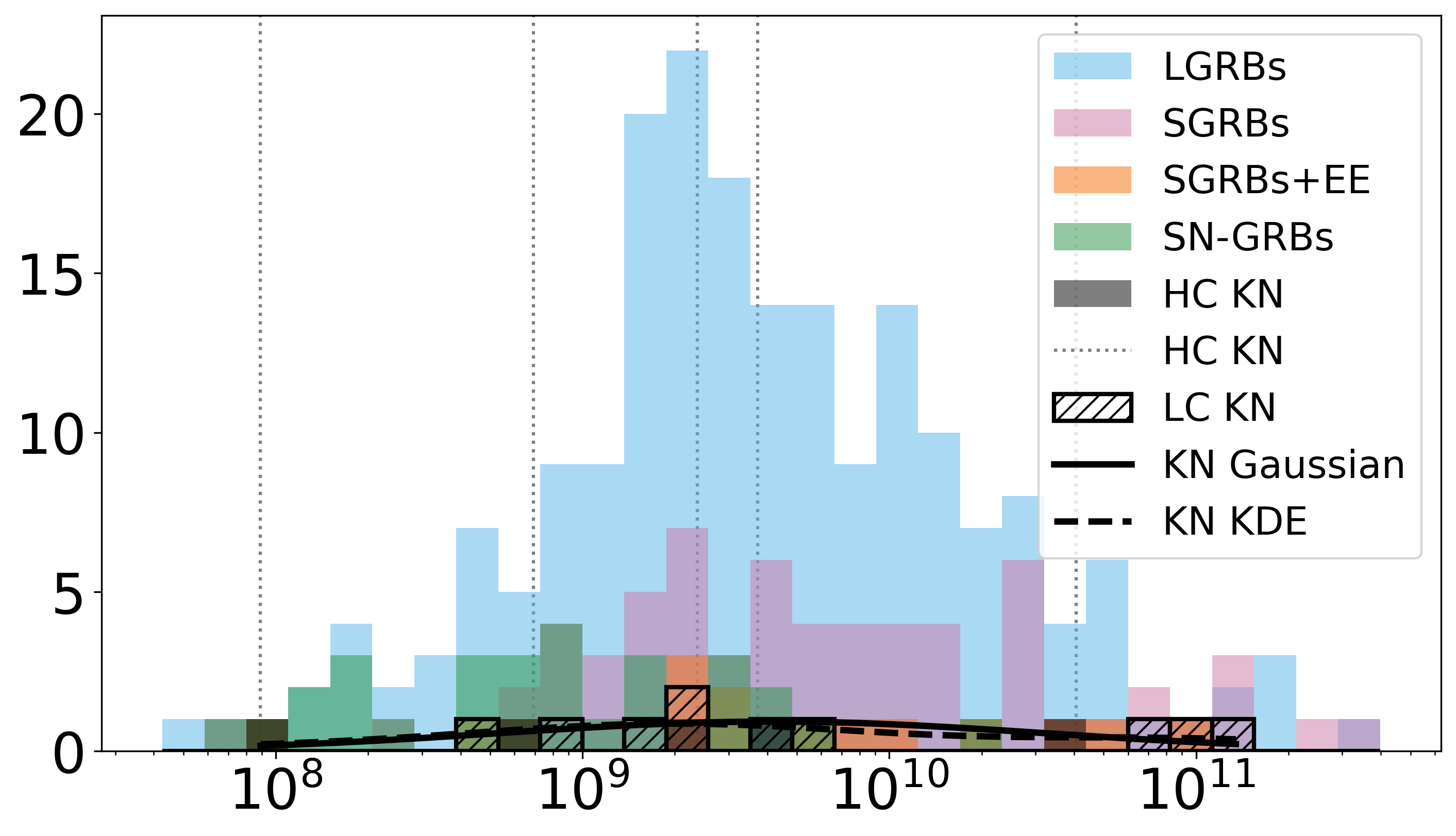}
        \caption{Galaxy stellar mass ($M_*$) [$M_\odot$]}
        \label{fig: grb mass hist}
    \end{subfigure}
    \caption{Histograms of host galaxy properties for the full dataset (415 GRBs). LGRBs are shown in blue, SGRBs in pink, and SGRB-EE in orange. SNe are shown in green, while HC KNe are shown in dark grey (and vertical dotted lines for additional ease) and LC KNe in black hatched. Gaussian and KDE fits are applied to the total KN group (solid and dashed curves respectively).}
    \label{fig:single-hist}
\end{figure*}

\begin{figure*}[h!]
    \centering
    \begin{subfigure}[b]{0.3\linewidth}
        \centering
        \includegraphics[width=\textwidth]{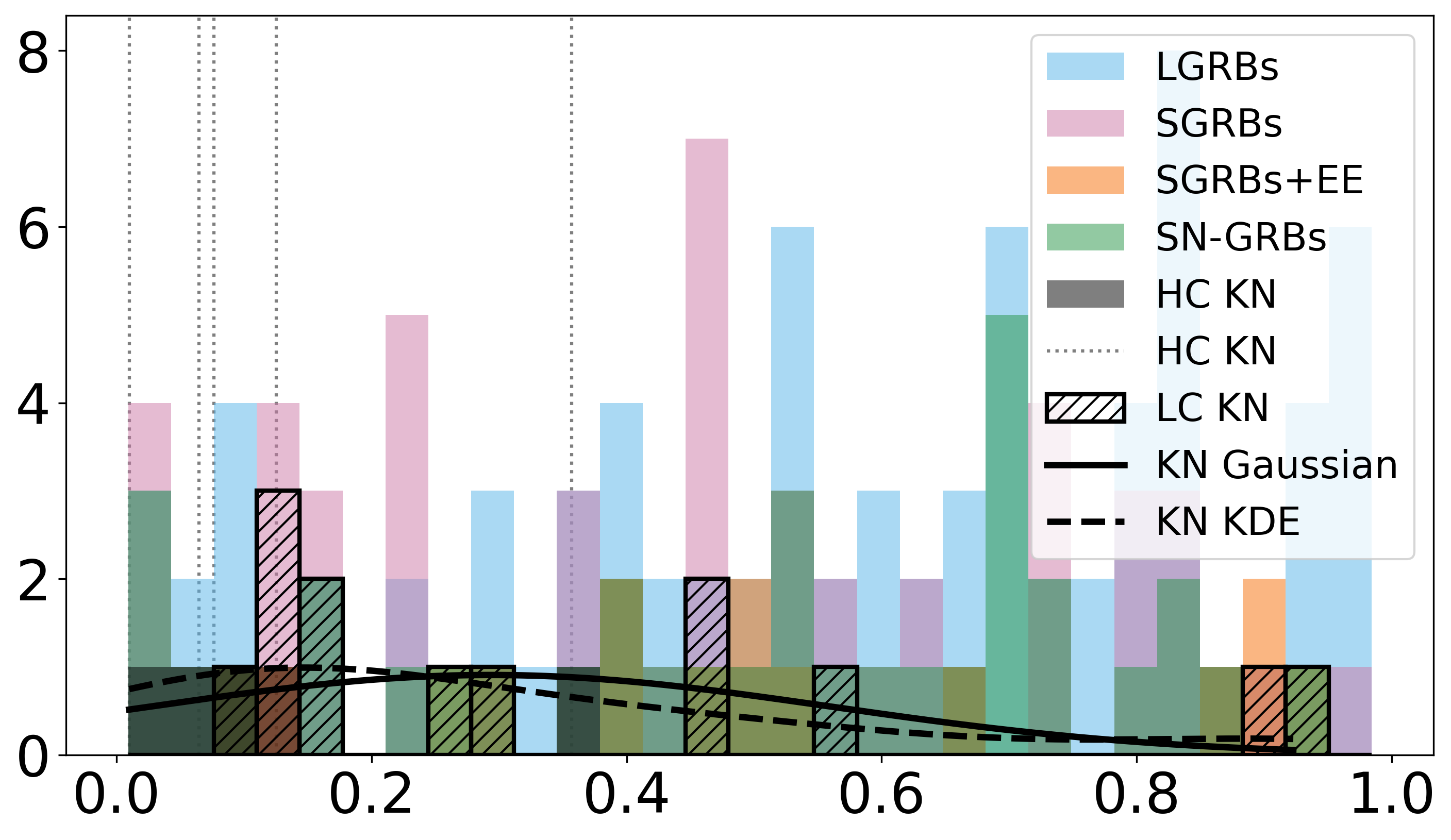}
        \caption{Redshift ($z$)}
        \label{fig: kn z1 z hist}
    \end{subfigure}
    \hfill
    \begin{subfigure}[b]{0.3\linewidth}
        \centering
        \includegraphics[width=\textwidth]{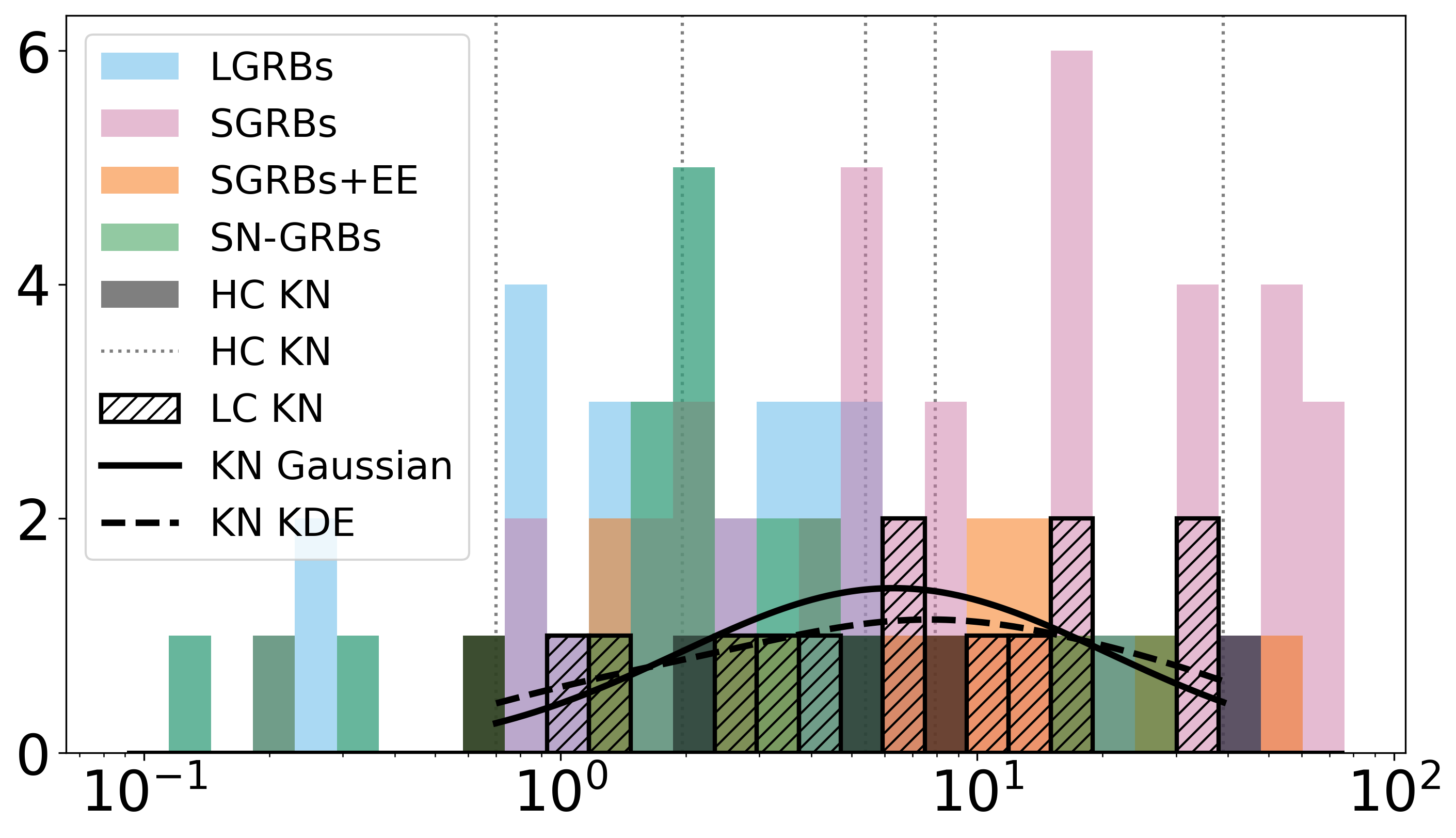}
        \caption{Projected offset [kpc]}
        \label{fig: kn z1 offset hist}
    \end{subfigure}
    \hfill
    \begin{subfigure}[b]{0.3\linewidth}
        \centering
        \includegraphics[width=\textwidth]{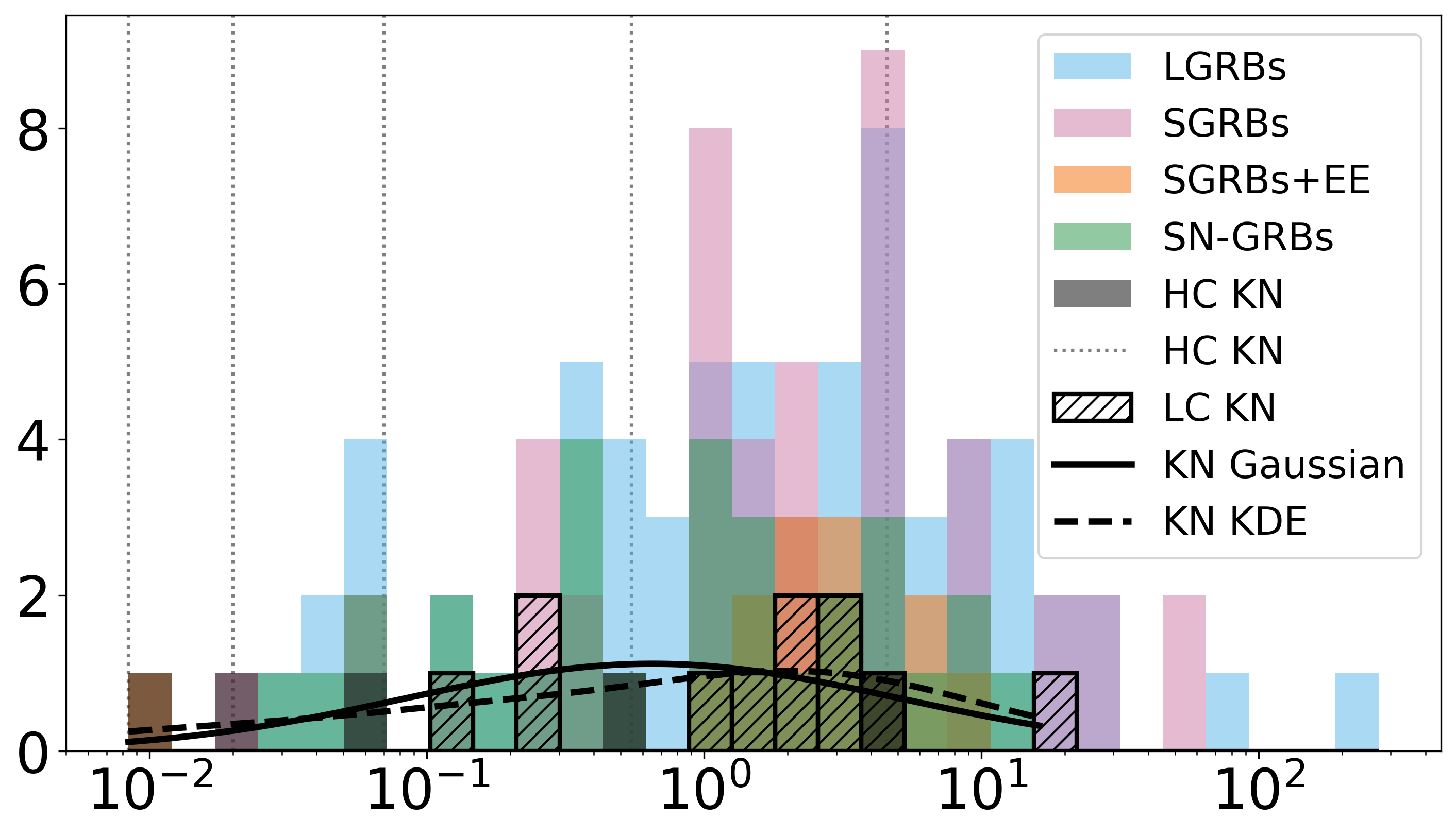}
        \caption{Star formation rate (SFR) [$M_\odot\,\mathrm{yr}^{-1}$]}
        \label{fig: kn z1 sft hist}
    \end{subfigure}

    \vspace{1em} 

    \begin{subfigure}[b]{0.3\linewidth}
        \centering
        \includegraphics[width=\textwidth]{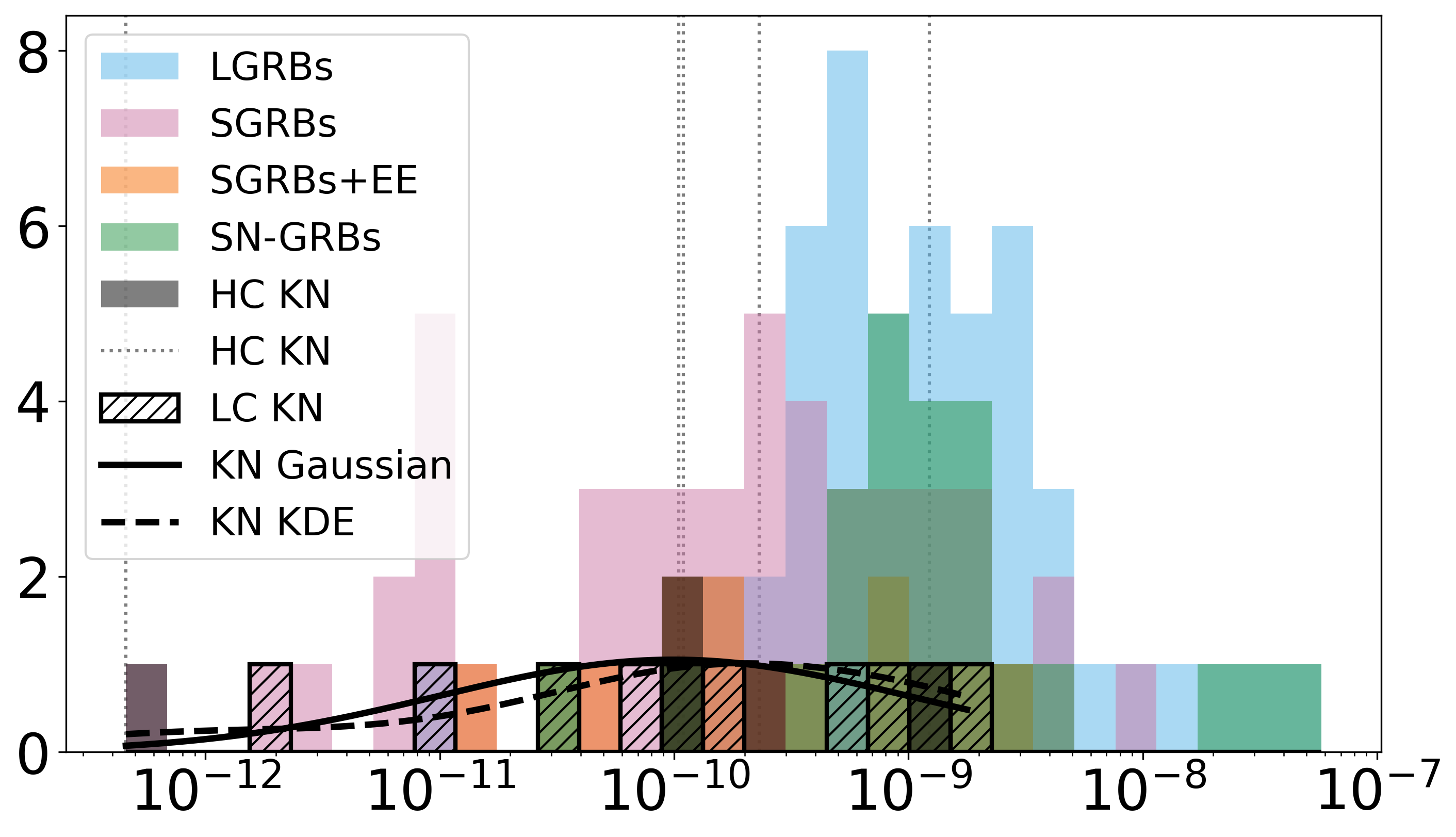}
        \caption{Specific SFR (sSFR) [$\mathrm{yr}^{-1}$]}
        \label{fig: kn z1 ssfr hist}
    \end{subfigure}
    \hfill
    \begin{subfigure}[b]{0.3\linewidth}
        \centering
        \includegraphics[width=\textwidth]{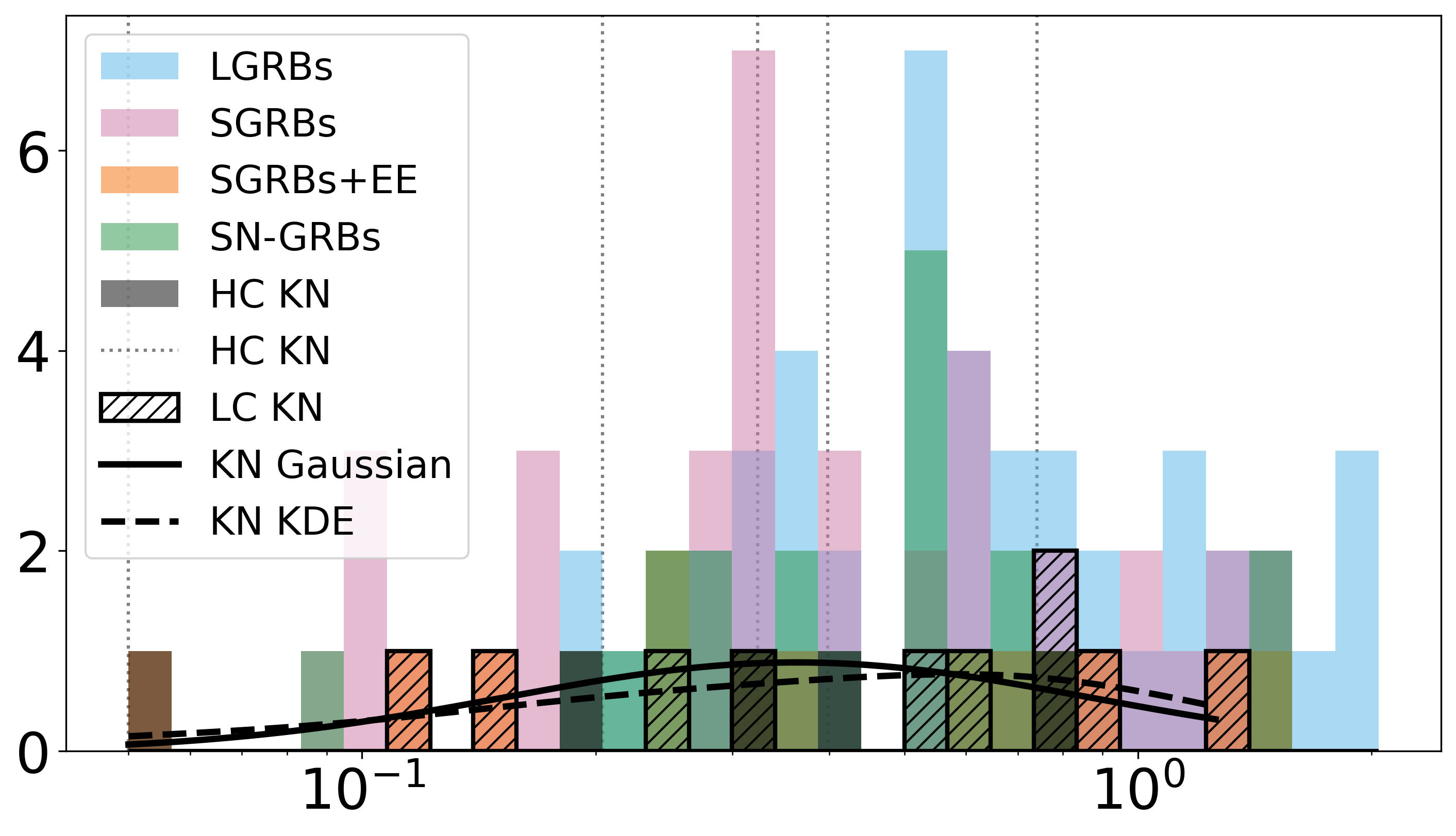}
        \caption{Metallicity ($Z$) [$Z_\odot$]}
        \label{fig: kn z1 metal hist}
    \end{subfigure}
    \hfill
    \begin{subfigure}[b]{0.3\linewidth}
        \centering
        \includegraphics[width=\textwidth]{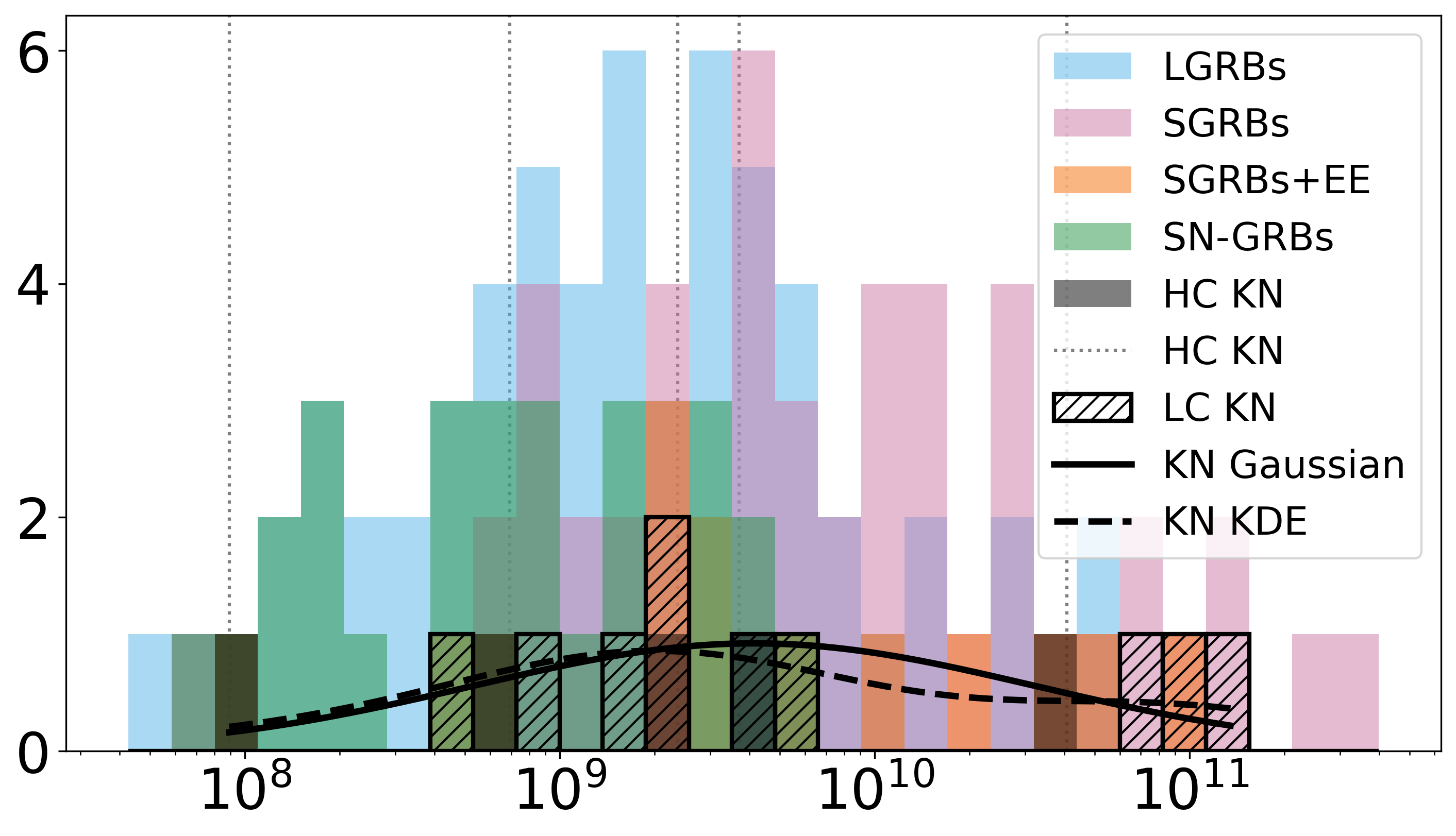}
        \caption{Galaxy stellar mass ($M_*$) [$M_\odot$]}
        \label{fig: kn z1 mass hist}
    \end{subfigure}
    \caption{Histograms of host galaxy properties for the dataset with z $<1$ (151 GRBs). LGRBs are shown in blue, SGRBs in pink, and SGRB-EE in orange. SNe are shown in green, while HC KNe are shown in dark grey (and vertical dotted lines for additional ease) and LC KNe in black hatched. Gaussian and KDE fits are applied to the total KN group (solid and dashed curves respectively).}
    \label{fig:single-hist z1}
\end{figure*}

To isolate host‑galaxy properties associated with KNe from those characteristic of collapsar environments, KN hosts are first compared directly to SN-GRBs and all GRB classes visually.
Figures~\ref{fig:single-hist} and \ref{fig:single-hist z1} illustrate the 1D distributions of host galaxy properties for the full GRB sample over all redshifts and z $<1$ subset, with the KN- and SN-GRB distributions overlaid.
These histograms present the observationally accessible parameter space from which the KN candidates are drawn and form the baseline for later comparisons.
The overall results for the z $<$ 0.5 sub-sample are similar to the z $<$ 1 sub-sample.

As discussed earlier, LGRBs are detected to higher redshift than SGRB and SGRB-EE as shown in Figure~\ref{fig: grb z hist}.
Any discriminatory power based on redshift disappears when examined for the z $<$ 1 and z $<$ 0.5 sub-samples (Figure \ref{fig: kn z1 z hist}, Appendix \ref{apx:plots}), where the GRB sub-type distributions are more complete.

In the full sample, KN-GRBs appear to have larger host offsets than LGRBs as seen in Figure~\ref{fig:single-hist}. 
There is no statistically significant difference in offsets between the KN-GRBs relative to SN-GRBs.
No statistically significant offset difference is observed between KN‑GRBs and the broader GRB populations in the redshift‑restricted subsamples.
The caveats for offset discussed in section \ref{sec:biases} remain important, which include the use of reported offsets (and for only $\sim46\%$ of the sample), localisation uncertainties, and host galaxy assumptions. 

Figures~\ref{fig: grb ssfr hist} and \ref{fig: kn z1 ssfr hist} show that KN-GRB hosts preferentially have lower sSFRs than SN-GRB hosts across all redshift regimes, while also showing substantial overlap with the SGRB and SGRB-EE populations.
In contrast, SN‑GRB hosts closely trace the higher sSFR distributions of LGRBs in all redshift sub-samples, consistent with the classical expectations for collapsar environments and helping enable KN- and SN-GRB population discrimination.
Other host properties do not show similarly promising univariate KN-GRB and SN‑GRB host separation, and overlap broadly with the GRB classes.
$M_*$, metallicity, and SFR exhibit substantial overlap between the KN- and SN‑GRB populations across all redshift regimes. 
In the full sample, the LGRB metallicity distribution appears bimodal, with a low‑metallicity component that vanishes in redshift‑restricted samples, indicating that this feature is driven by high‑redshift hosts. KN, SGRB, and SN‑GRB hosts predominantly occupy the higher‑metallicity regime, suggesting that metallicity alone is insufficient to distinguish progenitor class at low redshift, but may become informative when considered jointly with star‑formation properties.

The ROC and KS tests help to quantify univariate trends.
Tables of full statistical results are available in the supplementary materials, and summaries of the key results of each test that satisfy the statistically relevant thresholds are presented at the end of the section.

The strongest single‑parameter ROC discriminator between KN hosts and collapsar environments is sSFR, with AUC values consistently $\gtrsim 0.8$ across the SN-associated groups in the redshift‑restricted samples.
In contrast, metallicity and SFR perform poorly as single discriminators with AUC values close to 0.5 against SN‑GRBs, while $M_*$ provides only moderate separation.
Against the LGRB hosts, redshift, SFR, and sSFR all exhibit AUC $> 0.75$.
Redshift unsurprisingly demonstrates the strongest discriminatory power in the full sample (AUC $>0.95$), reflecting the strong low-redshift bias of confirmed KN detections.

KN hosts overlap substantially with the SGRB and SGRB-EE populations in most property combinations.
AUC values are typically close to 0.5 across the full and redshift-restricted samples, with corresponding ROC p-values exceeding 0.2, indicating limited discriminatory power when considered in isolation.
Small‑number statistics limit the strength of conclusions for the SGRB‑EE subsample, although modest differences appear in some star‑formation‑related properties for the high‑confidence KN subset.
GRB offset from host centroid shows only moderate discriminatory ability, particularly in the full sample, but this effect weakens at lower redshift.

The ROC results are supported by the 1D KS tests, which indicate that host‑galaxy star‑formation properties (SFR and sSFR) most frequently exhibit significant separation between KN hosts and comparison samples across multiple redshift regimes.
The most informative single host‑galaxy property distinguishing KN hosts from SN‑GRB hosts is sSFR. Across the full sample and redshift‑restricted sub-samples, the KN–SN comparisons in sSFR yield KS p‑values $<$ 0.05, indicating statistically significant differences in the underlying distributions.
KS test results for SFR, metallicity, and $M_*$ do not show statistically significant differences between KN hosts and SN-GRB hosts.

While the 1D analyses highlight sample distribution behaviours and regions where the available statistics remain limited, they help lend insight into galaxies that host KNe and SNe.
Historically, GRB–host centroid offset and host stellar mass have been common properties used to distinguish between GRB environments, particularly in distinguishing LGRBs and SGRBs, and in prioritising candidate compact object merger host galaxies in gravitational‑wave follow‑up.
In the full sample, host galaxy offset does help distinguish LGRBs from SGRBs.
In the redshift‑restricted subsamples (z $<$ 1 and z $<$ 0.5), offset and stellar mass provide only limited help in separating LGRBs from SGRBs, and do not effectively distinguish KN‑GRBs from SN‑GRBs.
The 1D analysis shows that sSFR is the most informative single host‑galaxy property to help separate KN- and SN-GRB hosts.

Results for the $z<0.5$ sample are consistent with the $z<1$ results, and available in the supplementary materials.

While informative, taken together, the univariate analysis suggests that no single host‑galaxy property provides a definitive discriminator of KN‑like environments.
These results motivate the multivariate analyses presented in the following section, where combinations of host‑galaxy properties reveal separations that are only weakly visible in 1D projections.

\paragraph{1D results summary}

We consider properties that have ROC AUC value of over 0.75 to be significantly above the 0.5 random chance value, and thus the most discriminatory power by this test.

For the whole sample, the properties that meet this threshold are:
\textbf{LGRBs:} $T_{90}$ (0.9476), $T_{90,rc}$ (0.8897), z (0.9403), offset (0.7937), SFR (0.7665), sSFR (0.8153), 
\textbf{SGRBs:} z (0.7795), 
\textbf{Non-KNe:} $T_{90}$ (0.9444), $T_{90,rc}$ (0.9444), $HR_{23}$ (0.8333), offset (0.8333), SFR (0.7500), sSFR (0.8000), 
\textbf{SNe:} $T_{90}$ (0.9248), $T_{90,rc}$ (0.9024), $HR_{23}$ (0.8021), $HR_{14}$ (0.7656), $HR_{24}$ (0.7865), $HR_{34}$ (0.7656), z (0.7523), sSFR (0.8267), $M_*$ (0.7583),
\textbf{Non-SNe:} $T_{90}$ (0.7955), $T_{90,rc}$ (0.7437), z (0.9104), SFR (0.7680).

For the $z<1$ sub-sample, the properties that meet this threshold are:
\textbf{LGRBs:} $T_{90}$ (0.9358), $T_{90,rc}$ (0.9155), z (0.7686), offset (0.7639 ), sSFR (0.8118 ), 
\textbf{SGRBs-EE:} z (0.8333), 
\textbf{SNe:} $T_{90}$ (0.9176), $T_{90,rc}$ (0.8985), $HR_{23}$ (0.8021), $HR_{14}$ (0.7656), $HR_{24}$ (0.7865), $HR_{34}$ (0.7656), sSFR (0.8522), $M_*$ (0.7782).

Results of the KS test with p-value below the threshold of 0.05 are considered statistically significant.
For the whole sample, the properties that passed the threshold for difference from the KN sample, and their p-values, are as follows:
\textbf{LGRBs:} $T_{90}$ ($<$0.0001), $T_{90,rc}$ ($<$0.0001), z ($<$0.0001), offset (0.0008), SFR (0.0007), and sSFR (0.0005), 
\textbf{SGRBs:} $T_{90}$ (0.0307), $T_{90,rc}$ (0.0210), z (0.0009 ), 
\textbf{SGRBs-EE:} z (0.0011), 
\textbf{Non-KNe:} $T_{90}$ ($<$0.0001), $T_{90,rc}$ ($<$0.0001), z ($<$0.0001), SFR (0.0028), sSFR (0.0040), 
\textbf{SNe:} $T_{90}$ ($<$0.0001), $T_{90,rc}$ ($<$0.0001), $HR_{23}$ (0.0243), z (0.0020), offset (0.0147), sSFR (0.0009), $M_*$ (0.0059), 
\textbf{Non-SNe:} $T_{90}$ ($<$0.0001), $T_{90,rc}$ (0.0002), z ($<$0.0001), SFR (0.0017), sSFR (0.0111).

For the $z<1$ subsample, those that passed the threshold are: 
\textbf{LGRBs:} $T_{90}$ ($<$0.0001), $T_{90,rc}$ ($<$0.0001), z ($<$0.0001), offset (0.0119), sSFR (0.0003), 
\textbf{SGRBs:} $T_{90}$ (0.0202), $T_{90,rc}$ (0.0202), z (0.0007), 
\textbf{SGRBs-EE:} z (0.0002), 
\textbf{Non-KNe:} $T_{90}$ (0.0183), z ($<$0.0001), sSFR (0.0151), 
\textbf{SNe:} $T_{90}$ ($<$0.0001), $T_{90,rc}$ ($<$0.0001), z (0.0002), offset (0.0302), sSFR (0.0002), $M_*$ (0.0340), 
\textbf{Non-SNe:} z (0.0002).

\subsection{Multivariate Analysis}

Given the small size of the KN sample and the sparsity of some comparison classes (particularly SGRB-EE), the multivariate statistical results are interpreted conservatively.
In many cases the 2D KS test yields inconclusive p-values due to insufficient population of one or more quadrants of parameter space. 
Rather than treating this as a failure of the method, we note that sparsely populated regions of host galaxy parameter space are themselves informative, particularly when KN hosts consistently avoid or preferentially occupy such regions.
We therefore consider the 2D KS and MMD test results in conjunction with visual inspection of the joint distributions, rather than relying on significance thresholds alone.

\begin{figure*}
  \centering
  \begin{subfigure}[b]{0.45\linewidth}
    \includegraphics[width=\linewidth]{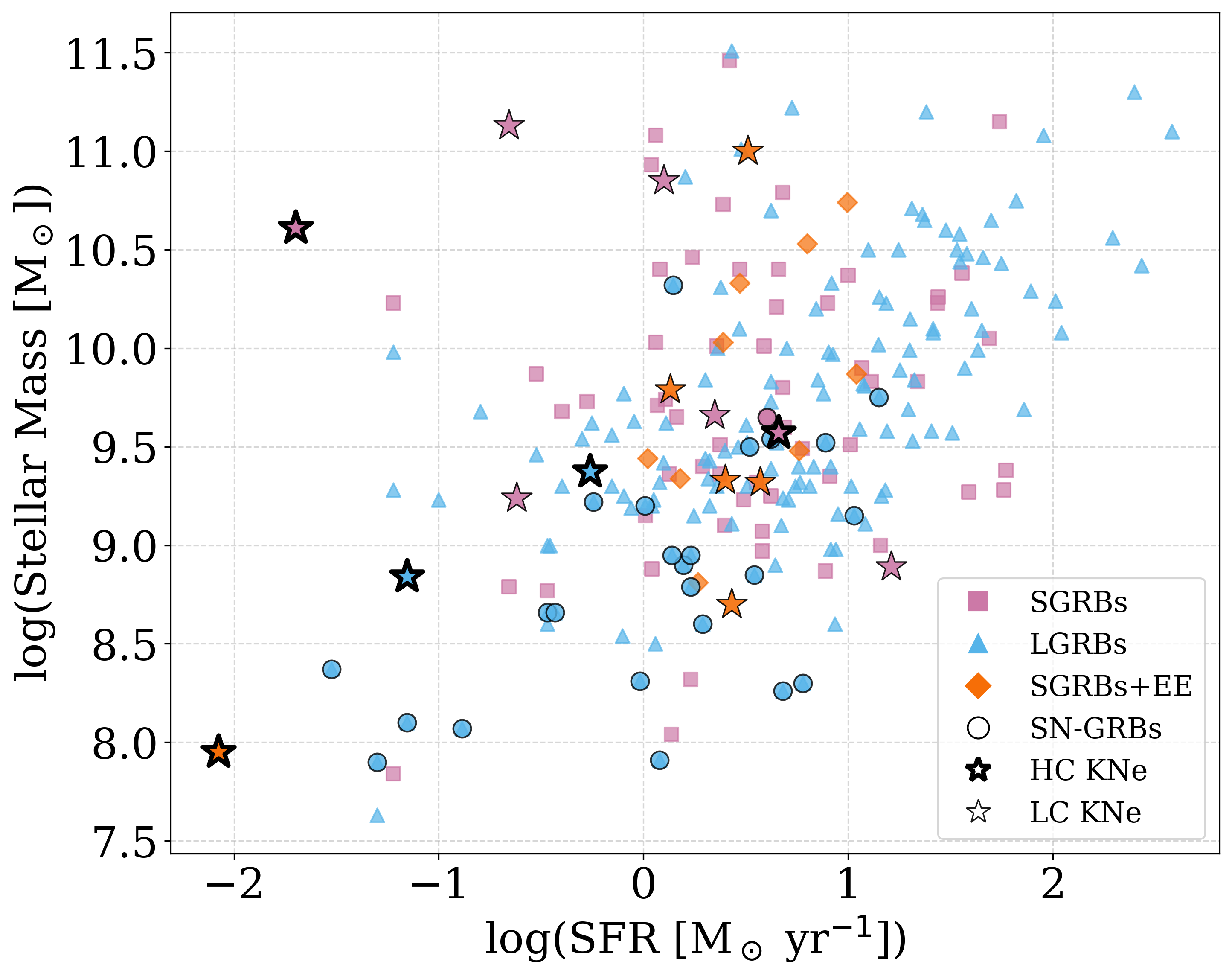}
    \caption{SFR $[M_\odot  yr^{-1}]$ v. Stellar Mass $[M_\odot]$}
  \end{subfigure}
  \begin{subfigure}[b]{0.45\linewidth}
    \includegraphics[width=\linewidth]{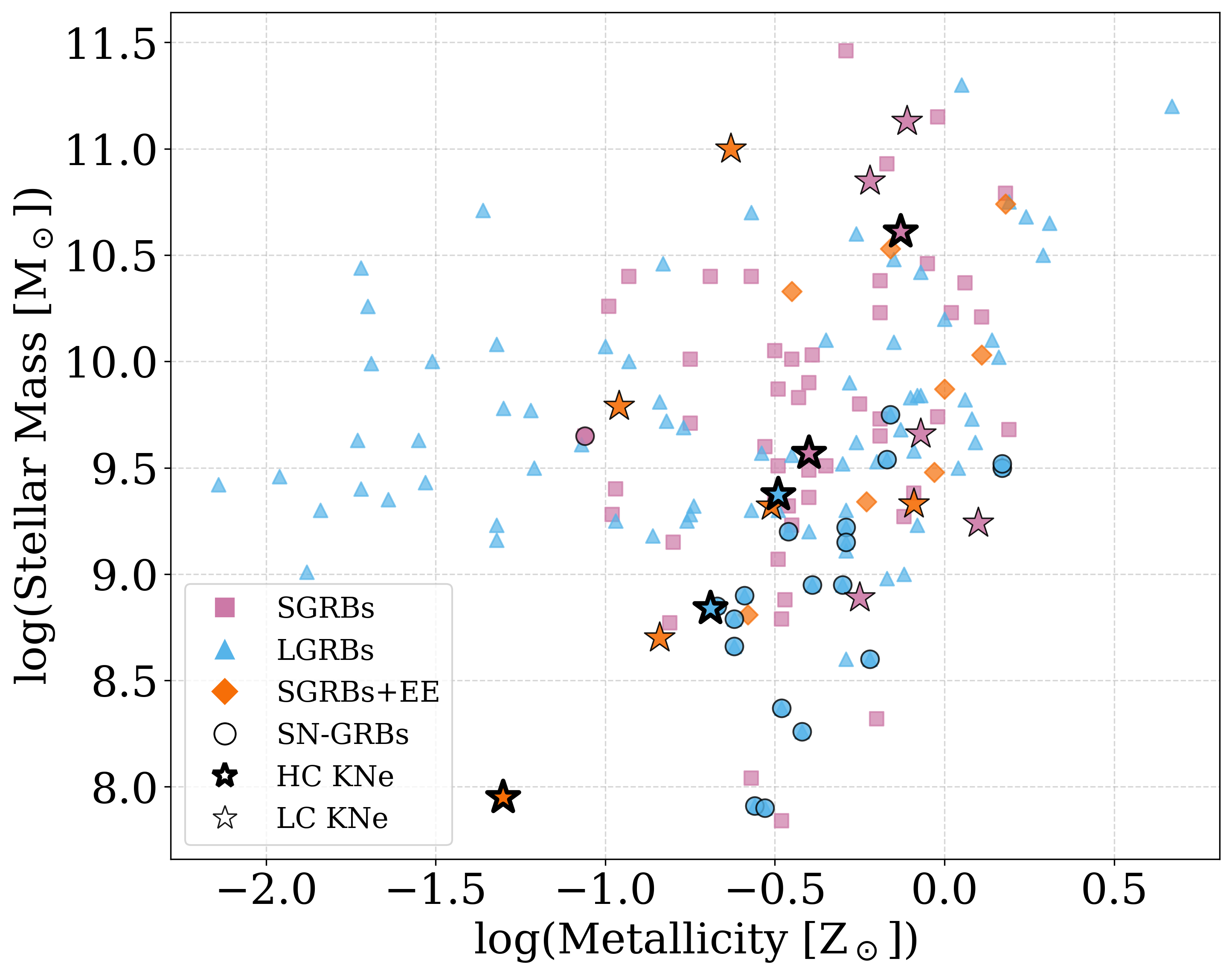}
    \caption{Metallicity $[Z_\odot]$ v. Stellar Mass $[M_\odot]$}
  \end{subfigure}
  \begin{subfigure}[b]{0.45\linewidth}
    \includegraphics[width=\linewidth]{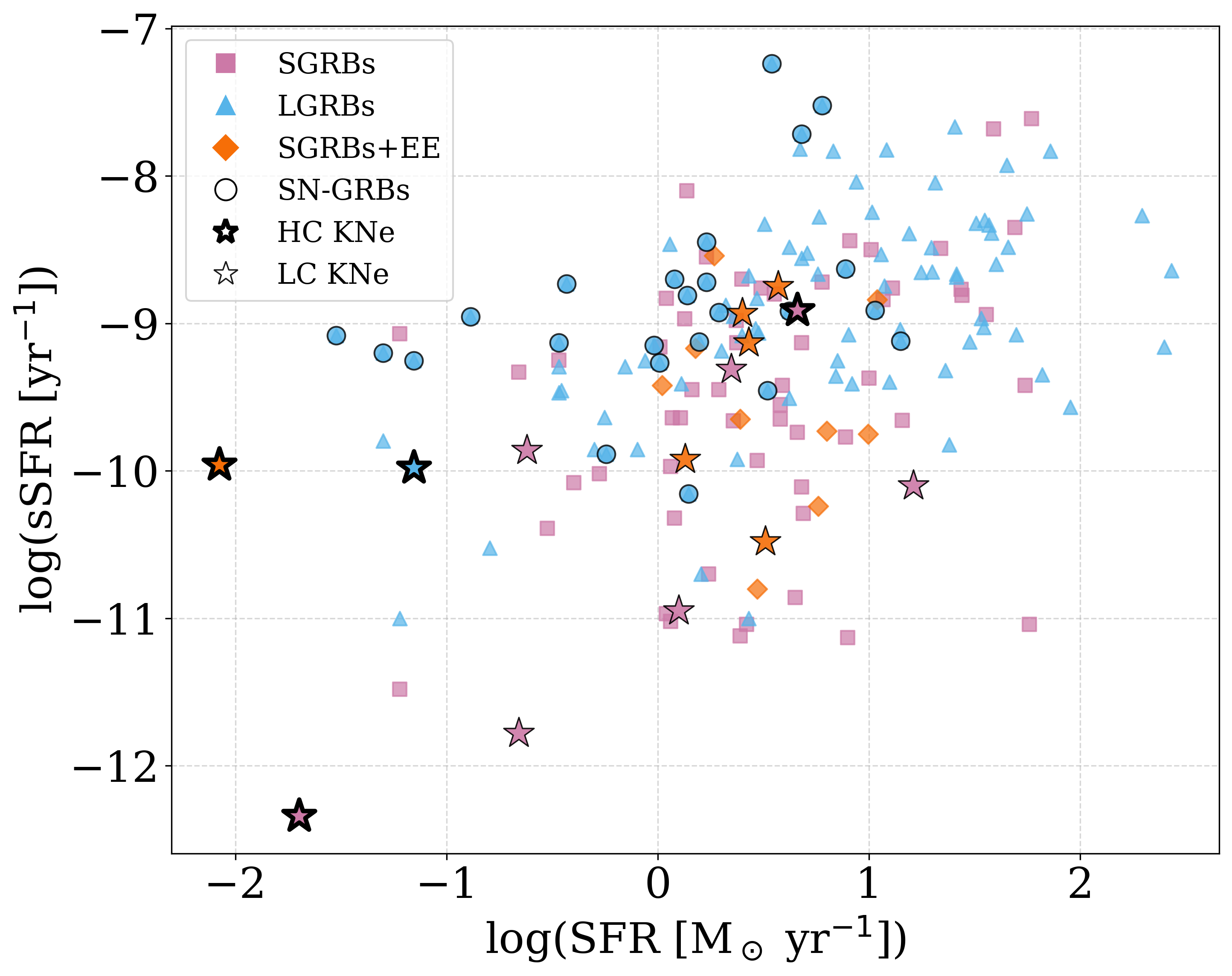}
    \caption{SFR $[M_\odot  yr^{-1}]$ v. sSFR $[yr^{-1}]$}
  \end{subfigure}
  \begin{subfigure}[b]{0.45\linewidth}
    \includegraphics[width=\linewidth]{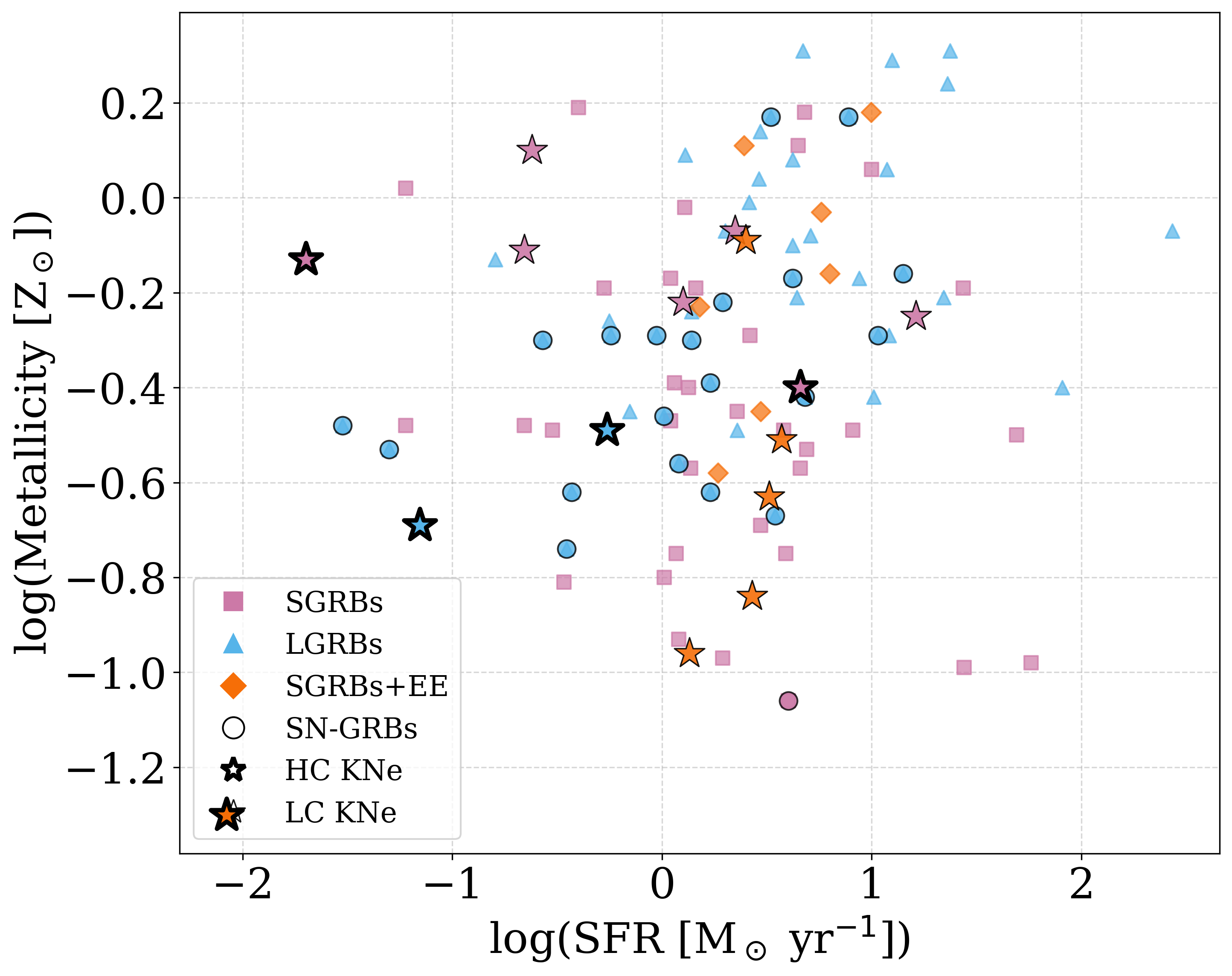}
    \caption{SFR $[M_\odot  yr^{-1}]$ v. Metallicity $[Z_\odot]$}
  \end{subfigure}
  \begin{subfigure}[b]{0.45\linewidth}
    \includegraphics[width=\linewidth]{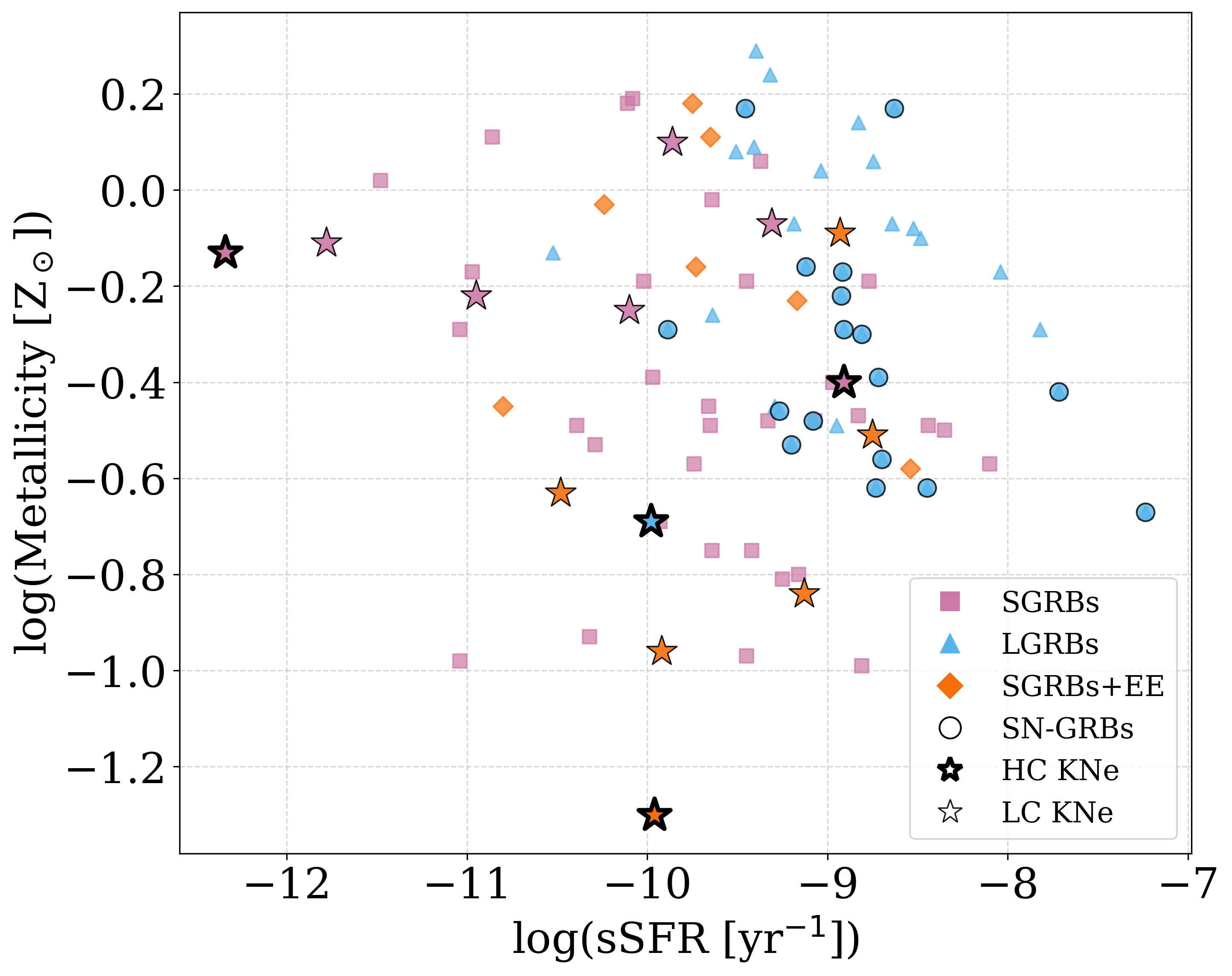}
    \caption{sSFR $[yr^{-1}]$ v. Metallicity $[Z_\odot]$}
  \end{subfigure}
  \begin{subfigure}[b]{0.45\linewidth}
    \includegraphics[width=\linewidth]{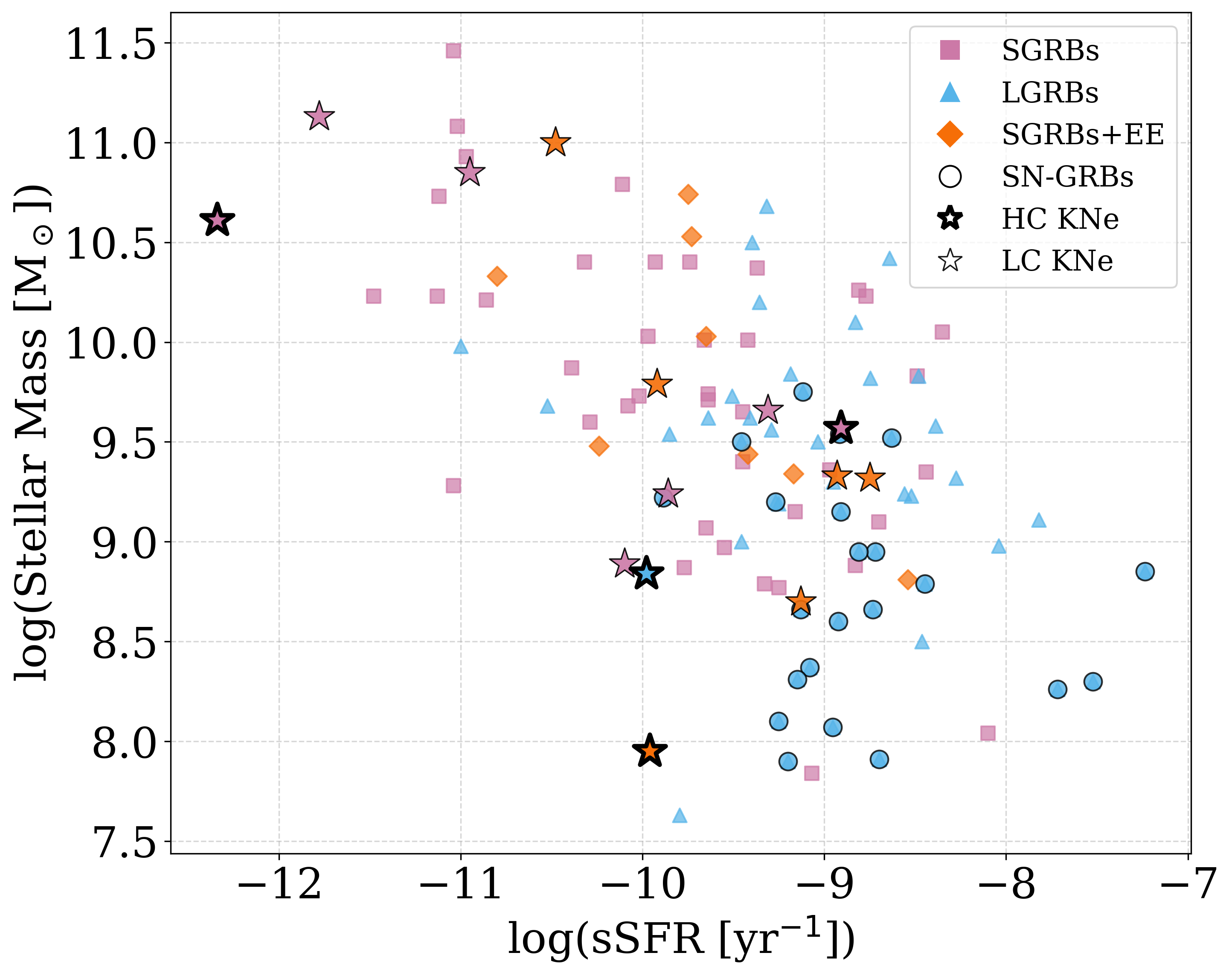}
    \caption{sSFR $[yr^{-1}]$ v. Stellar Mass $[M_\odot]$}
  \end{subfigure}

  \caption{Scatter plots of host property pairs in the full redshift sample.
    LGRBs are shown as blue triangles, SGRBs as pink squares, and SGRB-EE as orange diamonds. KNe are shown with star markers, coloured in accordance with their GRB duration class. High-confidence (HC) KNe are emphasised by thick marker edges, while low-confidence (LC) KNe have thin marker edges. SNe are shown as circles, also coloured by their GRB class. KN hosts tend to occupy regions of lower sSFR than SN-GRB hosts, particularly in the sSFR-$M_*$ and SFR-sSFR planes, while showing substantial overlap with the broader SGRB population.
    Plots of additional combinations of 2D property spaces are presented in Appendix \ref{apx:plots}.}
  \label{fig:scatter hosts}
\end{figure*}

\begin{figure*}
  \centering
  \begin{subfigure}[b]{0.45\linewidth}
    \includegraphics[width=\linewidth]{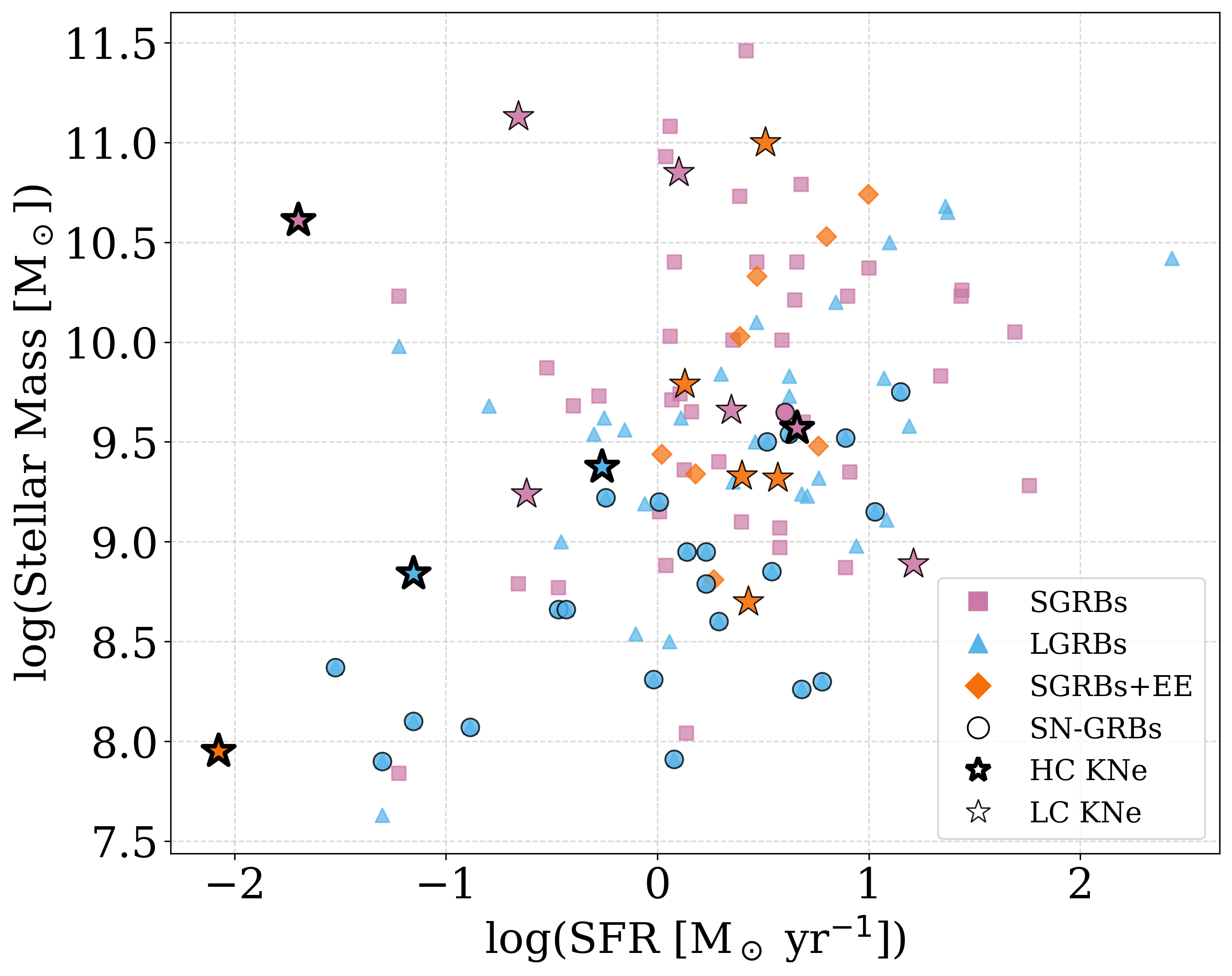}
    \caption{SFR $[M_\odot  yr^{-1}]$ v. Stellar Mass $[M_\odot]$}
  \end{subfigure}
  \begin{subfigure}[b]{0.45\linewidth}
    \includegraphics[width=\linewidth]{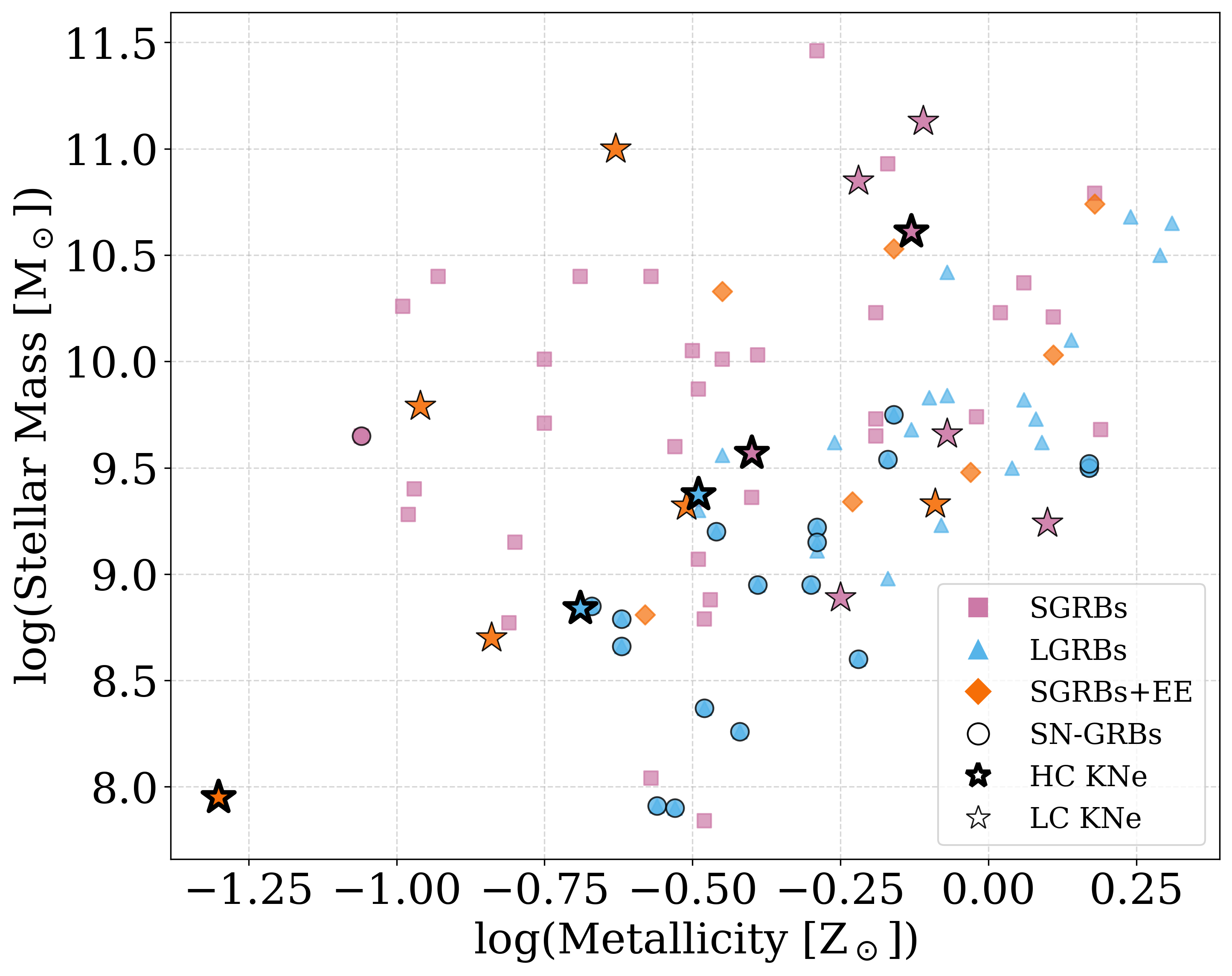}
    \caption{Metallicity $[Z_\odot]$ v. Stellar Mass $[M_\odot]$}
  \end{subfigure}
  \begin{subfigure}[b]{0.45\linewidth}
    \includegraphics[width=\linewidth]{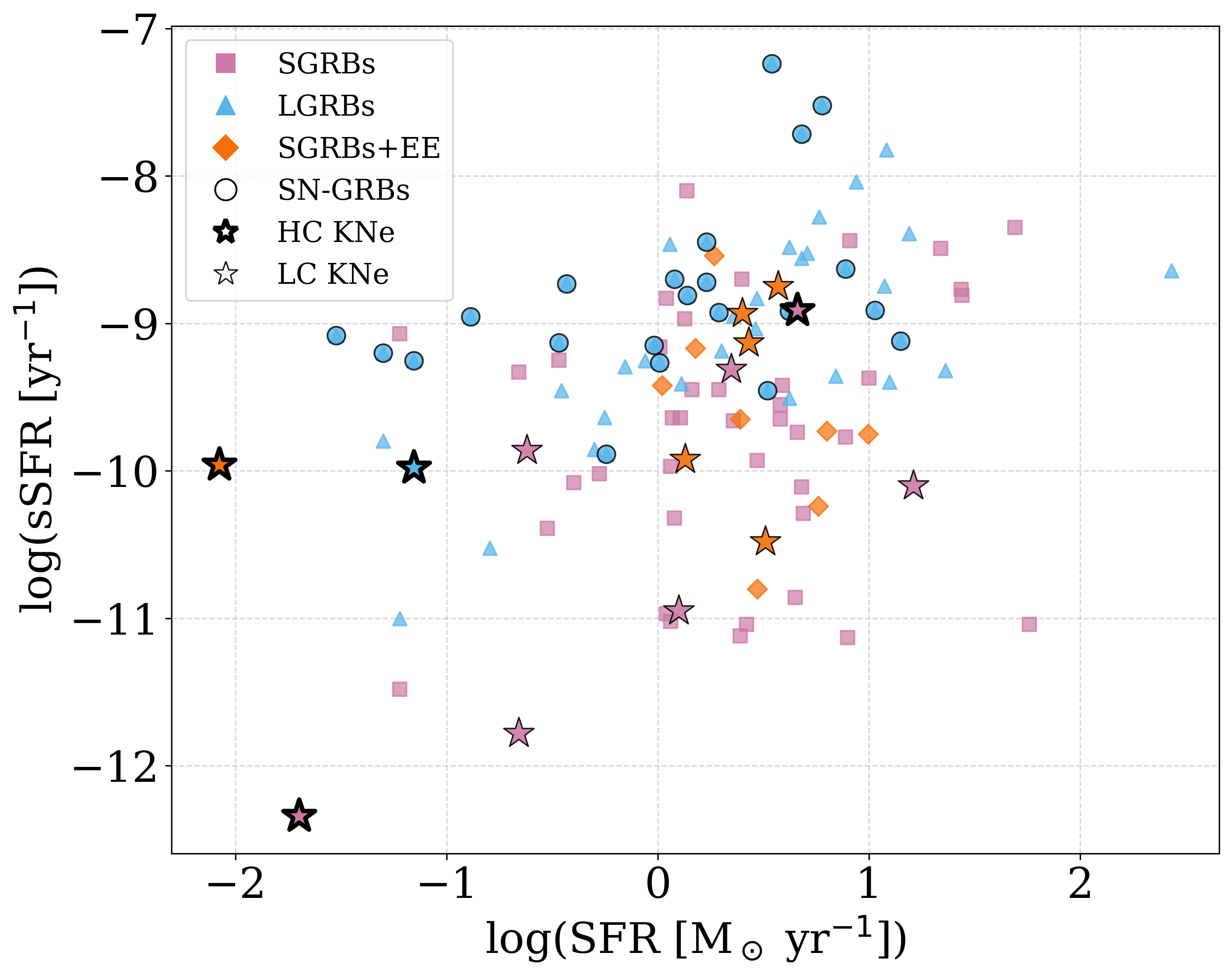}
    \caption{SFR $[M_\odot  yr^{-1}]$ v. sSFR $[yr^{-1}]$}
  \end{subfigure}
  \begin{subfigure}[b]{0.45\linewidth}
    \includegraphics[width=\linewidth]{Plots/SN/z1/SFR_vs_Metal_logX_logY.png}
    \caption{SFR $[M_\odot  yr^{-1}]$ v. Metallicity $[Z_\odot]$}
  \end{subfigure}
  \begin{subfigure}[b]{0.45\linewidth}
    \includegraphics[width=\linewidth]{Plots/SN/z1/sSFR_vs_Metal_logX_logY.png}
    \caption{sSFR $[yr^{-1}]$ v. Metallicity $[Z_\odot]$}
  \end{subfigure}
  \begin{subfigure}[b]{0.45\linewidth}
    \includegraphics[width=\linewidth]{Plots/SN/z1/sSFR_vs_M_star_logX_logY.png}
    \caption{sSFR $[yr^{-1}]$ v. Stellar Mass $[M_\odot]$}
  \end{subfigure}

  \caption{Scatter plots of host property pairs in the $z<1$ sample.
    LGRBs are shown as blue triangles, SGRBs as pink squares, and SGRB-EE as orange diamonds. KNe are shown with star markers, coloured in accordance with their GRB duration class. High-confidence (HC) KNe are emphasised by thick marker edges, while low-confidence (LC) KNe have thin marker edges. SNe are shown as circles, also coloured by their GRB class. In the $z<1$ sample, the visual separation between KN and SN-GRB hosts remains most apparent in planes involving sSFR, whereas KN hosts continue to overlap substantially with the SGRB population.
    Plots of additional combinations of 2D property spaces are presented in Appendix \ref{apx:plots}.}
  \label{fig:scatter hosts z1}
\end{figure*}

Across the full redshift range, as shown in Figure \ref{fig:scatter hosts}, several planes combining star–formation activity with either stellar mass or metallicity reveal regions of host–galaxy parameter space that are preferentially populated by KN hosts.
In visual projections, these same regions are comparatively under-represented by SN-GRB hosts.
These trends persist in the restricted z $<1$ (Figure \ref{fig:scatter hosts z1}) and z $<0.5$ (Figure~\ref{fig:scatter z5}) subsamples, indicating that they are not solely driven by redshift‑dependent selection effects.
While the plane $Z$-$M_*$ additionally shows a lone cluster of LGRB hosts, this cluster is the low $Z$ bump identified in the 1D histograms for the full sample, and drops from the sample when redshift restricted to z $<1$ and z $<0.5$.


The MMD test supports these visual trends, yielding low p-values for several star-formation-related property combinations in the KN-SN comparisons, even where the 2D KS test is formally inconclusive.

In the full sample, only the $Z$–$M_*$ plane yields a KS p–value below $p<0.05$ for the KN–SN comparison, and this result does not persist in the redshift–restricted subsample. Other property combinations yield low but non–significant p–values, indicating suggestive but not definitive separation.

While the combinations sSFR-$Z$ and $Z$-$M_*$ have the lowest values, they fail to meet the required threshold, indicating that at this redshift range, there is no definitive clear separation between KN hosts and SN hosts.

In contrast, multivariate comparisons between KN hosts and the SGRB population show substantial overlap across most property combinations.
Several planes, including redshift-sSFR, redshift-metallicity, and SFR-metallicity, exhibit modest but consistent differences for the total KN group.
This behaviour is consistent with expectations for compact-object merger environments, where KN hosts represent a particular observationally accessible subset rather than a separate host galaxy class.
Several planes (including redshift–sSFR and SFR–metallicity) show modest offsets for the KN group, but these differences are not sufficiently strong or consistent to support clear separation at current sample sizes.

Comparisons involving the SGRB‑EE population are further limited by small‑number statistics, and formal conclusions remain tentative.
Nevertheless, persistent differences appear in combinations involving redshift and star-formation activity, most notably in the SFR-$Z$ and redshift-SFR planes.
In several projections, KN hosts do not coincide with the densest regions occupied by SGRB‑EE hosts.
If confirmed with larger samples, these trends could reflect differences in progenitor delay times or formation channels, but at present they should be interpreted cautiously.

Correlations involving $T_{90}$ and projected offset are present, particularly relative to the LGRB population.
However, both quantities are strongly affected by observational biases and localisation uncertainties.
These apparent distinctions are not as yet sufficient to account for the KNe candidates with LGRBs or SGRBs-EE, which may initially be classified as long duration bursts.
Consequently, we treat duration and offset as contextual diagnostics rather than primary discriminators of KN-like host environments.

GRB HR provides a complementary diagnostic when considered jointly with host–galaxy properties.
In particular, planes combining hardness ratio with sSFR show stronger and more consistent separation between KN hosts and SN–GRB hosts than duration–based diagnostics alone. This reinforces the interpretation that prompt spectral information, rather than duration, carries physically relevant information when contextualised by host–galaxy environment.

Overall, the multivariate analysis suggests that combinations of host–galaxy star–formation properties reveal population–level differences between KN hosts and collapsar–associated hosts that are only weakly apparent in one–dimensional projections.
While KN hosts overlap substantially with the broader SGRB population, their systematic displacement from SN‑GRB hosts in joint host‑property space provides a physically motivated basis for the empirical multi-dimensional selection regions developed in section~\ref{sec: cuts}.

\paragraph{2D results summary}
For both the MMD and 2D extension of the KS test, a p-value of less than 0.05 represents a statistically significant value.

The results for the MMD tests for the whole sample are as that satisfy this threshold are:
\textbf{LGRBs:} z v. offset ($<$0.001), z v. SFR (0.018), z v. sSFR ($<$0.001), z v. metallicity ($<$0.001), offset v. SFR (0.008), offset v. sSFR (0.001), offset v. metallicity ($<$0.001), offset v. $M_*$ (0.041), SFR v. sSFR (0.037), SFR v. metallicity (0.011), 
\textbf{SGRBs:} z v. sSFR (0.004), z v. metallicity (0.002), 
\textbf{SGRBs-EE:} z v. SFR (0.042), z v. sSFR (0.008), SFR v. metallicity (0.020), 
\textbf{Non-KNe:} z v. offset (0.036), z v. SFR (0.031), z v. sSFR ($<$0.001), z v. metallicity ($<$0.001), SFR v. sSFR (0.037), SFR v metallicity (0.029), metallicity v. $M_*$ (0.079).
\textbf{SNe:} z v. offset (0.003), z v. $M_*$ (0.003), offset v. SFR (0.012), offset v. sSFR (0.026), offset v. $M_*$ (0.010), SFR v. $M_*$ (0.011), sSFR v. $M_*$ (0.002), metallicity v. $M_*$ (0.003)
\textbf{Non-SNe:} z v. SFR (0.018), z v. sSFR ($<$0.001), z. metallicity ($<$0.001), SFR v. sSFR (0.028), SFR v. metallicity (0.026).

And for the $z<1$ sub-sample:
\textbf{LGRBs:} z v. offset (0.004), z v. sSFR ($<$0.001), z v. metallicity ($<$0.001), z v. $M_*$ (0.018), offset v. SFR (0.012), offset v. sSFR (0.014), offset v. metallicity (0.022), offset v. $M_*$ (0.002), SFR v. $M_*$ (0.024), sSFR v. $M_*$ (0.008),  metallicity v. $M_*$ (0.041)
\textbf{SGRBs:} z v. sSFR ($<$0.001), z v. metallicity ($<$0.001), 
\textbf{SGRBs-EE:} z v. sSFR (0.003), z v. metallicity (0.013),
\textbf{Non-KNe:} z v. sSFR ($<$0.001), z v. metallicity ($<$0.001), z v. $M_*$ (0.026), offset v. $M_*$ (0.029), SFR v. $M_*$ (0.031), sSFR v. $M_*$ (0.032), metallicity v. $M_*$ (0.037),
\textbf{SNe:} z v. offset (0.023), z v. sSFR (0.006), z v. $M_*$ (0.001), offset v. SFR (0.038), offset v. $M_*$ (0.005), SFR v. $M_*$ (0.003), sSFR v. $M_*$ (0.004), metallicity v. $M_*$ (0.011), 
\textbf{Non-SNe:} z v. sSFR ($<$0.001), z v. metallicity ($<$0.001).

For the 2D KS tests, the combinations of properties that satisfy the p-value criteria are:
\textbf{LGRBs:} z v. offset (0.000650), z v. SFR (0.002116), z v. sSFR (0.043982), z v. metallicity (0.043982), z v. $M_*$ (0.000669), offset v. SFR (0.000867), offset v. sSFR (0.014223), offset v. $M_*$ (0.045961), sSFR v. metallicity (0.003573), sSFR v. $M_*$ (0.006234),
\textbf{Non-KNe:} z v. offset (0.001409), z v. SFR (0.002284), z v. metallicity (0.013732), z v. $M_*$ (0.004881), sSFr v. $M_*$ (0.027867),
\textbf{SNe:} metallicity v. $M_*$ (0.035711), 
\textbf{Non-SNe:} z v. offset (0.024185), z v. SFR (0.022751), z v. metallicity (0.027299), z v. $M_*$ (0.039432).

And for the $z<1$ sub-sample:
\textbf{LGRBs:} sSFR v. metallicity (0.016802), sSFR v. $M_*$ (0.028326), 
\textbf{SGRBs:} z v. offset (0.004791), z v. SFR (0.034675), 
\textbf{Non-KNe:}z v. offset (0.004504), z v. SFR (0.036624), z v. metallicity (0.028406), sSFR vs $M_*$ (0.047352).

\subsection{KN-LGRBs, long-SGRB-EEs and SN-SGRBs}

Two high-confidence KN candidates in our sample are associated with LGRBs, and at least one SGRB is associated with a confirmed SN.
These events highlight that prompt–emission duration alone is not a definitive discriminator of progenitor channel, and provide useful test cases for evaluating whether host–galaxy properties offer complementary information.
In addition, some SGRBs-EEs may be initially flagged and classified as long-duration bursts until their full prompt-emission structure is examined.
While the small number of such events precludes strong statistical conclusions, these cases provide useful tests of whether host galaxy properties offer complementary information beyond prompt-emission classification.

Given the very small number of such events, no statistical conclusions can be drawn from this subset alone.
Instead, these GRBs are examined as illustrative cases within the broader host–property parameter spaces explored.

In the host property projections explored here, the long duration KN candidates do not generally occupy the typical regions of the broader LGRB host population.
Rather, they fall within, or close to, the regions populated by the KN hosts and hosts of SGRBs and SGRBs-EE, particularly in planes that trace star-formation history and galaxy evolution, such as sSFR-$M_{*}$ and metallicity-related combinations.
Visually, the long-duration KN candidates are associated with moderate stellar masses and comparatively low sSFR, consistent with the environments preferred by the KN host population, rather than the high-sSFR star-forming regions more characteristic of collapsar LGRB hosts.

Conversely, the host galaxy of the SGRB with a confirmed SN counterpart is more consistent with the host–property distributions of SN–GRBs and LGRBs than with those of KN hosts.
While this single event cannot define a population, it serves as a complementary example of how duration–based classification can misidentify progenitor channel in both directions.

These cases therefore reinforce the interpretation that host–galaxy context provides useful qualitative information beyond prompt–emission duration, but they are not treated as independent evidence for host–based separation.
Broader conclusions are drawn from the population–level analyses presented elsewhere in this section.

\subsection{Host and GRB property selection and cuts}
\label{sec: cuts}

ROC analysis (Section~\ref{sec: analysis}) provides statistically optimal feature thresholds and highlights which parameters have the greatest discriminatory power (see supplementary materials for the results of the z $<1.0$ sample).

\begin{figure}
\centering
\includegraphics[width=0.95\linewidth]{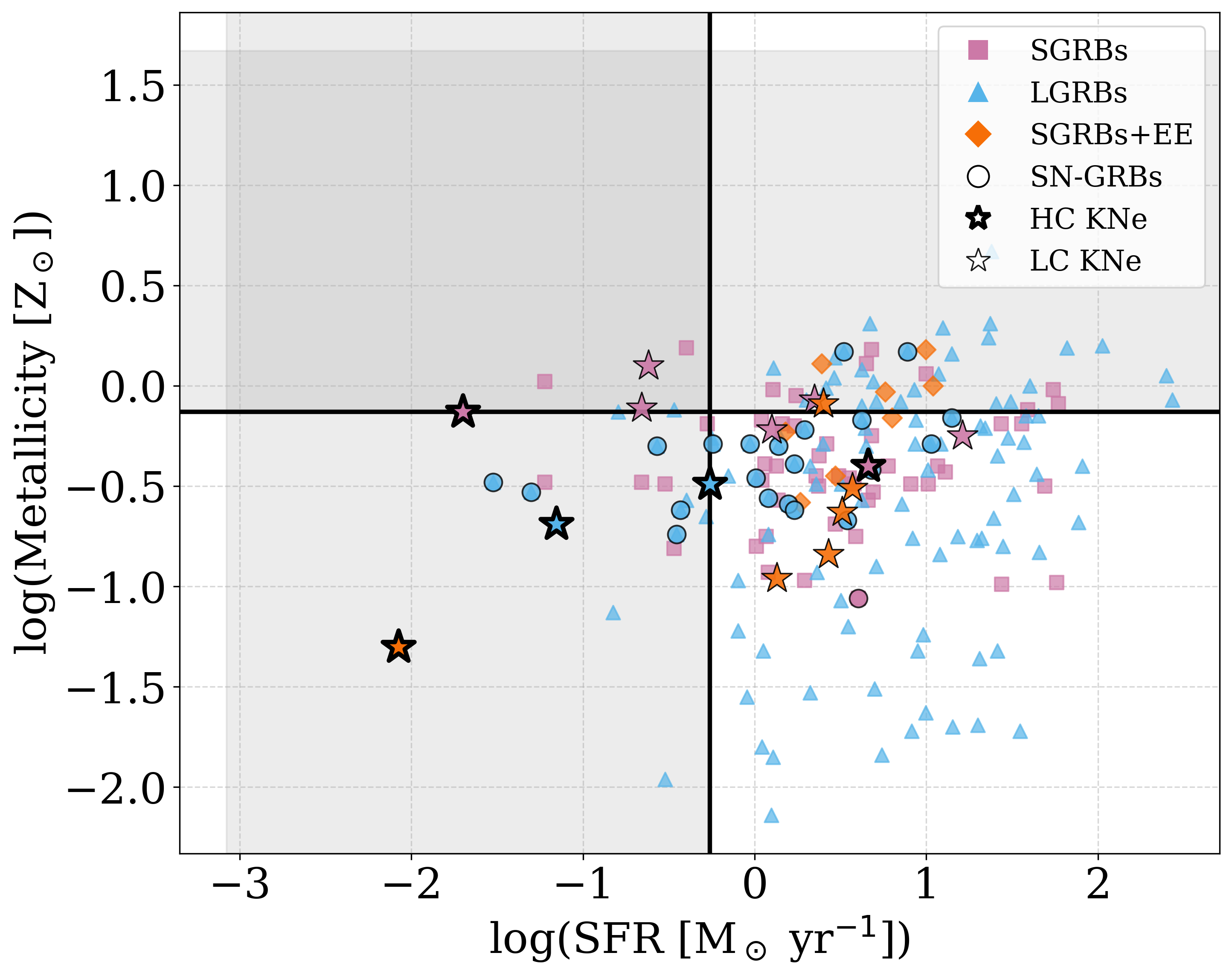}
\caption{The total sample with cuts in the $\log(\mathrm{SFR})$-$\log(\mathrm{Metallicity})$ plane with divisions based on the ROC-derived optimal thresholds (black lines).
The ROC derived optimal threshold excludes a subset of known KN candidates.
LGRBs are shown as blue triangles, SGRBs as pink squares, and SGRB-EE as orange diamonds. KNe are shown with star markers, coloured in accordance with their GRB duration class. High-confidence (HC) KNe are emphasised by thick marker edges, while low-confidence (LC) KNe have thin marker edges. SNe are shown as circles, also coloured by their GRB class.
Current statistics as calculated in this work would determine thresholds that would exclude a large subset of KNe (both high and low confidence) from this host property plane.
}
\label{fig:box sfr metal linlog AUC threshold}
\end{figure}

These thresholds provide a useful quantitative benchmark, but they are not the practical choice for follow-up triage because they trade completeness for purity and exclude a subset of known KN candidates.
Figure \ref{fig:box sfr metal linlog AUC threshold} illustrates this trade off, and the fact that, for now, these thresholds are not practically useful for follow-up prioritisation.
The SFR-Metallicity plane is used as a representative example because it combines broad sample coverage and clear visualisation of the exclusion of known KN candidates by ROC-optimised thresholds.
Although some host-property combinations achieve stronger statistical separation, several involve quantities such as offset that are available for fewer events and are subject to additional host-association uncertainties.

Given the primary goal of retaining all KN-like environments during time-critical observations, we instead explore empirically defined selection regions in host-galaxy parameter space.

These regions are not intended to serve as definitive classifiers of KN-GRB and host galaxy properties.
The current data set provides insight into GRB host galaxy properties and KN progenitors.
Inclusion of future KN-GRB, SN-GRB, LGRB, SGRB, and SGRB-EE host galaxy properties will refine these analyses and provide a more complete understanding.
The empirical selection regions are also deliberately constructed to remain inclusive of the full range of known HC and LC KN-GRBs and host properties.
The aim is to provide a possible, conservative framework for follow-up prioritisation with limited observational resources.
These regions reflect both the small size of the KN sample and the heterogeneous nature of host-property measurements available in real time. 
Finally, it should be noted that follow-up strategies based on these criteria will reinforce sampling within the selected regions of parameter space.
Complementary follow-up across the broader range of GRB host galaxy properties therefore remains important.

The empirically defined regions explored here are derived from the present sample and should therefore be interpreted as exploratory selection aids.
They are not externally validated classifiers or boundaries, and they are not intended to be applied rigidly to future samples.

\begin{figure}
        \centering
        \includegraphics[width=\linewidth]{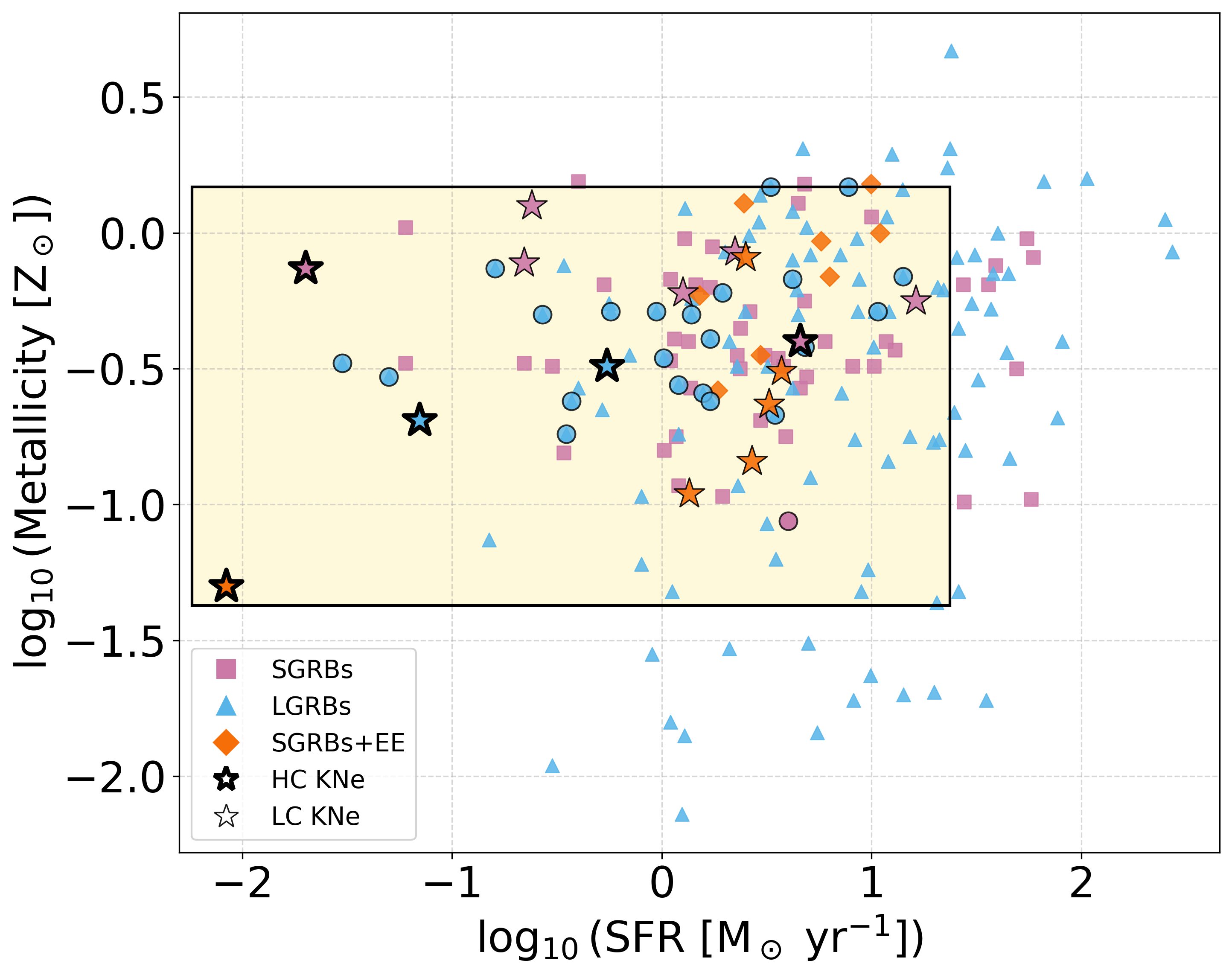}
        \caption{
        Region enclosing the KN candidates in the $\log(\mathrm{SFR})$ v. $\log(\mathrm{Metallicity})$ plane, determined by cutting in each property around the upper and lower extremes of the KN candidates with a 5\% buffer.
        By cutting in a box around the KN population in this space, 49 events can be removed from the sample.
        }
        \label{fig:box sfr metal loglog}
\end{figure}

More effective simple cuts could be made by simply defining an empirical region of host parameter space defined by the maximal and minimal values of known KN host galaxies. 
Figure~\ref{fig:box sfr metal loglog} shows how such cuts could be used by trimming events outside the region occupied by KNe across the two individual parameters of SFR and Metallicity.
Applying such buffered cuts to these properties can reduce our sample by up to $\sim45\%$, excluding regions of parameter space that are less likely to host a KN based on current observations.

The following subsections examine both single-plane and sequential applications of empirical regions to help define the range of KN-GRB and host galaxy properties.
The regions adopted here are defined by the observed extent of KN host properties in the relevant parameter spaces, with modest buffers to account for observational uncertainties and sample incompleteness.
This approach mirrors common practice in transient and galaxy selection problems.
A useful cut for GRB follow-up is one that substantially reduces the number of GRBs requiring immediate observational resources (which are finite) for programs that aim to increase the number of KNe efficiently at the risk of missing KNe on the tails of the distributions and residing outside the selection regions.
Finally, some cuts are identified in a manner that would help improve follow-up efficiency as additional host galaxy information becomes available for targeted GRBs over time.

\subsubsection{Host-property single cuts}
\label{sec:individualcuts}

This first approach uses empirical selection regions defined within individual 2D host-property planes, together with {\it Swift} HR$_{23}$, applied independently as single-step selection criteria.
Only $HR_{23}$ is considered in the remainder of this analysis.
Differences between the various hardness-ratio definitions were found to be minimal across the statistical tests described above, and $HR_{23}$ is a commonly adopted HR measure in the GRB literature \citep{sakamoto_global_2008}.

\begin{figure*}
  \centering
  \begin{subfigure}[b]{0.45\linewidth}
    \includegraphics[width=\linewidth]{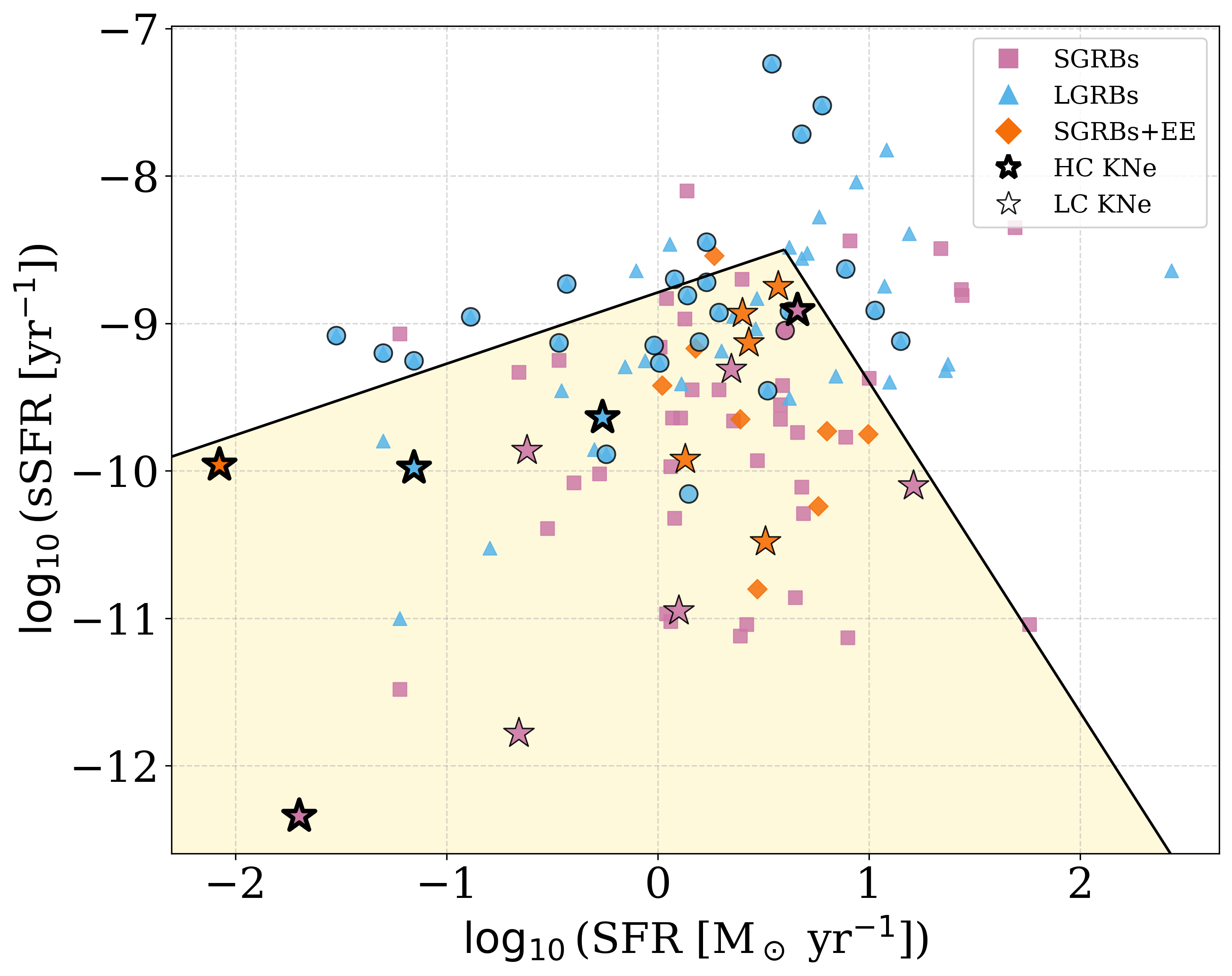}
    \caption{SFR-sSFR. These cuts exclude 35 events from the initial sample of 111 (32\% reduction). 13 SN-GRBs are excluded from the initial 22.}
    \label{fig:indiv_cuts sfr-ssfr}
  \end{subfigure}
  \begin{subfigure}[b]{0.45\linewidth}
    \includegraphics[width=\linewidth]{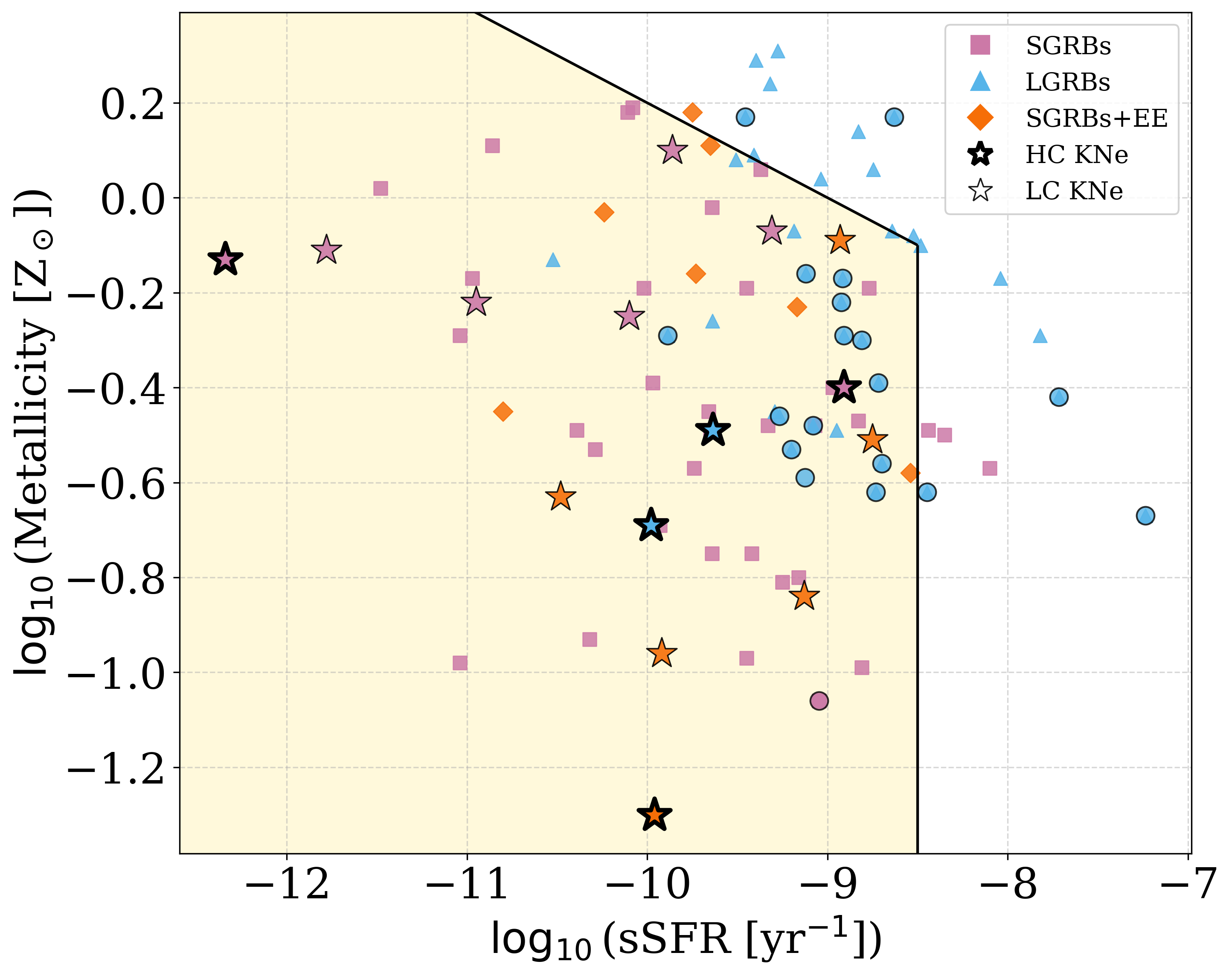}
    \caption{sSFR-$Z$. These cuts exclude 21 events from the initial sample of 91 (22\% reduction). 14 SN-GRBs are excluded from the initial 22.}
    \label{fig:indiv_cuts ssfr-Z}
  \end{subfigure}
  \begin{subfigure}[b]{0.45\linewidth}
    \includegraphics[width=\linewidth]{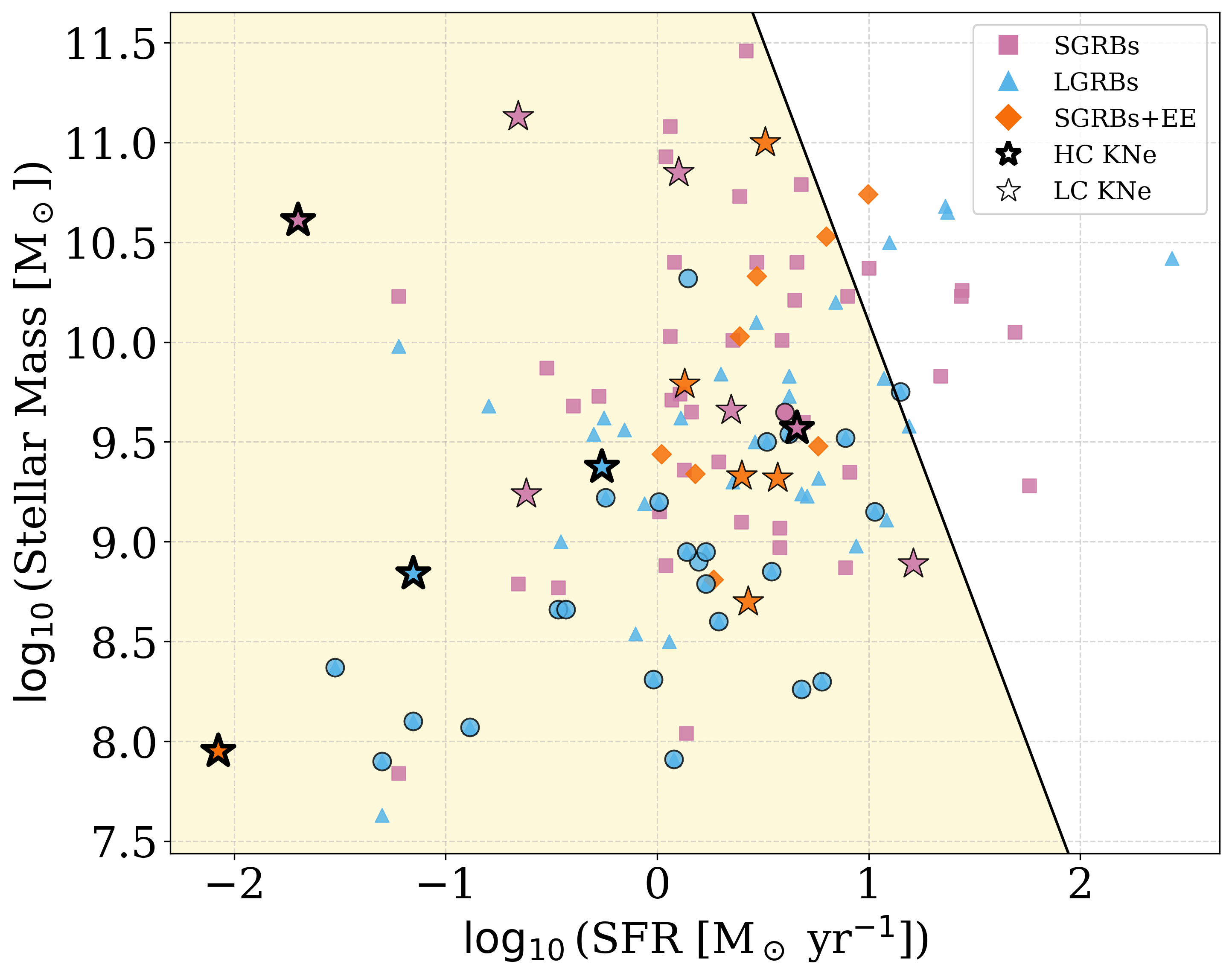}
    \caption{SFR-$M_*$. These cuts exclude 13 events from the initial sample of 115 (12\% reduction). 1 SN-GRB is excluded from the initial 25.}
    \label{fig:indiv_cuts sfr-mass}
  \end{subfigure}
  \begin{subfigure}[b]{0.45\linewidth}
    \includegraphics[width=\linewidth]{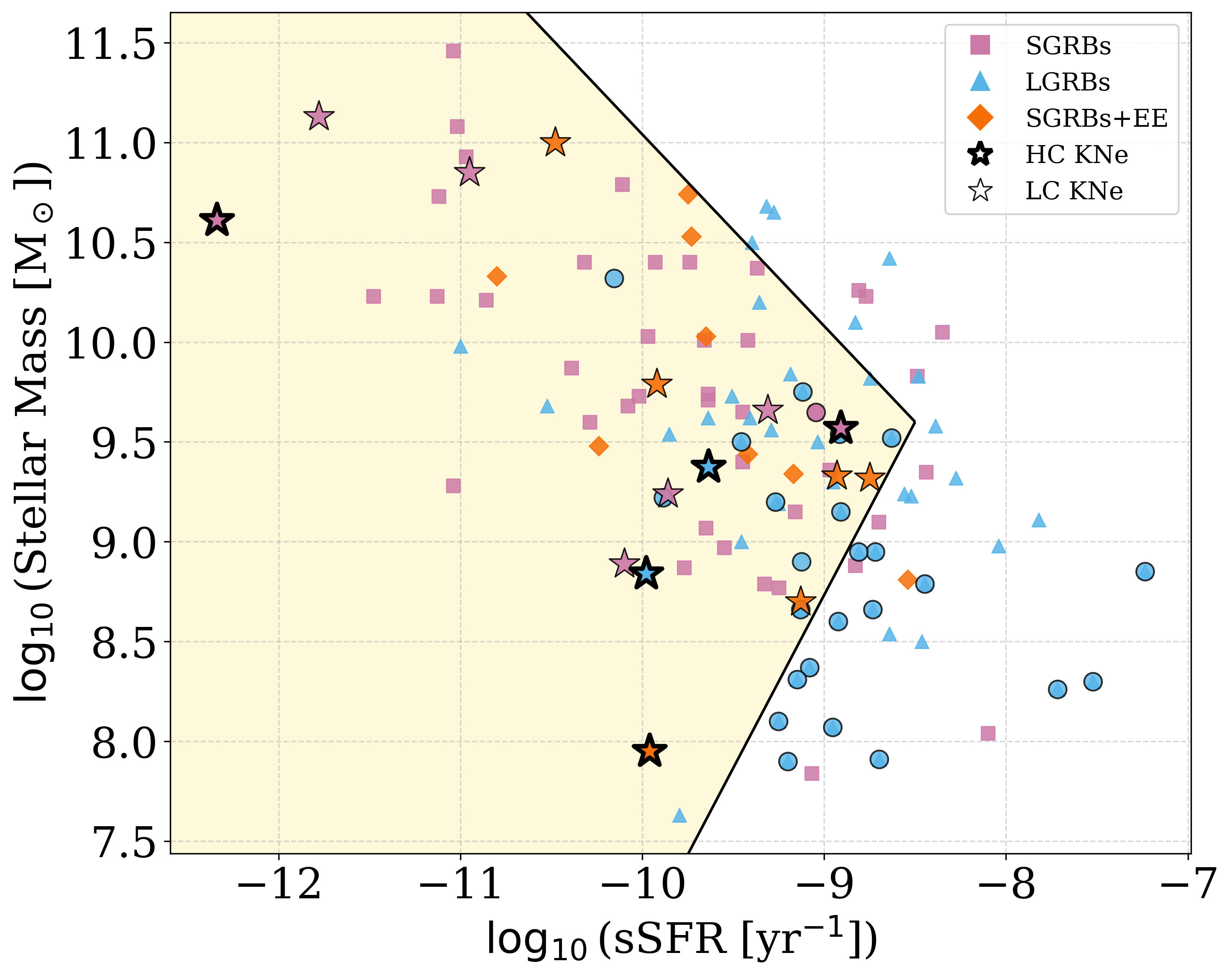}
    \caption{sSFR-$M_*$. These cuts exclude 36 events from the initial sample of 111 (32\% reduction). 14 SN-GRBs are excluded from the initial 24.}
    \label{fig:indiv_cuts ssfr-mass}
  \end{subfigure}
  \begin{subfigure}[b]{0.45\linewidth}
    \includegraphics[width=\linewidth]{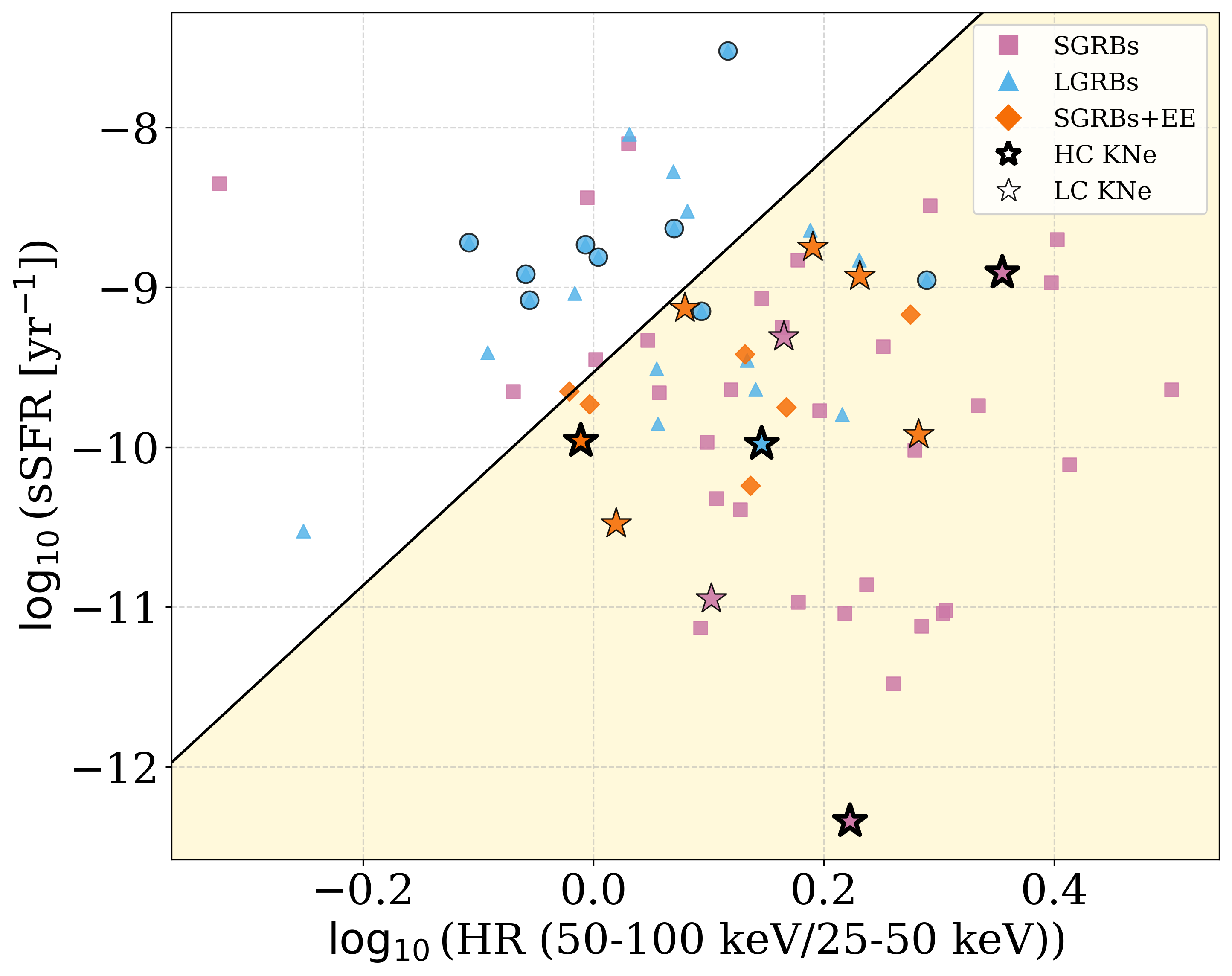}
    \caption{HR$_{23}$-sSFR. These cuts exclude 19 events from the initial sample of 70 (28\% reduction). 7 SN-GRBs are excluded from the initial 9.}
    \label{fig:indiv_cuts hr-ssfr}
  \end{subfigure}
  \begin{subfigure}[b]{0.45\linewidth}
    \includegraphics[width=\linewidth]{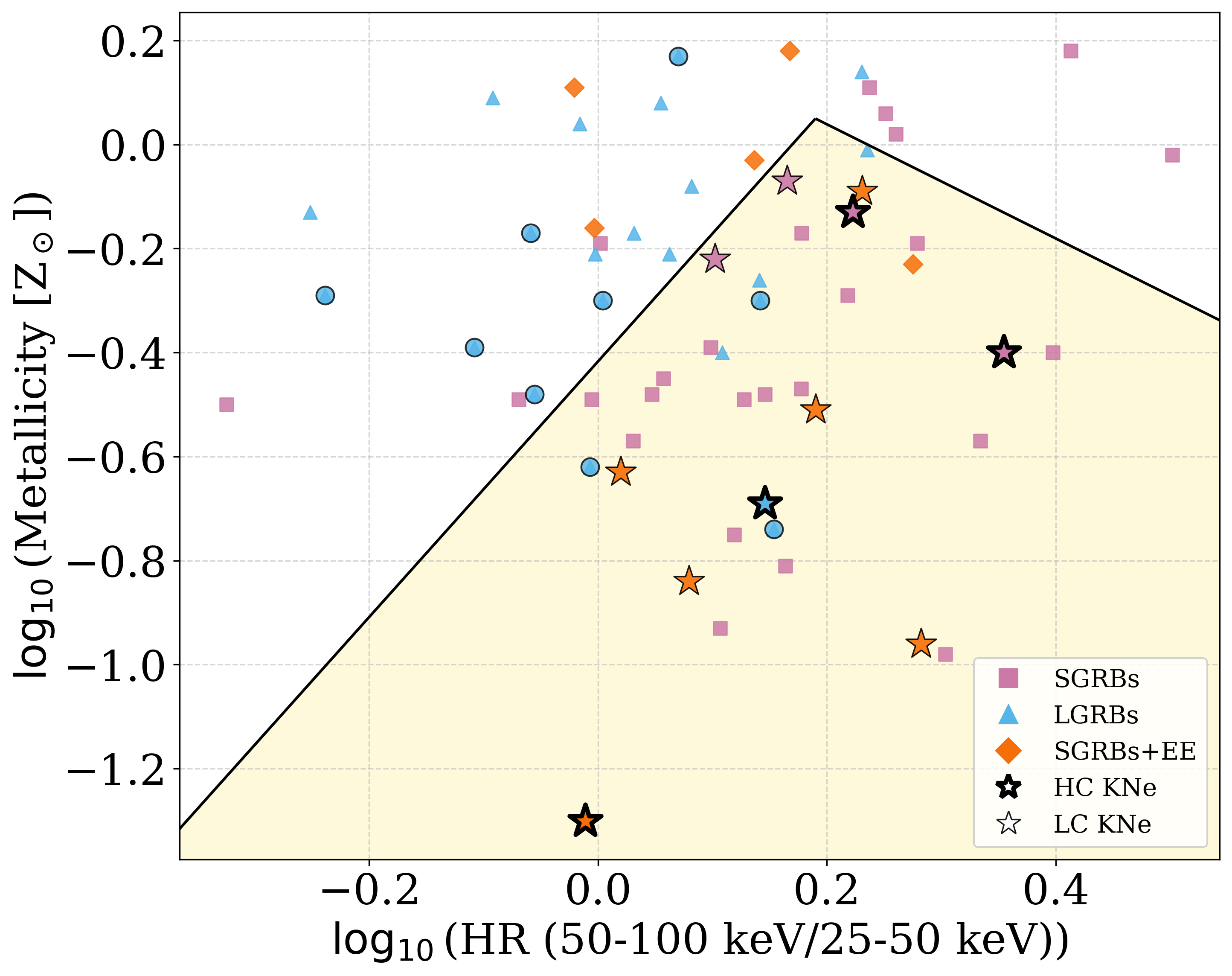}
    \caption{HR$_{23}$-$Z$. These cuts exclude 27 events from the initial sample of 62 (44\% reduction). 6 SN-GRBs are excluded from the initial 9.}
    \label{fig:indiv_cuts hr-Z}
  \end{subfigure}

  \caption{Simple single-plane cuts ($z<1$) enclosing all KN high- and low-confidence candidates. The yellow regions are the regions determined by eye to retain events that are consistent with KN hosts. Equations of the boundaries are presented in Table \ref{tab:selection_criteria}. These present possible choices for ways to use host and GRB properties to constrain to events consistent with KN events.}
  \label{fig:indiv_cuts}
\end{figure*}

In each case, a conservative region bounded by simple linear cuts is defined to enclose the full set of known HC and LC KN hosts.
GRBs that lie outside this region likely reside in the tails of the KN-GRB distributions and are also considered deprioritised as optimal follow-up candidates.
Figure~\ref{fig:indiv_cuts} illustrates some simple regions for the z $<$ 1 sample, and the formulae for the region boundaries are listed in Table~\ref{tab:selection_criteria}. 
The restricted $z<1$ subsample is prioritised for this analysis, as it balances completeness and observable practicality.
Plots for the full sample and the z $<$ 0.5 subsample can be found in Appendix \ref{apx:plots}.

The single–plane cuts presented below should be interpreted as illustrative examples rather than prescriptive rules. Each cut is defined empirically by the observed extent of KN host properties in the relevant parameter space, with modest buffers applied to account for measurement uncertainties and sample incompleteness.

\begin{figure}
    \centering
    \includegraphics[width=0.95\linewidth]{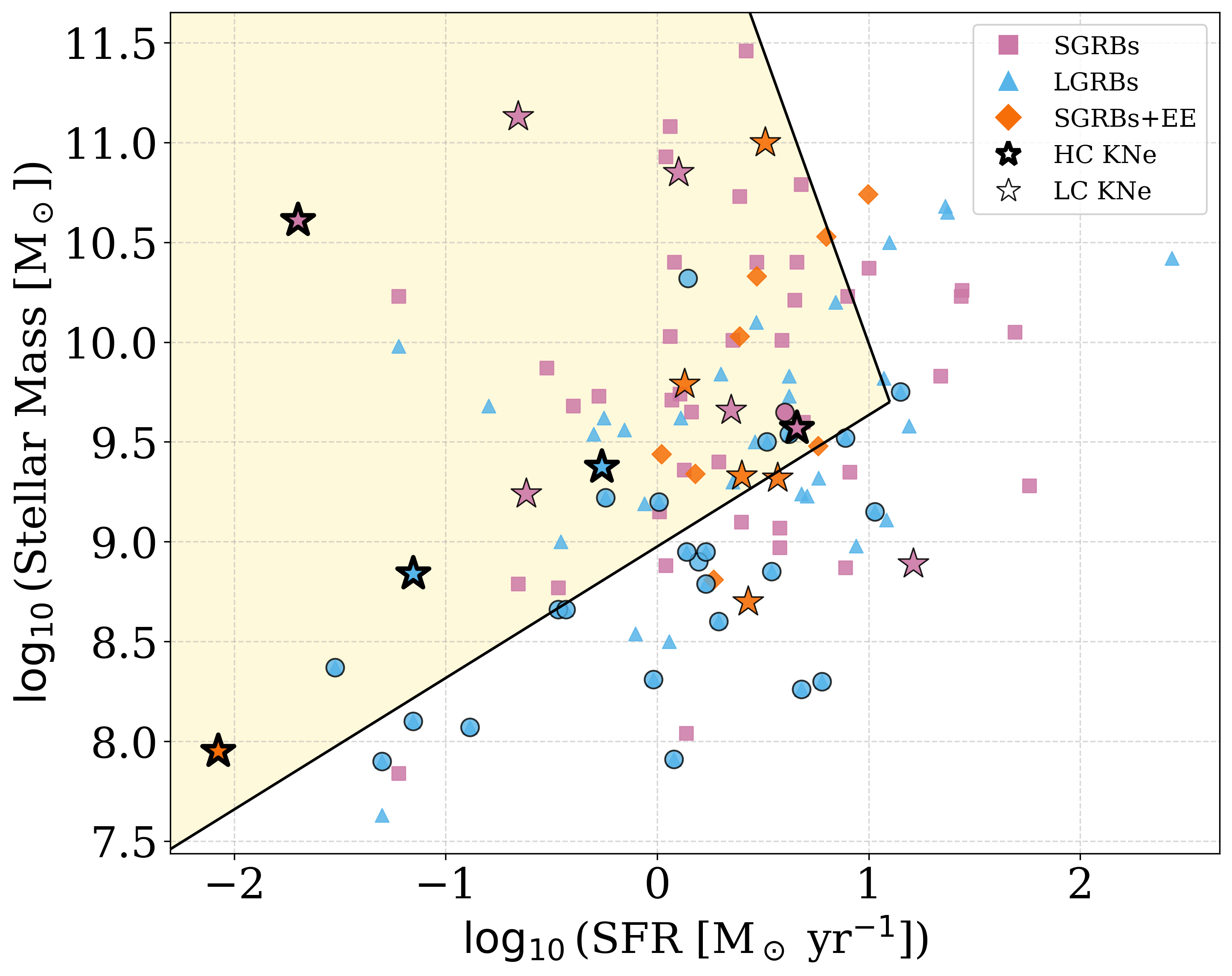}
    \caption{Simple cuts in the plane of sSFR-$M_*$ to determine a region (yellow) consistent with the hosts of the high-confidence (HC) KNe. These cuts exclude 35 events from the initial sample of 111 (32\% reduction), and remove 17 of the 25 SN-GRBs in this plane (68\% reduction).
    This cut, unlike those shown in Figure~\ref{fig:indiv_cuts}, excludes 3 LC KN in favour of maximally excluding SNe. This presents a possible choice for how to use host and GRB properties to constrain to events consistent with KN events.}
    \label{fig:sfr mass trim z1}
\end{figure}

Visually and statistically, the most effective single‑plane cuts for removing SN‑GRB hosts are those involving specific star‑formation rate.
In particular, the sSFR–SFR and sSFR–$M_*$ planes provide the cleanest rejection of collapsar‑associated host environments (both SN-GRBs and LGRBs) while retaining all KN candidates.
In these planes, SN‑GRBs cluster at high sSFR, tracing actively star‑forming galaxies, whereas KN hosts occupy systematically lower‑sSFR regions independent of GRB duration.
The sSFR-$M_*$ plane provides particularly strong rejection of SN-GRB hosts, if we are willing to sacrifice completeness of the KN sample by cutting 3 of the LC KNe in this sample. 
Importantly, all HC KN remain within the retained region.
This more stringent cut, shown in Figure~\ref{fig:sfr mass trim z1} and given by the final equation in Table~\ref{tab:selection_criteria}, removes 17 of the 25 SN-GRBs in the sample (68\% reduction).

Single-plane cuts remove from $\sim$15\% to $\sim$45\% of the GRB host population sample, depending on the property combination considered (Figure~\ref{fig:indiv_cuts}).
Planes involving star-formation activity in combination with either stellar mass or metallicity, most notably sSFR-$M_*$, SFR-$Z$, and SFR-$M_*$, consistently achieve efficient SN-GRB isolation from KN-GRB and the largest reduction of the broader GRB sample, while preserving all KN candidates.
Additionally, cuts on the planes of Metallicity and sSFR against prompt-emission HR (Figures~\ref{fig:indiv_cuts hr-Z} and \ref{fig:indiv_cuts hr-ssfr}) are useful for removing larger fractions of the GRB host sample (up to $\sim$50\% reduction).
However, these cuts are instrument-dependent, as they rely on {\it Swift} detector bandpasses or spectral modelling.
As a result, hardness-ratio-based cuts are treated as supplementary rather than primary selection tools.

The 2D plots provide new insight into KN-GRB and other GRB host properties and the selection cut results suggest that single host-property plane assessments can substantially reduce the number of GRBs that require immediate follow-up resources, while remaining conservative with respect to KN retention.
The selection cuts are not intended to provide decisive classification, but rather to demonstrate the potential efficiency gains achievable with simple, interpretable host-property filters.

\begin{table}
\centering
\begin{tabular}{l l}
\hline
Plane & Line boundary (all logs unless noted) \\
\hline
sSFR-$M_*$ & $\log\mathrm{M_*} > 1.733 \log\mathrm{sSFR} + 24.333$ \\
 & $\log\mathrm{M_*} < -0.960 \log\mathrm{sSFR} + 1.440$ \\
\hline
sSFR-$Z$ & $\log\mathrm{sSFR} < -8.500$ \\
 & $\log\mathrm{Z} < -0.200 \log\mathrm{sSFR} - 1.800$ \\
\hline
SFR-sSFR & $\log\mathrm{sSFR} < 0.484 \log\mathrm{SFR} - 8.790$ \\
 & $\log\mathrm{sSFR} < -2.241 \log\mathrm{SFR} - 7.155$ \\
\hline
SFR-$M_*$ & $\log\mathrm{SFR} < -2.821 \log\mathrm{M_*} + 12.923 $ \\
\hline
SFR-$Z$ & $\log\mathrm{Z} > 0.620 \log\mathrm{SFR} - 1.180 $ \\
 & $ \log\mathrm{Z} < -0.233 \log\mathrm{SFR} + 0.100 $ \\
\hline
$Z$-$M_*$ & $\log\mathrm{M_*} > 1.324 \log\mathrm{Z} + 8.985$ \\
 & $\log\mathrm{M_*} < -6.875 \log\mathrm{Z} + 10.625$ \\
\hline
HR$_{23}$-sSFR & $\log\mathrm{sSFR} < 6.667 \log\mathrm{HR_{23}} - 9.533$ \\
\hline
HR$_{23}$-SFR & $\log\mathrm{HR_{23}} > -0.050$ \\
 & $\log\mathrm{SFR} < 0.750$ \\
\hline
HR$_{23}$-$M_*$ & $ \log\mathrm{M_*} < -5.357 \log\mathrm{HR_{23}} + 11.964$ \\
\hline
HR$_{23}$-$Z$ & $\log\mathrm{Z} < 2.458 \log\mathrm{HR_{23}} - 0.417$ \\
 & $\log\mathrm{Z} < -1.098 \log\mathrm{HR_{23}} + 0.259$ \\
\hline
\hline
! SFR-$M_*$ & $\log\mathrm{SFR} < 0.659 \log\mathrm{M_*} + 8.976 $ \\
\hline
\end{tabular}
\caption{Linear boundary equations for the empirical cut regions in the 2D planes used to exclude GRBs that are inconsistent with the observed KN host property occupied regions for the $z<1$ sample.\\
Note the final boundary line (marked with an !) removes 3 LC KN from the sample, the only boundary presented here that cuts any of the candidate KN, in favour of maximally removing SNe.}
\label{tab:selection_criteria}
\end{table}

\subsubsection{Host-property sequential cuts}
\label{sec:sequentialcuts}

We next explore the effect of applying multiple host-property selection regions sequentially.
All criteria can be applied simultaneously or sequentially, with the latter for realistic follow-up workflows, where host‑galaxy information becomes available incrementally and prioritisation decisions are refined as additional data are obtained.
Again, the $z<1$ subsample is the focus, as it is more representative of the practical follow-up regime for KNe and better balances completeness with observational feasibility. Plots and cuts for the full sample and z $<$ 0.5 are in Appendix \ref{apx:plots}.

Several combinations of two empirical host-property cuts reduce the GRB host sample by approximately $\sim$25-60\% while retaining all known KN candidates.
Sequences that apply HR-based cuts tend to remove about 50\% of the sample.
Sequences that rely on host galaxy properties alone, particularly those involving star-formation activity, achieve substantial reductions of $\sim35$-$45\%$ while preserving all KN candidates.
Notably, different sequences involving star-formation activity, stellar mass, and metallicity converge on similar retained sample sizes, indicating that the selections are not strongly dependent on the order in which cuts are applied.
This behaviour suggests that the prioritisation framework is to some extent resilient to incomplete or staggered data availability.

Across all tested sequences, combinations involving sSFR provide the strongest and most stable rejection of SN‑GRB and other non-KN host environments, while retaining all HC KN candidates. 
The fact that multiple independent sequences converge on similar retained sample sizes suggests that the prioritisation framework is not sensitive to the precise ordering of cuts. 
Instead, it reflects a physically motivated separation between KN and SN host environments.

Importantly, these sequential cuts retain KN candidates associated with both SGRBs and LGRBs, while rejecting host galaxies consistent with SN‑GRBs. 
This indicates that the framework operates independently of prompt‑emission classification and remains useful under realistic observing conditions. 
Observers may therefore choose more stringent or more conservative sequences depending on resource constraints and risk tolerance, without fundamentally altering the underlying selection of KN‑consistent environments.

For instance:\\
\noindent \underline{{\bf Sequential cut:} sample size $\rightarrow$ after 1st cut $\rightarrow$ after 2nd cut}

\begin{itemize}
    \item \textbf{HR$_{23}$-SFR then HR$_{23}$-sSFR:} $70\rightarrow50\rightarrow40$ \\($\sim43\%$ removed - Figure~\ref{fig:seq_cuts hr-sfr hr-ssfr})
    \item \textbf{HR$_{23}$-SFR then HR$_{23}$-$Z$:} $62\rightarrow44\rightarrow32$ \\($\sim50\%$ removed - Figure~\ref{fig:seq_cuts hr-sfr hr-Z})
    \item \textbf{SFR-$Z$ then sSFR-$M_*$:} $88\rightarrow65\rightarrow47$ \\($\sim45\%$ removed - Figure~\ref{fig:seq_cuts sfr-M ssfr-Z})
    \item \textbf{sSFR-$Z$ then sSFR-$M_*$:} $88\rightarrow61\rightarrow49$ \\($\sim45\%$ removed - Figure~\ref{fig:seq_cuts ssfr-Z ssfr-M})
    \item \textbf{SFR-$Z$ then $Z$-$M_*$:} $91\rightarrow66\rightarrow60$ \\($\sim45\%$ removed - Figure~\ref{fig:seq_cuts sfr-Z Z-M})
    \item \textbf{SFR-$M_*$ then sSFR-$Z$:} $88\rightarrow78\rightarrow57$ \\($\sim35\%$ removed - Figure~\ref{fig:seq_cuts sfr-M ssfr-Z})
\end{itemize}

The single and sequential cut analyses indicate that modest combinations of readily accessible host–galaxy properties can substantially reduce the number of GRBs requiring immediate follow–up while retaining environments consistent with all candidate KN hosts.
These reductions are achieved without reliance on prompt–emission duration and remain useful across different redshift–restricted samples.

The numerical boundaries adopted here are data set-dependent, and therefore intentionally conservative and should not be interpreted as necessarily physically meaningful thresholds.
Their value lies in demonstrating the potential gains in follow–up efficiency achievable with simple, interpretable host–property filters under realistic observational constraints.

\section{Discussion}
\label{sec: discussion}

Previous work and observational efforts to detect KNe have focused on SGRBs or SGRB-EEs.
This approach prioritises SFR and $M_*$ for KN host galaxies, as SGRB hosts have been found to trace both \citep{Berger2011}.

Such methods have been proposed to assist follow-up efforts following gravitational wave events \citep{Kanner_2012, Gehrels_2016}, and were successfully implemented for the detection of the optical counterpart to GW~170817/GRB~170817A \citep{Coulter2017_SwopeDiscovery,coulter_gravity_2024}.

Several recent studies have explored the relationship between GRB host galaxies, compact-object merger environments, and the growing population of atypical GRBs.
For example, \citet{Jeong_2024} found that stellar mass alone does not adequately describe likely merger host galaxies and argued that both stellar mass and sSFR contribute to identifying compact-object merger environments.
This result is broadly consistent with the present work, where sSFR emerges as the strongest single host-galaxy discriminator between KN-GRB and SN-GRB hosts.
Similarly, \citet{skobe2026hostgalaxiesmergerenvironments} examined the hosts of nine KN-GRBs and found no clear morphological distinction between KN-associated GRBs of any class.
They also demonstrated that inferred offsets can depend sensitively on host modelling choices.
These conclusions are also consistent with the present analysis, where offset does not emerge as a particularly powerful discriminator between KN-GRB and SN-GRB populations and where substantial diversity is observed across KN host environments.

Recent studies have also questioned the reliability of duration-based classifications.
\citet{Dong_2025} argued that LGRBs lacking associated SNe may represent a population distinct from classical collapsars, while \citet{Li_2026} found that KN-GRBs do not behave as simple tracers of delayed star formation. 
Not all proposed KN-associated LGRBs necessarily require compact-object merger progenitors.
For example, \citet{Ristic_2026} showed that the observed emission from GRB~211211A and GRB~230307A may also be reproduced within a collapsar framework.

Together, these results support the view that progenitor environments are unlikely to be fully characterised by a single observable quantity and motivate the use of multiple host-galaxy diagnostics when prioritising follow-up.

This work does not seek to determine the physical progenitor of individual events.
Instead, it focuses on whether host-galaxy properties provide useful empirical information for identifying environments that are more commonly associated with KN candidates.
Consequently, the utility of the proposed host-based prioritisation framework does not depend on any individual event having a uniquely determined progenitor channel.

\subsection{KN host properties}

In this analysis, neither SFR nor $M_*$ alone emerge as a strong standalone discriminator between KN hosts and the broader SGRB and SGRBs-EE populations.
The population analysis presented in this work indicate that KNe host galaxies preferentially occupy environments characterised by comparatively low sSFRs and moderate $M_*$.
Rather than tracing the most actively star‑forming regions, KN hosts are typically found in galaxies where star formation has declined relative to the accumulated stellar mass.
This places them in environments that are more evolved than classical LGRB and SN‑GRB hosts, while remaining broadly consistent with the diversity of SGRB host galaxies.
This result likely reflects a combination of broad intrinsic scatter between stellar mass and stellar population age, method-dependent systematics in published $M_*$ estimates arising from choices such as the IMF, stellar population synthesis model, dust law, and star formation history assumptions, and the fact that evolutionary state is more directly traced by $sSFR=\mathrm{SFR}/M_*$.
As a result, $sSFR$ can provide clearer separation even when $M_*$ alone shows substantial overlap.

Beyond examining the separation of KN hosts with SGRBs or LGRBs is the need to test their separation from SN hosts. 
Two subsets of events provide particularly informative tests of this interpretation. 
Firstly, the two KN candidates associated with LGRBs occupy host‑galaxy regions consistent with the broader KN and SGRB populations, rather than with classical LGRB or, importantly, SN‑GRB hosts. 
These events exhibit comparatively low sSFR and moderate $M_*$, indicating that host‑galaxy context can assist in correctly identifying KN-like environments even when their long-duration prompt‑emission suggests otherwise.
Secondly, the SGRB in our sample with an associated SN does not occupy the KN‑consistent regions of host‑property space. 
Instead, its host properties align more with the SN‑GRB and LGRB populations, reinforcing that prompt duration alone can misclassify progenitor channel in both directions.

These cases illustrate that neither prompt‑emission duration, nor SFR or M$_*$ are necessary nor sufficient for discriminating between KN-GRBs and SN-GRBs. 
This work has shown that host‑galaxy properties, particularly sSFR and HR vs.\,sSFR provide a means of prioritising KN-like environments relative to SN-GRB-like environments as supported by consistent results across multiple statistical tests and redshift regimes.

\subsection{Observers checklist}
\label{subsec:checklist}

We outline a practical, observer-oriented prioritisation workflow that translates the empirical host-property selection regions into actionable decision pathways.
They are not intended to be definitive KN identification tools, but rather to illustrate how host galaxy information could be integrated into follow-up strategies to enhance the likelihood of KN discovery.
In this sense, the checklist functions primarily as a conservative filter against SN‑GRB–like host galaxies.

These pathways are designed to be applied in real time during follow-up of GRBs, with the aim of efficiently identifying candidates consistent with known KN host environments while optimising the use of limited observational resources.
In realistic follow-up scenarios, host galaxy information becomes available incrementally, and different observing programs may favour either completeness or efficiency depending on available resources. 
These suggested pathways are structured to allow for early-stage triage based on limited data, followed by more refined prioritisation as additional host properties are characterised.
They are explicitly constructed to retain KN candidates associated with both SGRBs and LGRBs, and to remain useful despite any uncertainties in prompt‑emission classification.

Host–galaxy guided prioritisation is not intended to replace prompt–emission based GRB classification or gravitational–wave–triggered follow–up strategies.
It is also not applicable to hostless events, poorly localised bursts, or cases where host associations are ambiguous.
Instead, it provides a complementary layer of information when host–galaxy properties are available, particularly for events with ambiguous prompt–emission characteristics.

These checklists are primarily based on the $z<1$ subsample, where the sample is more complete and the KN host properties are better represented.
Both photometric and spectroscopic routes converge on similar regions of host-property space, reflecting the underlying population-level trends rather than method-specific differences.

\subsubsection{Photometric route (no spectroscopy yet)}
\label{sec:photometric_route}

The photometric routes are intended for use when only broadband imaging and catalogue‑level information are available to determine host galaxy mass and SFR, typically within hours to days of a GRB trigger.

\paragraph{(P1) Single-step}
\begin{itemize}
    \item \textbf{sSFR-$M_*$}\\
    or
    \item \textbf{HR$_{23}$-sSFR} ~~ when {\it Swift} HR (or similar) is available
\end{itemize}
In our $z<1$ compilation this single sSFR-$M_*$ cut removes $\approx30\%$ of the GRB host sample, while keeping all KN candidates, and removed $\approx60\%$ of the SN sample (Figure~\ref{fig:indiv_cuts ssfr-mass}).
The effectiveness of this step arises from its ability to exclude high‑sSFR, actively star‑forming galaxies that dominate the SN‑GRB and classical collapsar population, while preserving the low‑sSFR environments consistently occupied by KN hosts. 

The single HR$_{23}$-sSFR cut is effective in removing $\approx 30\%$ of the GRB host sample and $\approx 75\%$ of the SN sample, while keeping all KN candidates (Figure~\ref{fig:indiv_cuts hr-ssfr}).

\paragraph{(P2) Three-step when Swift/BAT HR (or similar) is available}
\begin{enumerate}
  \item \textbf{HR$_{23}$-sSFR},
  \item \textbf{HR$_{23}$-$M_*$},
  \item \textbf{sSFR-$M_*$}.
\end{enumerate}

\begin{figure*}
  \centering
  \begin{subfigure}[b]{0.32\linewidth}
    \includegraphics[width=\linewidth]{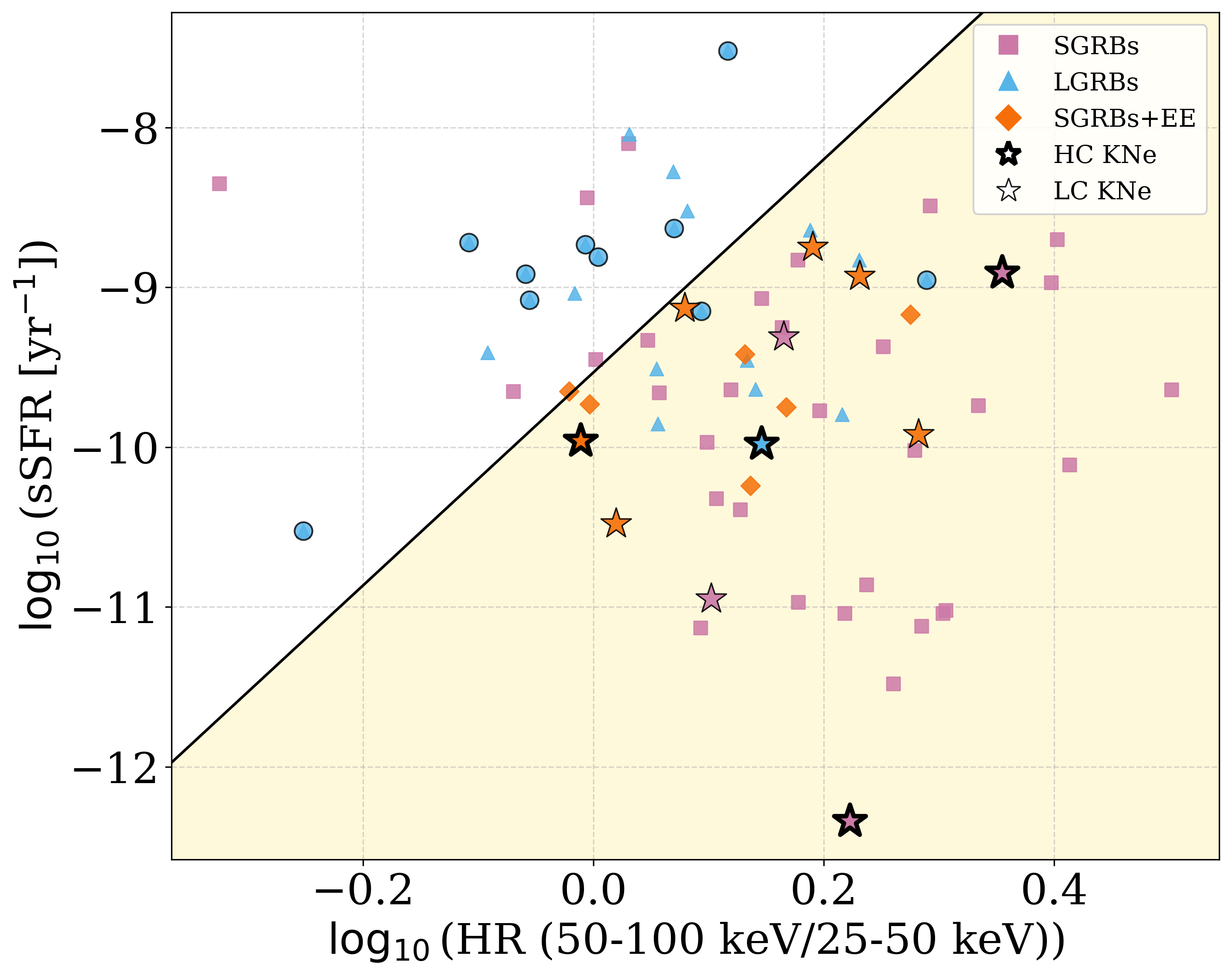}
    \caption{Step 1: $HR_{23}$ vs.\ $sSFR$. The first of three sequential cuts. Shown cuts exclude 19 events from the initial sample of 70, leaving 51.}
  \end{subfigure}
  \hspace{0.08cm}
  \begin{subfigure}[b]{0.32\linewidth}
    \includegraphics[width=\linewidth]{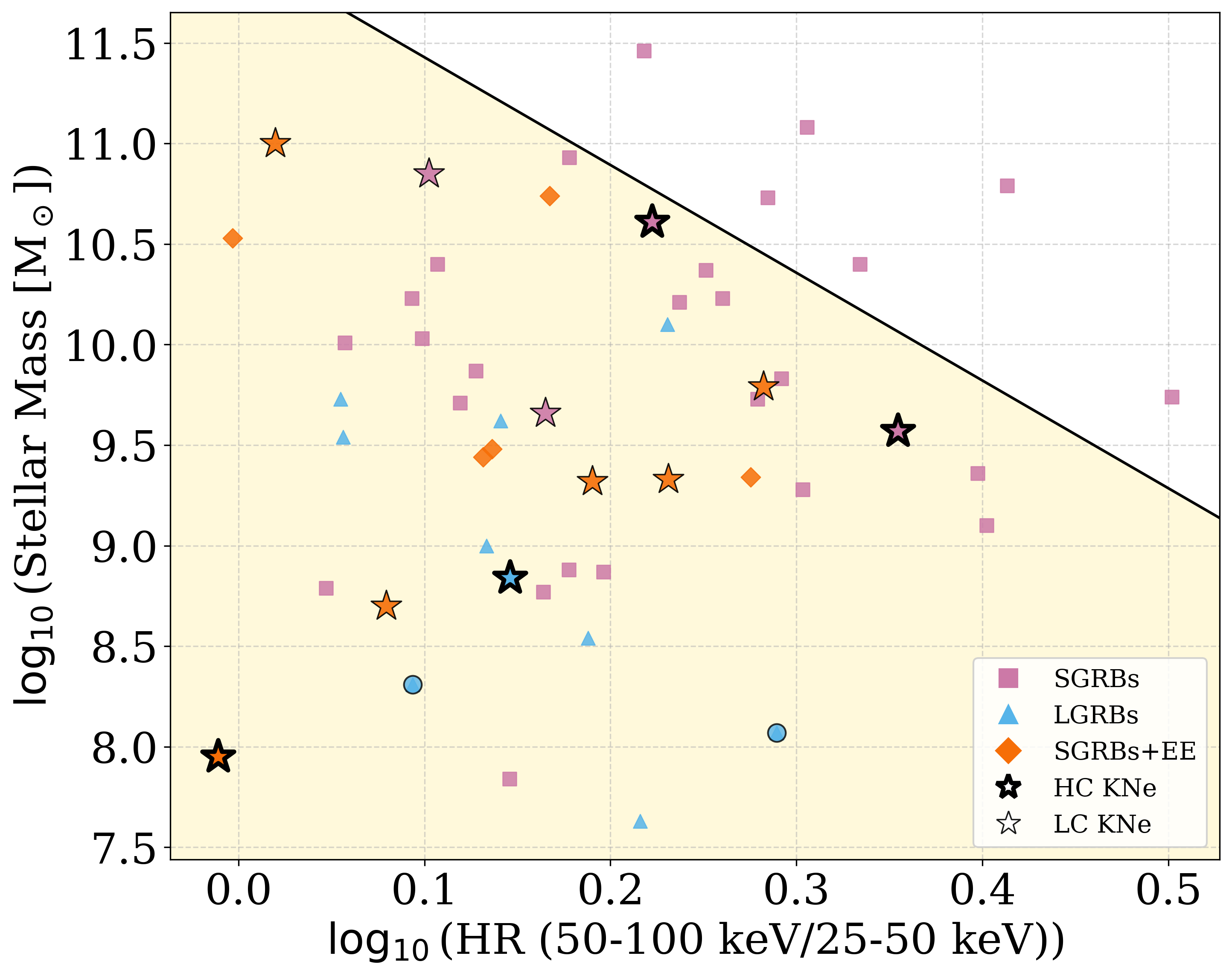}
    \caption{Step 2: $HR_{23}$ vs.\ $M_*$. Shown cuts exclude 6 events from the previous surviving sample of 51, leaving 45 of the original 70.}
  \end{subfigure}
  \hspace{0.08cm}
  \begin{subfigure}[b]{0.32\linewidth}
    \includegraphics[width=\linewidth]{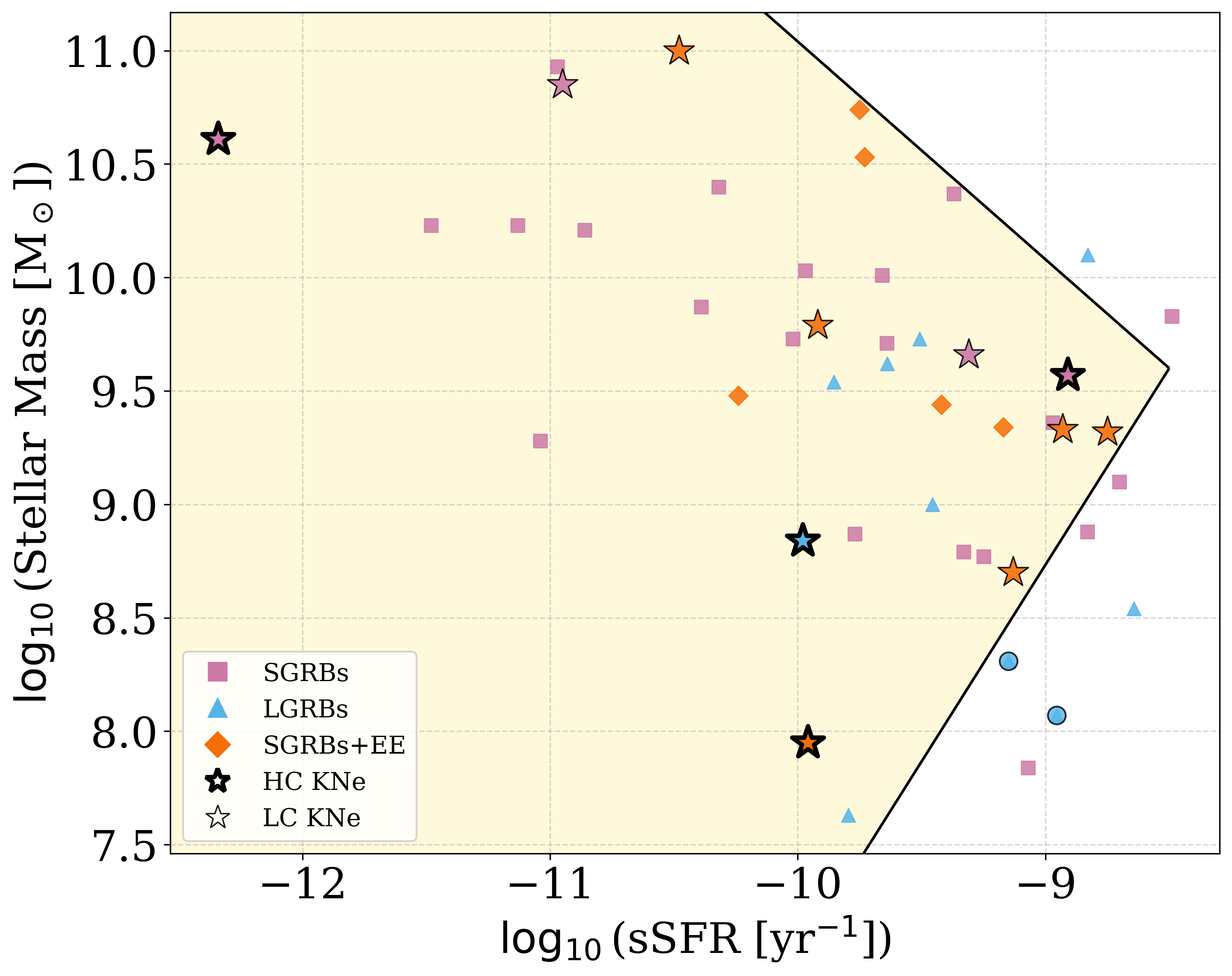}
    \caption{Step 3: sSFR vs.\ $M_*$. Shown cuts exclude 8 events from the previous surviving sample of 45, leaving 37 of the original 70.}
  \end{subfigure}
  \caption{Photometric HR-enabled sequential host galaxy cuts (P2). A three-step sequence is shown when Swift HR is available. In our sample of 70 GRBs with all necessary property information, the applied cuts reduced the sample size by 47\% to a region consistent with the current known KN sample. See Table~\ref{tab:route_outcomes} for the sequence, and Table~\ref{tab:selection_criteria} for the equations of the boundaries.}
  \label{fig:phot_seq_3}
\end{figure*}

Applied sequentially, this pathway reduces the GRB host sample by $\approx50\%$, converging on the same retained KN‑consistent environments regardless of the precise ordering of the HR‑based cuts (Figure~\ref{fig:phot_seq_3}). 
This set of three steps in total removes all but 2 SN-GRBs in the first step.
In this sequence, hardness‑ratio diagnostics accelerate the removal of SN‑GRB–like hosts, while sSFR‑based cuts determine the final retained population.
The three-step kept/total is reported in Table~\ref{tab:route_outcomes}.

\subsubsection{Spectroscopic route (redshift + line diagnostics)}
\label{sec:spectroscopic_route}

When redshifts and spectroscopic diagnostics, for host‑galaxy metallicities and more accurate mass and SFRs, are available, they can be incorporated directly into the prioritisation process.

\paragraph{(S1) Single-step}
\begin{itemize}
    \item \textbf{sSFR-$Z$} \\
    or
    \item \textbf{$HR_{23}$-$Z$} ~~ when {\it Swift} HR (or similar) is available
\end{itemize}

In our $z<1$ compilation this single sSFR-$Z$ cut removes $\approx20\%$ of the GRB host sample, while keeping all KN candidates, and removed $\approx60\%$ of the SN sample (Figure~\ref{fig:indiv_cuts ssfr-Z}).

The single HR$_{23}$-$Z$ cut is effective in removing $\approx45\%$ of the GRB host sample and $\approx60\%$ of the SN sample, while keeping all KN candidates (Figure~\ref{fig:indiv_cuts hr-Z}).

Metallicity is one of the key additions when spectroscopic information is available, and the sSFR-$Z$ plane provides a strong discriminator between KN‑consistent and SN‑consistent environments, while HR-based cuts can further enhance the efficiency of SN‑GRB host removal when available.
The cuts from the photometric route remain useful in the spectroscopic route, and can be applied to further refine the retained sample after the initial spectroscopic cuts, depending on the observer's preference for completeness versus efficiency.

\paragraph{(S2) Three-step when Swift/BAT HR (or similar) is available}
\begin{enumerate}
  \item \textbf{HR$_{23}$-sSFR},
  \item \textbf{HR$_{23}$-$Z$},
  \item \textbf{sSFR-$M_*$}.
\end{enumerate}

This sequence achieves a total reduction of $\approx50\%$ of the initial GRB host sample, and removes all SN-GRBs in our sample across these properties. 
As in the photometric case, sequences that include sSFR converge on similar retained sets independent of cut order, suggesting that the prioritisation outcome is not sensitive to the exact sequence chosen.
With the conservative choice of sSFR-$M_*$ for the final step, the three-step kept/total is reported in Table~\ref{tab:route_outcomes}.

For photometric or spectroscopic programs willing to accept the loss of a small number of LC KN candidates may optionally exchange the final step for the SFR-$M_*$ cut shown in Figure~\ref{fig:sfr mass trim z1} and given by the final equation in Table~\ref{tab:selection_criteria}.

\begin{enumerate}
  \item \textbf{HR$_{23}$-sSFR},
  \item \textbf{HR$_{23}$-$Z$},
  \item \textbf{SFR-$M_*$ (stringent)}.
\end{enumerate}

\begin{figure*}
  \centering
  \begin{subfigure}[b]{0.32\linewidth}
    \includegraphics[width=\linewidth]{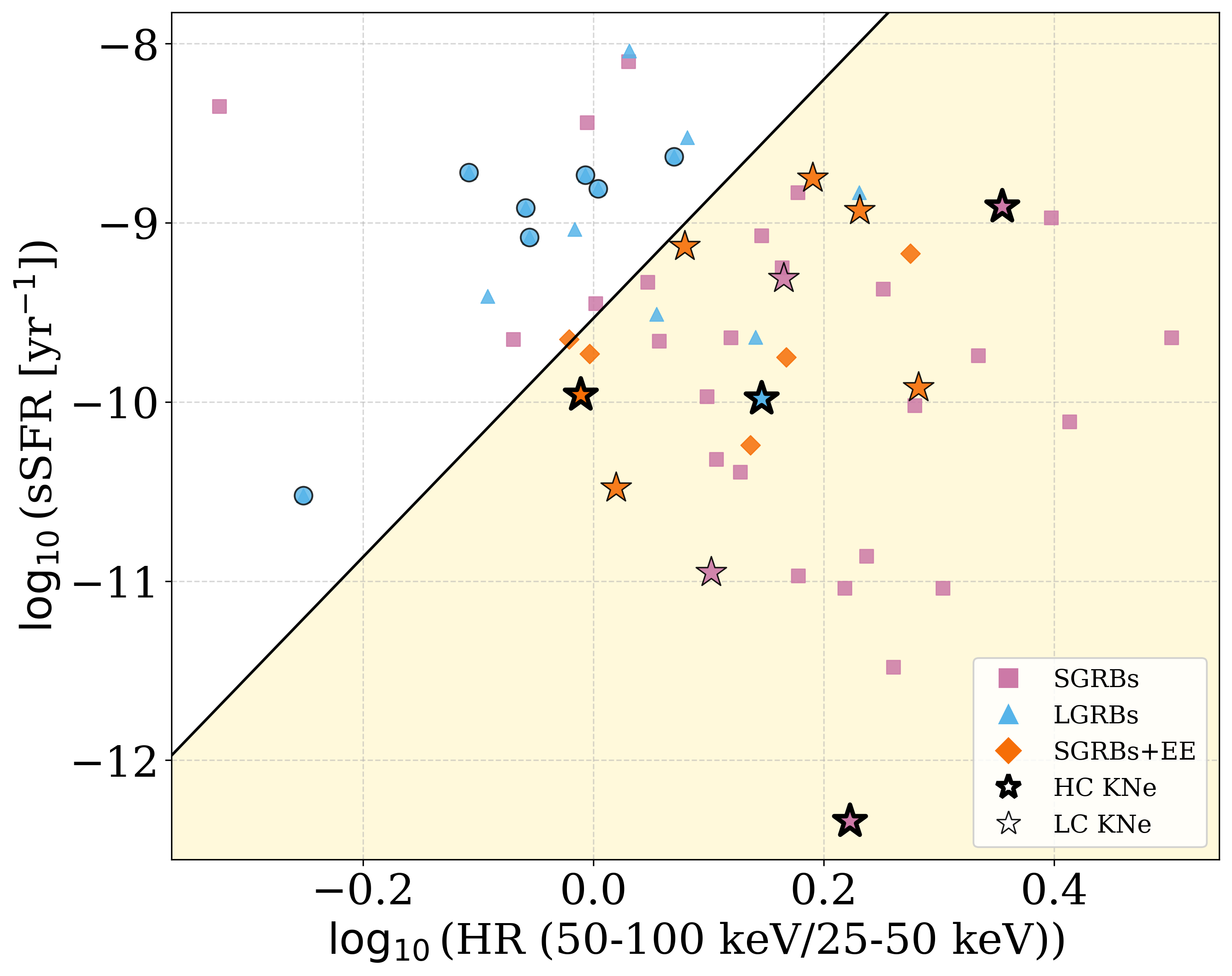}
    \caption{Step 1: $HR_{23}$ vs.\ sSFR. These cuts exclude 17 events from the initial sample of 55.}
  \end{subfigure}
  \begin{subfigure}[b]{0.32\linewidth}
    \includegraphics[width=\linewidth]{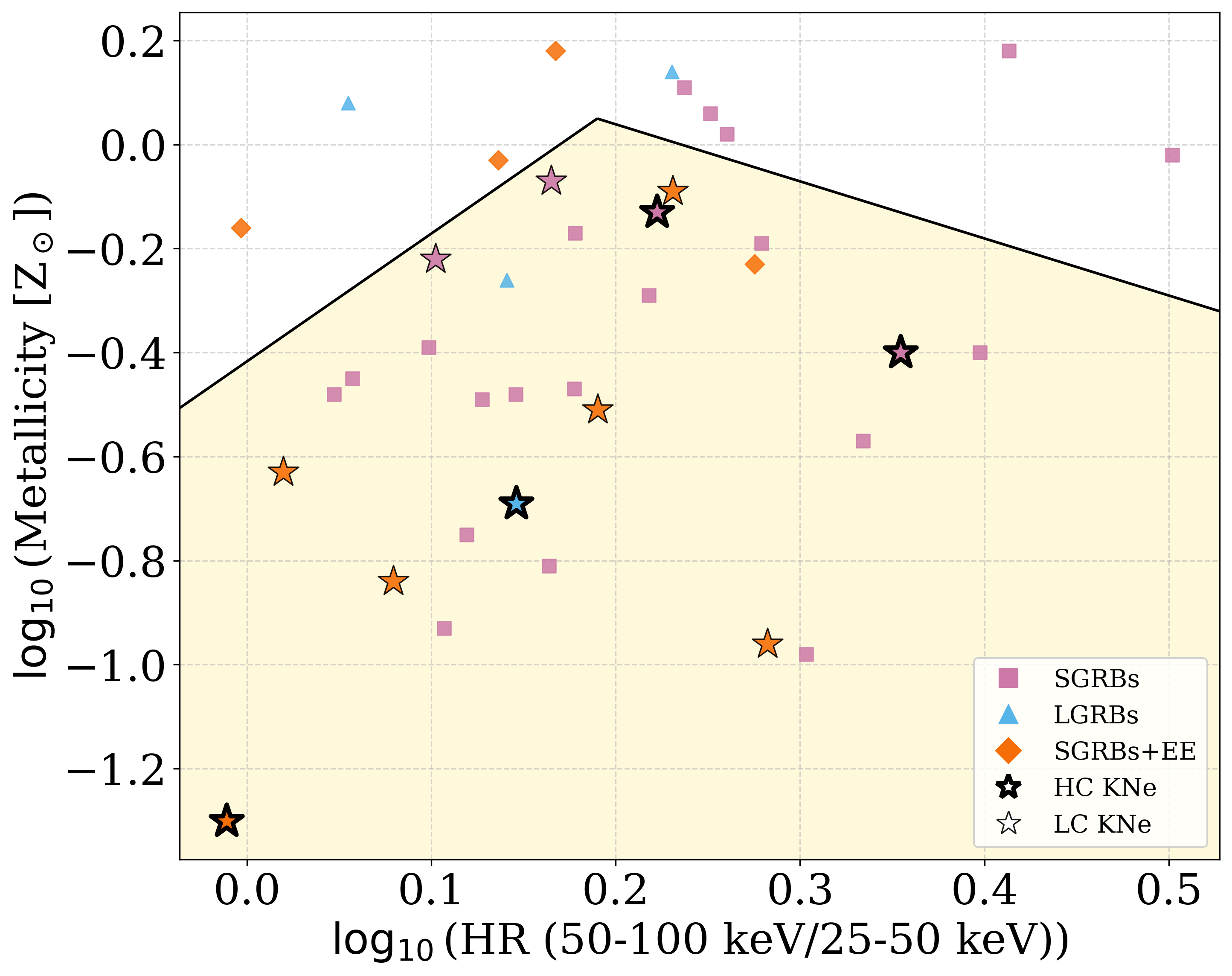}
    \caption{Step 2: $HR_{23}$ vs.\ $Z$. These cuts exclude 10 events from the previous sample of 38.}
  \end{subfigure}
  \begin{subfigure}[b]{0.32\linewidth}
    \includegraphics[width=\linewidth]{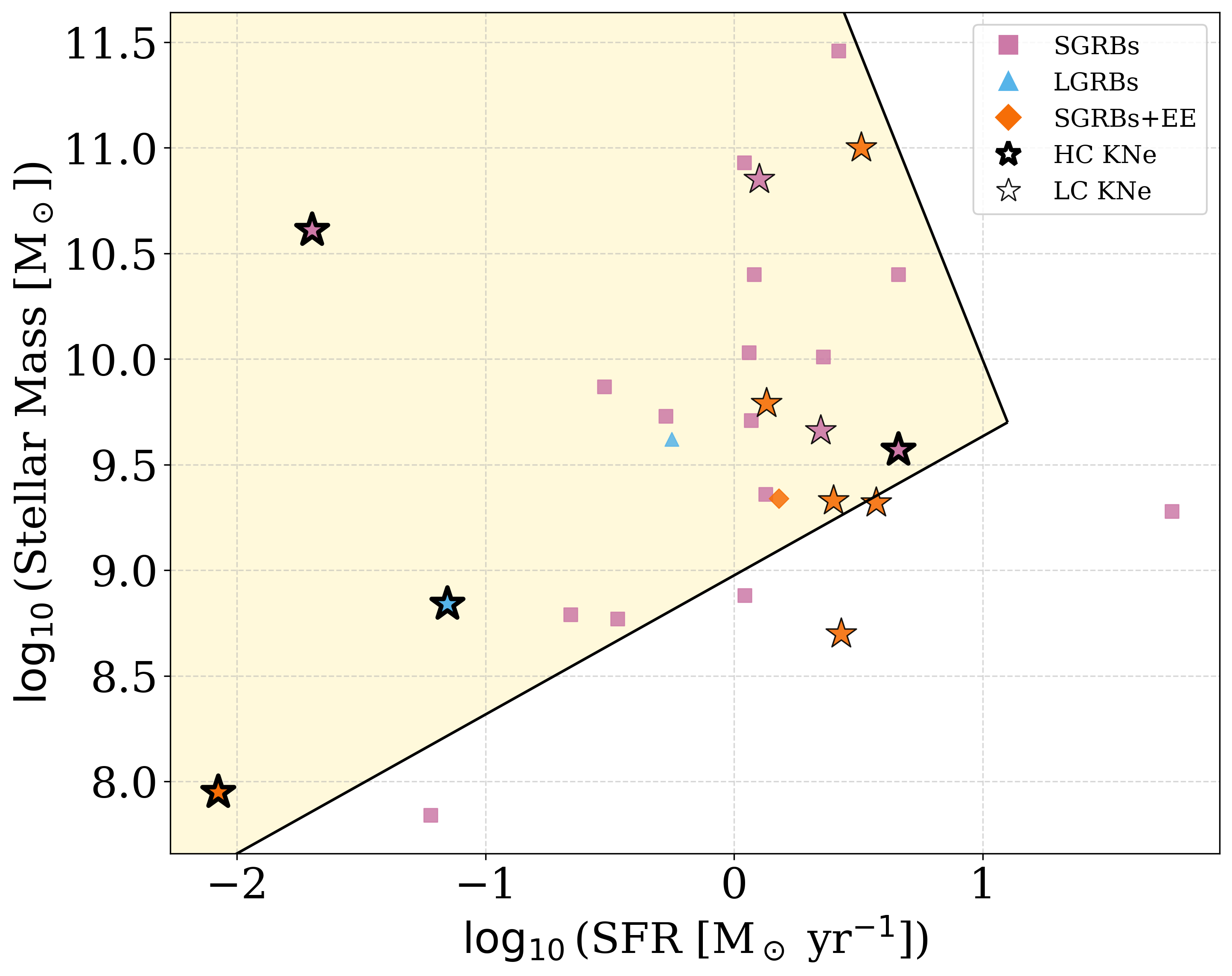}
    \caption{Step 3: SFR vs.\ $M_*$ (stringent alternative). These cuts exclude 5 events from the previous sample of 28, while also excluding 2 LC KNe.}
  \end{subfigure}
  \caption{Stringent alternative for spectroscopy HR-enabled route (S2.1). In our sample of 55 GRBs with all necessary property information, the applied cuts reduced the sample size by 58\% to a region consistent with the current known KN sample. This pathway does eliminate 2 LC KN candidates in the final step, but it also excludes all SN-GRBs from the sample subset.
  See Table~\ref{tab:route_outcomes} for the sequence, and Table~\ref{tab:selection_criteria} for the equations of the boundaries.}
  \label{fig:spec_seq_3 trim}
\end{figure*}

This three step pathway (Figure~\ref{fig:spec_seq_3 trim}) achieves a total reduction of $\approx60\%$ while retaining all high-confidence KN candidates, but would sacrifice 3 low-confidence KNe in the sample.

\begin{figure*}
  \centering
  \begin{subfigure}[b]{0.32\linewidth}
    \includegraphics[width=\linewidth]{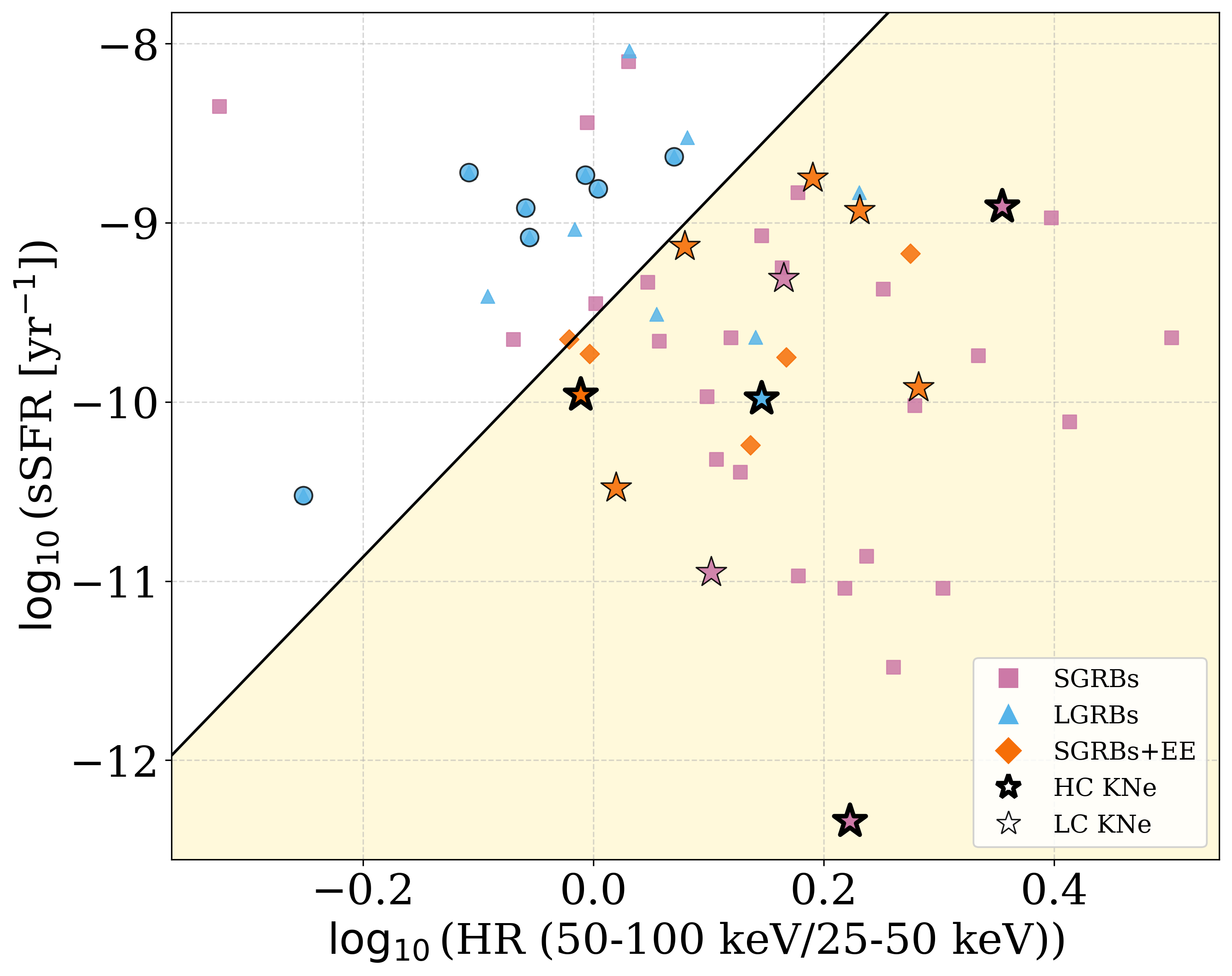}
    \caption{Step 1: $HR_{23}$ vs.\ sSFR. These cuts exclude 17 events from the initial sample of 55.}
  \end{subfigure}
  \begin{subfigure}[b]{0.32\linewidth}
    \includegraphics[width=\linewidth]{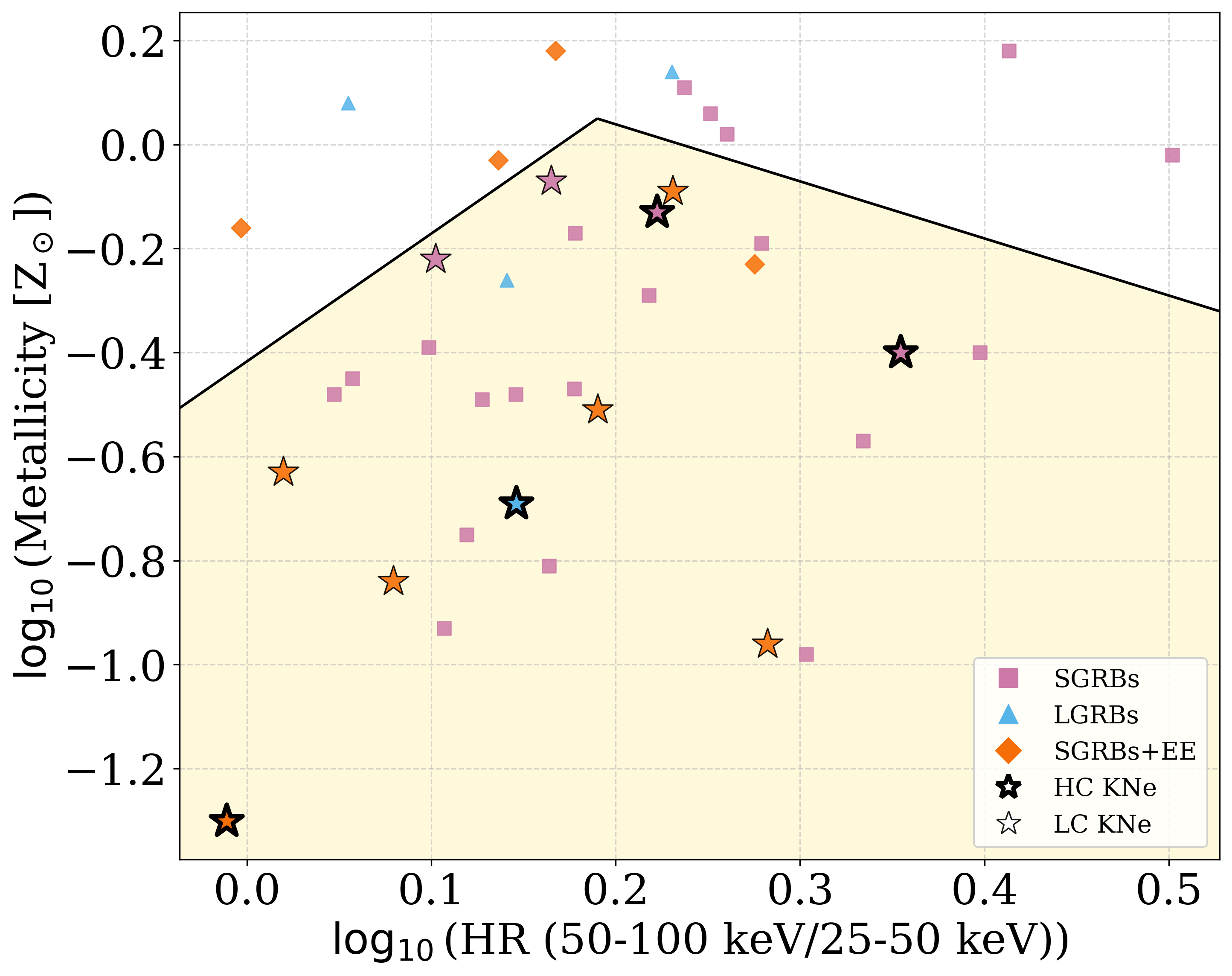}
    \caption{Step 2: $HR_{23}$ vs.\ $Z$. These cuts exclude 10 events from the previous sample of 38.}
  \end{subfigure}
  \begin{subfigure}[b]{0.32\linewidth}
    \includegraphics[width=\linewidth]{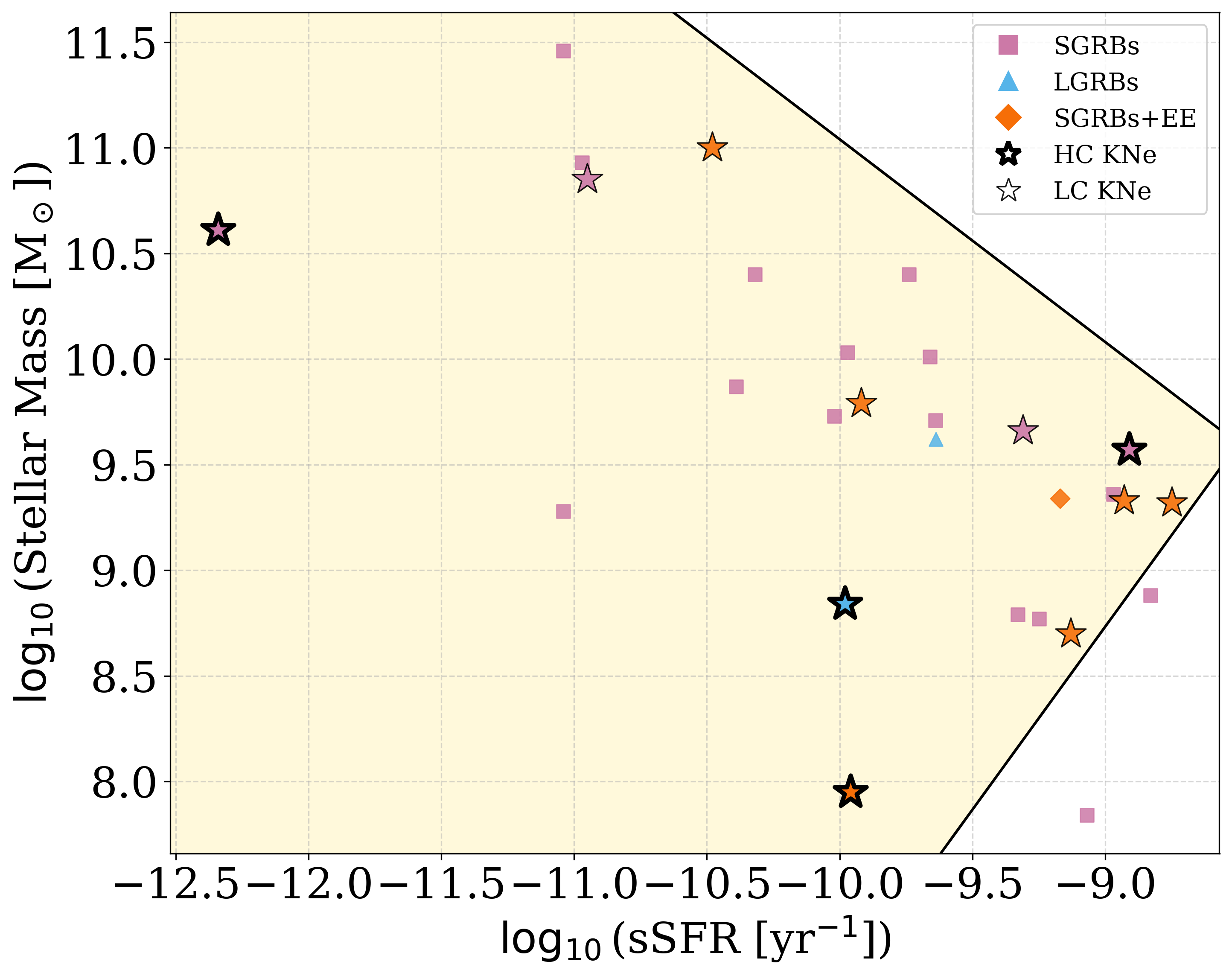}
    \caption{Step 3: sSFR vs.\ $M_*$. These cuts exclude 2 events from the previous sample of 28.}
  \end{subfigure}
  \caption{Spectroscopy HR-enabled route (S2). We recommend the three-step sequence when Swift HR is available. In our sample of 55 GRBs with all necessary property information, the applied cuts reduced the sample size by 53\% to a region consistent with the current known KN sample. See Table~\ref{tab:route_outcomes} for the sequence, and Table~\ref{tab:selection_criteria} for the equations of the boundaries.}
  \label{fig:spec_seq_3}
\end{figure*}

\begin{table*}
\centering
\caption{Sequence route outcomes ($z<1$) listing retained counts after each step. All regions enclose the full KN set. HR steps use Swift/BAT HR$_{23}$.
Efficiency estimates are in-sample and subject to optimistic bias; out-of-sample performance has not been validated.}
\label{tab:route_outcomes}
\begin{tabular}{l l l l l }
\hline
Route & Step 1 & Step 2 & Step 3 & \% reduction\\
\hline
(P1.1) Photometric, single-step & sSFR-$M_*$: $111\rightarrow75$ & -- & -- & 32\\
(P1.2) Photometric, single-step & $HR_{23}$-sSFR: $70\rightarrow51$ & -- & -- & 27\\
(P2) Photometric, multi-step & HR$_{23}$-sSFR: $70\rightarrow51$ & HR$_{23}$-$M_*$: $51\rightarrow45$ & sSFR-$M_*$: $45\rightarrow37$ & 47\\

(S1.1) Spectroscopic, single-step & sSFR-Z: $91\rightarrow70$ & -- & -- & 23\\
(S1.2) Spectroscopic, single-step & HR$_{23}$-Z: $62\rightarrow35$ & -- & -- & 44\\
(S2.1) Spectroscopic, multi-step & HR$_{23}$-sSFR: $55\rightarrow38$ & HR$_{23}$-$Z$: $38\rightarrow28$ & sSFR-$M_*$: $28\rightarrow26$ & 53\\
(S2.2) Spectroscopic, multi-step (stringent) & HR$_{23}$-sSFR: $55\rightarrow38$ & HR$_{23}$-$Z$: $38\rightarrow28$ & SFR-$M_*$: $28\rightarrow23$ & 58\\
\hline
\end{tabular}
\end{table*}

Across all routes, prioritisation effectiveness is driven primarily by host‑galaxy star‑formation history, as traced by sSFR rate. HR information improves efficiency when available, but does not alter the identity of the retained KN‑consistent environments.
Importantly, all recommended pathways correctly retain KN candidates associated with LGRBs, and reject SN‑GRB environments even when prompt‑emission duration is ambiguous.

Observers may therefore select either conservative or more stringent pathways (or their own criteria) depending on available resources and scientific goals, with confidence that the underlying prioritisation framework reflects physically motivated distinctions between KN and SN host environments.

We highlight that the reduction rates presented here and in Table \ref{tab:selection_criteria} are in-sample estimates, as the boundaries are derived from the same data used to evaluate the framework. 
Thus they quantify how effectively the present sample can be partitioned under these steps, but they do not determine performance on future GRBs.
This framework should be considered as an aid for prioritisation, which will be validated and improved with additional events.

The analysis presented here makes use of \textit{Swift} observational data, reflecting the central role that the mission played in GRB discovery, localisation, and follow-up over the past two decades.
While the scientific data products used here were derived using \textit{Swift/BAT}, the broader prioritisation framework developed is instrument independent and can be applied to current and future observatories using comparable prompt-emission information.
Current facilities such as \textit{Fermi}, \textit{SVOM}, and \textit{Einstein Probe}, together with future high-energy transient facilities will therefore remain important for implementing and extending similar GRB follow-up strategies such as that provided here.
In particular, the ECLAIRs imager aboard \textit{SVOM} ($4\text{-}150\text{ keV}$) overlaps substantially with the \textit{Swift}/BAT bandpass ($15\text{-}150\text{ keV}$), while its onboard X-ray telescope (MXT) provides rapid arcsecond localisations, making it especially well suited to applying the prioritisation pathways explored in this study \citep{2016SVOMprospects}.

\section{Conclusions}
\label{sec: conclusions}

The identification of a small number of candidate KN-LGRBs and SN-SGRBs suggests that prompt-emission duration alone may not always provide a reliable indicator of the underlying progenitor channel.
Host galaxy properties and burst hardness ratios provide a physically motivated and valuable framework for understanding the conditions that are most likely to host KN counterparts.

Using a sample of 415 GRBs compiled from the literature with host‑galaxy characterisation, the environments of high‑ and low‑confidence KN candidates are compared against those of LGRBs, SGRBs, SGRB-EEs, and, critically, GRBs with spectroscopically confirmed SNe, with the aim to isolate host‑galaxy signatures that distinguish between compact object merger‑ and collapsar‑associated environments independent of GRB prompt‑emission duration.

Across both univariate and multivariate analyses, host galaxy star-formation properties emerge as the most informative discriminators.
In particular, sSFR provides the most informative single host property discriminator between KN hosts and hosts of SN-GRBs and LGRBs, and this separation persists after controlling for redshift‑dependent selection effects through redshift‑restricted subsamples ($z<1$ and $z<0.5$).
Metallicity and stellar mass alone show substantial overlap between populations and do not provide reliable standalone separation, though they gain discriminatory power when considered jointly with star‑formation properties.

Kilonova hosts overlap substantially with the broader SGRB population across most host‑property projections, consistent with expectations that SGRBs are associated with KNe. 
They do not constitute a distinct host‑galaxy class, but rather occupy a restricted subset of KN associated environments that are currently accessible to KN detection.
Two complementary subsets of events illustrate this clearly: two LGRBs with KN candidates occupy host‑galaxy regions consistent with KN and compact object merger environments rather than classical LGRB or SN‑GRB hosts, and the SGRB with an associated SN in our sample aligns more with collapsar‑like host properties rather than with the KN population. 
These cases demonstrate that prompt‑emission duration can misclassify progenitor channel in both directions, and that host‑galaxy properties may provide a more reliable physical discriminator.

Building on these results, we translate population level trends into a practical, conservative observer follow-up framework that is practical with heterogeneous data quality and realistic observing constraints. 
Empirically defined host‑property regions, particularly those involving sSFR, preferentially exclude SN‑GRB‑like, actively star‑forming host environments while retaining all currently known HC KN hosts. 
{\it Swift} hardness‑ratio–based diagnostics provide discriminatory power comparable to that of host‑galaxy properties when available, but similar levels of prioritisation can be achieved using host‑galaxy information alone.
By explicitly prioritising completeness over purity, and by testing reliability across multiple redshift regimes, this study proposes host‑property-guided GRB follow‑up from a conceptual tool that could be implemented as an observer strategy.

The principal outcomes of this study can be summarised as follows:

\begin{itemize}
    \item Host galaxy properties provide a useful complementary means to prioritise promising KN-GRB candidates, especially against SN-GRB-like host environments, without relying solely on prompt-emission duration.
    \item KN host galaxies preferentially occupy low-sSFR environments relative to typical SN-GRB and LGRB hosts, a trend that remains after controlling for redshift-dependent selection effects.
    \item No single host property is sufficient for unambiguous identification of KN-GRBs compared to SN-GRBs. However, combinations of star-formation activity with stellar mass or metallicity reveal consistent population-level separations. 
    \item LGRBs with KN candidates occupy host galaxy regions more consistent with compact object merger associated environments than with classical LGRB hosts. This suggests that host galaxy properties may provide a more reliable discriminator between these event types.
    \item Empirically defined, host-property selection regions can reduce the number of GRB candidates requiring immediate follow-up by $\sim$25–60\% depending on data availability and observing strategy, while retaining all known high‑confidence kilonova hosts, as shown in Table~\ref{tab:selection_criteria} for the boundaries of these regions.
    While these cuts are not yet externally validated, the reduction should be interpreted as an in-sample prioritisation estimate rather than a demonstrated real-world performance gain.
    \item Observer-oriented prioritisation pathways based on photometric and spectroscopic information provide a practical framework for improving the efficiency of kilonova searches under realistic time‑critical observing constraints (see Section~\ref{subsec:checklist}).
\end{itemize}

All host galaxy properties used in this work are those reported in the literature and depend on underlying assumptions regarding stellar population modelling, star-formation histories, dust attenuation, and calibration choices and described in Section~\ref{sec: data}.
While redshift effects are addressed, caution must be used against drawing strong conclusions about intrinsic population differences. 
Nevertheless, the persistence of population-level trends across heterogeneous datasets and multiple redshift regimes suggests that host galaxy context provides a physically motivated and valuable complement to GRB prompt-emission classification.
Additionally, the host-guided prioritisation is not applicable to hostless events, poorly localised bursts, or cases with ambiguous host associations.
In such scenarios, GRB-based criteria should retain priority until reliable host galaxy information becomes available.

Host classification and morphology may play a powerful role in host selection and understanding GRB host type properties and was an intended to be a part of this work.
However, the dataset did not enable a statistically significant analysis.
Future progress will require a larger sample of well‑characterised KNe and their hosts, as well as assembling large GRB host samples with homogeneous measurement techniques to reduce systematic uncertainties.
As observing capabilities improve and data volumes increase, additional host properties such as morphological indicators or spatially resolved star‑formation diagnostics may further refine host‑based prioritisation.
This will be particularly relevant for next‑generation surveys such as the Vera C. Rubin Observatory, which is expected to discover millions of transients per night.
In the interim, host‑guided triage frameworks such as those presented here offer a practical route to increasing the efficiency and yield of kilonova detections in GRB follow‑up campaigns, particularly when observing resources are limited.

At the time this work was initiated and originally prepared, \textit{Swift} remained fully operational, and the end of the mission was not anticipated.
The mission ceased operations and re-entered the atmosphere during the review process of this manuscript.

The end of the \textit{Swift} mission during the preparation of this work highlights the continuing importance of facilities capable of rapidly detecting, localising, and characterising high-energy transients.
Wide-field gamma-ray and X-ray observatories remain essential for identifying candidate KN-producing GRBs and enabling the time-critical follow-up required to detect their rapidly evolving counterparts.
The framework presented here is not tied to a specific instrument and can be applied using comparable prompt-emission products from current and future facilities, emphasising the scientific value of continued investment in high-energy transient astronomy.

\section*{Acknowledgements}
We acknowledge the use of public data from the Swift data archive.

Special thanks are extended to Krzysztof Bolejko for his guidance and supervision during the research and for reviewing drafts of the manuscript.

K.S. thanks Prof. Andrew Cole, Prof. Jean-Philippe Beaulieu, Dr. Bryn Emptage, Dr. Kym Hill, Dr. Keith Bolton, Dr. Tony Sprent, Thomas Plunkett, and Dr. David Warren for their support throughout this work, including discussions, observations, and technical guidance. KS also thanks the SVOM collaboration, the OzGrav team, the LIGO Scientific Collaboration, and the DWF team for their support and collegiality throughout this project.

\section*{Funding Statement}
This research is supported by an Australian Government Research Training Program (RTP) Scholarship. 
J.C. acknowledges funding from the Australian Research Council Discovery Project DP200102102. 
This research is supported by the Australian Research Council Centre of Excellence for Gravitational Wave Discovery (OzGrav) CE230100016. 

\section*{Data Availability}

All data publicly available in the literature. Machine readable version of the data table (including reference to original sources) are available here: \url{https://github.com/CassidyGM/Data_GRB_KN_SN_hosts}

\section*{Author Contributions}
Conceptualisation: C.M., K.S., J.C. Methodology: C.M., K.S., J.C. Data curation: C.M. Data visualisation: C.M., K.S., J.C. Writing original draft: C.M., Reviewing draft: K.S., J.C., Supervision: K.S. J.C.

All authors approved the final submitted draft.

\bibliography{bib.bib}

@article{OConnor2022_shorthosts,
    author = {O’Connor, B and Troja, E and Dichiara, S and Beniamini, P and Cenko, S B and Kouveliotou, C and González, J B and Durbak, J and Gatkine, P and Kutyrev, A and Sakamoto, T and Sánchez-Ramírez, R and Veilleux, S},
    title = {A deep survey of short GRB host galaxies over z ∼ 0–2: implications for offsets, redshifts, and environments},
    journal = {Monthly Notices of the Royal Astronomical Society},
    volume = {515},
    number = {4},
    pages = {4890-4928},
    year = {2022},
    month = {07},
    issn = {0035-8711},
    doi = {10.1093/mnras/stac1982},
    url = {https://doi.org/10.1093/mnras/stac1982},
    eprint = {https://academic.oup.com/mnras/article-pdf/515/4/4890/45471437/stac1982.pdf},
}

@article{Fong2022_shortsI,
doi = {10.3847/1538-4357/ac91d0},
url = {https://dx.doi.org/10.3847/1538-4357/ac91d0},
year = {2022},
month = {nov},
publisher = {The American Astronomical Society},
volume = {940},
number = {1},
pages = {56},
author = {Fong, Wen-fai and Nugent, Anya E. and Dong, Yuxin and Berger, Edo and Paterson, Kerry and Chornock, Ryan and Levan, Andrew and Blanchard, Peter and Alexander, Kate D. and Andrews, Jennifer and Cobb, Bethany E. and Cucchiara, Antonino and Fox, Derek and Fryer, Chris L. and Gordon, Alexa C. and Kilpatrick, Charles D. and Lunnan, Ragnhild and Margutti, Raffaella and Miller, Adam and Milne, Peter and Nicholl, Matt and Perley, Daniel and Rastinejad, Jillian and Escorial, Alicia Rouco and Schroeder, Genevieve and Smith, Nathan and Tanvir, Nial and Terreran, Giacomo},
title = {Short GRB Host Galaxies. I. Photometric and Spectroscopic Catalogs, Host Associations, and Galactocentric Offsets},
journal = {The Astrophysical Journal}
}

@article{Lyman2017_longhosts,
    author = {Lyman, J. D. and Levan, A. J. and Tanvir, N. R. and Fynbo, J. P. U. and McGuire, J. T. W. and Perley, D. A. and Angus, C. R. and Bloom, J. S. and Conselice, C. J. and Fruchter, A. S. and Hjorth, J. and Jakobsson, P. and Starling, R. L. C.},
    title = {The host galaxies and explosion sites of long-duration gamma-ray bursts: Hubble Space Telescope near-infrared imaging},
    journal = {Monthly Notices of the Royal Astronomical Society},
    volume = {467},
    number = {2},
    pages = {1795-1817},
    year = {2017},
    month = {01},
    issn = {0035-8711},
    doi = {10.1093/mnras/stx220},
    url = {https://doi.org/10.1093/mnras/stx220},
    eprint = {https://academic.oup.com/mnras/article-pdf/467/2/1795/10874612/stx220.pdf},
}

@article{Hjorth2012_longtoughI,
doi = {10.1088/0004-637X/756/2/187},
url = {https://dx.doi.org/10.1088/0004-637X/756/2/187},
year = {2012},
month = {aug},
publisher = {The American Astronomical Society},
volume = {756},
number = {2},
pages = {187},
author = {Hjorth, Jens and Malesani, Daniele and Jakobsson, Páll and Jaunsen, Andreas O. and Fynbo, Johan P. U. and Gorosabel, Javier and Krühler, Thomas and Levan, Andrew J. and Michałowski, Michał J. and Milvang-Jensen, Bo and Møller, Palle and Schulze, Steve and Tanvir, Nial R. and Watson, Darach},
title = {THE OPTICALLY UNBIASED GAMMA-RAY BURST HOST (TOUGH) SURVEY. I. SURVEY DESIGN AND CATALOGS*},
journal = {The Astrophysical Journal}
}

@ARTICLE{Nugent2022_SwiftII,
       author = {{Nugent}, Anya E. and {Fong}, Wen-Fai and {Dong}, Yuxin and {Leja}, Joel and {Berger}, Edo and {Zevin}, Michael and {Chornock}, Ryan and {Cobb}, Bethany E. and {Kelley}, Luke Zoltan and {Kilpatrick}, Charles D. and {Levan}, Andrew and {Margutti}, Raffaella and {Paterson}, Kerry and {Perley}, Daniel and {Escorial}, Alicia Rouco and {Smith}, Nathan and {Tanvir}, Nial},
        title = "{Short GRB Host Galaxies. II. A Legacy Sample of Redshifts, Stellar Population Properties, and Implications for Their Neutron Star Merger Origins}",
      journal = {\apj},
         year = 2022,
        month = nov,
       volume = {940},
       number = {1},
          eid = {57},
        pages = {57},
          doi = {10.3847/1538-4357/ac91d1},
archivePrefix = {arXiv},
       eprint = {2206.01764},
 primaryClass = {astro-ph.GA},
       adsurl = {https://ui.adsabs.harvard.edu/abs/2022ApJ...940...57N}
}

@article{Jeong_2024,
doi = {10.3847/1538-4357/ad6b2a},
url = {https://dx.doi.org/10.3847/1538-4357/ad6b2a},
year = {2024},
month = {oct},
publisher = {The American Astronomical Society},
volume = {974},
number = {1},
pages = {114},
author = {Jeong, Mankeun and Im, Myungshin},
title = {Host Galaxy Properties of Gamma-Ray Bursts Involving Neutron Star Binary Mergers and Their Impact on Kilonovae Rates},
journal = {The Astrophysical Journal}
}

@ARTICLE{Bloom2002_hosts,
       author = {{Bloom}, J.~S. and {Kulkarni}, S.~R. and {Djorgovski}, S.~G.},
        title = "{The Observed Offset Distribution of Gamma-Ray Bursts from Their Host Galaxies: A Robust Clue to the Nature of the Progenitors}",
      journal = {\aj},
         year = 2002,
        month = mar,
       volume = {123},
       number = {3},
        pages = {1111-1148},
          doi = {10.1086/338893},
archivePrefix = {arXiv},
       eprint = {astro-ph/0010176},
 primaryClass = {astro-ph},
       adsurl = {https://ui.adsabs.harvard.edu/abs/2002AJ....123.1111B}
}

@article{berger_short_2010,
	title = {A {SHORT} {GAMMA}-{RAY} {BURST} “{NO}-{HOST}” {PROBLEM}? {INVESTIGATING} {LARGE} {PROGENITOR} {OFFSETS} {FOR} {SHORT} {GRBs} {WITH} {OPTICAL} {AFTERGLOWS}},
	volume = {722},
	issn = {0004-637X, 1538-4357},
	shorttitle = {A {SHORT} {GAMMA}-{RAY} {BURST} “{NO}-{HOST}” {PROBLEM}?},
	url = {https://iopscience.iop.org/article/10.1088/0004-637X/722/2/1946},
	doi = {10.1088/0004-637X/722/2/1946},
	number = {2},
	urldate = {2026-04-22},
	journal = {The Astrophysical Journal},
	author = {Berger, E.},
	month = oct,
	year = {2010},
	pages = {1946--1961},
}

@article{Abbott_2017,
doi = {10.3847/2041-8213/aa920c},
url = {https://dx.doi.org/10.3847/2041-8213/aa920c},
year = {2017},
month = {oct},
publisher = {The American Astronomical Society},
volume = {848},
number = {2},
pages = {L13},
author = {Abbott, B. P. and others},
title = {Gravitational Waves and Gamma-Rays from a Binary Neutron Star Merger: GW170817 and GRB 170817A},
journal = {The Astrophysical Journal Letters}
}

@article{Abbott_MMobs,
doi = {10.3847/2041-8213/aa91c9},
url = {https://dx.doi.org/10.3847/2041-8213/aa91c9},
year = {2017},
month = {oct},
publisher = {The American Astronomical Society},
volume = {848},
number = {2},
pages = {L12},
author = {B. P. Abbott and others},
title = {Multi-messenger Observations of a Binary Neutron Star Merger*},
journal = {The Astrophysical Journal Letters},
}

@article{Goldstein_2017,
doi = {10.3847/2041-8213/aa8f41},
url = {https://dx.doi.org/10.3847/2041-8213/aa8f41},
year = {2017},
month = {oct},
publisher = {The American Astronomical Society},
volume = {848},
number = {2},
pages = {L14},
author = {Goldstein, A. and Veres, P. and Burns, E. and Briggs, M. S. and Hamburg, R. and Kocevski, D. and Wilson-Hodge, C. A. and Preece, R. D. and Poolakkil, S. and Roberts, O. J. and Hui, C. M. and Connaughton, V. and Racusin, J. and Kienlin, A. von and Canton, T. Dal and Christensen, N. and Littenberg, T. and Siellez, K. and Blackburn, L. and Broida, J. and Bissaldi, E. and Cleveland, W. H. and Gibby, M. H. and Giles, M. M. and Kippen, R. M. and McBreen, S. and McEnery, J. and Meegan, C. A. and Paciesas, W. S. and Stanbro, M.},
title = {An Ordinary Short Gamma-Ray Burst with Extraordinary Implications: Fermi-GBM Detection of GRB 170817A},
journal = {The Astrophysical Journal Letters}
}

@article{gal-yam_novel_2006,
title = {A novel explosive process is required for the γ-ray burst {GRB} 060614},
volume = {444},
issn = {1476-4687},
url = {https://doi.org/10.1038/nature05373},
doi = {10.1038/nature05373},
number = {7122},
journal = {Nature},
author = {Gal-Yam, A. and Fox, D. B. and Price, P. A. and Ofek, E. O. and Davis, M. R. and Leonard, D. C. and Soderberg, A. M. and Schmidt, B. P. and Lewis, K. M. and Peterson, B. A. and Kulkarni, S. R. and Berger, E. and Cenko, S. B. and Sari, R. and Sharon, K. and Frail, D. and Moon, D.-S. and Brown, P. J. and Cucchiara, A. and Harrison, F. and Piran, T. and Persson, S. E. and McCarthy, P. J. and Penprase, B. E. and Chevalier, R. A. and MacFadyen, A. I.},
month = dec,
year = {2006},
pages = {1053--1055},
}

@ARTICLE{Yang2022_211211a,
       author = {{Yang}, Jun and {Ai}, Shunke and {Zhang}, Bin-Bin and {Zhang}, Bing and {Liu}, Zi-Ke and {Wang}, Xiangyu Ivy and {Yang}, Yu-Han and {Yin}, Yi-Han and {Li}, Ye and {L{\"u}}, Hou-Jun},
        title = "{A long-duration gamma-ray burst with a peculiar origin}",
      journal = {\nat},
         year = 2022,
        month = dec,
       volume = {612},
       number = {7939},
        pages = {232-235},
          doi = {10.1038/s41586-022-05403-8},
archivePrefix = {arXiv},
       eprint = {2204.12771},
 primaryClass = {astro-ph.HE},
       adsurl = {https://ui.adsabs.harvard.edu/abs/2022Natur.612..232Y}
}

@ARTICLE{Troja2022_211211a,
       author = {{Troja}, E. and {Fryer}, C.~L. and {O'Connor}, B. and {Ryan}, G. and {Dichiara}, S. and {Kumar}, A. and {Ito}, N. and {Gupta}, R. and {Wollaeger}, R.~T. and {Norris}, J.~P. and {Kawai}, N. and {Butler}, N.~R. and {Aryan}, A. and {Misra}, K. and {Hosokawa}, R. and {Murata}, K.~L. and {Niwano}, M. and {Pandey}, S.~B. and {Kutyrev}, A. and {van Eerten}, H.~J. and {Chase}, E.~A. and {Hu}, Y. -D. and {Caballero-Garcia}, M.~D. and {Castro-Tirado}, A.~J.},
        title = "{A nearby long gamma-ray burst from a merger of compact objects}",
      journal = {\nat},
         year = 2022,
        month = dec,
       volume = {612},
       number = {7939},
        pages = {228-231},
          doi = {10.1038/s41586-022-05327-3},
archivePrefix = {arXiv},
       eprint = {2209.03363},
 primaryClass = {astro-ph.HE},
       adsurl = {https://ui.adsabs.harvard.edu/abs/2022Natur.612..228T}
}

@ARTICLE{Rastinejad2022_211211a,
       author = {{Rastinejad}, Jillian C. and {Gompertz}, Benjamin P. and {Levan}, Andrew J. and {Fong}, Wen-fai and {Nicholl}, Matt and {Lamb}, Gavin P. and {Malesani}, Daniele B. and {Nugent}, Anya E. and {Oates}, Samantha R. and {Tanvir}, Nial R. and {de Ugarte Postigo}, Antonio and {Kilpatrick}, Charles D. and {Moore}, Christopher J. and {Metzger}, Brian D. and {Ravasio}, Maria Edvige and {Rossi}, Andrea and {Schroeder}, Genevieve and {Jencson}, Jacob and {Sand}, David J. and {Smith}, Nathan and {Ag{\"u}{\'\i} Fern{\'a}ndez}, Jos{\'e} Feliciano and {Berger}, Edo and {Blanchard}, Peter K. and {Chornock}, Ryan and {Cobb}, Bethany E. and {De Pasquale}, Massimiliano and {Fynbo}, Johan P.~U. and {Izzo}, Luca and {Kann}, D. Alexander and {Laskar}, Tanmoy and {Marini}, Ester and {Paterson}, Kerry and {Escorial}, Alicia Rouco and {Sears}, Huei M. and {Th{\"o}ne}, Christina C.},
        title = "{A kilonova following a long-duration gamma-ray burst at 350 Mpc}",
      journal = {\nat},
         year = 2022,
        month = dec,
       volume = {612},
       number = {7939},
        pages = {223-227},
          doi = {10.1038/s41586-022-05390-w},
archivePrefix = {arXiv},
       eprint = {2204.10864},
 primaryClass = {astro-ph.HE},
       adsurl = {https://ui.adsabs.harvard.edu/abs/2022Natur.612..223R}
}

@ARTICLE{Ahumada2021_200826,
       author = {{Ahumada}, Tom{\'a}s and {Singer}, Leo P. and {Anand}, Shreya and {Coughlin}, Michael W. and {Kasliwal}, Mansi M. and {Ryan}, Geoffrey and {Andreoni}, Igor and {Cenko}, S. Bradley and {Fremling}, Christoffer and {Kumar}, Harsh and {Pang}, Peter T.~H. and {Burns}, Eric and {Cunningham}, Virginia and {Dichiara}, Simone and {Dietrich}, Tim and {Svinkin}, Dmitry S. and {Almualla}, Mouza and {Castro-Tirado}, Alberto J. and {De}, Kishalay and {Dunwoody}, Rachel and {Gatkine}, Pradip and {Hammerstein}, Erica and {Iyyani}, Shabnam and {Mangan}, Joseph and {Perley}, Dan and {Purkayastha}, Sonalika and {Bellm}, Eric and {Bhalerao}, Varun and {Bolin}, Bryce and {Bulla}, Mattia and {Cannella}, Christopher and {Chandra}, Poonam and {Duev}, Dmitry A. and {Frederiks}, Dmitry and {Gal-Yam}, Avishay and {Graham}, Matthew and {Ho}, Anna Y.~Q. and {Hurley}, Kevin and {Karambelkar}, Viraj and {Kool}, Erik C. and {Kulkarni}, S.~R. and {Mahabal}, Ashish and {Masci}, Frank and {McBreen}, Sheila and {Pandey}, Shashi B. and {Reusch}, Simeon and {Ridnaia}, Anna and {Rosnet}, Philippe and {Rusholme}, Benjamin and {Carracedo}, Ana Sagu{\'e}s and {Smith}, Roger and {Soumagnac}, Maayane and {Stein}, Robert and {Troja}, Eleonora and {Tsvetkova}, Anastasia and {Walters}, Richard and {Valeev}, Azamat F.},
        title = "{Discovery and confirmation of the shortest gamma-ray burst from a collapsar}",
      journal = {Nature Astronomy},
         year = 2021,
        month = jul,
       volume = {5},
        pages = {917-927},
          doi = {10.1038/s41550-021-01428-7},
archivePrefix = {arXiv},
       eprint = {2105.05067},
 primaryClass = {astro-ph.HE},
       adsurl = {https://ui.adsabs.harvard.edu/abs/2021NatAs...5..917A}
}

@article{Lu_2022_211227,
doi = {10.3847/2041-8213/ac6e3a},
url = {https://dx.doi.org/10.3847/2041-8213/ac6e3a},
year = {2022},
month = {may},
publisher = {The American Astronomical Society},
volume = {931},
number = {2},
pages = {L23},
author = {Lü, Hou-Jun and Yuan, Hao-Yu and Yi, Ting-Feng and Wang, Xiang-Gao and Hu, You-Dong and Yuan, Yong and Rice, Jared and Wang, Jian-Guo and Cao, Jia-Xin and Kong, De-Feng and Fernandez-García, Emilio and Castro-Tirado, Alberto J. and Lian, Ji-Shun and Gan, Wen-Pei and Wang, Shan-Qin and Xin, Li-Ping and Caballero-García, M. D. and Fan, Yu-Feng and Liang, En-Wei},
title = {GRB 211227A as a Peculiar Long Gamma-Ray Burst from a Compact Star Merger},
journal = {The Astrophysical Journal Letters}
}

@ARTICLE{FongBerger2013,
       author = {{Fong}, W. and {Berger}, E.},
        title = "{The Locations of Short Gamma-Ray Bursts as Evidence for Compact Object Binary Progenitors}",
      journal = {\apj},
         year = 2013,
        month = oct,
       volume = {776},
       number = {1},
          eid = {18},
        pages = {18},
          doi = {10.1088/0004-637X/776/1/18},
archivePrefix = {arXiv},
       eprint = {1307.0819},
 primaryClass = {astro-ph.HE},
       adsurl = {https://ui.adsabs.harvard.edu/abs/2013ApJ...776...18F}
}

@ARTICLE{Woosley1993_collapsar,
       author = {{Woosley}, S.~E.},
        title = "{Gamma-Ray Bursts from Stellar Mass Accretion Disks around Black Holes}",
      journal = {\apj},
         year = 1993,
        month = mar,
       volume = {405},
        pages = {273},
          doi = {10.1086/172359},
       adsurl = {https://ui.adsabs.harvard.edu/abs/1993ApJ...405..273W}
}

@ARTICLE{MacFadyen1999_collapsar,
       author = {{MacFadyen}, A.~I. and {Woosley}, S.~E.},
        title = "{Collapsars: Gamma-Ray Bursts and Explosions in ``Failed Supernovae''}",
      journal = {\apj},
         year = 1999,
        month = oct,
       volume = {524},
       number = {1},
        pages = {262-289},
          doi = {10.1086/307790},
archivePrefix = {arXiv},
       eprint = {astro-ph/9810274},
 primaryClass = {astro-ph},
       adsurl = {https://ui.adsabs.harvard.edu/abs/1999ApJ...524..262M}
}

@ARTICLE{Eichler1989_merger,
       author = {{Eichler}, David and {Livio}, Mario and {Piran}, Tsvi and {Schramm}, David N.},
        title = "{Nucleosynthesis, neutrino bursts and {\ensuremath{\gamma}}-rays from coalescing neutron stars}",
      journal = {\nat},
         year = 1989,
        month = jul,
       volume = {340},
       number = {6229},
        pages = {126-128},
          doi = {10.1038/340126a0},
       adsurl = {https://ui.adsabs.harvard.edu/abs/1989Natur.340..126E}
}

@ARTICLE{Narayan1992_merger,
       author = {{Narayan}, Ramesh and {Paczynski}, Bohdan and {Piran}, Tsvi},
        title = "{Gamma-Ray Bursts as the Death Throes of Massive Binary Stars}",
      journal = {\apjl},
         year = 1992,
        month = aug,
       volume = {395},
        pages = {L83},
          doi = {10.1086/186493},
archivePrefix = {arXiv},
       eprint = {astro-ph/9204001},
 primaryClass = {astro-ph},
       adsurl = {https://ui.adsabs.harvard.edu/abs/1992ApJ...395L..83N}
}

@ARTICLE{Galama1998_GRB980425SN,
       author = {{Galama}, T.~J. and {Vreeswijk}, P.~M. and {van Paradijs}, J. and {Kouveliotou}, C. and {Augusteijn}, T. and {B{\"o}hnhardt}, H. and {Brewer}, J.~P. and {Doublier}, V. and {Gonzalez}, J. -F. and {Leibundgut}, B. and {Lidman}, C. and {Hainaut}, O.~R. and {Patat}, F. and {Heise}, J. and {in't Zand}, J. and {Hurley}, K. and {Groot}, P.~J. and {Strom}, R.~G. and {Mazzali}, P.~A. and {Iwamoto}, K. and {Nomoto}, K. and {Umeda}, H. and {Nakamura}, T. and {Young}, T.~R. and {Suzuki}, T. and {Shigeyama}, T. and {Koshut}, T. and {Kippen}, M. and {Robinson}, C. and {de Wildt}, P. and {Wijers}, R.~A.~M.~J. and {Tanvir}, N. and {Greiner}, J. and {Pian}, E. and {Palazzi}, E. and {Frontera}, F. and {Masetti}, N. and {Nicastro}, L. and {Feroci}, M. and {Costa}, E. and {Piro}, L. and {Peterson}, B.~A. and {Tinney}, C. and {Boyle}, B. and {Cannon}, R. and {Stathakis}, R. and {Sadler}, E. and {Begam}, M.~C. and {Ianna}, P.},
        title = "{An unusual supernova in the error box of the {\ensuremath{\gamma}}-ray burst of 25 April 1998}",
      journal = {\nat},
         year = 1998,
        month = oct,
       volume = {395},
       number = {6703},
        pages = {670-672},
          doi = {10.1038/27150},
archivePrefix = {arXiv},
       eprint = {astro-ph/9806175},
 primaryClass = {astro-ph},
       adsurl = {https://ui.adsabs.harvard.edu/abs/1998Natur.395..670G}
}

@ARTICLE{Woosley2006_GRBSN,
       author = {{Woosley}, S.~E. and {Bloom}, J.~S.},
        title = "{The Supernova Gamma-Ray Burst Connection}",
      journal = {\araa},
         year = 2006,
        month = sep,
       volume = {44},
       number = {1},
        pages = {507-556},
          doi = {10.1146/annurev.astro.43.072103.150558},
archivePrefix = {arXiv},
       eprint = {astro-ph/0609142},
 primaryClass = {astro-ph},
       adsurl = {https://ui.adsabs.harvard.edu/abs/2006ARA&A..44..507W}
}

@ARTICLE{Li1998_NSmergers,
       author = {{Li}, Li-Xin and {Paczy{\'n}ski}, Bohdan},
        title = "{Transient Events from Neutron Star Mergers}",
      journal = {\apjl},
         year = 1998,
        month = nov,
       volume = {507},
       number = {1},
        pages = {L59-L62},
          doi = {10.1086/311680},
archivePrefix = {arXiv},
       eprint = {astro-ph/9807272},
 primaryClass = {astro-ph},
       adsurl = {https://ui.adsabs.harvard.edu/abs/1998ApJ...507L..59L}
}

@ARTICLE{Metzger2010_rprocess,
       author = {{Metzger}, B.~D. and {Mart{\'\i}nez-Pinedo}, G. and {Darbha}, S. and {Quataert}, E. and {Arcones}, A. and {Kasen}, D. and {Thomas}, R. and {Nugent}, P. and {Panov}, I.~V. and {Zinner}, N.~T.},
        title = "{Electromagnetic counterparts of compact object mergers powered by the radioactive decay of r-process nuclei}",
      journal = {\mnras},
         year = 2010,
        month = aug,
       volume = {406},
       number = {4},
        pages = {2650-2662},
          doi = {10.1111/j.1365-2966.2010.16864.x},
archivePrefix = {arXiv},
       eprint = {1001.5029},
 primaryClass = {astro-ph.HE},
       adsurl = {https://ui.adsabs.harvard.edu/abs/2010MNRAS.406.2650M}
}

@ARTICLE{Piran2013_EMmerger,
       author = {{Piran}, Tsvi and {Nakar}, Ehud and {Rosswog}, Stephan},
        title = "{The electromagnetic signals of compact binary mergers}",
      journal = {\mnras},
         year = 2013,
        month = apr,
       volume = {430},
       number = {3},
        pages = {2121-2136},
          doi = {10.1093/mnras/stt037},
archivePrefix = {arXiv},
       eprint = {1204.6242},
 primaryClass = {astro-ph.HE},
       adsurl = {https://ui.adsabs.harvard.edu/abs/2013MNRAS.430.2121P}
}

@ARTICLE{Ascenzi2019_Nsconstraints,
       author = {{Ascenzi}, Stefano and {De Lillo}, Nicola and {Haster}, Carl-Johan and {Ohme}, Frank and {Pannarale}, Francesco},
        title = "{Constraining the Neutron Star Radius with Joint Gravitational-wave and Short Gamma-Ray Burst Observations of Neutron Star-Black Hole Coalescing Binaries}",
      journal = {\apj},
         year = 2019,
        month = jun,
       volume = {877},
       number = {2},
          eid = {94},
        pages = {94},
          doi = {10.3847/1538-4357/ab1b15},
archivePrefix = {arXiv},
       eprint = {1808.06848},
 primaryClass = {astro-ph.HE},
       adsurl = {https://ui.adsabs.harvard.edu/abs/2019ApJ...877...94A}
}

@ARTICLE{Kasen2017_heavyelements,
       author = {{Kasen}, Daniel and {Metzger}, Brian and {Barnes}, Jennifer and {Quataert}, Eliot and {Ramirez-Ruiz}, Enrico},
        title = "{Origin of the heavy elements in binary neutron-star mergers from a gravitational-wave event}",
      journal = {\nat},
         year = 2017,
        month = nov,
       volume = {551},
       number = {7678},
        pages = {80-84},
          doi = {10.1038/nature24453},
archivePrefix = {arXiv},
       eprint = {1710.05463},
 primaryClass = {astro-ph.HE},
       adsurl = {https://ui.adsabs.harvard.edu/abs/2017Natur.551...80K}
}

@ARTICLE{Coulter2017_SwopeDiscovery,
       author = {{Coulter}, D.~A. and {Foley}, R.~J. and {Kilpatrick}, C.~D. and {Drout}, M.~R. and {Piro}, A.~L. and {Shappee}, B.~J. and {Siebert}, M.~R. and {Simon}, J.~D. and {Ulloa}, N. and {Kasen}, D. and {Madore}, B.~F. and {Murguia-Berthier}, A. and {Pan}, Y. -C. and {Prochaska}, J.~X. and {Ramirez-Ruiz}, E. and {Rest}, A. and {Rojas-Bravo}, C.},
        title = "{Swope Supernova Survey 2017a (SSS17a), the optical counterpart to a gravitational wave source}",
      journal = {Science},
         year = 2017,
        month = dec,
       volume = {358},
       number = {6370},
        pages = {1556-1558},
          doi = {10.1126/science.aap9811},
archivePrefix = {arXiv},
       eprint = {1710.05452},
 primaryClass = {astro-ph.HE},
       adsurl = {https://ui.adsabs.harvard.edu/abs/2017Sci...358.1556C}
}

@ARTICLE{Cowperthwaite2017_knfitting,
       author = {{Cowperthwaite}, P.~S. and {Berger}, E. and {Villar}, V.~A. and {Metzger}, B.~D. and {Nicholl}, M. and {Chornock}, R. and {Blanchard}, P.~K. and {Fong}, W. and {Margutti}, R. and {Soares-Santos}, M. and {Alexander}, K.~D. and {Allam}, S. and {Annis}, J. and {Brout}, D. and {Brown}, D.~A. and {Butler}, R.~E. and {Chen}, H. -Y. and {Diehl}, H.~T. and {Doctor}, Z. and {Drout}, M.~R. and {Eftekhari}, T. and {Farr}, B. and {Finley}, D.~A. and {Foley}, R.~J. and {Frieman}, J.~A. and {Fryer}, C.~L. and {Garc{\'\i}a-Bellido}, J. and {Gill}, M.~S.~S. and {Guillochon}, J. and {Herner}, K. and {Holz}, D.~E. and {Kasen}, D. and {Kessler}, R. and {Marriner}, J. and {Matheson}, T. and {Neilsen}, Jr., E.~H. and {Quataert}, E. and {Palmese}, A. and {Rest}, A. and {Sako}, M. and {Scolnic}, D.~M. and {Smith}, N. and {Tucker}, D.~L. and {Williams}, P.~K.~G. and {Balbinot}, E. and {Carlin}, J.~L. and {Cook}, E.~R. and {Durret}, F. and {Li}, T.~S. and {Lopes}, P.~A.~A. and {Louren{\c{c}}o}, A.~C.~C. and {Marshall}, J.~L. and {Medina}, G.~E. and {Muir}, J. and {Mu{\~n}oz}, R.~R. and {Sauseda}, M. and {Schlegel}, D.~J. and {Secco}, L.~F. and {Vivas}, A.~K. and {Wester}, W. and {Zenteno}, A. and {Zhang}, Y. and {Abbott}, T.~M.~C. and {Banerji}, M. and {Bechtol}, K. and {Benoit-L{\'e}vy}, A. and {Bertin}, E. and {Buckley-Geer}, E. and {Burke}, D.~L. and {Capozzi}, D. and {Carnero Rosell}, A. and {Carrasco Kind}, M. and {Castander}, F.~J. and {Crocce}, M. and {Cunha}, C.~E. and {D'Andrea}, C.~B. and {da Costa}, L.~N. and {Davis}, C. and {DePoy}, D.~L. and {Desai}, S. and {Dietrich}, J.~P. and {Drlica-Wagner}, A. and {Eifler}, T.~F. and {Evrard}, A.~E. and {Fernandez}, E. and {Flaugher}, B. and {Fosalba}, P. and {Gaztanaga}, E. and {Gerdes}, D.~W. and {Giannantonio}, T. and {Goldstein}, D.~A. and {Gruen}, D. and {Gruendl}, R.~A. and {Gutierrez}, G. and {Honscheid}, K. and {Jain}, B. and {James}, D.~J. and {Jeltema}, T. and {Johnson}, M.~W.~G. and {Johnson}, M.~D. and {Kent}, S. and {Krause}, E. and {Kron}, R. and {Kuehn}, K. and {Nuropatkin}, N. and {Lahav}, O. and {Lima}, M. and {Lin}, H. and {Maia}, M.~A.~G. and {March}, M. and {Martini}, P. and {McMahon}, R.~G. and {Menanteau}, F. and {Miller}, C.~J. and {Miquel}, R. and {Mohr}, J.~J. and {Neilsen}, E. and {Nichol}, R.~C. and {Ogando}, R.~L.~C. and {Plazas}, A.~A. and {Roe}, N. and {Romer}, A.~K. and {Roodman}, A. and {Rykoff}, E.~S. and {Sanchez}, E. and {Scarpine}, V. and {Schindler}, R. and {Schubnell}, M. and {Sevilla-Noarbe}, I. and {Smith}, M. and {Smith}, R.~C. and {Sobreira}, F. and {Suchyta}, E. and {Swanson}, M.~E.~C. and {Tarle}, G. and {Thomas}, D. and {Thomas}, R.~C. and {Troxel}, M.~A. and {Vikram}, V. and {Walker}, A.~R. and {Wechsler}, R.~H. and {Weller}, J. and {Yanny}, B. and {Zuntz}, J.},
        title = "{The Electromagnetic Counterpart of the Binary Neutron Star Merger LIGO/Virgo GW170817. II. UV, Optical, and Near-infrared Light Curves and Comparison to Kilonova Models}",
      journal = {\apjl},
         year = 2017,
        month = oct,
       volume = {848},
       number = {2},
          eid = {L17},
        pages = {L17},
          doi = {10.3847/2041-8213/aa8fc7},
archivePrefix = {arXiv},
       eprint = {1710.05840},
 primaryClass = {astro-ph.HE},
       adsurl = {https://ui.adsabs.harvard.edu/abs/2017ApJ...848L..17C}
}

@Inbook{Fermi,
author="Thompson, David J.
and Wilson-Hodge, Colleen A.",
editor="Bambi, Cosimo
and Santangelo, Andrea",
title="Fermi Gamma-Ray Space Telescope",
bookTitle="Handbook of X-ray and Gamma-ray Astrophysics",
year="2022",
publisher="Springer Nature Singapore",
address="Singapore",
pages="1--31",
isbn="978-981-16-4544-0",
doi="10.1007/978-981-16-4544-0_58-1",
url="https://doi.org/10.1007/978-981-16-4544-0_58-1"
}

@ARTICLE{Swift,
       author = {{Gehrels}, N. and {Chincarini}, G. and {Giommi}, P. and {Mason}, K.~O. and {Nousek}, J.~A. and {Wells}, A.~A. and {White}, N.~E. and {Barthelmy}, S.~D. and {Burrows}, D.~N. and {Cominsky}, L.~R. and {Hurley}, K.~C. and {Marshall}, F.~E. and {M{\'e}sz{\'a}ros}, P. and {Roming}, P.~W.~A. and {Angelini}, L. and {Barbier}, L.~M. and {Belloni}, T. and {Campana}, S. and {Caraveo}, P.~A. and {Chester}, M.~M. and {Citterio}, O. and {Cline}, T.~L. and {Cropper}, M.~S. and {Cummings}, J.~R. and {Dean}, A.~J. and {Feigelson}, E.~D. and {Fenimore}, E.~E. and {Frail}, D.~A. and {Fruchter}, A.~S. and {Garmire}, G.~P. and {Gendreau}, K. and {Ghisellini}, G. and {Greiner}, J. and {Hill}, J.~E. and {Hunsberger}, S.~D. and {Krimm}, H.~A. and {Kulkarni}, S.~R. and {Kumar}, P. and {Lebrun}, F. and {Lloyd-Ronning}, N.~M. and {Markwardt}, C.~B. and {Mattson}, B.~J. and {Mushotzky}, R.~F. and {Norris}, J.~P. and {Osborne}, J. and {Paczynski}, B. and {Palmer}, D.~M. and {Park}, H. -S. and {Parsons}, A.~M. and {Paul}, J. and {Rees}, M.~J. and {Reynolds}, C.~S. and {Rhoads}, J.~E. and {Sasseen}, T.~P. and {Schaefer}, B.~E. and {Short}, A.~T. and {Smale}, A.~P. and {Smith}, I.~A. and {Stella}, L. and {Tagliaferri}, G. and {Takahashi}, T. and {Tashiro}, M. and {Townsley}, L.~K. and {Tueller}, J. and {Turner}, M.~J.~L. and {Vietri}, M. and {Voges}, W. and {Ward}, M.~J. and {Willingale}, R. and {Zerbi}, F.~M. and {Zhang}, W.~W.},
        title = "{The Swift Gamma-Ray Burst Mission}",
      journal = {\apj},
         year = 2004,
        month = aug,
       volume = {611},
       number = {2},
        pages = {1005-1020},
          doi = {10.1086/422091},
archivePrefix = {arXiv},
       eprint = {astro-ph/0405233},
 primaryClass = {astro-ph},
       adsurl = {https://ui.adsabs.harvard.edu/abs/2004ApJ...611.1005G}
}

@ARTICLE{Fong2017_KNsearch,
       author = {{Fong}, W. and {Berger}, E. and {Blanchard}, P.~K. and {Margutti}, R. and {Cowperthwaite}, P.~S. and {Chornock}, R. and {Alexander}, K.~D. and {Metzger}, B.~D. and {Villar}, V.~A. and {Nicholl}, M. and {Eftekhari}, T. and {Williams}, P.~K.~G. and {Annis}, J. and {Brout}, D. and {Brown}, D.~A. and {Chen}, H. -Y. and {Doctor}, Z. and {Diehl}, H.~T. and {Holz}, D.~E. and {Rest}, A. and {Sako}, M. and {Soares-Santos}, M.},
        title = "{The Electromagnetic Counterpart of the Binary Neutron Star Merger LIGO/Virgo GW170817. VIII. A Comparison to Cosmological Short-duration Gamma-Ray Bursts}",
      journal = {\apjl},
         year = 2017,
        month = oct,
       volume = {848},
       number = {2},
          eid = {L23},
        pages = {L23},
          doi = {10.3847/2041-8213/aa9018},
archivePrefix = {arXiv},
       eprint = {1710.05438},
 primaryClass = {astro-ph.HE},
       adsurl = {https://ui.adsabs.harvard.edu/abs/2017ApJ...848L..23F}
}

@article{Gompertz2018_KNsearch,
  author = {Gompertz, B. P. and Levan, A. J. and Tanvir, N. R. and et al.},
  title = {The diversity of kilonovae from short gamma-ray bursts},
  journal = {The Astrophysical Journal},
  year = {2018},
  volume = {860},
  number = {1},
  pages = {62},
  doi = {10.3847/1538-4357/aac2b6}
}

@ARTICLE{Troja_swift18years,
       author = {{Troja}, Eleonora},
        title = "{Eighteen Years of Kilonova Discoveries with Swift}",
      journal = {Universe},
         year = 2023,
        month = may,
       volume = {9},
       number = {6},
          eid = {245},
        pages = {245},
          doi = {10.3390/universe9060245},
archivePrefix = {arXiv},
       eprint = {2305.18531},
 primaryClass = {astro-ph.HE},
       adsurl = {https://ui.adsabs.harvard.edu/abs/2023Univ....9..245T}
}

@ARTICLE{Levan2024_230307a,
       author = {{Levan}, Andrew J. and {Gompertz}, Benjamin P. and {Salafia}, Om Sharan and {Bulla}, Mattia and {Burns}, Eric and {Hotokezaka}, Kenta and {Izzo}, Luca and {Lamb}, Gavin P. and {Malesani}, Daniele B. and {Oates}, Samantha R. and {Ravasio}, Maria Edvige and {Rouco Escorial}, Alicia and {Schneider}, Benjamin and {Sarin}, Nikhil and {Schulze}, Steve and {Tanvir}, Nial R. and {Ackley}, Kendall and {Anderson}, Gemma and {Brammer}, Gabriel B. and {Christensen}, Lise and {Dhillon}, Vikram S. and {Evans}, Phil A. and {Fausnaugh}, Michael and {Fong}, Wen-fai and {Fruchter}, Andrew S. and {Fryer}, Chris and {Fynbo}, Johan P.~U. and {Gaspari}, Nicola and {Heintz}, Kasper E. and {Hjorth}, Jens and {Kennea}, Jamie A. and {Kennedy}, Mark R. and {Laskar}, Tanmoy and {Leloudas}, Giorgos and {Mandel}, Ilya and {Martin-Carrillo}, Antonio and {Metzger}, Brian D. and {Nicholl}, Matt and {Nugent}, Anya and {Palmerio}, Jesse T. and {Pugliese}, Giovanna and {Rastinejad}, Jillian and {Rhodes}, Lauren and {Rossi}, Andrea and {Saccardi}, Andrea and {Smartt}, Stephen J. and {Stevance}, Heloise F. and {Tohuvavohu}, Aaron and {van der Horst}, Alexander and {Vergani}, Susanna D. and {Watson}, Darach and {Barclay}, Thomas and {Bhirombhakdi}, Kornpob and {Breedt}, Elm{\'e} and {Breeveld}, Alice A. and {Brown}, Alexander J. and {Campana}, Sergio and {Chrimes}, Ashley A. and {D'Avanzo}, Paolo and {D'Elia}, Valerio and {De Pasquale}, Massimiliano and {Dyer}, Martin J. and {Galloway}, Duncan K. and {Garbutt}, James A. and {Green}, Matthew J. and {Hartmann}, Dieter H. and {Jakobsson}, P{\'a}ll and {Kerry}, Paul and {Kouveliotou}, Chryssa and {Langeroodi}, Danial and {Le Floc'h}, Emeric and {Leung}, James K. and {Littlefair}, Stuart P. and {Munday}, James and {O'Brien}, Paul and {Parsons}, Steven G. and {Pelisoli}, Ingrid and {Sahman}, David I. and {Salvaterra}, Ruben and {Sbarufatti}, Boris and {Steeghs}, Danny and {Tagliaferri}, Gianpiero and {Th{\"o}ne}, Christina C. and {de Ugarte Postigo}, Antonio and {Kann}, David Alexander},
        title = "{Heavy-element production in a compact object merger observed by JWST}",
      journal = {\nat},
         year = 2024,
        month = feb,
       volume = {626},
       number = {8000},
        pages = {737-741},
          doi = {10.1038/s41586-023-06759-1},
archivePrefix = {arXiv},
       eprint = {2307.02098},
 primaryClass = {astro-ph.HE},
       adsurl = {https://ui.adsabs.harvard.edu/abs/2024Natur.626..737L}
}

@ARTICLE{Norris2002_grb,
       author = {{Norris}, J.~P.},
        title = "{Implications of the Lag-Luminosity Relationship for Unified Gamma-Ray Burst Paradigms}",
      journal = {\apj},
         year = 2002,
        month = nov,
       volume = {579},
       number = {1},
        pages = {386-403},
          doi = {10.1086/342747},
archivePrefix = {arXiv},
       eprint = {astro-ph/0201503},
 primaryClass = {astro-ph},
       adsurl = {https://ui.adsabs.harvard.edu/abs/2002ApJ...579..386N}
}

@ARTICLE{Norris2006_see,
       author = {{Norris}, J.~P. and {Bonnell}, J.~T.},
        title = "{Short Gamma-Ray Bursts with Extended Emission}",
      journal = {\apj},
         year = 2006,
        month = may,
       volume = {643},
       number = {1},
        pages = {266-275},
          doi = {10.1086/502796},
archivePrefix = {arXiv},
       eprint = {astro-ph/0601190},
 primaryClass = {astro-ph},
       adsurl = {https://ui.adsabs.harvard.edu/abs/2006ApJ...643..266N}
}

@ARTICLE{Gehrels2006_newclassification,
       author = {{Gehrels}, N. and {Norris}, J.~P. and {Barthelmy}, S.~D. and {Granot}, J. and {Kaneko}, Y. and {Kouveliotou}, C. and {Markwardt}, C.~B. and {M{\'e}sz{\'a}ros}, P. and {Nakar}, E. and {Nousek}, J.~A. and {O'Brien}, P.~T. and {Page}, M. and {Palmer}, D.~M. and {Parsons}, A.~M. and {Roming}, P.~W.~A. and {Sakamoto}, T. and {Sarazin}, C.~L. and {Schady}, P. and {Stamatikos}, M. and {Woosley}, S.~E.},
        title = "{A new {\ensuremath{\gamma}}-ray burst classification scheme from GRB060614}",
      journal = {\nat},
         year = 2006,
        month = dec,
       volume = {444},
       number = {7122},
        pages = {1044-1046},
          doi = {10.1038/nature05376},
archivePrefix = {arXiv},
       eprint = {astro-ph/0610635},
 primaryClass = {astro-ph},
       adsurl = {https://ui.adsabs.harvard.edu/abs/2006Natur.444.1044G}
}

@ARTICLE{Scolnic2018_howmamyKN,
       author = {{Scolnic}, D. and {Kessler}, R. and {Brout}, D. and {Cowperthwaite}, P.~S. and {Soares-Santos}, M. and {Annis}, J. and {Herner}, K. and {Chen}, H. -Y. and {Sako}, M. and {Doctor}, Z. and {Butler}, R.~E. and {Palmese}, A. and {Diehl}, H.~T. and {Frieman}, J. and {Holz}, D.~E. and {Berger}, E. and {Chornock}, R. and {Villar}, V.~A. and {Nicholl}, M. and {Biswas}, R. and {Hounsell}, R. and {Foley}, R.~J. and {Metzger}, J. and {Rest}, A. and {Garc{\'\i}a-Bellido}, J. and {M{\"o}ller}, A. and {Nugent}, P. and {Abbott}, T.~M.~C. and {Abdalla}, F.~B. and {Allam}, S. and {Bechtol}, K. and {Benoit-L{\'e}vy}, A. and {Bertin}, E. and {Brooks}, D. and {Buckley-Geer}, E. and {Carnero Rosell}, A. and {Carrasco Kind}, M. and {Carretero}, J. and {Castander}, F.~J. and {Cunha}, C.~E. and {D'Andrea}, C.~B. and {da Costa}, L.~N. and {Davis}, C. and {Doel}, P. and {Drlica-Wagner}, A. and {Eifler}, T.~F. and {Flaugher}, B. and {Fosalba}, P. and {Gaztanaga}, E. and {Gerdes}, D.~W. and {Gruen}, D. and {Gruendl}, R.~A. and {Gschwend}, J. and {Gutierrez}, G. and {Hartley}, W.~G. and {Honscheid}, K. and {James}, D.~J. and {Johnson}, M.~W.~G. and {Johnson}, M.~D. and {Krause}, E. and {Kuehn}, K. and {Kuhlmann}, S. and {Lahav}, O. and {Li}, T.~S. and {Lima}, M. and {Maia}, M.~A.~G. and {March}, M. and {Marshall}, J.~L. and {Menanteau}, F. and {Miquel}, R. and {Neilsen}, E. and {Plazas}, A.~A. and {Sanchez}, E. and {Scarpine}, V. and {Schubnell}, M. and {Sevilla-Noarbe}, I. and {Smith}, M. and {Smith}, R.~C. and {Sobreira}, F. and {Suchyta}, E. and {Swanson}, M.~E.~C. and {Tarle}, G. and {Thomas}, R.~C. and {Tucker}, D.~L. and {Walker}, A.~R. and {DES Collaboration}},
        title = "{How Many Kilonovae Can Be Found in Past, Present, and Future Survey Data Sets?}",
      journal = {\apjl},
         year = 2018,
        month = jan,
       volume = {852},
       number = {1},
          eid = {L3},
        pages = {L3},
          doi = {10.3847/2041-8213/aa9d82},
archivePrefix = {arXiv},
       eprint = {1710.05845},
 primaryClass = {astro-ph.IM},
       adsurl = {https://ui.adsabs.harvard.edu/abs/2018ApJ...852L...3S}
}

@ARTICLE{Guessoum2018_detectingKN,
       author = {{Guessoum}, N. and {Zitouni}, H. and {Mochkovitch}, R.},
        title = "{Detecting the imprint of a kilonova or supernova in short gamma-ray burst afterglows}",
      journal = {\aap},
         year = 2018,
        month = dec,
       volume = {620},
          eid = {A131},
        pages = {A131},
          doi = {10.1051/0004-6361/201832940},
archivePrefix = {arXiv},
       eprint = {1901.09220},
 primaryClass = {astro-ph.HE},
       adsurl = {https://ui.adsabs.harvard.edu/abs/2018A&A...620A.131G}
}

@ARTICLE{Kouveliotou1993_twoclasses,
       author = {{Kouveliotou}, Chryssa and {Meegan}, Charles A. and {Fishman}, Gerald J. and {Bhat}, Narayana P. and {Briggs}, Michael S. and {Koshut}, Thomas M. and {Paciesas}, William S. and {Pendleton}, Geoffrey N.},
        title = "{Identification of Two Classes of Gamma-Ray Bursts}",
      journal = {\apjl},
         year = 1993,
        month = aug,
       volume = {413},
        pages = {L101},
          doi = {10.1086/186969},
       adsurl = {https://ui.adsabs.harvard.edu/abs/1993ApJ...413L.101K}
}

@ARTICLE{Christensen2004_hostSFRs,
       author = {{Christensen}, L. and {Hjorth}, J. and {Gorosabel}, J.},
        title = "{UV star-formation rates of GRB host galaxies}",
      journal = {\aap},
         year = 2004,
        month = oct,
       volume = {425},
        pages = {913-926},
          doi = {10.1051/0004-6361:20040361},
archivePrefix = {arXiv},
       eprint = {astro-ph/0407066},
 primaryClass = {astro-ph},
       adsurl = {https://ui.adsabs.harvard.edu/abs/2004A&A...425..913C}
}

@article{Abbott2017_PhysRevLett,
  title = {GW170817: Observation of Gravitational Waves from a Binary Neutron Star Inspiral},
  author = {Abbott, B. P. and Abbott, R. and Abbott, T. D. and Acernese, F. and Ackley, K. and Adams, C. and Adams, T. and Addesso, P. and Adhikari, R. X. and Adya, V. B. and Affeldt, C. and Afrough, M. and Agarwal, B. and Agathos, M. and Agatsuma, K. and Aggarwal, N. and Aguiar, O. D. and Aiello, L. and Ain, A. and Ajith, P. and Allen, B. and Allen, G. and Allocca, A. and Altin, P. A. and Amato, A. and Ananyeva, A. and Anderson, S. B. and Anderson, W. G. and Angelova, S. V. and Antier, S. and Appert, S. and Arai, K. and Araya, M. C. and Areeda, J. S. and Arnaud, N. and Arun, K. G. and Ascenzi, S. and Ashton, G. and Ast, M. and Aston, S. M. and Astone, P. and Atallah, D. V. and Aufmuth, P. and Aulbert, C. and AultONeal, K. and Austin, C. and Avila-Alvarez, A. and Babak, S. and Bacon, P. and Bader, M. K. M. and Bae, S. and Bailes, M. and Baker, P. T. and Baldaccini, F. and Ballardin, G. and Ballmer, S. W. and Banagiri, S. and Barayoga, J. C. and Barclay, S. E. and Barish, B. C. and Barker, D. and Barkett, K. and Barone, F. and Barr, B. and Barsotti, L. and Barsuglia, M. and Barta, D. and Barthelmy, S. D. and Bartlett, J. and Bartos, I. and Bassiri, R. and Basti, A. and Batch, J. C. and Bawaj, M. and Bayley, J. C. and Bazzan, M. and B\'ecsy, B. and Beer, C. and Bejger, M. and Belahcene, I. and Bell, A. S. and Berger, B. K. and Bergmann, G. and Bernuzzi, S. and Bero, J. J. and Berry, C. P. L. and Bersanetti, D. and Bertolini, A. and Betzwieser, J. and Bhagwat, S. and Bhandare, R. and Bilenko, I. A. and Billingsley, G. and Billman, C. R. and Birch, J. and Birney, I. A. and Birnholtz, O. and Biscans, S. and Biscoveanu, S. and Bisht, A. and Bitossi, M. and Biwer, C. and Bizouard, M. A. and Blackburn, J. K. and Blackman, J. and Blair, C. D. and Blair, D. G. and Blair, R. M. and Bloemen, S. and Bock, O. and Bode, N. and Boer, M. and Bogaert, G. and Bohe, A. and Bondu, F. and Bonilla, E. and Bonnand, R. and Boom, B. A. and Bork, R. and Boschi, V. and Bose, S. and Bossie, K. and Bouffanais, Y. and Bozzi, A. and Bradaschia, C. and Brady, P. R. and Branchesi, M. and Brau, J. E. and Briant, T. and Brillet, A. and Brinkmann, M. and Brisson, V. and Brockill, P. and Broida, J. E. and Brooks, A. F. and Brown, D. A. and Brown, D. D. and Brunett, S. and Buchanan, C. C. and Buikema, A. and Bulik, T. and Bulten, H. J. and Buonanno, A. and Buskulic, D. and Buy, C. and Byer, R. L. and Cabero, M. and Cadonati, L. and Cagnoli, G. and Cahillane, C. and Calder\'on Bustillo, J. and Callister, T. A. and Calloni, E. and Camp, J. B. and Canepa, M. and Canizares, P. and Cannon, K. C. and Cao, H. and Cao, J. and Capano, C. D. and Capocasa, E. and Carbognani, F. and Caride, S. and Carney, M. F. and Carullo, G. and Casanueva Diaz, J. and Casentini, C. and Caudill, S. and Cavagli\`a, M. and Cavalier, F. and Cavalieri, R. and Cella, G. and Cepeda, C. B. and Cerd\'a-Dur\'an, P. and Cerretani, G. and Cesarini, E. and Chamberlin, S. J. and Chan, M. and Chao, S. and Charlton, P. and Chase, E. and Chassande-Mottin, E. and Chatterjee, D. and Chatziioannou, K. and Cheeseboro, B. D. and Chen, H. Y. and Chen, X. and Chen, Y. and Cheng, H.-P. and Chia, H. and Chincarini, A. and Chiummo, A. and Chmiel, T. and Cho, H. S. and Cho, M. and Chow, J. H. and Christensen, N. and Chu, Q. and Chua, A. J. K. and Chua, S. and Chung, A. K. W. and Chung, S. and Ciani, G. and Ciolfi, R. and Cirelli, C. E. and Cirone, A. and Clara, F. and Clark, J. A. and Clearwater, P. and Cleva, F. and Cocchieri, C. and Coccia, E. and Cohadon, P.-F. and Cohen, D. and Colla, A. and Collette, C. G. and Cominsky, L. R. and Constancio, M. and Conti, L. and Cooper, S. J. and Corban, P. and Corbitt, T. R. and Cordero-Carri\'on, I. and Corley, K. R. and Cornish, N. and Corsi, A. and Cortese, S. and Costa, C. A. and Coughlin, M. W. and Coughlin, S. B. and Coulon, J.-P. and Countryman, S. T. and Couvares, P. and Covas, P. B. and Cowan, E. E. and Coward, D. M. and Cowart, M. J. and Coyne, D. C. and Coyne, R. and Creighton, J. D. E. and Creighton, T. D. and Cripe, J. and Crowder, S. G. and Cullen, T. J. and Cumming, A. and Cunningham, L. and Cuoco, E. and Dal Canton, T. and D\'alya, G. and Danilishin, S. L. and D'Antonio, S. and Danzmann, K. and Dasgupta, A. and Da Silva Costa, C. F. and Dattilo, V. and Dave, I. and Davier, M. and Davis, D. and Daw, E. J. and Day, B. and De, S. and DeBra, D. and Degallaix, J. and De Laurentis, M. and Del\'eglise, S. and Del Pozzo, W. and Demos, N. and Denker, T. and Dent, T. and De Pietri, R. and Dergachev, V. and De Rosa, R. and DeRosa, R. T. and De Rossi, C. and DeSalvo, R. and de Varona, O. and Devenson, J. and Dhurandhar, S. and D\'{\i}az, M. C. and Dietrich, T. and Di Fiore, L. and Di Giovanni, M. and Di Girolamo, T. and Di Lieto, A. and Di Pace, S. and Di Palma, I. and Di Renzo, F. and Doctor, Z. and Dolique, V. and Donovan, F. and Dooley, K. L. and Doravari, S. and Dorrington, I. and Douglas, R. and Dovale \'Alvarez, M. and Downes, T. P. and Drago, M. and Dreissigacker, C. and Driggers, J. C. and Du, Z. and Ducrot, M. and Dudi, R. and Dupej, P. and Dwyer, S. E. and Edo, T. B. and Edwards, M. C. and Effler, A. and Eggenstein, H.-B. and Ehrens, P. and Eichholz, J. and Eikenberry, S. S. and Eisenstein, R. A. and Essick, R. C. and Estevez, D. and Etienne, Z. B. and Etzel, T. and Evans, M. and Evans, T. M. and Factourovich, M. and Fafone, V. and Fair, H. and Fairhurst, S. and Fan, X. and Farinon, S. and Farr, B. and Farr, W. M. and Fauchon-Jones, E. J. and Favata, M. and Fays, M. and Fee, C. and Fehrmann, H. and Feicht, J. and Fejer, M. M. and Fernandez-Galiana, A. and Ferrante, I. and Ferreira, E. C. and Ferrini, F. and Fidecaro, F. and Finstad, D. and Fiori, I. and Fiorucci, D. and Fishbach, M. and Fisher, R. P. and Fitz-Axen, M. and Flaminio, R. and Fletcher, M. and Fong, H. and Font, J. A. and Forsyth, P. W. F. and Forsyth, S. S. and Fournier, J.-D. and Frasca, S. and Frasconi, F. and Frei, Z. and Freise, A. and Frey, R. and Frey, V. and Fries, E. M. and Fritschel, P. and Frolov, V. V. and Fulda, P. and Fyffe, M. and Gabbard, H. and Gadre, B. U. and Gaebel, S. M. and Gair, J. R. and Gammaitoni, L. and Ganija, M. R. and Gaonkar, S. G. and Garcia-Quiros, C. and Garufi, F. and Gateley, B. and Gaudio, S. and Gaur, G. and Gayathri, V. and Gehrels, N. and Gemme, G. and Genin, E. and Gennai, A. and George, D. and George, J. and Gergely, L. and Germain, V. and Ghonge, S. and Ghosh, Abhirup and Ghosh, Archisman and Ghosh, S. and Giaime, J. A. and Giardina, K. D. and Giazotto, A. and Gill, K. and Glover, L. and Goetz, E. and Goetz, R. and Gomes, S. and Goncharov, B. and Gonz\'alez, G. and Gonzalez Castro, J. M. and Gopakumar, A. and Gorodetsky, M. L. and Gossan, S. E. and Gosselin, M. and Gouaty, R. and Grado, A. and Graef, C. and Granata, M. and Grant, A. and Gras, S. and Gray, C. and Greco, G. and Green, A. C. and Gretarsson, E. M. and Groot, P. and Grote, H. and Grunewald, S. and Gruning, P. and Guidi, G. M. and Guo, X. and Gupta, A. and Gupta, M. K. and Gushwa, K. E. and Gustafson, E. K. and Gustafson, R. and Halim, O. and Hall, B. R. and Hall, E. D. and Hamilton, E. Z. and Hammond, G. and Haney, M. and Hanke, M. M. and Hanks, J. and Hanna, C. and Hannam, M. D. and Hannuksela, O. A. and Hanson, J. and Hardwick, T. and Harms, J. and Harry, G. M. and Harry, I. W. and Hart, M. J. and Haster, C.-J. and Haughian, K. and Healy, J. and Heidmann, A. and Heintze, M. C. and Heitmann, H. and Hello, P. and Hemming, G. and Hendry, M. and Heng, I. S. and Hennig, J. and Heptonstall, A. W. and Heurs, M. and Hild, S. and Hinderer, T. and Ho, W. C. G. and Hoak, D. and Hofman, D. and Holt, K. and Holz, D. E. and Hopkins, P. and Horst, C. and Hough, J. and Houston, E. A. and Howell, E. J. and Hreibi, A. and Hu, Y. M. and Huerta, E. A. and Huet, D. and Hughey, B. and Husa, S. and Huttner, S. H. and Huynh-Dinh, T. and Indik, N. and Inta, R. and Intini, G. and Isa, H. N. and Isac, J.-M. and Isi, M. and Iyer, B. R. and Izumi, K. and Jacqmin, T. and Jani, K. and Jaranowski, P. and Jawahar, S. and Jim\'enez-Forteza, F. and Johnson, W. W. and Johnson-McDaniel, N. K. and Jones, D. I. and Jones, R. and Jonker, R. J. G. and Ju, L. and Junker, J. and Kalaghatgi, C. V. and Kalogera, V. and Kamai, B. and Kandhasamy, S. and Kang, G. and Kanner, J. B. and Kapadia, S. J. and Karki, S. and Karvinen, K. S. and Kasprzack, M. and Kastaun, W. and Katolik, M. and Katsavounidis, E. and Katzman, W. and Kaufer, S. and Kawabe, K. and K\'ef\'elian, F. and Keitel, D. and Kemball, A. J. and Kennedy, R. and Kent, C. and Key, J. S. and Khalili, F. Y. and Khan, I. and Khan, S. and Khan, Z. and Khazanov, E. A. and Kijbunchoo, N. and Kim, Chunglee and Kim, J. C. and Kim, K. and Kim, W. and Kim, W. S. and Kim, Y.-M. and Kimbrell, S. J. and King, E. J. and King, P. J. and Kinley-Hanlon, M. and Kirchhoff, R. and Kissel, J. S. and Kleybolte, L. and Klimenko, S. and Knowles, T. D. and Koch, P. and Koehlenbeck, S. M. and Koley, S. and Kondrashov, V. and Kontos, A. and Korobko, M. and Korth, W. Z. and Kowalska, I. and Kozak, D. B. and Kr\"amer, C. and Kringel, V. and Krishnan, B. and Kr\'olak, A. and Kuehn, G. and Kumar, P. and Kumar, R. and Kumar, S. and Kuo, L. and Kutynia, A. and Kwang, S. and Lackey, B. D. and Lai, K. H. and Landry, M. and Lang, R. N. and Lange, J. and Lantz, B. and Lanza, R. K. and Larson, S. L. and Lartaux-Vollard, A. and Lasky, P. D. and Laxen, M. and Lazzarini, A. and Lazzaro, C. and Leaci, P. and Leavey, S. and Lee, C. H. and Lee, H. K. and Lee, H. M. and Lee, H. W. and Lee, K. and Lehmann, J. and Lenon, A. and Leon, E. and Leonardi, M. and Leroy, N. and Letendre, N. and Levin, Y. and Li, T. G. F. and Linker, S. D. and Littenberg, T. B. and Liu, J. and Liu, X. and Lo, R. K. L. and Lockerbie, N. A. and London, L. T. and Lord, J. E. and Lorenzini, M. and Loriette, V. and Lormand, M. and Losurdo, G. and Lough, J. D. and Lousto, C. O. and Lovelace, G. and L\"uck, H. and Lumaca, D. and Lundgren, A. P. and Lynch, R. and Ma, Y. and Macas, R. and Macfoy, S. and Machenschalk, B. and MacInnis, M. and Macleod, D. M. and Maga\~na Hernandez, I. and Maga\~na-Sandoval, F. and Maga\~na Zertuche, L. and Magee, R. M. and Majorana, E. and Maksimovic, I. and Man, N. and Mandic, V. and Mangano, V. and Mansell, G. L. and Manske, M. and Mantovani, M. and Marchesoni, F. and Marion, F. and M\'arka, S. and M\'arka, Z. and Markakis, C. and Markosyan, A. S. and Markowitz, A. and Maros, E. and Marquina, A. and Marsh, P. and Martelli, F. and Martellini, L. and Martin, I. W. and Martin, R. M. and Martynov, D. V. and Marx, J. N. and Mason, K. and Massera, E. and Masserot, A. and Massinger, T. J. and Masso-Reid, M. and Mastrogiovanni, S. and Matas, A. and Matichard, F. and Matone, L. and Mavalvala, N. and Mazumder, N. and McCarthy, R. and McClelland, D. E. and McCormick, S. and McCuller, L. and McGuire, S. C. and McIntyre, G. and McIver, J. and McManus, D. J. and McNeill, L. and McRae, T. and McWilliams, S. T. and Meacher, D. and Meadors, G. D. and Mehmet, M. and Meidam, J. and Mejuto-Villa, E. and Melatos, A. and Mendell, G. and Mercer, R. A. and Merilh, E. L. and Merzougui, M. and Meshkov, S. and Messenger, C. and Messick, C. and Metzdorff, R. and Meyers, P. M. and Miao, H. and Michel, C. and Middleton, H. and Mikhailov, E. E. and Milano, L. and Miller, A. L. and Miller, B. B. and Miller, J. and Millhouse, M. and Milovich-Goff, M. C. and Minazzoli, O. and Minenkov, Y. and Ming, J. and Mishra, C. and Mitra, S. and Mitrofanov, V. P. and Mitselmakher, G. and Mittleman, R. and Moffa, D. and Moggi, A. and Mogushi, K. and Mohan, M. and Mohapatra, S. R. P. and Molina, I. and Montani, M. and Moore, C. J. and Moraru, D. and Moreno, G. and Morisaki, S. and Morriss, S. R. and Mours, B. and Mow-Lowry, C. M. and Mueller, G. and Muir, A. W. and Mukherjee, Arunava and Mukherjee, D. and Mukherjee, S. and Mukund, N. and Mullavey, A. and Munch, J. and Mu\~niz, E. A. and Muratore, M. and Murray, P. G. and Nagar, A. and Napier, K. and Nardecchia, I. and Naticchioni, L. and Nayak, R. K. and Neilson, J. and Nelemans, G. and Nelson, T. J. N. and Nery, M. and Neunzert, A. and Nevin, L. and Newport, J. M. and Newton, G. and Ng, K. K. Y. and Nguyen, P. and Nguyen, T. T. and Nichols, D. and Nielsen, A. B. and Nissanke, S. and Nitz, A. and Noack, A. and Nocera, F. and Nolting, D. and North, C. and Nuttall, L. K. and Oberling, J. and O'Dea, G. D. and Ogin, G. H. and Oh, J. J. and Oh, S. H. and Ohme, F. and Okada, M. A. and Oliver, M. and Oppermann, P. and Oram, Richard J. and O'Reilly, B. and Ormiston, R. and Ortega, L. F. and O'Shaughnessy, R. and Ossokine, S. and Ottaway, D. J. and Overmier, H. and Owen, B. J. and Pace, A. E. and Page, J. and Page, M. A. and Pai, A. and Pai, S. A. and Palamos, J. R. and Palashov, O. and Palomba, C. and Pal-Singh, A. and Pan, Howard and Pan, Huang-Wei and Pang, B. and Pang, P. T. H. and Pankow, C. and Pannarale, F. and Pant, B. C. and Paoletti, F. and Paoli, A. and Papa, M. A. and Parida, A. and Parker, W. and Pascucci, D. and Pasqualetti, A. and Passaquieti, R. and Passuello, D. and Patil, M. and Patricelli, B. and Pearlstone, B. L. and Pedraza, M. and Pedurand, R. and Pekowsky, L. and Pele, A. and Penn, S. and Perez, C. J. and Perreca, A. and Perri, L. M. and Pfeiffer, H. P. and Phelps, M. and Piccinni, O. J. and Pichot, M. and Piergiovanni, F. and Pierro, V. and Pillant, G. and Pinard, L. and Pinto, I. M. and Pirello, M. and Pitkin, M. and Poe, M. and Poggiani, R. and Popolizio, P. and Porter, E. K. and Post, A. and Powell, J. and Prasad, J. and Pratt, J. W. W. and Pratten, G. and Predoi, V. and Prestegard, T. and Prijatelj, M. and Principe, M. and Privitera, S. and Prix, R. and Prodi, G. A. and Prokhorov, L. G. and Puncken, O. and Punturo, M. and Puppo, P. and P\"urrer, M. and Qi, H. and Quetschke, V. and Quintero, E. A. and Quitzow-James, R. and Raab, F. J. and Rabeling, D. S. and Radkins, H. and Raffai, P. and Raja, S. and Rajan, C. and Rajbhandari, B. and Rakhmanov, M. and Ramirez, K. E. and Ramos-Buades, A. and Rapagnani, P. and Raymond, V. and Razzano, M. and Read, J. and Regimbau, T. and Rei, L. and Reid, S. and Reitze, D. H. and Ren, W. and Reyes, S. D. and Ricci, F. and Ricker, P. M. and Rieger, S. and Riles, K. and Rizzo, M. and Robertson, N. A. and Robie, R. and Robinet, F. and Rocchi, A. and Rolland, L. and Rollins, J. G. and Roma, V. J. and Romano, J. D. and Romano, R. and Romel, C. L. and Romie, J. H. and Rosi\ifmmode \acute{n}\else \'{n}\fi{}ska, D. and Ross, M. P. and Rowan, S. and R\"udiger, A. and Ruggi, P. and Rutins, G. and Ryan, K. and Sachdev, S. and Sadecki, T. and Sadeghian, L. and Sakellariadou, M. and Salconi, L. and Saleem, M. and Salemi, F. and Samajdar, A. and Sammut, L. and Sampson, L. M. and Sanchez, E. J. and Sanchez, L. E. and Sanchis-Gual, N. and Sandberg, V. and Sanders, J. R. and Sassolas, B. and Sathyaprakash, B. S. and Saulson, P. R. and Sauter, O. and Savage, R. L. and Sawadsky, A. and Schale, P. and Scheel, M. and Scheuer, J. and Schmidt, J. and Schmidt, P. and Schnabel, R. and Schofield, R. M. S. and Sch\"onbeck, A. and Schreiber, E. and Schuette, D. and Schulte, B. W. and Schutz, B. F. and Schwalbe, S. G. and Scott, J. and Scott, S. M. and Seidel, E. and Sellers, D. and Sengupta, A. S. and Sentenac, D. and Sequino, V. and Sergeev, A. and Shaddock, D. A. and Shaffer, T. J. and Shah, A. A. and Shahriar, M. S. and Shaner, M. B. and Shao, L. and Shapiro, B. and Shawhan, P. and Sheperd, A. and Shoemaker, D. H. and Shoemaker, D. M. and Siellez, K. and Siemens, X. and Sieniawska, M. and Sigg, D. and Silva, A. D. and Singer, L. P. and Singh, A. and Singhal, A. and Sintes, A. M. and Slagmolen, B. J. J. and Smith, B. and Smith, J. R. and Smith, R. J. E. and Somala, S. and Son, E. J. and Sonnenberg, J. A. and Sorazu, B. and Sorrentino, F. and Souradeep, T. and Spencer, A. P. and Srivastava, A. K. and Staats, K. and Staley, A. and Steinke, M. and Steinlechner, J. and Steinlechner, S. and Steinmeyer, D. and Stevenson, S. P. and Stone, R. and Stops, D. J. and Strain, K. A. and Stratta, G. and Strigin, S. E. and Strunk, A. and Sturani, R. and Stuver, A. L. and Summerscales, T. Z. and Sun, L. and Sunil, S. and Suresh, J. and Sutton, P. J. and Swinkels, B. L. and Szczepa\ifmmode \acute{n}\else \'{n}\fi{}czyk, M. J. and Tacca, M. and Tait, S. C. and Talbot, C. and Talukder, D. and Tanner, D. B. and T\'apai, M. and Taracchini, A. and Tasson, J. D. and Taylor, J. A. and Taylor, R. and Tewari, S. V. and Theeg, T. and Thies, F. and Thomas, E. G. and Thomas, M. and Thomas, P. and Thorne, K. A. and Thorne, K. S. and Thrane, E. and Tiwari, S. and Tiwari, V. and Tokmakov, K. V. and Toland, K. and Tonelli, M. and Tornasi, Z. and Torres-Forn\'e, A. and Torrie, C. I. and T\"oyr\"a, D. and Travasso, F. and Traylor, G. and Trinastic, J. and Tringali, M. C. and Trozzo, L. and Tsang, K. W. and Tse, M. and Tso, R. and Tsukada, L. and Tsuna, D. and Tuyenbayev, D. and Ueno, K. and Ugolini, D. and Unnikrishnan, C. S. and Urban, A. L. and Usman, S. A. and Vahlbruch, H. and Vajente, G. and Valdes, G. and Vallisneri, M. and van Bakel, N. and van Beuzekom, M. and van den Brand, J. F. J. and Van Den Broeck, C. and Vander-Hyde, D. C. and van der Schaaf, L. and van Heijningen, J. V. and van Veggel, A. A. and Vardaro, M. and Varma, V. and Vass, S. and Vas\'uth, M. and Vecchio, A. and Vedovato, G. and Veitch, J. and Veitch, P. J. and Venkateswara, K. and Venugopalan, G. and Verkindt, D. and Vetrano, F. and Vicer\'e, A. and Viets, A. D. and Vinciguerra, S. and Vine, D. J. and Vinet, J.-Y. and Vitale, S. and Vo, T. and Vocca, H. and Vorvick, C. and Vyatchanin, S. P. and Wade, A. R. and Wade, L. E. and Wade, M. and Walet, R. and Walker, M. and Wallace, L. and Walsh, S. and Wang, G. and Wang, H. and Wang, J. Z. and Wang, W. H. and Wang, Y. F. and Ward, R. L. and Warner, J. and Was, M. and Watchi, J. and Weaver, B. and Wei, L.-W. and Weinert, M. and Weinstein, A. J. and Weiss, R. and Wen, L. and Wessel, E. K. and We\ss{}els, P. and Westerweck, J. and Westphal, T. and Wette, K. and Whelan, J. T. and Whitcomb, S. E. and Whiting, B. F. and Whittle, C. and Wilken, D. and Williams, D. and Williams, R. D. and Williamson, A. R. and Willis, J. L. and Willke, B. and Wimmer, M. H. and Winkler, W. and Wipf, C. C. and Wittel, H. and Woan, G. and Woehler, J. and Wofford, J. and Wong, K. W. K. and Worden, J. and Wright, J. L. and Wu, D. S. and Wysocki, D. M. and Xiao, S. and Yamamoto, H. and Yancey, C. C. and Yang, L. and Yap, M. J. and Yazback, M. and Yu, Hang and Yu, Haocun and Yvert, M. and Zadro\ifmmode \dot{z}\else \.{z}\fi{}ny, A. and Zanolin, M. and Zelenova, T. and Zendri, J.-P. and Zevin, M. and Zhang, L. and Zhang, M. and Zhang, T. and Zhang, Y.-H. and Zhao, C. and Zhou, M. and Zhou, Z. and Zhu, S. J. and Zhu, X. J. and Zimmerman, A. B. and Zucker, M. E. and Zweizig, J.},
  collaboration = {LIGO Scientific Collaboration and Virgo Collaboration},
  journal = {Phys. Rev. Lett.},
  volume = {119},
  issue = {16},
  pages = {161101},
  numpages = {18},
  year = {2017},
  month = {Oct},
  publisher = {American Physical Society},
  doi = {10.1103/PhysRevLett.119.161101},
  url = {https://link.aps.org/doi/10.1103/PhysRevLett.119.161101}
}

@ARTICLE{Sokolov2001_hosts,
       author = {{Sokolov}, V.~V. and {Fatkhullin}, T.~A. and {Castro-Tirado}, A.~J. and {Fruchter}, A.~S. and {Komarova}, V.~N. and {Kasimova}, E.~R. and {Dodonov}, S.~N. and {Afanasiev}, V.~L. and {Moiseev}, A.~V.},
        title = "{Host galaxies of gamma-ray bursts: Spectral energy distributions and internal extinction}",
      journal = {\aap},
         year = 2001,
        month = jun,
       volume = {372},
        pages = {438-455},
          doi = {10.1051/0004-6361:20010512},
archivePrefix = {arXiv},
       eprint = {astro-ph/0104102},
 primaryClass = {astro-ph},
       adsurl = {https://ui.adsabs.harvard.edu/abs/2001A&A...372..438S}
}

@ARTICLE{Vergani2015_LongSFR1,
       author = {{Vergani}, S.~D. and {Salvaterra}, R. and {Japelj}, J. and {Le Floc'h}, E. and {D'Avanzo}, P. and {Fernandez-Soto}, A. and {Kr{\"u}hler}, T. and {Melandri}, A. and {Boissier}, S. and {Covino}, S. and {Puech}, M. and {Greiner}, J. and {Hunt}, L.~K. and {Perley}, D. and {Petitjean}, P. and {Vinci}, T. and {Hammer}, F. and {Levan}, A. and {Mannucci}, F. and {Campana}, S. and {Flores}, H. and {Gomboc}, A. and {Tagliaferri}, G.},
        title = "{Are long gamma-ray bursts biased tracers of star formation? Clues from the host galaxies of the Swift/BAT6 complete sample of LGRBs . I. Stellar mass at z < 1}",
      journal = {\aap},
         year = 2015,
        month = sep,
       volume = {581},
          eid = {A102},
        pages = {A102},
          doi = {10.1051/0004-6361/201425013},
archivePrefix = {arXiv},
       eprint = {1409.7064},
 primaryClass = {astro-ph.HE},
       adsurl = {https://ui.adsabs.harvard.edu/abs/2015A&A...581A.102V}
}

@ARTICLE{Japelj2016_LongSFR2,
       author = {{Japelj}, J. and {Vergani}, S.~D. and {Salvaterra}, R. and {D'Avanzo}, P. and {Mannucci}, F. and {Fernandez-Soto}, A. and {Boissier}, S. and {Hunt}, L.~K. and {Atek}, H. and {Rodr{\'\i}guez-Mu{\~n}oz}, L. and {Scodeggio}, M. and {Cristiani}, S. and {Le Floc'h}, E. and {Flores}, H. and {Gallego}, J. and {Ghirlanda}, G. and {Gomboc}, A. and {Hammer}, F. and {Perley}, D.~A. and {Pescalli}, A. and {Petitjean}, P. and {Puech}, M. and {Rafelski}, M. and {Tagliaferri}, G.},
        title = "{Are long gamma-ray bursts biased tracers of star formation? Clues from the host galaxies of the Swift/BAT6 complete sample of bright LGRBs. II. Star formation rates and metallicities at z < 1}",
      journal = {\aap},
         year = 2016,
        month = may,
       volume = {590},
          eid = {A129},
        pages = {A129},
          doi = {10.1051/0004-6361/201628314},
archivePrefix = {arXiv},
       eprint = {1604.01034},
 primaryClass = {astro-ph.HE},
       adsurl = {https://ui.adsabs.harvard.edu/abs/2016A&A...590A.129J}
}

@ARTICLE{Palmerio2019_LongSFR3,
       author = {{Palmerio}, J.~T. and {Vergani}, S.~D. and {Salvaterra}, R. and {Sanders}, R.~L. and {Japelj}, J. and {Vidal-Garc{\'\i}a}, A. and {D'Avanzo}, P. and {Corre}, D. and {Perley}, D.~A. and {Shapley}, A.~E. and {Boissier}, S. and {Greiner}, J. and {Le Floc'h}, E. and {Wiseman}, P.},
        title = "{Are long gamma-ray bursts biased tracers of star formation? Clues from the host galaxies of the Swift/BAT6 complete sample of bright LGRBs. III. Stellar masses, star formation rates, and metallicities at z > 1}",
      journal = {\aap},
         year = 2019,
        month = mar,
       volume = {623},
          eid = {A26},
        pages = {A26},
          doi = {10.1051/0004-6361/201834179},
archivePrefix = {arXiv},
       eprint = {1901.02457},
 primaryClass = {astro-ph.HE},
       adsurl = {https://ui.adsabs.harvard.edu/abs/2019A&A...623A..26P}
}

@ARTICLE{Perley2016_lowZhosts,
       author = {{Perley}, D.~A. and {Tanvir}, N.~R. and {Hjorth}, J. and {Laskar}, T. and {Berger}, E. and {Chary}, R. and {de Ugarte Postigo}, A. and {Fynbo}, J.~P.~U. and {Kr{\"u}hler}, T. and {Levan}, A.~J. and {Micha{\l}owski}, M.~J. and {Schulze}, S.},
        title = "{The Swift GRB Host Galaxy Legacy Survey. II. Rest-frame Near-IR Luminosity Distribution and Evidence for a Near-solar Metallicity Threshold}",
      journal = {\apj},
         year = 2016,
        month = jan,
       volume = {817},
       number = {1},
          eid = {8},
        pages = {8},
          doi = {10.3847/0004-637X/817/1/8},
archivePrefix = {arXiv},
       eprint = {1504.02479},
 primaryClass = {astro-ph.GA},
       adsurl = {https://ui.adsabs.harvard.edu/abs/2016ApJ...817....8P}
}

@ARTICLE{Berger2009_shorthosts,
       author = {{Berger}, E.},
        title = "{The Host Galaxies of Short-Duration Gamma-Ray Bursts: Luminosities, Metallicities, and Star-Formation Rates}",
      journal = {\apj},
         year = 2009,
        month = jan,
       volume = {690},
       number = {1},
        pages = {231-237},
          doi = {10.1088/0004-637X/690/1/231},
archivePrefix = {arXiv},
       eprint = {0805.0306},
 primaryClass = {astro-ph},
       adsurl = {https://ui.adsabs.harvard.edu/abs/2009ApJ...690..231B}
}

@ARTICLE{Perley2009_080503,
       author = {{Perley}, D.~A. and {Metzger}, B.~D. and {Granot}, J. and {Butler}, N.~R. and {Sakamoto}, T. and {Ramirez-Ruiz}, E. and {Levan}, A.~J. and {Bloom}, J.~S. and {Miller}, A.~A. and {Bunker}, A. and {Chen}, H.-W. and {Filippenko}, A.~V. and {Gehrels}, N. and {Glazebrook}, K. and {Hall}, P.~B. and {Hurley}, K.~C. and {Kocevski}, D. and {Li}, W. and {Lopez}, S. and {Norris}, J. and {Piro}, A.~L. and {Poznanski}, D. and {Prochaska}, J.~X. and {Quataert}, E. and {Tanvir}, N.},
        title = "{GRB 080503: Implications of a Naked Short Gamma-Ray Burst Dominated by Extended Emission}",
      journal = {\apj},
         year = 2009,
        month = may,
       volume = {696},
       number = {2},
        pages = {1871-1885},
          doi = {10.1088/0004-637X/696/2/1871},
archivePrefix = {arXiv},
       eprint = {0811.1044},
 primaryClass = {astro-ph},
       adsurl = {https://ui.adsabs.harvard.edu/abs/2009ApJ...696.1871P}
}

@ARTICLE{Zhou080503,
       author = {{Zhou}, Hao and {Jin}, Zhi-Ping and {Covino}, Stefano and {Lei}, Lei and {An}, Yu and {Gong}, Hong-Yu and {Fan}, Yi-Zhong and {Wei}, Da-Ming},
        title = "{GRB 080503: A Very Early Blue Kilonova and an Adjacent Nonthermal Radiation Component}",
      journal = {\apj},
         year = 2023,
        month = feb,
       volume = {943},
       number = {2},
          eid = {104},
        pages = {104},
          doi = {10.3847/1538-4357/acac9b},
archivePrefix = {arXiv},
       eprint = {2212.08555},
 primaryClass = {astro-ph.HE},
       adsurl = {https://ui.adsabs.harvard.edu/abs/2023ApJ...943..104Z}
}

@ARTICLE{Gao080503,
       author = {{Gao}, He and {Ding}, Xuan and {Wu}, Xue-Feng and {Dai}, Zi-Gao and {Zhang}, Bing},
        title = "{GRB 080503 Late Afterglow Re-brightening: Signature of a Magnetar-powered Merger-nova}",
      journal = {\apj},
         year = 2015,
        month = jul,
       volume = {807},
       number = {2},
          eid = {163},
        pages = {163},
          doi = {10.1088/0004-637X/807/2/163},
archivePrefix = {arXiv},
       eprint = {1506.06816},
 primaryClass = {astro-ph.HE},
       adsurl = {https://ui.adsabs.harvard.edu/abs/2015ApJ...807..163G}
}

@ARTICLE{2012ARA&A..50..531K_sfr,
       author = {{Kennicutt}, Robert C. and {Evans}, Neal J.},
        title = "{Star Formation in the Milky Way and Nearby Galaxies}",
      journal = {\araa},
         year = 2012,
        month = sep,
       volume = {50},
        pages = {531-608},
          doi = {10.1146/annurev-astro-081811-125610},
archivePrefix = {arXiv},
       eprint = {1204.3552},
 primaryClass = {astro-ph.GA},
       adsurl = {https://ui.adsabs.harvard.edu/abs/2012ARA&A..50..531K}
}

@ARTICLE{walcher_sed,
       author = {{Walcher}, Jakob and {Groves}, Brent and {Budav{\'a}ri}, Tam{\'a}s and {Dale}, Daniel},
        title = "{Fitting the integrated spectral energy distributions of galaxies}",
      journal = {\apss},
         year = 2011,
        month = jan,
       volume = {331},
       number = {1},
        pages = {1-51},
          doi = {10.1007/s10509-010-0458-z},
archivePrefix = {arXiv},
       eprint = {1008.0395},
 primaryClass = {astro-ph.CO},
       adsurl = {https://ui.adsabs.harvard.edu/abs/2011Ap&SS.331....1W}
}

@ARTICLE{Conroy_sed,
       author = {{Conroy}, Charlie},
        title = "{Modeling the Panchromatic Spectral Energy Distributions of Galaxies}",
      journal = {\araa},
         year = 2013,
        month = aug,
       volume = {51},
       number = {1},
        pages = {393-455},
          doi = {10.1146/annurev-astro-082812-141017},
archivePrefix = {arXiv},
       eprint = {1301.7095},
 primaryClass = {astro-ph.CO},
       adsurl = {https://ui.adsabs.harvard.edu/abs/2013ARA&A..51..393C}
}

@ARTICLE{Kewley_metal,
       author = {{Kewley}, Lisa J. and {Ellison}, Sara L.},
        title = "{Metallicity Calibrations and the Mass-Metallicity Relation for Star-forming Galaxies}",
      journal = {\apj},
         year = 2008,
        month = jul,
       volume = {681},
       number = {2},
        pages = {1183-1204},
          doi = {10.1086/587500},
archivePrefix = {arXiv},
       eprint = {0801.1849},
 primaryClass = {astro-ph},
       adsurl = {https://ui.adsabs.harvard.edu/abs/2008ApJ...681.1183K}
}

@ARTICLE{2003MNRAS.344.1000B,
       author = {{Bruzual}, G. and {Charlot}, S.},
        title = "{Stellar population synthesis at the resolution of 2003}",
      journal = {\mnras},
         year = 2003,
        month = oct,
       volume = {344},
       number = {4},
        pages = {1000-1028},
          doi = {10.1046/j.1365-8711.2003.06897.x},
archivePrefix = {arXiv},
       eprint = {astro-ph/0309134},
 primaryClass = {astro-ph},
       adsurl = {https://ui.adsabs.harvard.edu/abs/2003MNRAS.344.1000B}
}

@article{kolmogorov1933sulla,
  title={Sulla determinazione empirica di una legge di distribuzione},
  author={Kolmogorov, Andrey},
  journal={Giornale dell'Istituto Italiano degli Attuari},
  volume={4},
  pages={83--91},
  year={1933}
}

@article{smirnov1948table,
  title={Table for estimating the goodness of fit of empirical distributions},
  author={Smirnov, Nikolai},
  journal={The Annals of Mathematical Statistics},
  volume={19},
  number={2},
  pages={279--281},
  year={1948},
  publisher={JSTOR}
}

@book{efron_bootstrap_1994,
	series = {Chapman \& {Hall}/{CRC} {Monographs} on {Statistics} \& {Applied} {Probability}},
	title = {An {Introduction} to the {Bootstrap}},
	isbn = {978-0-412-04231-7},
	url = {https://books.google.com.au/books?id=gLlpIUxRntoC},
	publisher = {Taylor \& Francis},
	author = {Efron, B. and Tibshirani, R.J.},
	year = {1994},
	lccn = {93004489},
}

@article{fawcett_ROC_2006,
	title = {An introduction to {ROC} analysis},
	volume = {27},
	issn = {0167-8655},
	url = {https://www.sciencedirect.com/science/article/pii/S016786550500303X},
	doi = {https://doi.org/10.1016/j.patrec.2005.10.010},
	number = {8},
	journal = {Pattern Recognition Letters},
	author = {Fawcett, Tom},
	year = {2006},
	pages = {861--874},
}

@article{hanley_rocauc_1982,
	title = {The meaning and use of the area under a receiver operating characteristic ({ROC}) curve.},
	volume = {143},
	issn = {0033-8419, 1527-1315},
	url = {http://pubs.rsna.org/doi/10.1148/radiology.143.1.7063747},
	doi = {10.1148/radiology.143.1.7063747},
	language = {en},
	number = {1},
	urldate = {2026-03-30},
	journal = {Radiology},
	author = {Hanley, J A and McNeil, B J},
	month = apr,
	year = {1982},
	pages = {29--36},
}

@incollection{fisher_statistical_1992,
	address = {New York, NY},
	title = {Statistical {Methods} for {Research} {Workers}},
	isbn = {978-1-4612-4380-9},
	url = {https://doi.org/10.1007/978-1-4612-4380-9_6},
	doi = {10.1007/978-1-4612-4380-9_6},
	booktitle = {Breakthroughs in {Statistics}: {Methodology} and {Distribution}},
	publisher = {Springer New York},
	author = {Fisher, R. A.},
	editor = {Kotz, Samuel and Johnson, Norman L.},
	year = {1992},
	pages = {66--70},
}

@article{MMD,
author = {Gretton, Arthur and Borgwardt, Karsten M. and Rasch, Malte J. and Sch\"{o}lkopf, Bernhard and Smola, Alexander},
title = {A kernel two-sample test},
year = {2012},
issue_date = {3/1/2012},
publisher = {JMLR.org},
volume = {13},
number = {null},
issn = {1532-4435},
journal = {J. Mach. Learn. Res.},
month = mar,
pages = {723–773},
numpages = {51}
}

@article{sakamoto_global_2008,
	title = {Global {Properties} of {X}-{Ray} {Flashes} and {X}-{Ray}-{Rich} {Gamma}-{Ray} {Bursts} {Observed} by {Swift}},
	volume = {679},
	url = {https://doi.org/10.1086/586884},
	doi = {10.1086/586884},
	number = {1},
	journal = {The Astrophysical Journal},
	author = {Sakamoto, T. and Hullinger, D. and Sato, G. and Yamazaki, R. and Barbier, L. and Barthelmy, S. D. and Cummings, J. R. and Fenimore, E. E. and Gehrels, N. and Krimm, H. A. and Lamb, D. Q. and Markwardt, C. B. and Osborne, J. P. and Palmer, D. M. and Parsons, A. M. and Stamatikos, M. and Tueller, J.},
	month = may,
	year = {2008},
	pages = {570},
}

@ARTICLE{Berger2011,
       author = {{Berger}, Edo},
        title = "{The environments of short-duration gamma-ray bursts and implications for their progenitors}",
      journal = {\nar},
         year = 2011,
        month = jan,
       volume = {55},
       number = {1-2},
        pages = {1-22},
          doi = {10.1016/j.newar.2010.10.001},
archivePrefix = {arXiv},
       eprint = {1005.1068},
 primaryClass = {astro-ph.HE},
       adsurl = {https://ui.adsabs.harvard.edu/abs/2011NewAR..55....1B}
}

@article{Kanner_2012,
doi = {10.1088/0004-637X/759/1/22},
url = {https://doi.org/10.1088/0004-637X/759/1/22},
year = {2012},
month = {oct},
publisher = {The American Astronomical Society},
volume = {759},
number = {1},
pages = {22},
author = {Kanner, Jonah and Camp, Jordan and Racusin, Judith and Gehrels, Neil and White, Darren},
title = {SEEKING COUNTERPARTS TO ADVANCED LIGO/Virgo TRANSIENTS WITH SWIFT},
journal = {The Astrophysical Journal}
}

@article{Gehrels_2016,
doi = {10.3847/0004-637X/820/2/136},
url = {https://doi.org/10.3847/0004-637X/820/2/136},
year = {2016},
month = {mar},
publisher = {The American Astronomical Society},
volume = {820},
number = {2},
pages = {136},
author = {Gehrels, Neil and Cannizzo, John K. and Kanner, Jonah and Kasliwal, Mansi M. and Nissanke, Samaya and Singer, Leo P.},
title = {GALAXY STRATEGY FOR LIGO-VIRGO GRAVITATIONAL WAVE COUNTERPART SEARCHES},
journal = {The Astrophysical Journal}
}

@misc{coulter_gravity_2024,
	title = {The {Gravity} {Collective}: {A} {Comprehensive} {Analysis} of the {Electromagnetic} {Search} for the {Binary} {Neutron} {Star} {Merger} {GW190425}},
	shorttitle = {The {Gravity} {Collective}},
	url = {http://arxiv.org/abs/2404.15441},
	doi = {10.48550/arXiv.2404.15441},
	urldate = {2026-04-11},
	publisher = {arXiv},
	author = {Coulter, D. A. and Kilpatrick, C. D. and Jones, D. O. and Foley, R. J. and Filippenko, A. V. and Zheng, W. and Swift, J. J. and Rahman, G. S. and Stacey, H. E. and Piro, A. L. and Rojas-Bravo, C. and Vilchez, J. Anais and Muñoz-Elgueta, N. and Arcavi, I. and Dimitriadis, G. and Siebert, M. R. and Bloom, J. S. and Bustamante-Rosell, M. J. and Clever, K. E. and Davis, K. W. and Kutcka, J. and Macias, P. and McGill, P. and Quiñonez, P. J. and Ramirez-Ruiz, E. and Siellez, K. and Tinyanont, S. and Cenko, S. B. and Drout, M. R. and Hausen, R. and Jacobson-Galán, W. V. and Howell, D. Andrew and Kasen, D. and McCully, C. and Rest, A. and Taggart, K. and Valenti, S.},
	month = apr,
	year = {2024},
	note = {arXiv:2404.15441 [astro-ph]},
}

@article{troja_nearby_2022,
	title = {A nearby long gamma-ray burst from a merger of compact objects},
	volume = {612},
	copyright = {2022 The Author(s)},
	issn = {1476-4687},
	url = {https://www.nature.com/articles/s41586-022-05327-3},
	doi = {10.1038/s41586-022-05327-3},
	language = {en},
	number = {7939},
	urldate = {2025-09-16},
	journal = {Nature},
	publisher = {Nature Publishing Group},
	author = {Troja, E. and Fryer, C. L. and O’Connor, B. and Ryan, G. and Dichiara, S. and Kumar, A. and Ito, N. and Gupta, R. and Wollaeger, R. T. and Norris, J. P. and Kawai, N. and Butler, N. R. and Aryan, A. and Misra, K. and Hosokawa, R. and Murata, K. L. and Niwano, M. and Pandey, S. B. and Kutyrev, A. and van Eerten, H. J. and Chase, E. A. and Hu, Y.-D. and Caballero-Garcia, M. D. and Castro-Tirado, A. J.},
	month = dec,
	year = {2022},
	pages = {228--231},
}

@article{yang_long-duration_2022,
	title = {A long-duration gamma-ray burst with a peculiar origin},
	volume = {612},
	issn = {0028-0836, 1476-4687},
	url = {https://www.nature.com/articles/s41586-022-05403-8},
	doi = {10.1038/s41586-022-05403-8},
	language = {en},
	number = {7939},
	urldate = {2025-09-17},
	journal = {Nature},
	author = {Yang, Jun and Ai, Shunke and Zhang, Bin-Bin and Zhang, Bing and Liu, Zi-Ke and Wang, Xiangyu Ivy and Yang, Yu-Han and Yin, Yi-Han and Li, Ye and Lü, Hou-Jun},
	month = dec,
	year = {2022},
	pages = {232--235},
}

@article{ofek_grb_2007,
	title = {{GRB} 060505: {A} {Possible} {Short}‐{Duration} {Gamma}‐{Ray} {Burst} in a {Star}‐forming {Region} at a {Redshift} of 0.09},
	volume = {662},
	issn = {0004-637X, 1538-4357},
	shorttitle = {{GRB} 060505},
	url = {https://iopscience.iop.org/article/10.1086/518082},
	doi = {10.1086/518082},
	language = {en},
	number = {2},
	urldate = {2025-09-17},
	journal = {The Astrophysical Journal},
	author = {Ofek, E. O. and Cenko, S. B. and Gal‐Yam, A. and Fox, D. B. and Nakar, E. and Rau, A. and Frail, D. A. and Kulkarni, S. R. and Price, P. A. and Schmidt, B. P. and Soderberg, A. M. and Peterson, B. and Berger, E. and Sharon, K. and Shemmer, O. and Penprase, B. E. and Chevalier, R. A. and Brown, P. J. and Burrows, D. N. and Gehrels, N. and Harrison, F. and Holland, S. T. and Mangano, V. and McCarthy, P. J. and Moon, D.‐S. and Nousek, J. A. and Persson, S. E. and Piran, T. and Sari, R.},
	month = jun,
	year = {2007},
	pages = {1129--1135},
}

@article{berger_r_2013,
	title = {{AN} \textit{r} -{PROCESS} {KILONOVA} {ASSOCIATED} {WITH} {THE} {SHORT}-{HARD} {GRB} {130603B}},
	volume = {774},
	copyright = {http://iopscience.iop.org/info/page/text-and-data-mining},
	issn = {2041-8205, 2041-8213},
	url = {https://iopscience.iop.org/article/10.1088/2041-8205/774/2/L23},
	doi = {10.1088/2041-8205/774/2/L23},
	number = {2},
	urldate = {2025-10-08},
	journal = {The Astrophysical Journal},
	author = {Berger, E. and Fong, W. and Chornock, R.},
	month = aug,
	year = {2013},
	pages = {L23},
}

@article{tanvir_kilonova_2013,
	title = {A `kilonova' associated with the short-duration γ-ray burst {GRB} {130603B}},
	volume = {500},
	issn = {0028-0836},
	url = {https://ui.adsabs.harvard.edu/abs/2013Natur.500..547T},
	doi = {10.1038/nature12505},
	urldate = {2025-10-08},
	journal = {Nature},
	author = {Tanvir, N. R. and Levan, A. J. and Fruchter, A. S. and Hjorth, J. and Hounsell, R. A. and Wiersema, K. and Tunnicliffe, R. L.},
	month = aug,
	year = {2013},
	note = {ADS Bibcode: 2013Natur.500..547T},
	pages = {547--549},
}

@article{jin_macronova_2016,
	title = {The {Macronova} in {GRB} 050709 and the {GRB}-macronova connection},
	volume = {7},
	issn = {2041-1723},
	url = {https://ui.adsabs.harvard.edu/abs/2016NatCo...712898J},
	doi = {10.1038/ncomms12898},
	urldate = {2025-10-08},
	journal = {Nature Communications},
	author = {Jin, Zhi-Ping and Hotokezaka, Kenta and Li, Xiang and Tanaka, Masaomi and D'Avanzo, Paolo and Fan, Yi-Zhong and Covino, Stefano and Wei, Da-Ming and Piran, Tsvi},
	month = sep,
	year = {2016},
	note = {ADS Bibcode: 2016NatCo...712898J},
	pages = {12898},
}

@article{rastinejad_probing_2021,
	title = {Probing {Kilonova} {Ejecta} {Properties} {Using} a {Catalog} of {Short} {Gamma}-{Ray} {Burst} {Observations}},
	volume = {916},
	issn = {0004-637X},
	url = {https://ui.adsabs.harvard.edu/abs/2021ApJ...916...89R},
	doi = {10.3847/1538-4357/ac04b4},
	urldate = {2025-10-08},
	journal = {The Astrophysical Journal},
	publisher = {IOP},
	author = {Rastinejad, J. C. and Fong, W. and Kilpatrick, C. D. and Paterson, K. and Tanvir, N. R. and Levan, A. J. and Metzger, B. D. and Berger, E. and Chornock, R. and Cobb, B. E. and Laskar, T. and Milne, P. and Nugent, A. E. and Smith, N.},
	month = aug,
	year = {2021},
	note = {ADS Bibcode: 2021ApJ...916...89R},
	pages = {89},
}

@article{yang_possible_2015,
	title = {A possible macronova in the late afterglow of the long-short burst {GRB} 060614},
	volume = {6},
	issn = {2041-1723},
	url = {https://ui.adsabs.harvard.edu/abs/2015NatCo...6.7323Y},
	doi = {10.1038/ncomms8323},
	urldate = {2025-10-08},
	journal = {Nature Communications},
	author = {Yang, Bin and Jin, Zhi-Ping and Li, Xiang and Covino, Stefano and Zheng, Xian-Zhong and Hotokezaka, Kenta and Fan, Yi-Zhong and Piran, Tsvi and Wei, Da-Ming},
	month = jun,
	year = {2015},
	note = {ADS Bibcode: 2015NatCo...6.7323Y},
	pages = {7323},
}

@article{dimple_evidence_2023,
	title = {Evidence for {Two} {Distinct} {Populations} of {Kilonova}-associated {Gamma}-{Ray} {Bursts}},
	volume = {949},
	issn = {2041-8205, 2041-8213},
	url = {https://iopscience.iop.org/article/10.3847/2041-8213/acd4c4},
	doi = {10.3847/2041-8213/acd4c4},
	number = {2},
	urldate = {2026-04-22},
	journal = {The Astrophysical Journal Letters},
	author = {{Dimple} and Misra, K. and Arun, K. G.},
	month = jun,
	year = {2023},
	pages = {L22},
}

@article{ascenzi_luminosity_2019,
	title = {A luminosity distribution for kilonovae based on short gamma-ray burst afterglows},
	volume = {486},
	copyright = {https://academic.oup.com/journals/pages/open\_access/funder\_policies/chorus/standard\_publication\_model},
	issn = {0035-8711, 1365-2966},
	url = {https://academic.oup.com/mnras/article/486/1/672/5421637},
	doi = {10.1093/mnras/stz891},
	language = {en},
	number = {1},
	urldate = {2026-04-22},
	journal = {Monthly Notices of the Royal Astronomical Society},
	author = {Ascenzi, Stefano and Coughlin, Michael W and Dietrich, Tim and Foley, Ryan J and Ramirez-Ruiz, Enrico and Piranomonte, Silvia and Mockler, Brenna and Murguia-Berthier, Ariadna and Fryer, Chris L and Lloyd-Ronning, Nicole M and Rosswog, Stephan},
	month = jun,
	year = {2019},
	pages = {672--690},
}

@article{rossi_comparison_2020,
	title = {A comparison between short {GRB} afterglows and {AT2017gfo}: shedding light on kilonovae properties},
	volume = {493},
	issn = {0035-8711, 1365-2966},
	shorttitle = {A comparison between short {GRB} afterglows and {AT2017gfo}},
	url = {http://arxiv.org/abs/1901.05792},
	doi = {10.1093/mnras/staa479},
	number = {3},
	urldate = {2026-04-22},
	journal = {Monthly Notices of the Royal Astronomical Society},
	author = {Rossi, A. and Stratta, G. and Maiorano, E. and Spighi, D. and Masetti, N. and Palazzi, E. and Gardini, A. and Melandri, A. and Nicastro, L. and Pian, E. and Branchesi, M. and Dadina, M. and Testa, V. and Brocato, S. and Benetti, S. and Ciolfi, R. and Covino, S. and D'Elia, V. and Grado, A. and Izzo, L. and Perego, A. and Piranomonte, S. and Salvaterra, R. and Selsing, J. and Tomasella, L. and Yang, S. and Vergani, D. and Amati, L. and Stephen, J. B.},
	month = apr,
	year = {2020},
	note = {arXiv:1901.05792 [astro-ph]},
	pages = {3379--3397},
}

@misc{rastinejad_uniform_2024,
	title = {Uniform {Modeling} of {Observed} {Kilonovae}: {Implications} for {Diversity} and the {Progenitors} of {Merger}-{Driven} {Long} {Gamma}-{Ray} {Bursts}},
	shorttitle = {Uniform {Modeling} of {Observed} {Kilonovae}},
	url = {http://arxiv.org/abs/2409.02158},
	doi = {10.48550/arXiv.2409.02158},
	urldate = {2026-04-22},
	publisher = {arXiv},
	author = {Rastinejad, J. C. and Fong, W. and Kilpatrick, C. D. and Nicholl, M. and Metzger, B. D.},
	month = nov,
	year = {2024},
	note = {arXiv:2409.02158 [astro-ph]},
}

@misc{yang_lanthanide-rich_2023,
	title = {A lanthanide-rich kilonova in the aftermath of a long gamma-ray burst},
	url = {http://arxiv.org/abs/2308.00638},
	doi = {10.48550/arXiv.2308.00638},
	urldate = {2026-04-22},
	publisher = {arXiv},
	author = {Yang, Yu-Han and Troja, Eleonora and O'Connor, Brendan and Fryer, Chris L. and Im, Myungshin and Durbak, Joe and Paek, Gregory S. H. and Ricci, Roberto and Bom, Clécio R. De and Gillanders, James H. and Castro-Tirado, Alberto J. and Peng, Zong-Kai and Dichiara, Simone and Ryan, Geoffrey and Eerten, Hendrik van and Dai, Zi-Gao and Chang, Seo-Won and Choi, Hyeonho and De, Kishalay and Hu, Youdong and Kilpatrick, Charles D. and Kutyrev, Alexander and Jeong, Mankeun and Lee, Chung-Uk and Makler, Martin and Navarete, Felipe and Pérez-García, Ignacio},
	month = aug,
	year = {2023},
	note = {arXiv:2308.00638 [astro-ph]},
}

@article{oconnor_tale_2021,
	title = {A tale of two mergers: constraints on kilonova detection in two short {GRBs} at z\${\textbackslash}sim\$0.5},
	issn = {0035-8711, 1365-2966},
	shorttitle = {A tale of two mergers},
	url = {http://arxiv.org/abs/2012.00026},
	doi = {10.1093/mnras/stab132},
	urldate = {2026-04-22},
	journal = {Monthly Notices of the Royal Astronomical Society},
	author = {O'Connor, B. and Troja, E. and Dichiara, S. and Chase, E. A. and Ryan, G. and Cenko, S. B. and Fryer, C. L. and Ricci, R. and Marshall, F. and Kouveliotou, C. and Wollaeger, R. T. and Fontes, C. J. and Korobkin, O. and Gatkine, P. and Kutyrev, A. and Veilleux, S. and Kawai, N. and Sakamoto, T.},
	year = {2021},
	note = {arXiv:2012.00026 [astro-ph]},
}

@article{fong_broad-band_2021,
	title = {The {Broad}-band {Counterpart} of the {Short} {GRB} {200522A} at \$z=0.5536\$: {A} {Luminous} {Kilonova} or a {Collimated} {Outflow} with a {Reverse} {Shock}?},
	volume = {906},
	issn = {0004-637X, 1538-4357},
	shorttitle = {The {Broad}-band {Counterpart} of the {Short} {GRB} {200522A} at \$z=0.5536\$},
	url = {http://arxiv.org/abs/2008.08593},
	doi = {10.3847/1538-4357/abc74a},
	number = {2},
	urldate = {2026-04-22},
	journal = {The Astrophysical Journal},
	author = {Fong, W. and Laskar, T. and Rastinejad, J. and Escorial, A. Rouco and Schroeder, G. and Barnes, J. and Kilpatrick, C. D. and Paterson, K. and Berger, E. and Metzger, B. D. and Dong, Y. and Nugent, A. E. and Strausbaugh, R. and Blanchard, P. K. and Goyal, A. and Cucchiara, A. and Terreran, G. and Alexander, K. D. and Eftekhari, T. and Fryer, C. and Margalit, B. and Margutti, R. and Nicholl, M.},
	month = jan,
	year = {2021},
	note = {arXiv:2008.08593 [astro-ph]},
	pages = {127},
}

@article{kasliwal_infrared_2017,
	title = {Infrared {Emission} from {Kilonovae}: {The} {Case} of the {Nearby} {Short} {Hard} {Burst} {GRB} {160821B}},
	volume = {843},
	issn = {2041-8205, 2041-8213},
	shorttitle = {Infrared {Emission} from {Kilonovae}},
	url = {https://iopscience.iop.org/article/10.3847/2041-8213/aa799d},
	doi = {10.3847/2041-8213/aa799d},
	number = {2},
	urldate = {2026-04-22},
	journal = {The Astrophysical Journal Letters},
	author = {Kasliwal, Mansi M. and Korobkin, Oleg and Lau, Ryan M. and Wollaeger, Ryan and Fryer, Christopher L.},
	month = jul,
	year = {2017},
	pages = {L34},
}

@article{lamb_short_2019,
	title = {Short {GRB} {160821B}: {A} {Reverse} {Shock}, a {Refreshed} {Shock}, and a {Well}-sampled {Kilonova}},
	volume = {883},
	issn = {0004-637X, 1538-4357},
	shorttitle = {Short {GRB} {160821B}},
	url = {https://iopscience.iop.org/article/10.3847/1538-4357/ab38bb},
	doi = {10.3847/1538-4357/ab38bb},
	number = {1},
	urldate = {2026-04-22},
	journal = {The Astrophysical Journal},
	author = {Lamb, G. P. and Tanvir, N. R. and Levan, A. J. and Postigo, A. De Ugarte and Kawaguchi, K. and Corsi, A. and Evans, P. A. and Gompertz, B. and Malesani, D. B. and Page, K. L. and Wiersema, K. and Rosswog, S. and Shibata, M. and Tanaka, M. and Horst, A. J. Van Der and Cano, Z. and Fynbo, J. P. U. and Fruchter, A. S. and Greiner, J. and Heintz, K. E. and Higgins, A. and Hjorth, J. and Izzo, L. and Jakobsson, P. and Kann, D. A. and O’Brien, P. T. and Perley, D. A. and Pian, E. and Pugliese, G. and Starling, R. L. C. and Thöne, C. C. and Watson, D. and Wijers, R. A. M. J. and Xu, D.},
	month = sep,
	year = {2019},
	pages = {48},
}

@article{troja_afterglow_2019,
	title = {The afterglow and kilonova of the short {GRB} {160821B}},
	copyright = {http://creativecommons.org/licenses/by/4.0/},
	issn = {0035-8711, 1365-2966},
	url = {https://academic.oup.com/mnras/advance-article/doi/10.1093/mnras/stz2255/5554752},
	doi = {10.1093/mnras/stz2255},
	language = {en},
	urldate = {2026-04-22},
	journal = {Monthly Notices of the Royal Astronomical Society},
	author = {Troja, E and Castro-Tirado, A J and González, J Becerra and Hu, Y and Ryan, G S and Cenko, S B and Ricci, R and Novara, G and Sánchez-Rámirez, R and Acosta-Pulido, J A and Ackley, K D and Caballero García, M D and Eikenberry, S S and Guziy, S and Jeong, S and Lien, A Y and Márquez, I and Pandey, S B and Park, I H and Sakamoto, T and Tello, J C and Sokolov, I V and Sokolov, V V and Tiengo, A and Valeev, A F and Zhang, B B and Veilleux, S},
	month = aug,
	year = {2019},
	pages = {stz2255},
}

@article{fong_afterglow_2016,
	title = {{THE} {AFTERGLOW} {AND} {EARLY}-{TYPE} {HOST} {GALAXY} {OF} {THE} {SHORT} {GRB} {150101B} {AT} z = 0.1343},
	volume = {833},
	issn = {0004-637X, 1538-4357},
	url = {https://iopscience.iop.org/article/10.3847/1538-4357/833/2/151},
	doi = {10.3847/1538-4357/833/2/151},
	number = {2},
	urldate = {2026-04-22},
	journal = {The Astrophysical Journal},
	author = {Fong, W. and Margutti, R. and Chornock, R. and Berger, E. and Shappee, B. J. and Levan, A. J. and Tanvir, N. R. and Smith, N. and Milne, P. A. and Laskar, T. and Fox, D. B. and Lunnan, R. and Blanchard, P. K. and Hjorth, J. and Wiersema, K. and Van Der Horst, A. J. and Zaritsky, D.},
	month = dec,
	year = {2016},
	pages = {151},
}

@article{troja_luminous_2018,
	title = {A luminous blue kilonova and an off-axis jet from a compact binary merger at z=0.1341},
	volume = {9},
	issn = {2041-1723},
	url = {http://arxiv.org/abs/1806.10624},
	doi = {10.1038/s41467-018-06558-7},
	number = {1},
	urldate = {2026-04-22},
	journal = {Nature Communications},
	author = {Troja, E. and Ryan, G. and Piro, L. and Eerten, H. van and Cenko, S. B. and Yoon, Y. and Lee, S.-K. and Im, M. and Sakamoto, T. and Gatkine, P. and Kutyrev, A. and Veilleux, S.},
	month = oct,
	year = {2018},
	note = {arXiv:1806.10624 [astro-ph]},
	pages = {4089},
}

@article{rueda_grb_2018,
	title = {{GRB} {170817A}-{GW170817}-{AT} 2017gfo and the observations of {NS}-{NS}, {NS}-{WD} and {WD}-{WD} mergers},
	volume = {2018},
	issn = {1475-7516},
	url = {http://arxiv.org/abs/1802.10027},
	doi = {10.1088/1475-7516/2018/10/006},
	number = {10},
	urldate = {2026-04-22},
	journal = {Journal of Cosmology and Astroparticle Physics},
	author = {Rueda, J. A. and Ruffini, R. and Wang, Y. and Almeida, U. Barres de and Bianco, C. L. and Chen, Y. and Lobato, R. V. and Maia, C. and Primorac, D. and Moradi, R. and Rodriguez, J. F.},
	month = oct,
	year = {2018},
	note = {arXiv:1802.10027 [astro-ph]},
	pages = {006--006},
}

@article{jin_kilonova_2019,
	title = {A kilonova associated with {GRB} 070809},
	volume = {4},
	issn = {2397-3366},
	url = {https://www.nature.com/articles/s41550-019-0892-y},
	doi = {10.1038/s41550-019-0892-y},
	language = {en},
	number = {1},
	urldate = {2026-04-22},
	journal = {Nature Astronomy},
	author = {Jin, Zhi-Ping and Covino, Stefano and Liao, Neng-Hui and Li, Xiang and D’Avanzo, Paolo and Fan, Yi-Zhong and Wei, Da-Ming},
	month = oct,
	year = {2019},
	pages = {77--82},
}

@article{gao_searching_2017,
	title = {Searching for {Magnetar}-powered {Merger}-novae from {Short} {GRBS}},
	volume = {837},
	issn = {0004-637X, 1538-4357},
	url = {https://iopscience.iop.org/article/10.3847/1538-4357/aa5be3},
	doi = {10.3847/1538-4357/aa5be3},
	number = {1},
	urldate = {2026-04-22},
	journal = {The Astrophysical Journal},
	author = {Gao, He and Zhang, Bing and Lü, Hou-Jun and Li, Ye},
	month = mar,
	year = {2017},
	pages = {50},
}

@misc{jin_kilonova_2021,
	title = {A kilonova from an ultra-quick merger of a neutron star binary},
	url = {http://arxiv.org/abs/2109.07694},
	doi = {10.48550/arXiv.2109.07694},
	urldate = {2026-04-22},
	publisher = {arXiv},
	author = {Jin, Zhi-Ping and Zhou, Hao and Covino, Stefano and Liao, Neng-Hui and Li, Xiang and Lei, Lei and D'Avanzo, Paolo and Fan, Yi-Zhong and Wei, Da-Ming},
	month = sep,
	year = {2021},
	note = {arXiv:2109.07694 [astro-ph]},
}

@article{xu_search_2009,
	title = {{IN} {SEARCH} {OF} {PROGENITORS} {FOR} {SUPERNOVALESS} {GAMMA}-{RAY} {BURSTS} 060505 {AND} 060614: {RE}-{EXAMINATION} {OF} {THEIR} {AFTERGLOWS}},
	volume = {696},
	issn = {0004-637X, 1538-4357},
	shorttitle = {{IN} {SEARCH} {OF} {PROGENITORS} {FOR} {SUPERNOVALESS} {GAMMA}-{RAY} {BURSTS} 060505 {AND} 060614},
	url = {https://iopscience.iop.org/article/10.1088/0004-637X/696/1/971},
	doi = {10.1088/0004-637X/696/1/971},
	number = {1},
	urldate = {2026-04-22},
	journal = {The Astrophysical Journal},
	author = {Xu, D. and Starling, R. L. C. and Fynbo, J. P. U. and Sollerman, J. and Yost, S. and Watson, D. and Foley, S. and O'Brien, P. T. and Hjorth, J.},
	month = may,
	year = {2009},
	pages = {971--979},
}

@article{mangano_swift_2007,
	title = {Swift observations of {GRB} 060614: an anomalous burst with a well behaved afterglow},
	volume = {470},
	issn = {0004-6361, 1432-0746},
	shorttitle = {Swift observations of {GRB} 060614},
	url = {http://www.aanda.org/10.1051/0004-6361:20077232},
	doi = {10.1051/0004-6361:20077232},
	number = {1},
	urldate = {2026-04-22},
	journal = {Astronomy \& Astrophysics},
	author = {Mangano, V. and Holland, S. T. and Malesani, D. and Troja, E. and Chincarini, G. and Zhang, B. and La Parola, V. and Brown, P. J. and Burrows, D. N. and Campana, S. and Capalbi, M. and Cusumano, G. and Della Valle, M. and Gehrels, N. and Giommi, P. and Grupe, D. and Guidorzi, C. and Mineo, T. and Moretti, A. and Osborne, J. P. and Pandey, S. B. and Perri, M. and Romano, P. and Roming, P. W. A. and Tagliaferri, G.},
	month = jul,
	year = {2007},
	pages = {105--118},
}

@ARTICLE{Boquien2014,
       author = {{Boquien}, M. and {Buat}, V. and {Perret}, V.},
        title = "{Impact of star formation history on the measurement of star formation rates}",
      journal = {\aap},
         year = 2014,
        month = nov,
       volume = {571},
          eid = {A72},
        pages = {A72},
          doi = {10.1051/0004-6361/201424441},
archivePrefix = {arXiv},
       eprint = {1409.5792},
 primaryClass = {astro-ph.GA},
       adsurl = {https://ui.adsabs.harvard.edu/abs/2014A&A...571A..72B}
}

@misc{skobe2026hostgalaxiesmergerenvironments,
      title={The host galaxies and merger environments of short and long gamma-ray bursts producing kilonovae}, 
      author={Hannah Skobe and Brendan O'Connor and Antonella Palmese and Lewi Westcott and Christopher J. Conselice and Katelyn Breivik},
      year={2026},
      eprint={2604.06586},
      archivePrefix={arXiv},
      primaryClass={astro-ph.HE},
      url={https://arxiv.org/abs/2604.06586}, 
}

@article{Li_2026,
doi = {10.3847/1538-4357/ae2f45},
url = {https://doi.org/10.3847/1538-4357/ae2f45},
year = {2026},
month = {feb},
publisher = {The American Astronomical Society},
volume = {998},
number = {1},
pages = {121},
author = {Li, Qin-Mei and Sun, Qi-Bin and Qian, Sheng-Bang and Zhu, Si-Yuan and Li, Fu-Xing},
title = {The Cosmic Star Formation History: Insights from Kilonova-associated Gamma-Ray Bursts},
journal = {The Astrophysical Journal}
}

@article{Ristic_2026,
doi = {10.3847/2041-8213/ae5e53},
url = {https://doi.org/10.3847/2041-8213/ae5e53},
year = {2026},
month = {apr},
publisher = {The American Astronomical Society},
volume = {1002},
number = {1},
pages = {L24},
author = {Ristić, Marko and Barker, Brandon L. and Cupp, Samuel and Gross, Axel and Lloyd-Ronning, Nicole and Korobkin, Oleg and Miller, Jonah M. and Mumpower, Matthew R.},
title = {Kilonovae and Long-duration Gamma-Ray Bursts},
journal = {The Astrophysical Journal Letters}
}

@article{Dong_2025,
doi = {10.3847/1538-4357/ae04e7},
url = {https://doi.org/10.3847/1538-4357/ae04e7},
year = {2025},
month = {oct},
publisher = {The American Astronomical Society},
volume = {993},
number = {1},
pages = {20},
author = {Dong, Xiao-Fei and Huang, Yong-Feng and Zhang, Zhi-Bin and Geng, Jin-Jun and Deng, Chen and Zou, Ze-Cheng and Hu, Chen-Ran and Amat, Orkash},
title = {A Statistical Study of the Gamma-Ray Burst and Supernova Association},
journal = {The Astrophysical Journal}
}

@article{hjorth_very_2003,
    title = {A very energetic supernova associated with the {\textbackslash}ensuremath{\textbackslash}gamma-ray burst of 29 {March} 2003},
    volume = {423},
    doi = {10.1038/nature01750},
    number = {6942},
    journal = {{\textbackslash}nat},
    author = {Hjorth, Jens and Sollerman, Jesper and Møller, Palle and Fynbo, Johan P. U. and Woosley, Stan E. and Kouveliotou, Chryssa and Tanvir, Nial R. and Greiner, Jochen and Andersen, Michael I. and Castro-Tirado, Alberto J. and Castro Cerón, José María and Fruchter, Andrew S. and Gorosabel, Javier and Jakobsson, Páll and Kaper, Lex and Klose, Sylvio and Masetti, Nicola and Pedersen, Holger and Pedersen, Kristian and Pian, Elena and Palazzi, Eliana and Rhoads, James E. and Rol, Evert and van den Heuvel, Edward P. J. and Vreeswijk, Paul M. and Watson, Darach and Wijers, Ralph A. M. J.},
    month = jun,
    year = {2003},
    note = {\_eprint: astro-ph/0306347},
    pages = {847--850},
}

@ARTICLE{2016SVOMprospects,
       author = {{Wei}, J. and {Cordier}, B. and {Antier}, S. and {Antilogus}, P. and {Atteia}, J.-L. and {Bajat}, A. and {Basa}, S. and {Beckmann}, V. and {Bernardini}, M.~G. and {Boissier}, S. and {Bouchet}, L. and {Burwitz}, V. and {Claret}, A. and {Dai}, Z.-G. and {Daigne}, F. and {Deng}, J. and {Dornic}, D. and {Feng}, H. and {Foglizzo}, T. and {Gao}, H. and {Gehrels}, N. and {Godet}, O. and {Goldwurm}, A. and {Gonzalez}, F. and {Gosset}, L. and {G{\"o}tz}, D. and {Gouiffes}, C. and {Grise}, F. and {Gros}, A. and {Guilet}, J. and {Han}, X. and {Huang}, M. and {Huang}, Y.-F. and {Jouret}, M. and {Klotz}, A. and {La Marle}, O. and {Lachaud}, C. and {Le Floch}, E. and {Lee}, W. and {Leroy}, N. and {Li}, L.-X. and {Li}, S.~C. and {Li}, Z. and {Liang}, E.-W. and {Lyu}, H. and {Mercier}, K. and {Migliori}, G. and {Mochkovitch}, R. and {O'Brien}, P. and {Osborne}, J. and {Paul}, J. and {Perinati}, E. and {Petitjean}, P. and {Piron}, F. and {Qiu}, Y. and {Rau}, A. and {Rodriguez}, J. and {Schanne}, S. and {Tanvir}, N. and {Vangioni}, E. and {Vergani}, S. and {Wang}, F.-Y. and {Wang}, J. and {Wang}, X.-G. and {Wang}, X.-Y. and {Watson}, A. and {Webb}, N. and {Wei}, J.~J. and {Willingale}, R. and {Wu}, C. and {Wu}, X.-F. and {Xin}, L.-P. and {Xu}, D. and {Yu}, S. and {Yu}, W.-F. and {Yu}, Y.-W. and {Zhang}, B. and {Zhang}, S.-N. and {Zhang}, Y. and {Zhou}, X.~L.},
        title = "{The Deep and Transient Universe in the SVOM Era: New Challenges and Opportunities - Scientific prospects of the SVOM mission}",
      journal = {arXiv e-prints},
         year = 2016,
        month = oct,
          eid = {arXiv:1610.06892},
        pages = {arXiv:1610.06892},
          doi = {10.48550/arXiv.1610.06892},
archivePrefix = {arXiv},
       eprint = {1610.06892},
 primaryClass = {astro-ph.IM},
       adsurl = {https://ui.adsabs.harvard.edu/abs/2016arXiv161006892W}
}

\appendix

\counterwithin{table}{section}
\renewcommand{\thetable}{\Alph{section}\arabic{table}}

\counterwithin{figure}{section}
\renewcommand{\thefigure}{\Alph{section}\arabic{figure}}

\section{Method/model comparison}
\label{apx:model comparison}

All host galaxy properties were converted to the following canonical units and symbols before analysis:
\begin{itemize}
    \item \textbf{SFR}: star-formation rate, $\mathrm{SFR}$, in $M_\odot\,\mathrm{yr}^{-1}$.
    \item \textbf{Specific SFR}: $\mathrm{sSFR} \equiv \mathrm{SFR}/M_*$ in $\mathrm{yr}^{-1}$.
    \item \textbf{Stellar mass}: $M_*$ in $M_\odot$.
    \item \textbf{Metallicity}: $Z \equiv (O/H)/(O/H)_\odot$, reported relative to solar. When sources publish $12+\log_{10}(O/H)$ we adopt $12+\log_{10}(O/H)_\odot=8.69$ as the solar reference.
    \item \textbf{Offsets}: projected physical offset in kpc (converted using the adopted cosmology).
\end{itemize}

Several catalogues report $\log_{10}$ values.
We convert to linear units and propagate asymmetric uncertainties analytically.
For a quantity $x$ with $\log_{10} x = \mu$ and asymmetric errors $\sigma_+,\sigma_-$ in dex, we use 
\[ x = 10^\mu,\qquad
\Delta x_+ = 10^{\mu+\sigma_+} - x,\qquad
\Delta x_- = x - 10^{\mu-\sigma_-}.
\]
This preserves asymmetry introduced by exponentiation.

Published metallicities mix different strong-line calibrations and methods for example $R_{23}$, N2, O3N2, direct-$T_e$ and various grid inferences.
To avoid imposing a single calibration and to reflect what observers typically have in hand, we do not re-calibrate to a common scale.
This choice deliberately mirrors real-time observing constraints and avoids introducing model-dependent systematics from cross-calibration formulae.

Multiple sources sometimes report the same property for a given host.
When this occurs, we prefer the largest, internally consistent catalogues/compilations, and measurements with explicit methods and uncertainties.
If two methods are equally robust, we take the one with the largest sample size to maximise internal consistency and smallest errors if possible.

\begin{figure}[hbt!]
\centering
\includegraphics[width=1\linewidth]{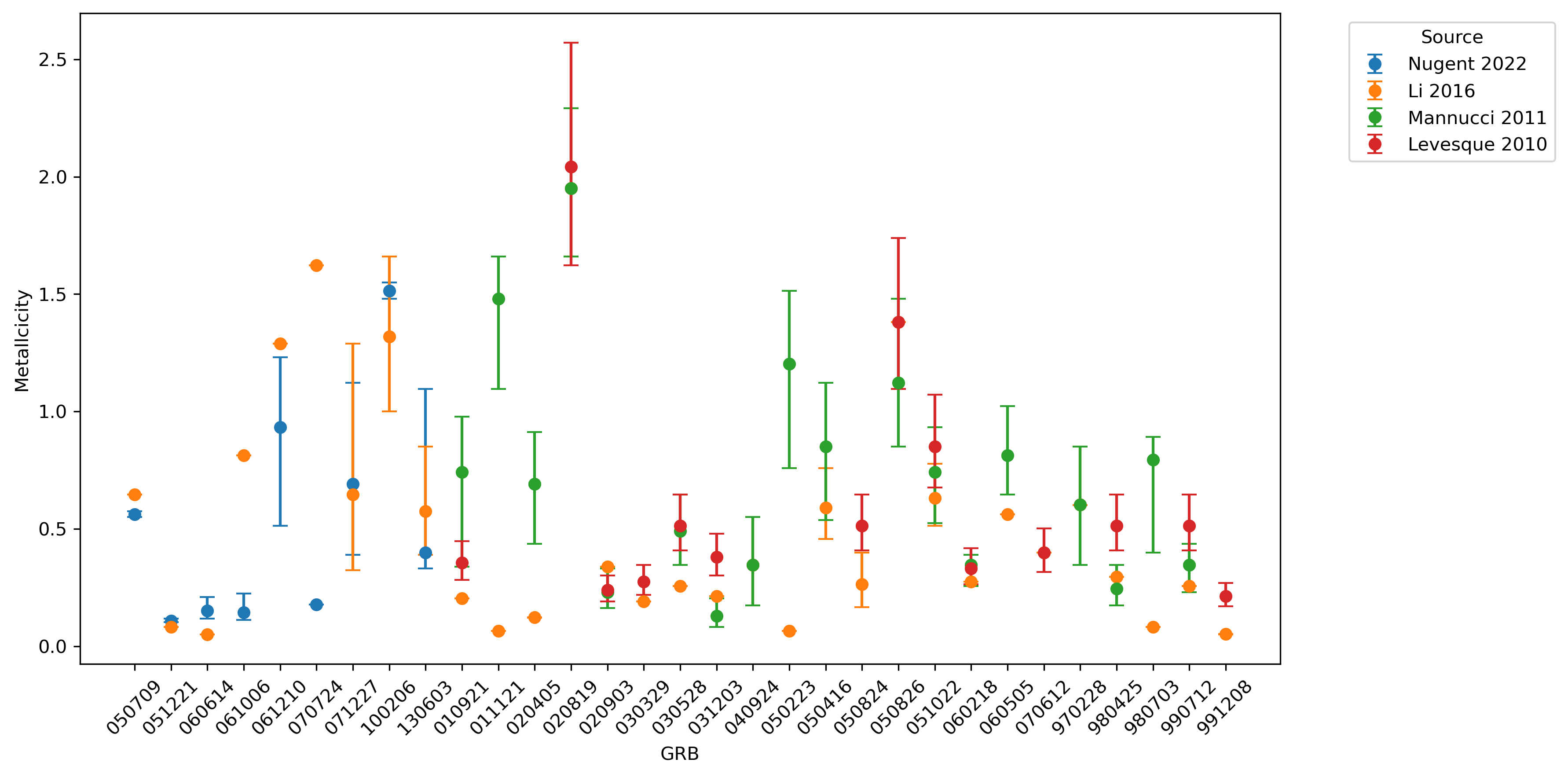}
\caption{Comparison of duplicate metallicity measurements across source families. Points show $Z/Z_\odot$ with asymmetric errors after converting from $12+\log_{10}(O/H)$. Colours encode the data source.
This style of plot was used to inspect inter-source consistency and to adjudicate duplicates.}
\label{fig:metallicity-duplicates}
\end{figure}

To visualise agreement among duplicates, we produced comparison plots by GRB, overlaying values and asymmetric error bars grouped by source family.
An example for metallicity is shown in Figure~\ref{fig:metallicity-duplicates}.
We inspected these plots to identify any systematic offsets or outliers among sources, and to confirm that the adopted values are representative of the underlying distribution.

\onecolumn
\section{Plots}
\label{apx:plots}

\subsection{1D}

\begin{figure*}[h!]
    \centering
    \begin{subfigure}[b]{0.3\linewidth}
        \centering
        \includegraphics[width=\textwidth]{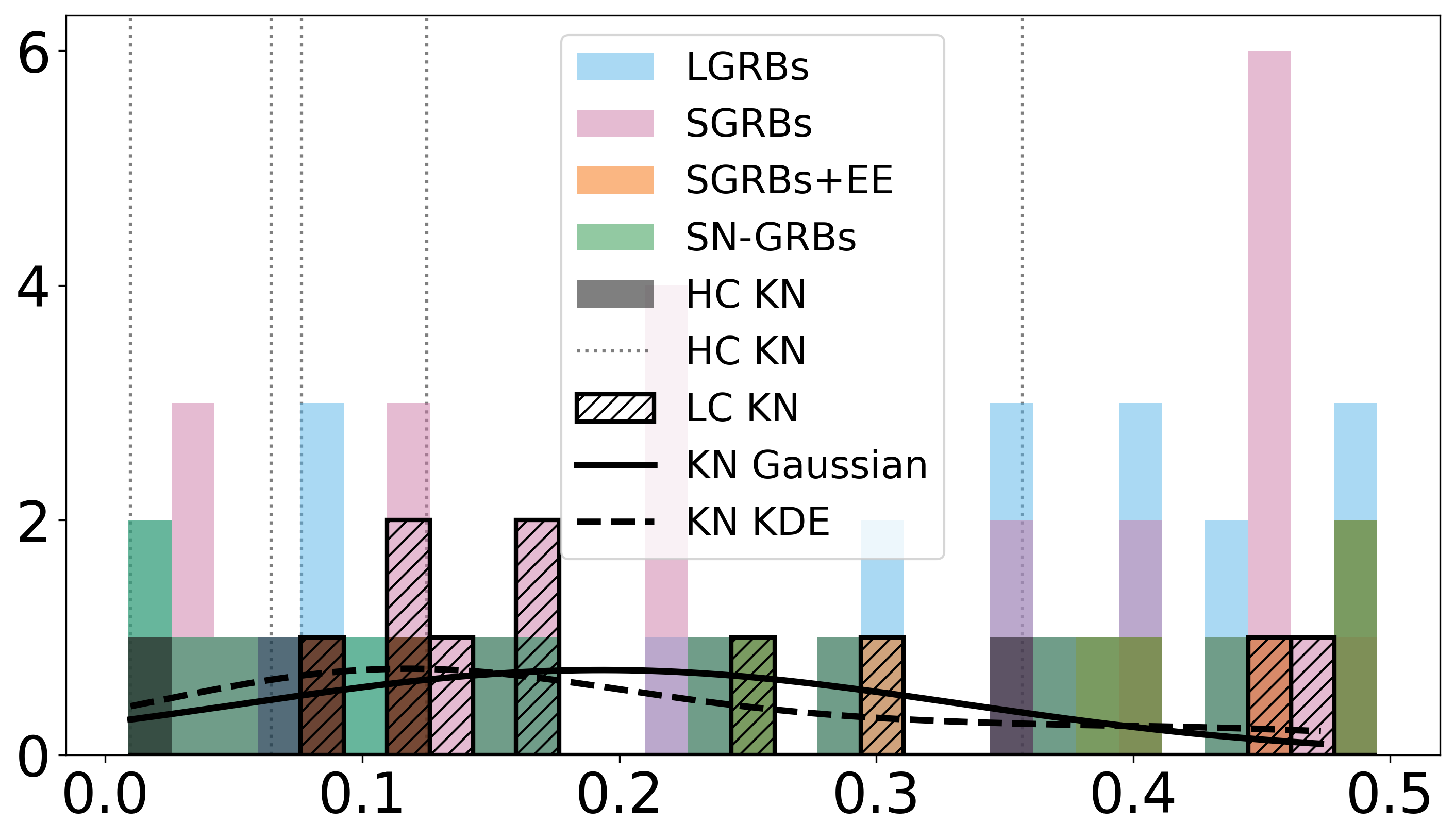}
        \caption{Redshift ($z$)}
        \label{fig: kn z5 z hist}
    \end{subfigure}
    \hfill
    \begin{subfigure}[b]{0.3\linewidth}
        \centering
        \includegraphics[width=\textwidth]{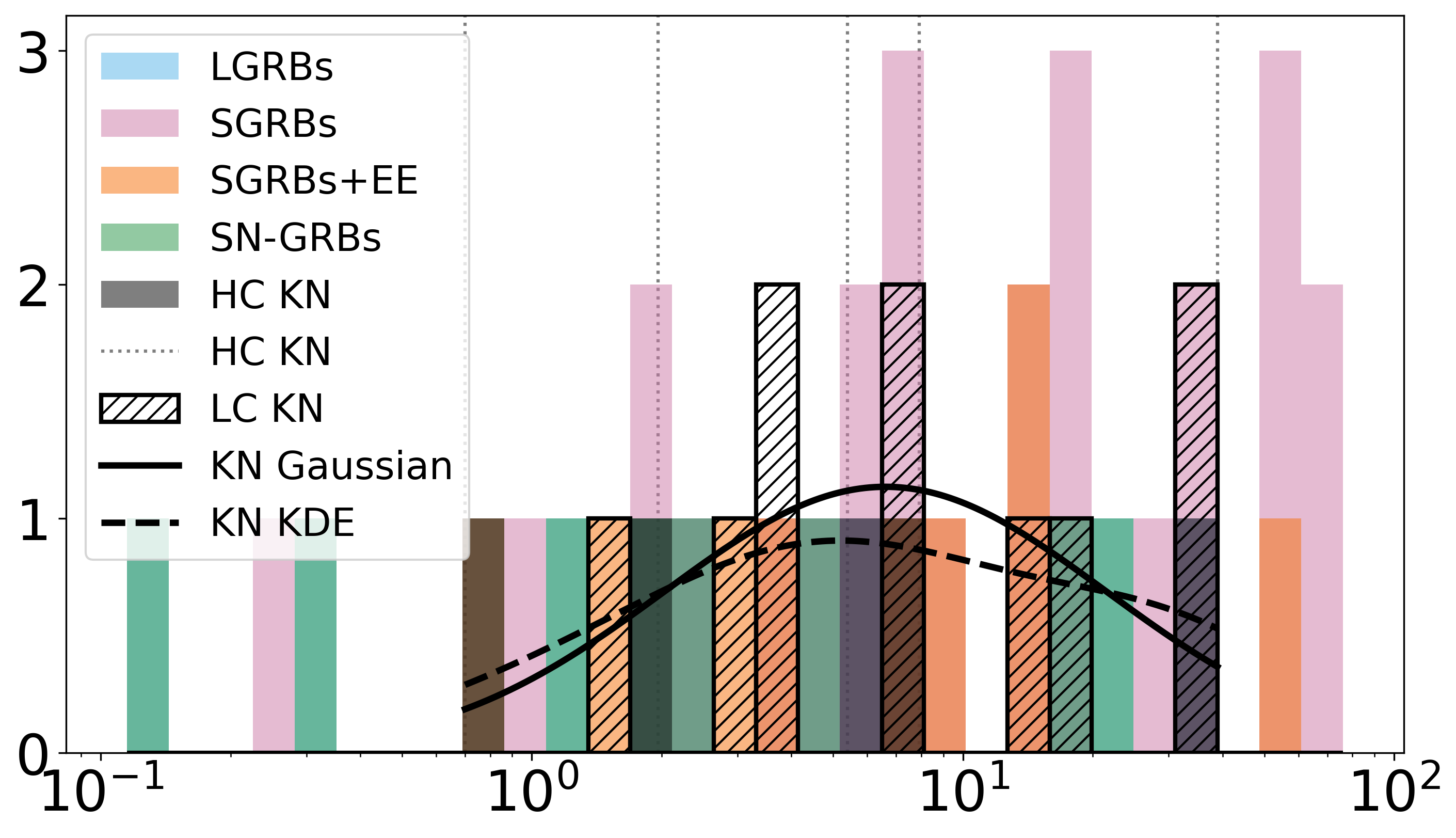}
        \caption{Projected offset [kpc]}
        \label{fig: kn z5 offset hist}
    \end{subfigure}
    \hfill
    \begin{subfigure}[b]{0.3\linewidth}
        \centering
        \includegraphics[width=\textwidth]{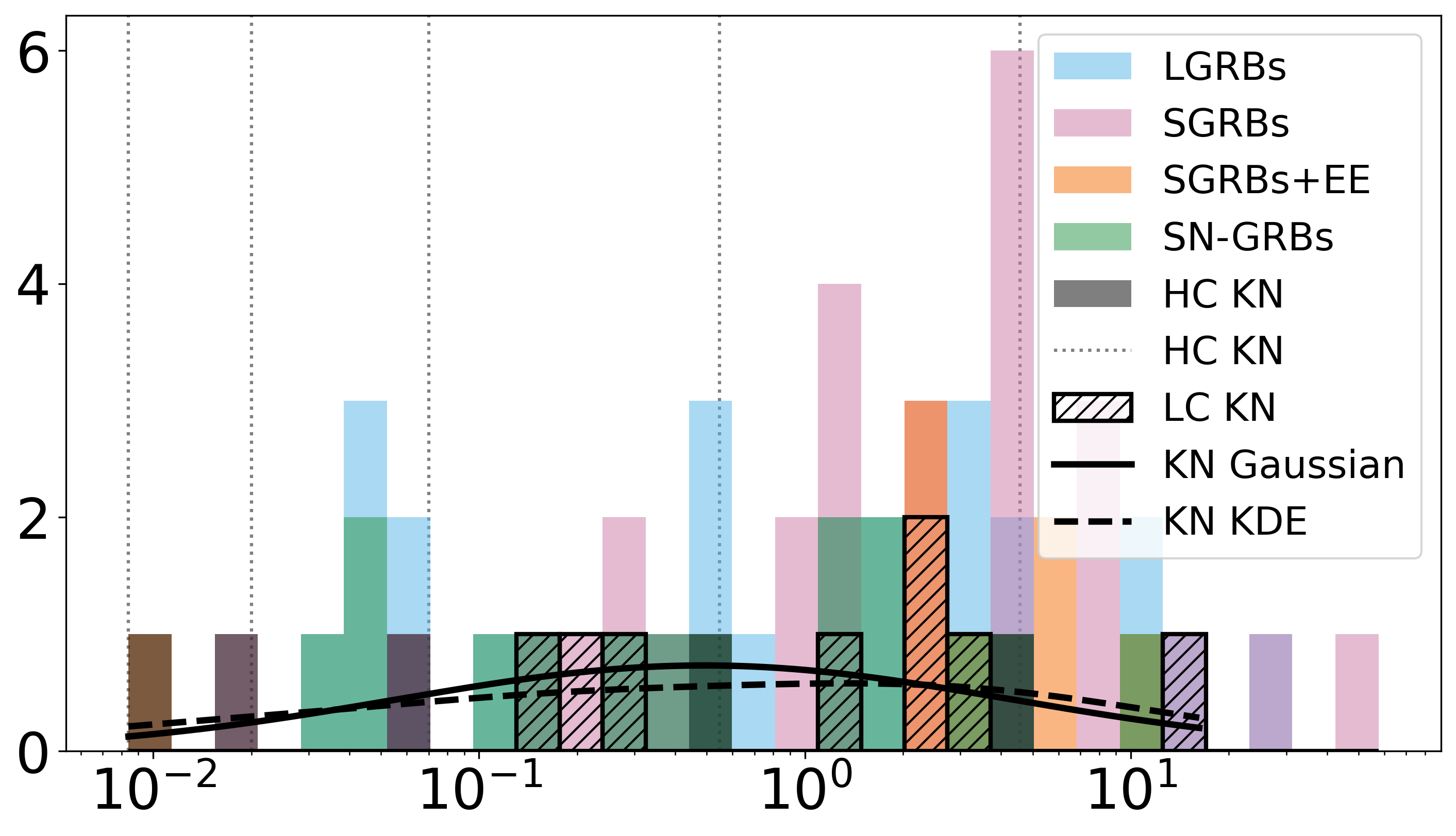}
        \caption{Star formation rate (SFR) [$M_\odot\,\mathrm{yr}^{-1}$]}
        \label{fig: kn z5 sft hist}
    \end{subfigure}

    \vspace{1em} 

    \begin{subfigure}[b]{0.3\linewidth}
        \centering
        \includegraphics[width=\textwidth]{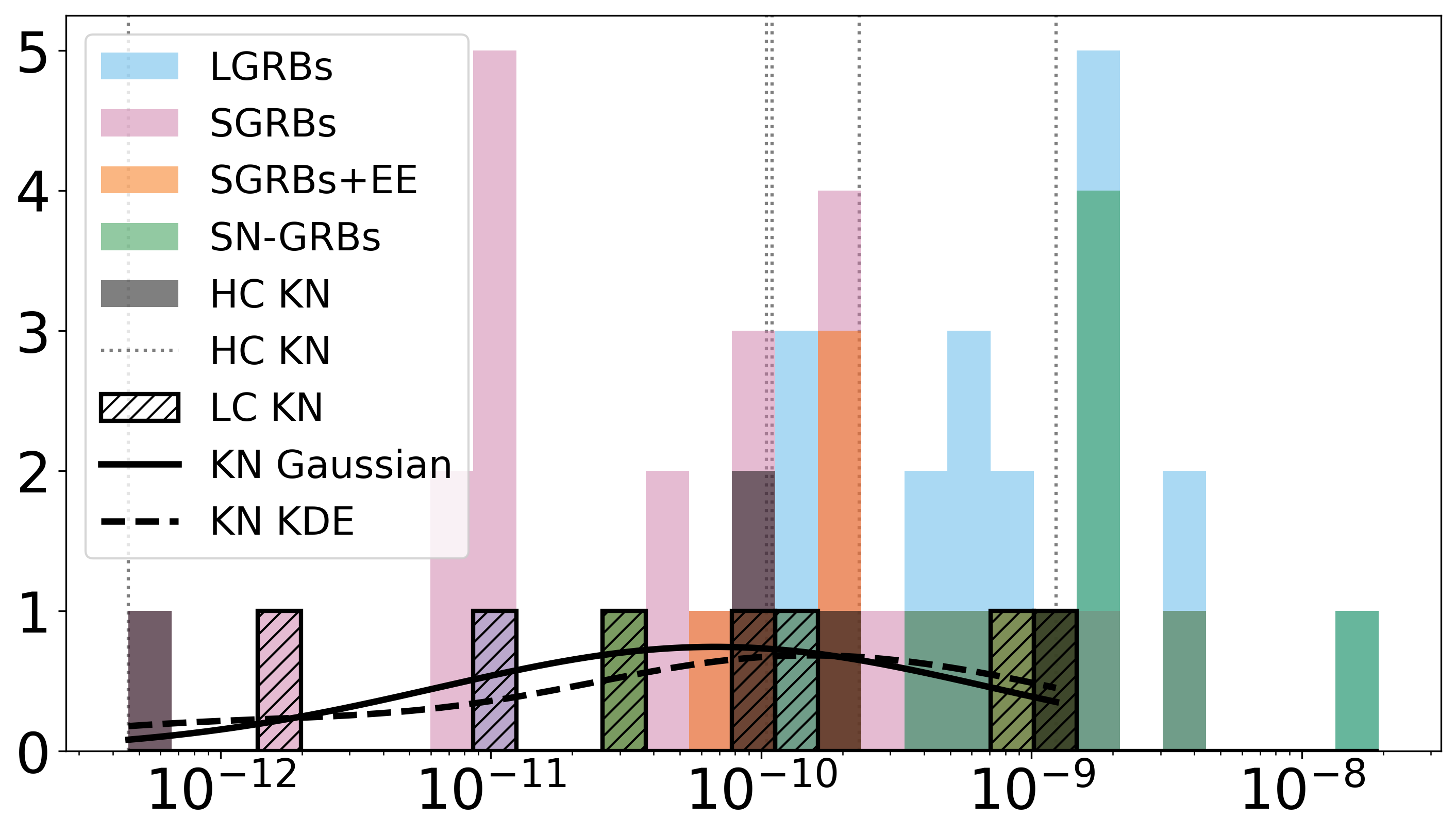}
        \caption{Specific SFR (sSFR) [$\mathrm{yr}^{-1}$]}
        \label{fig: kn z15 ssfr hist}
    \end{subfigure}
    \hfill
    \begin{subfigure}[b]{0.3\linewidth}
        \centering
        \includegraphics[width=\textwidth]{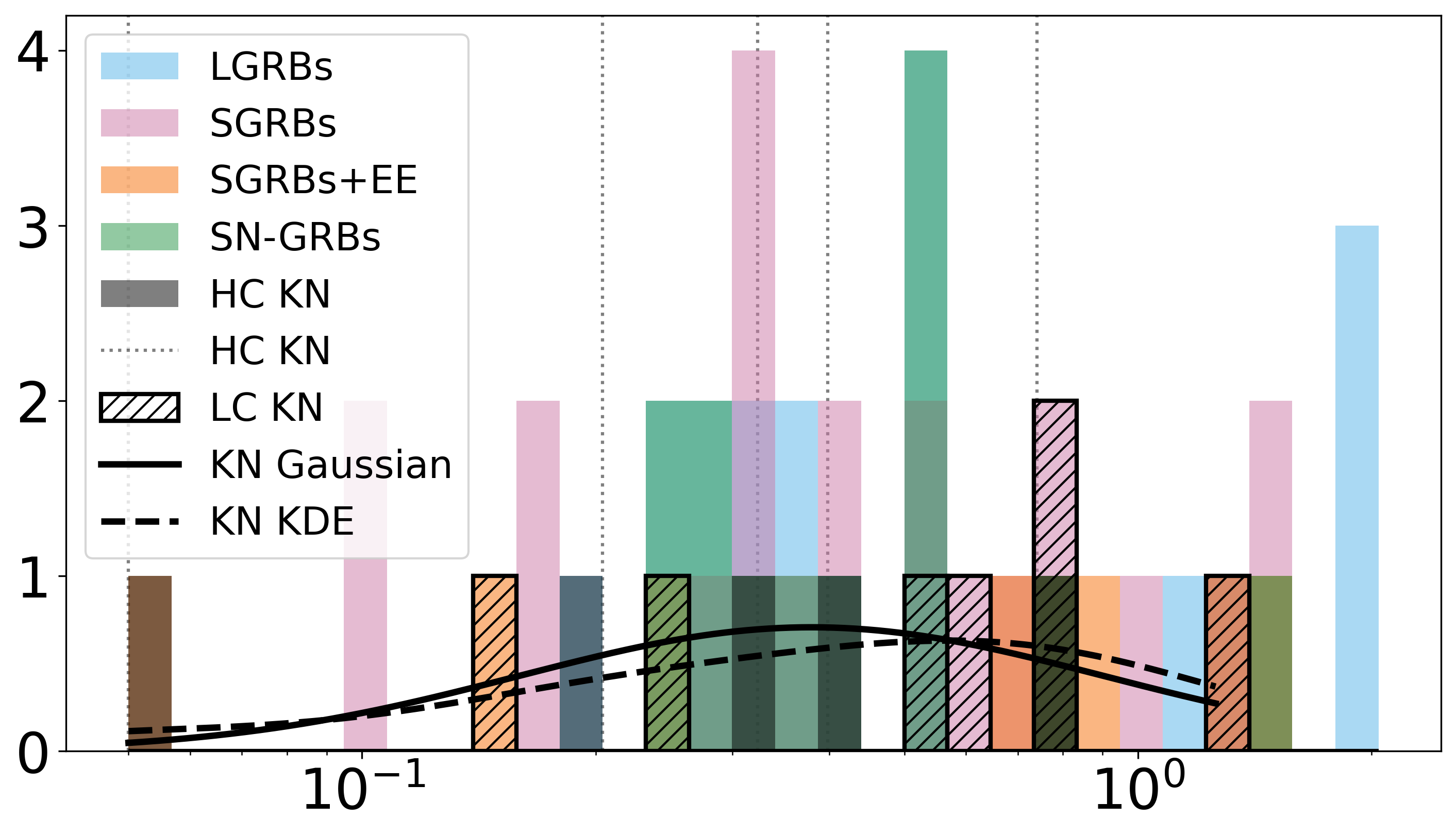}
        \caption{Metallicity ($Z$) [$Z_\odot$]}
        \label{fig: kn z5 metal hist}
    \end{subfigure}
    \hfill
    \begin{subfigure}[b]{0.3\linewidth}
        \centering
        \includegraphics[width=\textwidth]{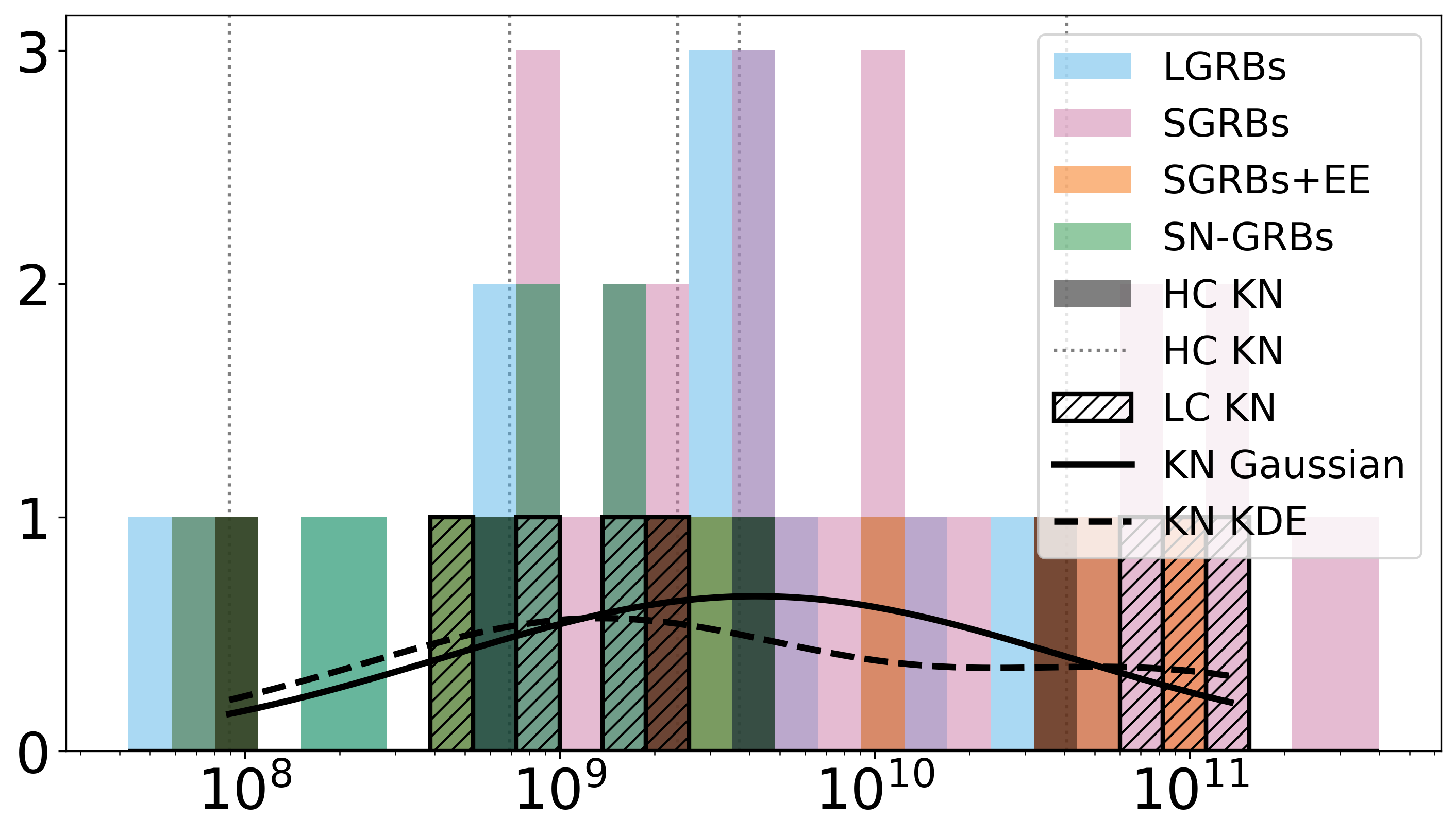}
        \caption{Galaxy stellar mass ($M_*$) [$M_\odot$]}
        \label{fig: kn z5 mass hist}
    \end{subfigure}
    \caption{Similar to Figure~\ref{fig:single-hist} but for z $<0.5$ events.}
    \label{fig:kn z5 single-hist}
\end{figure*}

\clearpage
\FloatBarrier
\subsection{2D}

\begin{figure*}[h!]
  \centering
  \begin{subfigure}[b]{0.32\linewidth}
    \includegraphics[width=\linewidth]{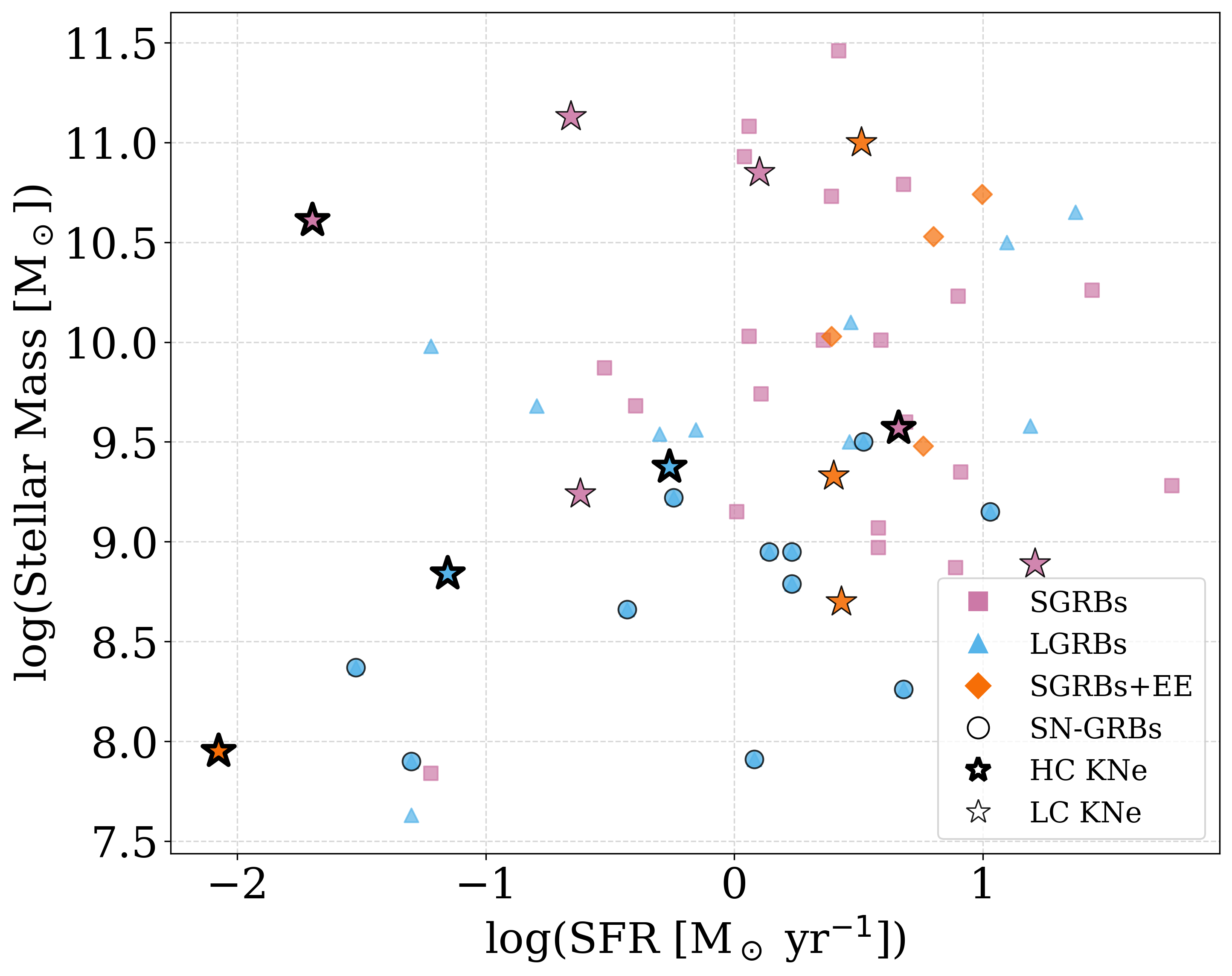}
    \caption{SFR $[M_\odot  yr^{-1}]$ v. Stellar Mass $[M_\odot]$}
  \end{subfigure}
  \begin{subfigure}[b]{0.32\linewidth}
    \includegraphics[width=\linewidth]{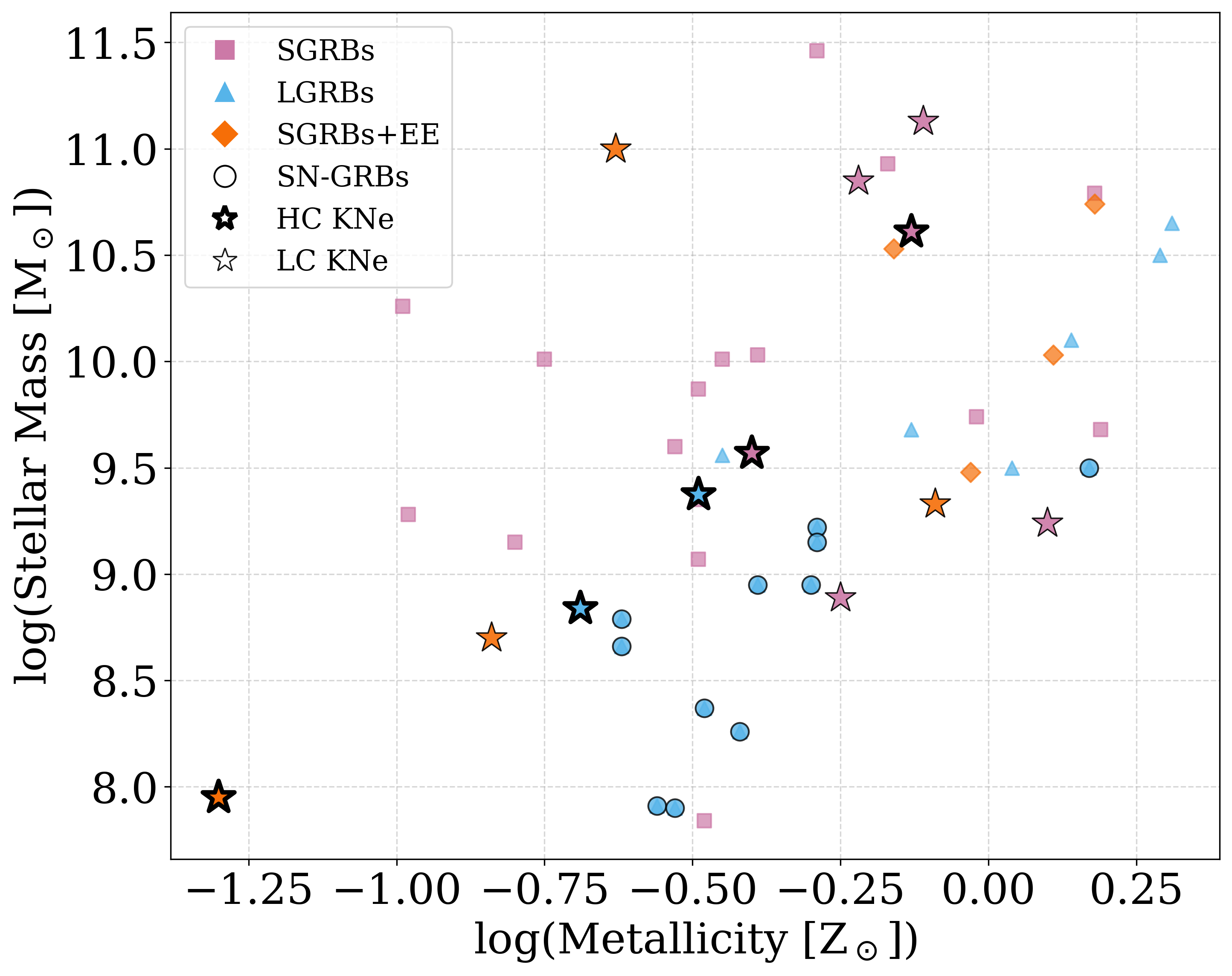}
    \caption{Metallicity $[Z_\odot]$ v. Stellar Mass $[M_\odot]$}
  \end{subfigure}
  \begin{subfigure}[b]{0.32\linewidth}
    \includegraphics[width=\linewidth]{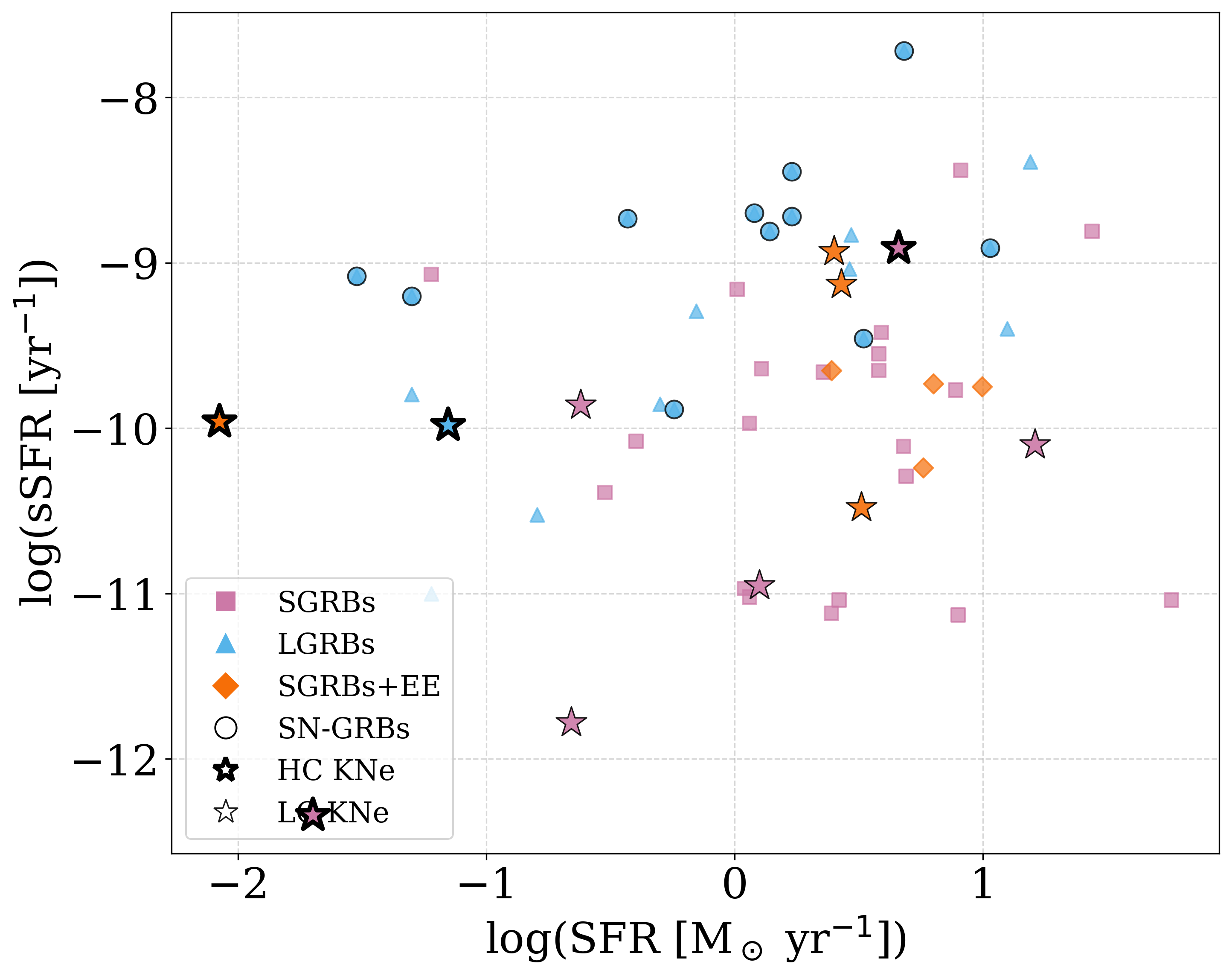}
    \caption{SFR $[M_\odot  yr^{-1}]$ v. sSFR $[yr^{-1}]$}
  \end{subfigure}

  \begin{subfigure}[b]{0.32\linewidth}
    \includegraphics[width=\linewidth]{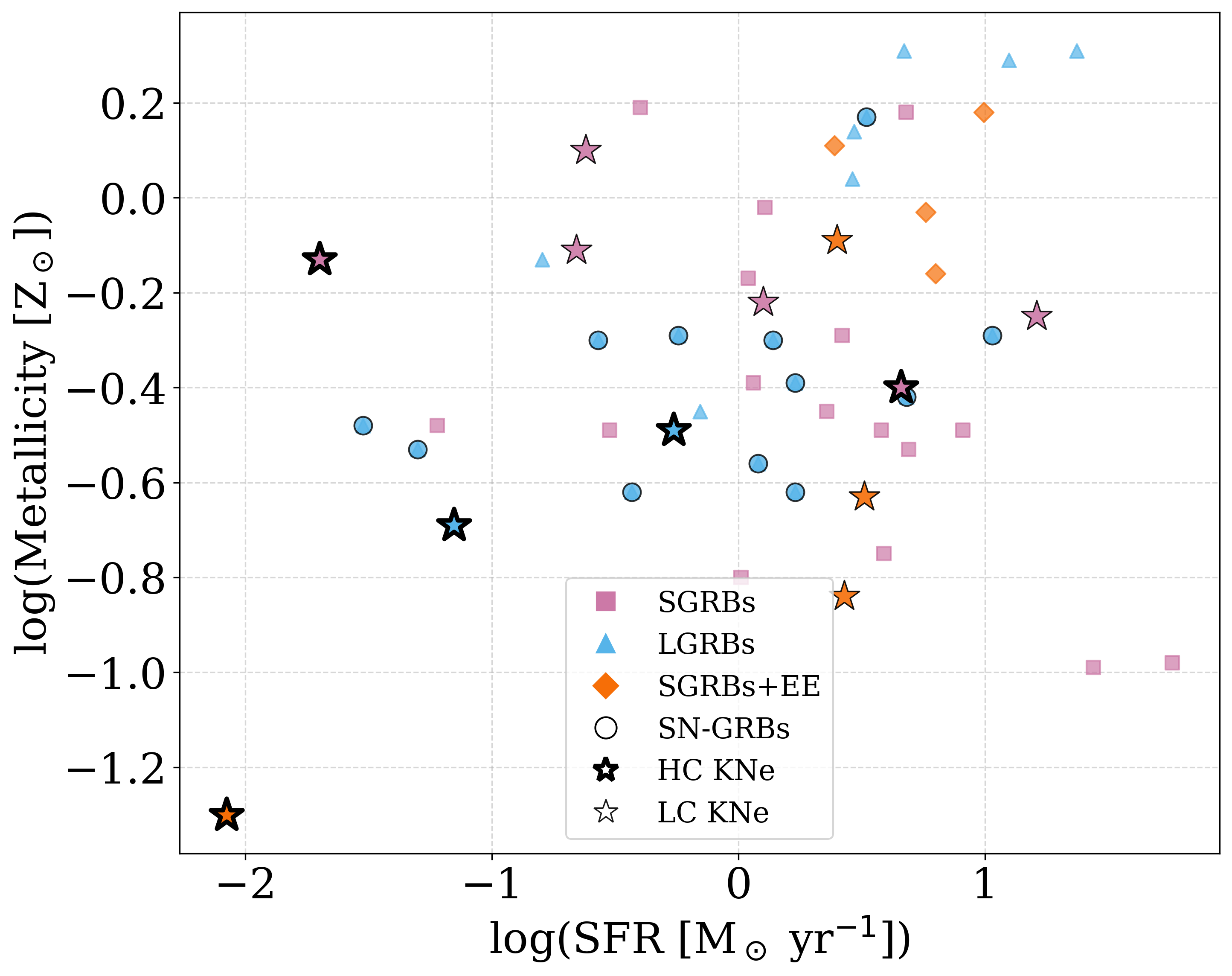}
    \caption{SFR $[M_\odot  yr^{-1}]$ v. Metallicity $[Z_\odot]$}
  \end{subfigure}
  \begin{subfigure}[b]{0.32\linewidth}
    \includegraphics[width=\linewidth]{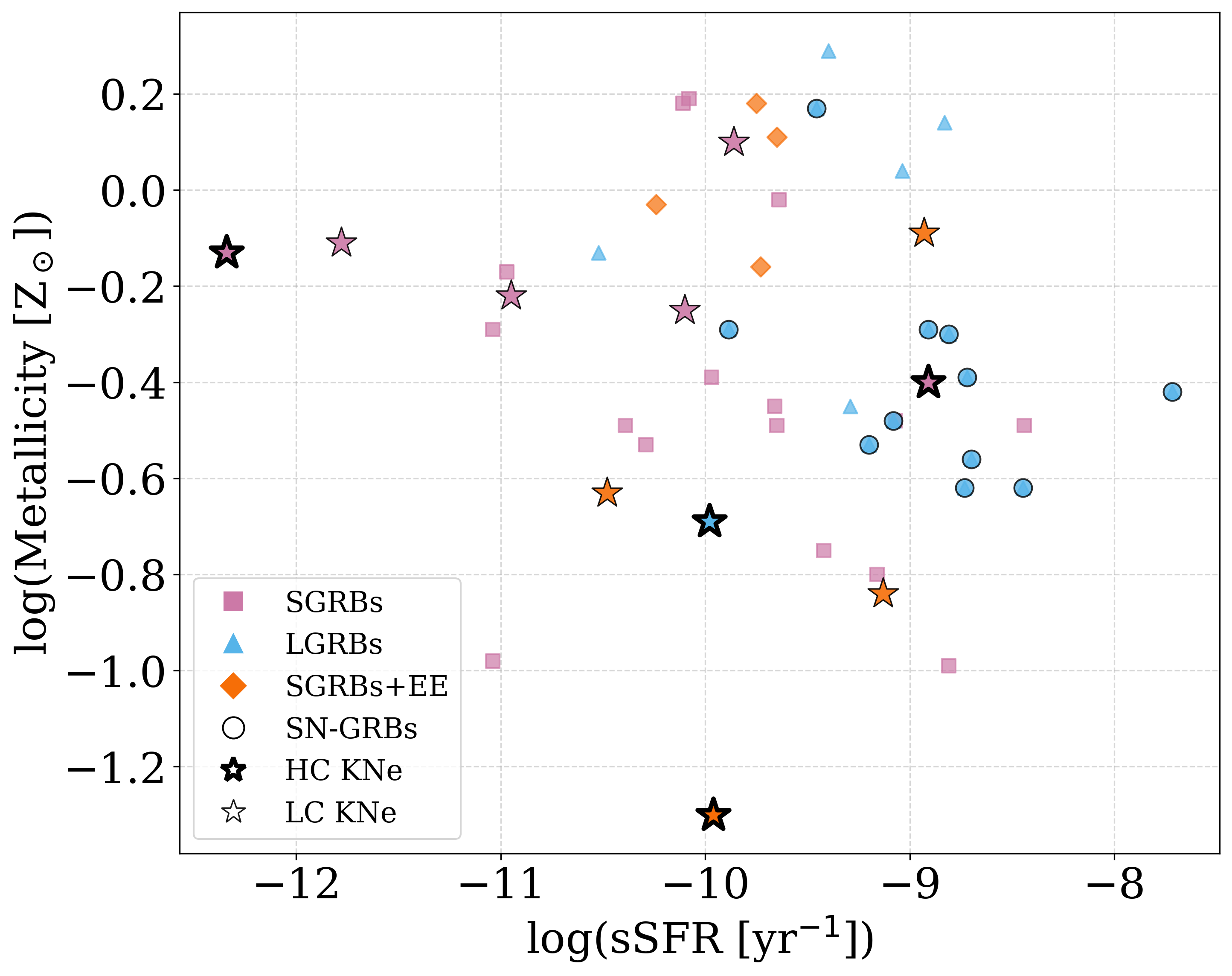}
    \caption{sSFR $[yr^{-1}]$ v. Metallicity $[Z_\odot]$}
  \end{subfigure}
  \begin{subfigure}[b]{0.32\linewidth}
    \includegraphics[width=\linewidth]{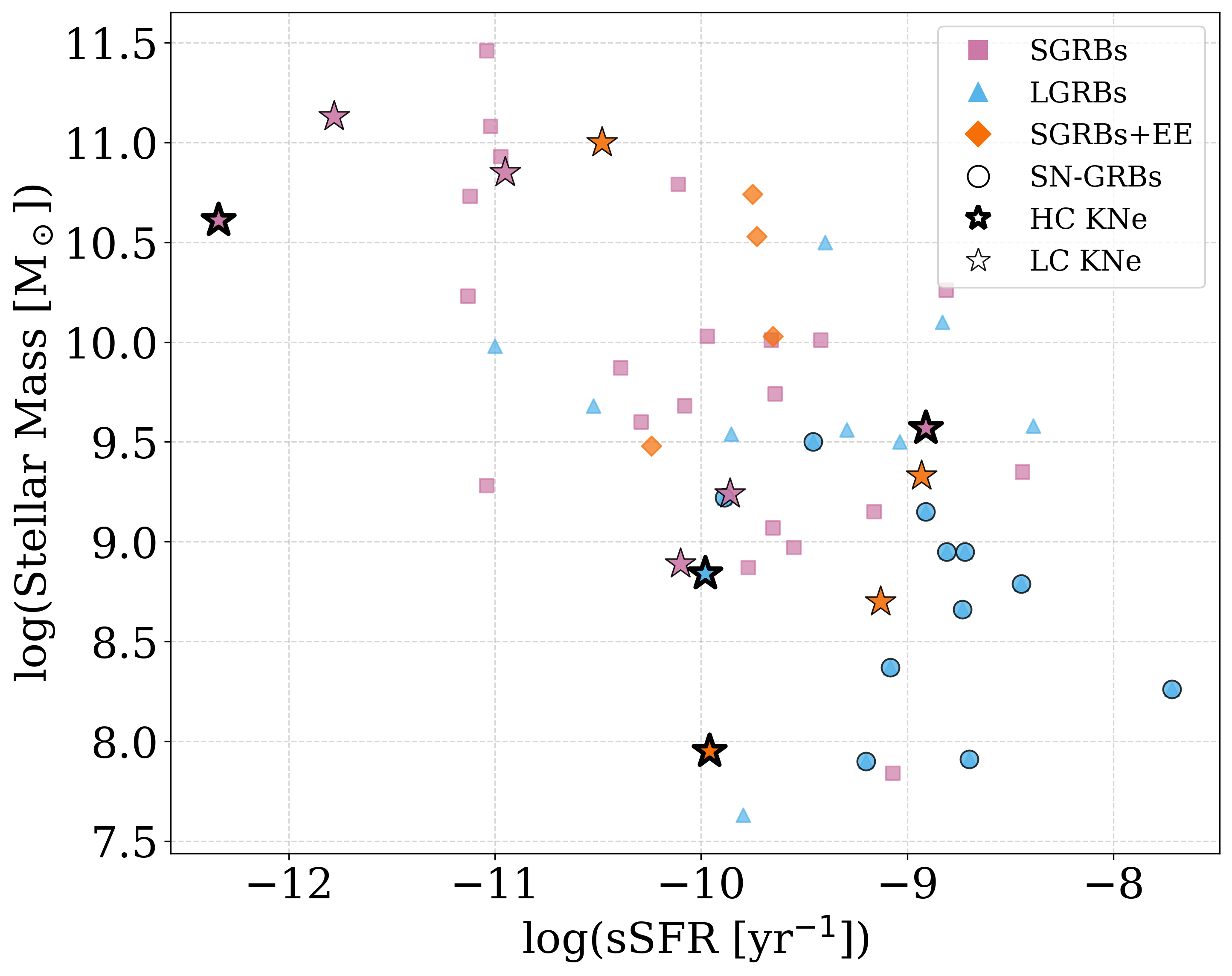}
    \caption{sSFR $[yr^{-1}]$ v. Stellar Mass $[M_\odot]$}
  \end{subfigure}

  \caption{Similar to Figure~\ref{fig:scatter hosts}, for redshift $<0.5$}
  \label{fig:scatter z5}
\end{figure*}

\clearpage
\FloatBarrier
\subsection{Criteria}

\begin{figure*}[h!]
    \centering
    \begin{subfigure}[b]{0.45\linewidth}
        \centering
        \includegraphics[width=\textwidth]{Plots/Criteria/sSFR_vs_Metal_logX_logY_z1.png}
        \caption{sSFR vs.\ $Z$. These cuts exclude 27 events from the initial sample of 88 (31\% reduction).}
        \label{fig: criteria ssfr metal}
    \end{subfigure}
    \hfill
    \begin{subfigure}[b]{0.45\linewidth}
        \centering
        \includegraphics[width=\textwidth]{Plots/Criteria/SFR_vs_sSFR_logX_logY_z1.png}
        \caption{SFR vs.\ sSFR. These cuts exclude 35 events from the initial sample of 111 (32\% reduction).}
        \label{fig: criteria sfr ssfr}
    \end{subfigure}
    \vspace{1em} 
    \begin{subfigure}[b]{0.45\linewidth}
        \centering
        \includegraphics[width=\textwidth]{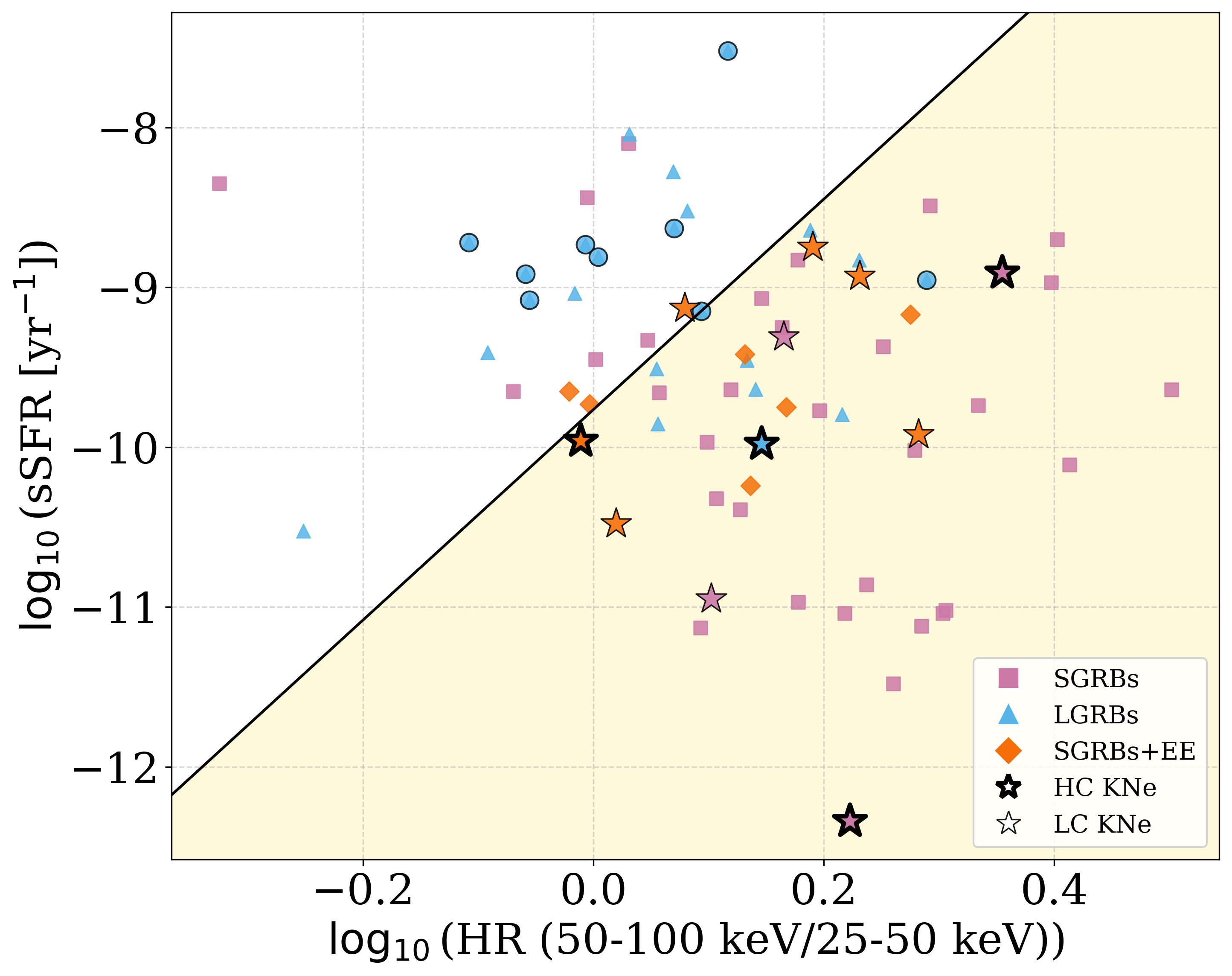}
        \caption{HR$_{23}$ vs.\ sSFR. These cuts exclude 7 events from the initial sample of 69 (11\% reduction)}
        \label{fig: criteria hr ssfr}
    \end{subfigure}
    \hfill
    \begin{subfigure}[b]{0.45\linewidth}
        \centering
        \includegraphics[width=\textwidth]{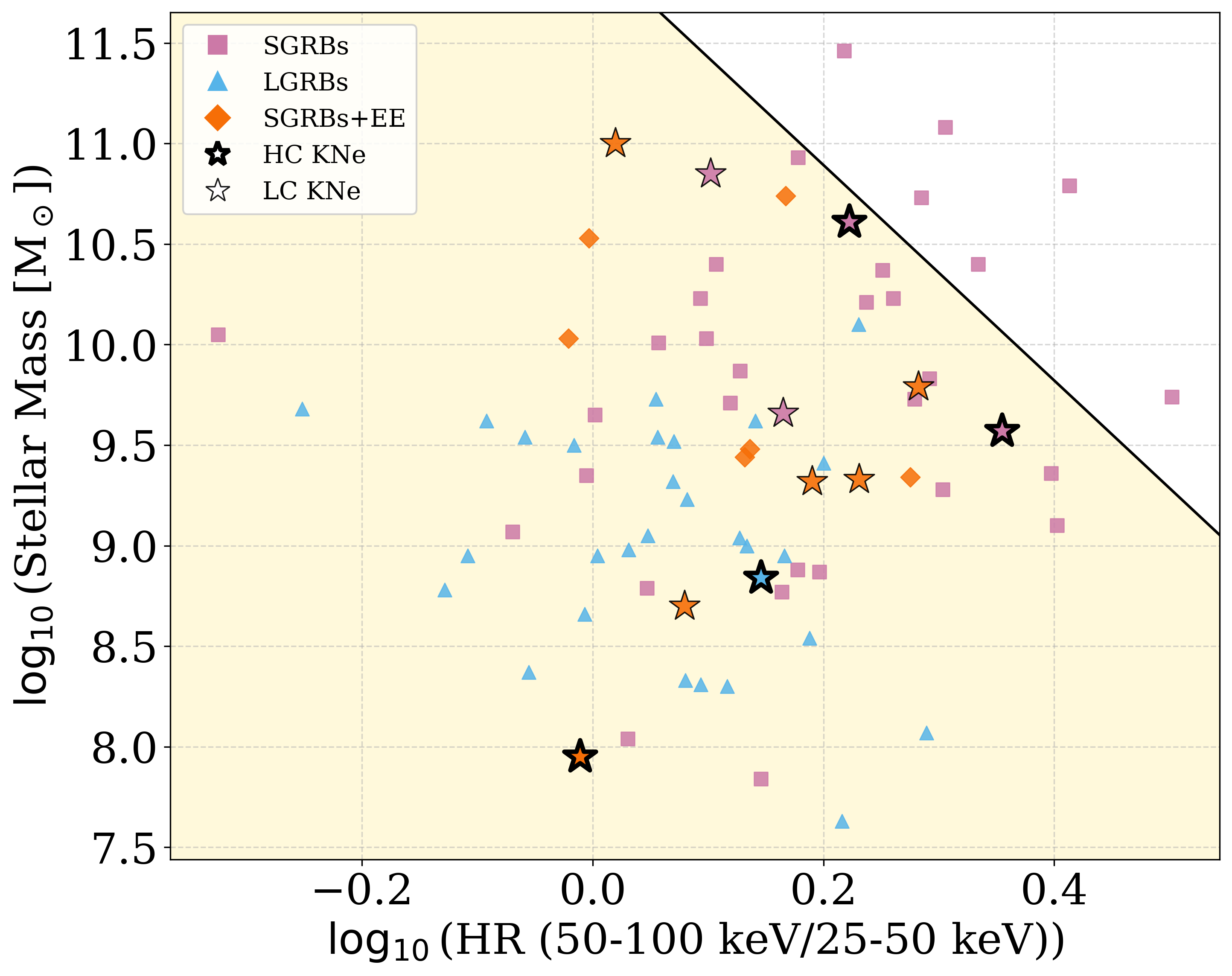}
        \caption{HR$_{23}$ vs.\ $M_*$. These cuts exclude 6 events from the initial sample of 76 (8\% reduction).}
        \label{fig: criteria r mass}
    \end{subfigure}
    \caption{Remaining conservative single-plane cuts ($z<1$) enclosing all KN candidates.}
    \label{fig: SN scatter}
\end{figure*}

\begin{figure*}[h!]
  \centering
  \begin{subfigure}[b]{0.45\linewidth}
    \includegraphics[width=\linewidth]{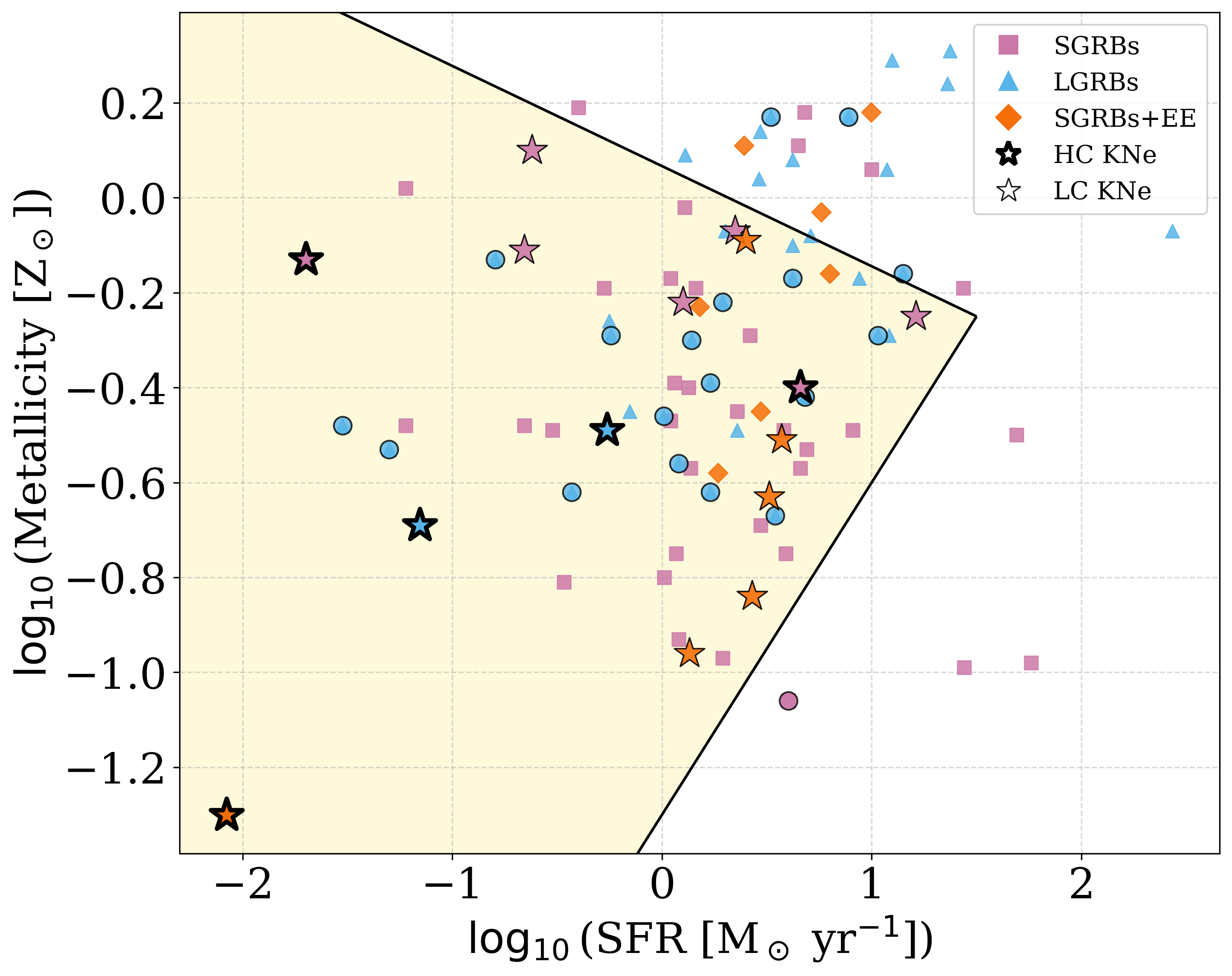}
    \caption{Step 1: SFR-$Z$. The first of three sequential cuts. Shown cuts exclude 25 events from the initial sample of 91, leaving 66.}
  \end{subfigure}
  \hspace{0.08cm}
  \begin{subfigure}[b]{0.45\linewidth}
    \includegraphics[width=\linewidth]{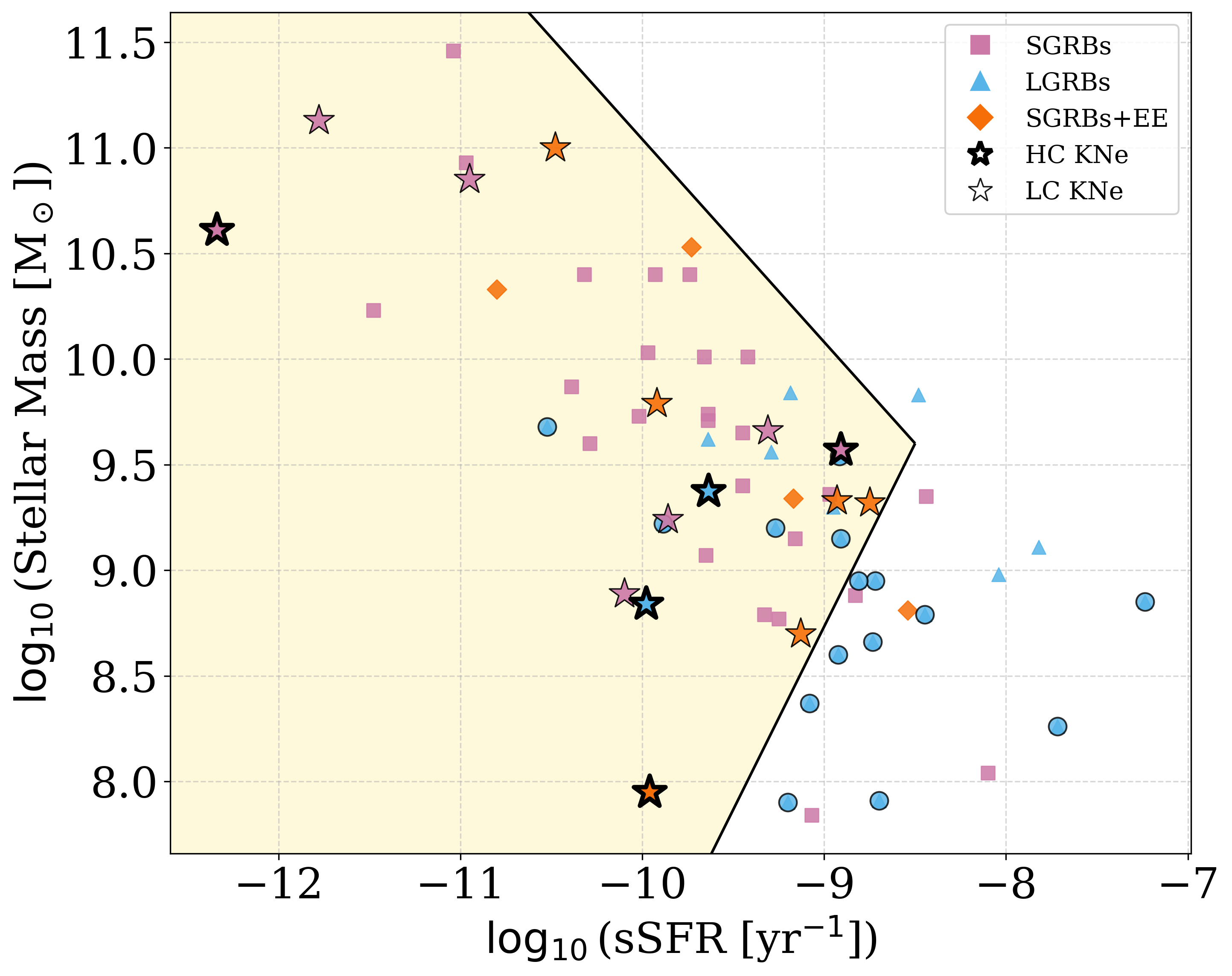}
    \caption{Step 2: sSFR-$M_*$. Shown cuts exclude 18 events from the previous surviving sample of 66, leaving 48 of the original 91.}
  \end{subfigure}
  \caption{SFR-$Z$ then sSFR-$M_*$. Example of a sequence of cuts on host property parameter spaces to effectively reduce the GRB sample to those consistent with KN hosts. In our sample of 91 GRBs with all necessary property information, the applied cuts reduced the sample size by 47\% to a region consistent with the current known KN sample. See Table~\ref{tab:selection_criteria} for the equations of the boundaries.}
  \label{fig:seq_cuts sfr-Z ssfr-M}
\end{figure*}

\begin{figure*}[h!]
  \centering
  \begin{subfigure}[b]{0.45\linewidth}
    \includegraphics[width=\linewidth]{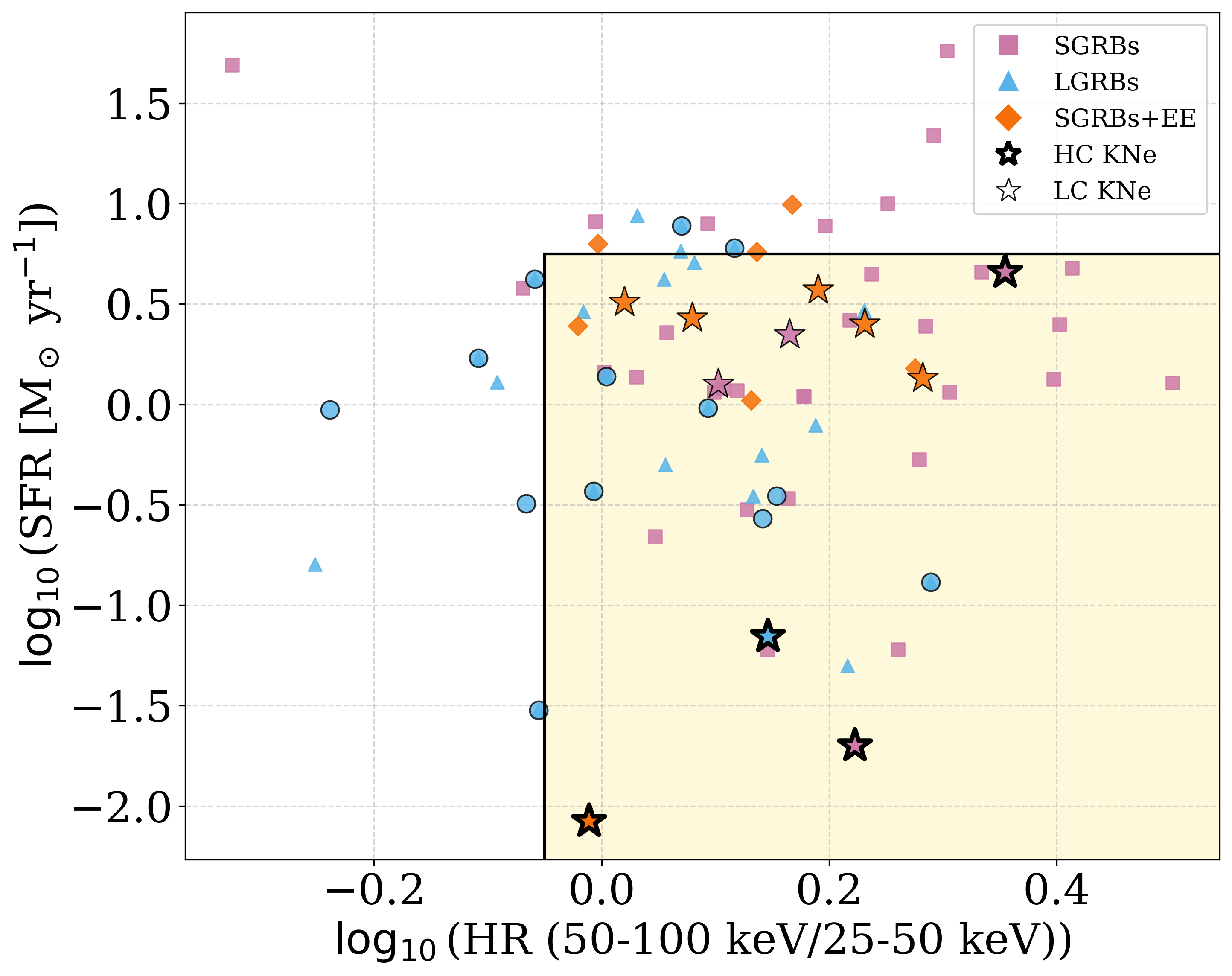}
    \caption{Step 1: $HR_{23}$-SFR. The first of three sequential cuts. Shown cuts exclude 18 events from the initial sample of 62, leaving 44.}
  \end{subfigure}
  \hspace{0.08cm}
  \begin{subfigure}[b]{0.45\linewidth}
    \includegraphics[width=\linewidth]{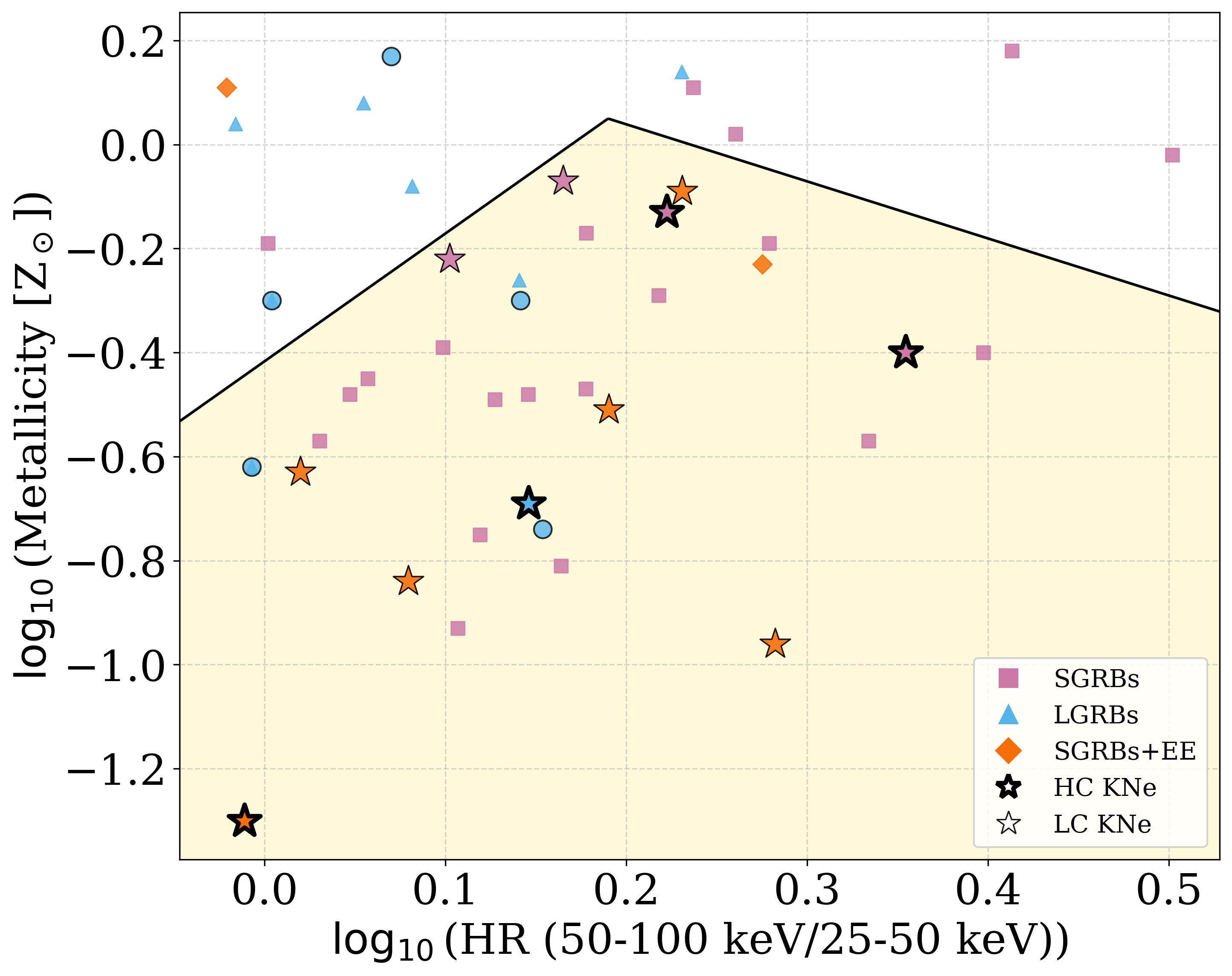}
    \caption{Step 2: $HR_{23}$-$Z$. Shown cuts exclude 12 events from the previous surviving sample of 44, leaving 32 of the original 62.}
  \end{subfigure}
  \caption{$HR_{23}$-SFR then $HR_{23}$-$Z$. Example of a sequence of cuts on host property parameter spaces to effectively reduce the GRB sample to those consistent with KN hosts. In our sample of 62 GRBs with all necessary property information, the applied cuts reduced the sample size by 52\% to a region consistent with the current known KN sample. See Table~\ref{tab:selection_criteria} for the equations of the boundaries.}
  \label{fig:seq_cuts hr-sfr hr-Z}
\end{figure*}

\begin{figure*}[h!]
  \centering
  \begin{subfigure}[b]{0.45\linewidth}
    \includegraphics[width=\linewidth]{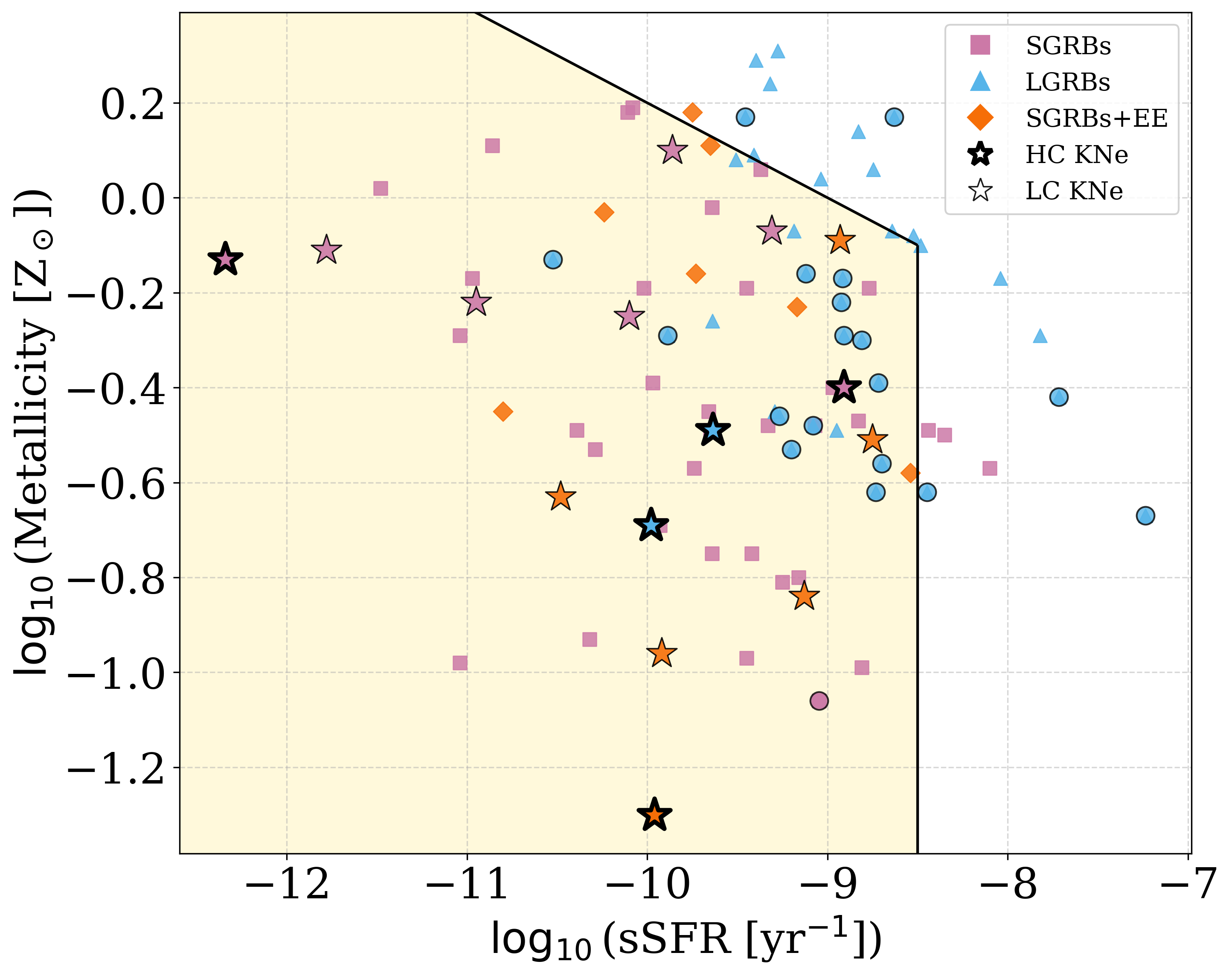}
    \caption{Step 1: sSFR-$Z$. The first of three sequential cuts. Shown cuts exclude 27 events from the initial sample of 91, leaving 70.}
  \end{subfigure}
  \hspace{0.08cm}
  \begin{subfigure}[b]{0.45\linewidth}
    \includegraphics[width=\linewidth]{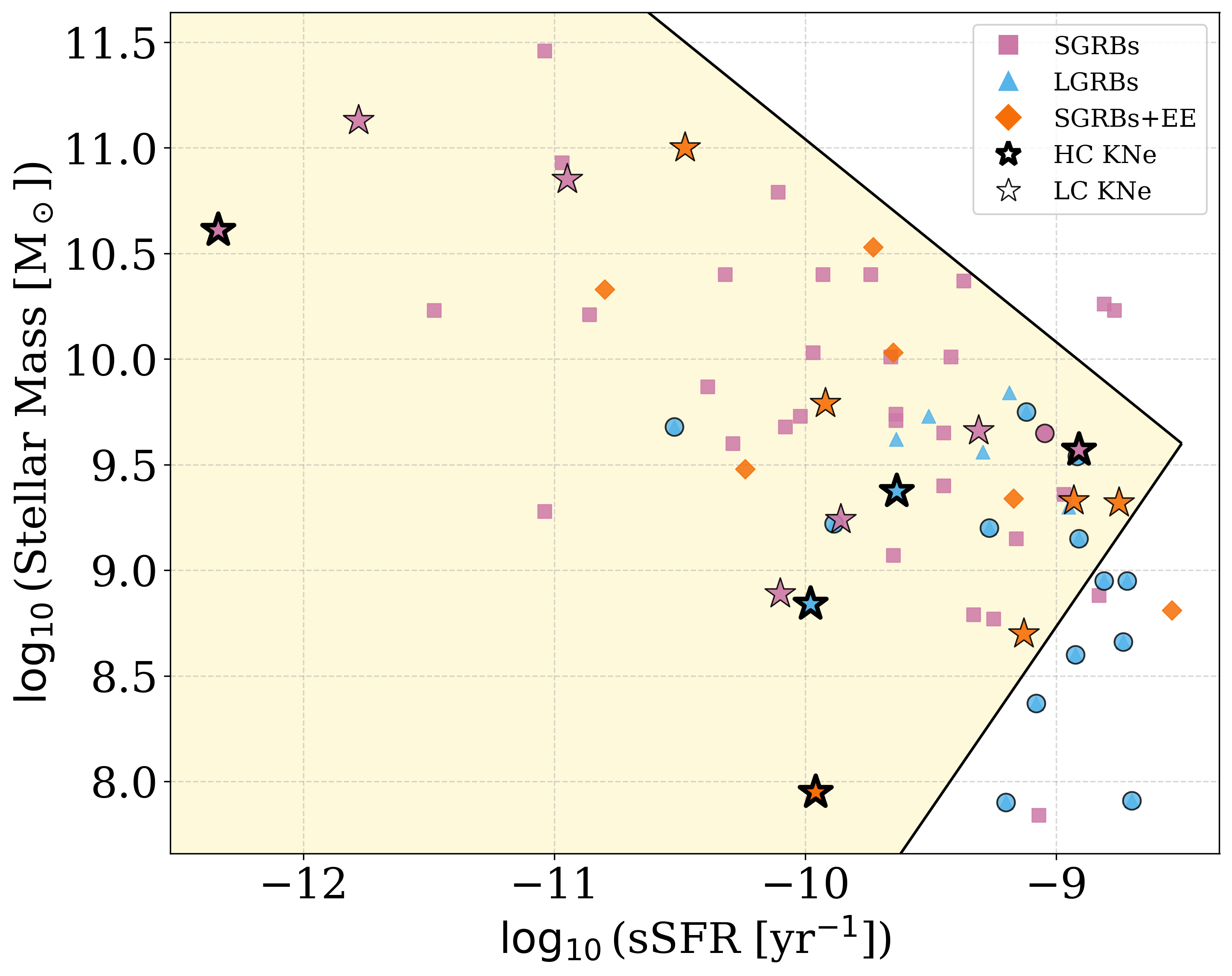}
    \caption{Step 2: sSFR-$M_*$. Shown cuts exclude 12 events from the previous surviving sample of 70, leaving 49 of the original 58.}
  \end{subfigure}
  \caption{sSFR-$Z$ then sSFR-$M_*$. Example of a sequence of cuts on host property parameter spaces to effectively reduce the GRB sample to those consistent with KN hosts. In our sample of 91 GRBs with all necessary property information, the applied cuts reduced the sample size by 36\% to a region consistent with the current known KN sample. See Table~\ref{tab:selection_criteria} for the equations of the boundaries.}
  \label{fig:seq_cuts ssfr-Z ssfr-M}
\end{figure*}

\begin{figure*}[h!]
  \centering
  \begin{subfigure}[b]{0.45\linewidth}
    \includegraphics[width=\linewidth]{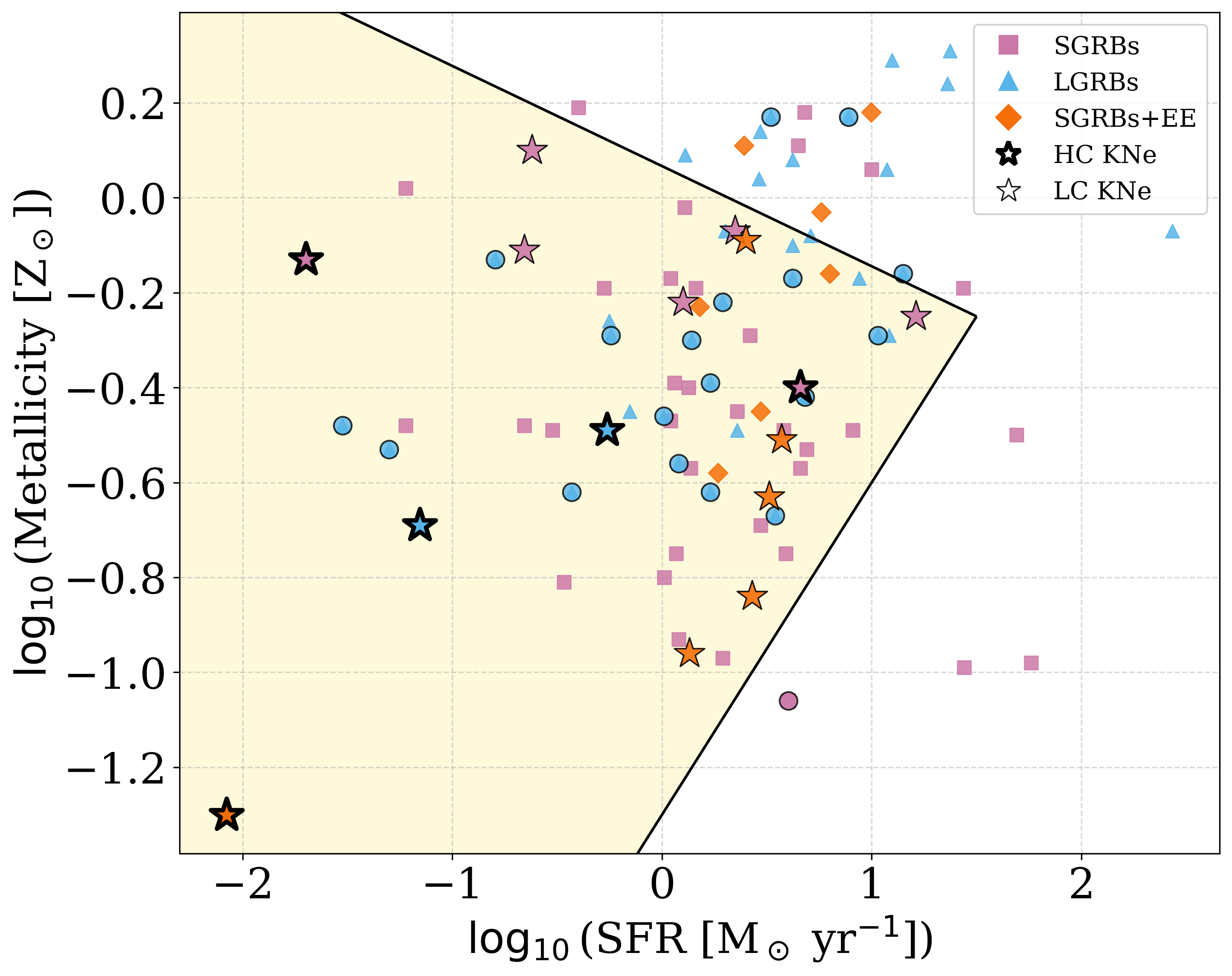}
    \caption{Step 1: SFR-$Z$. The first of three sequential cuts. Shown cuts exclude 25 events from the initial sample of 91, leaving 66.}
  \end{subfigure}
  \hspace{0.08cm}
  \begin{subfigure}[b]{0.45\linewidth}
    \includegraphics[width=\linewidth]{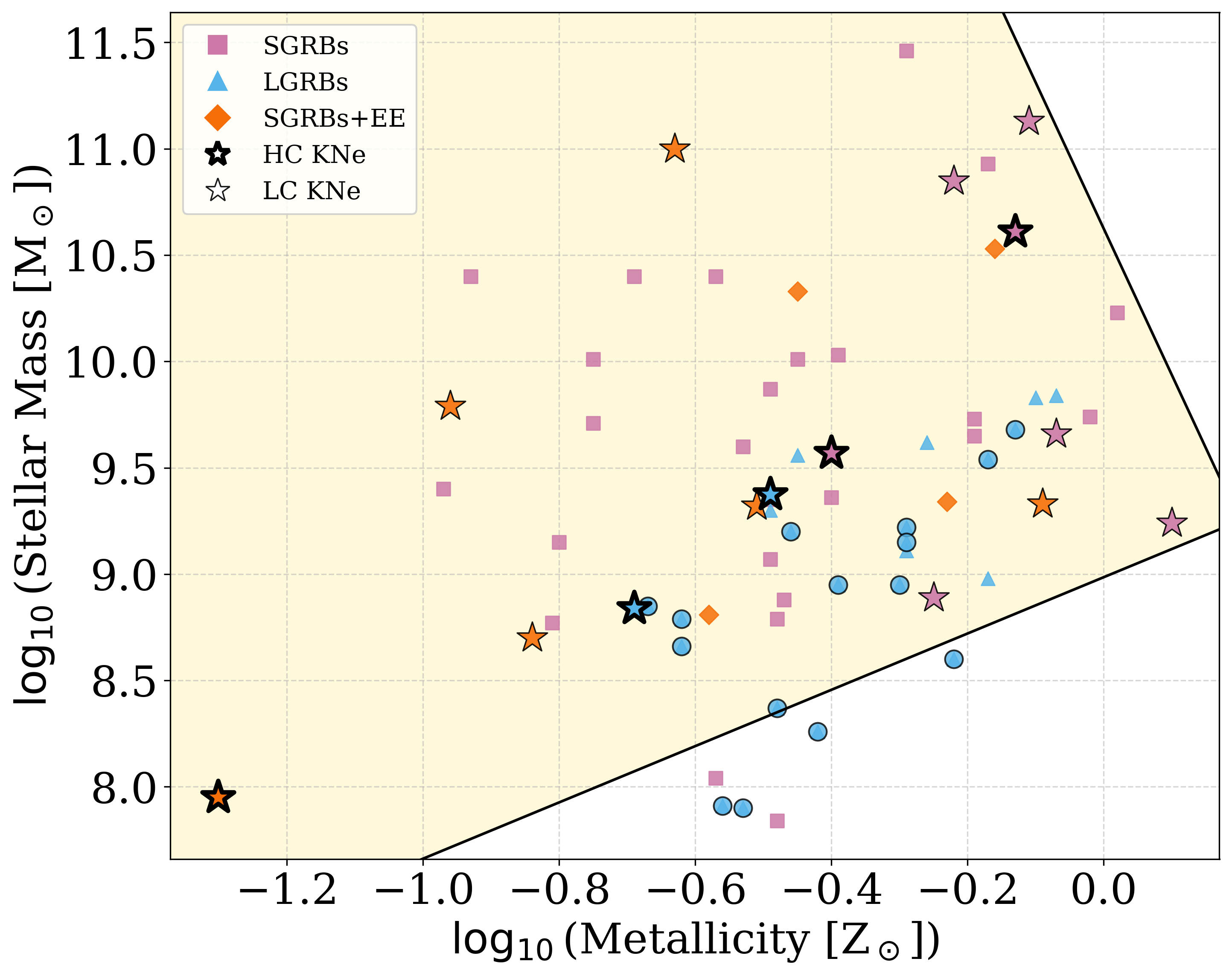}
    \caption{Step 2: $Z$-$M_*$. Shown cuts exclude 6 events from the previous surviving sample of 66, leaving 60 of the original 91.}
  \end{subfigure}
  \caption{SFR-$Z$ then $Z$-$M_*$. Example of a sequence of cuts on host property parameter spaces to effectively reduce the GRB sample to those consistent with KN hosts. In our sample of 91 GRBs with all necessary property information, the applied cuts reduced the sample size by 66\% to a region consistent with the current known KN sample. See Table~\ref{tab:selection_criteria} for the equations of the boundaries.}
  \label{fig:seq_cuts sfr-Z Z-M}
\end{figure*}

\begin{figure*}[h!]
  \centering
  \begin{subfigure}[b]{0.45\linewidth}
    \includegraphics[width=\linewidth]{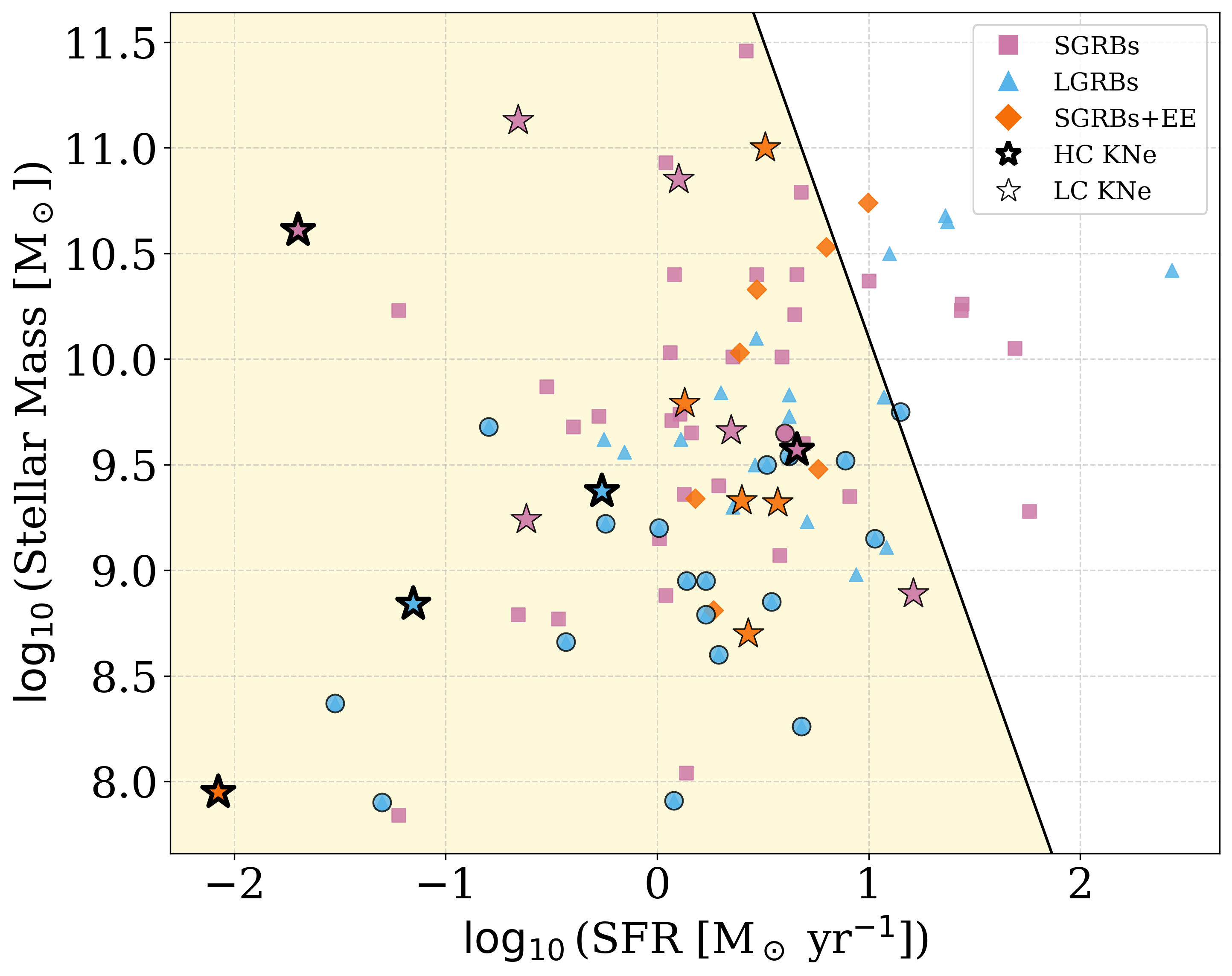}
    \caption{Step 1: SFR-$M_*$. The first of three sequential cuts. Shown cuts exclude 10 events from the initial sample of 88, leaving 78.}
  \end{subfigure}
  \hspace{0.08cm}
  \begin{subfigure}[b]{0.45\linewidth}
    \includegraphics[width=\linewidth]{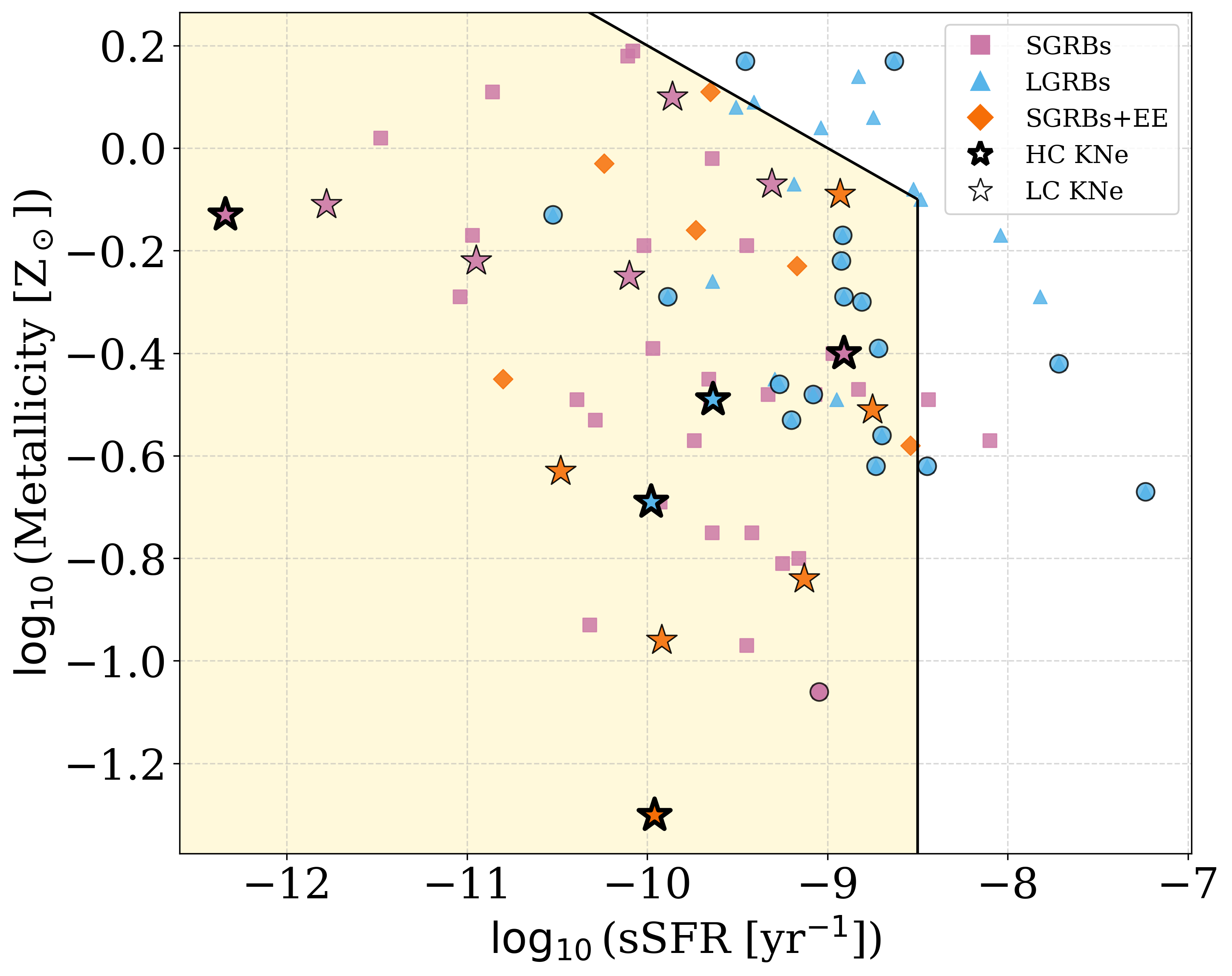}
    \caption{Step 2: sSFR-$Z$. Shown cuts exclude 21 events from the previous surviving sample of 78, leaving 57 of the original 88.}
  \end{subfigure}
  \caption{SFR-$M_*$ then sSFR-$Z$. Example of a sequence of cuts on host property parameter spaces to effectively reduce the GRB sample to those consistent with KN hosts. In our sample of 88 GRBs with all necessary property information, the applied cuts reduced the sample size by 65\% to a region consistent with the current known KN sample. See Table~\ref{tab:selection_criteria} for the equations of the boundaries.}
  \label{fig:seq_cuts sfr-M ssfr-Z}
\end{figure*}

\begin{figure*}[h!]
  \centering
  \begin{subfigure}[b]{0.45\linewidth}
    \includegraphics[width=\linewidth]{Plots/Criteria/SequentialCuts/HR_23_vs_SFR_logX_logY_z1clean2.png}
    \caption{Step 1: $HR_{23}$-SFR. The first of three sequential cuts. Shown cuts exclude 20 events from the initial sample of 70, leaving 50.}
  \end{subfigure}
  \hspace{0.08cm}
  \begin{subfigure}[b]{0.45\linewidth}
    \includegraphics[width=\linewidth]{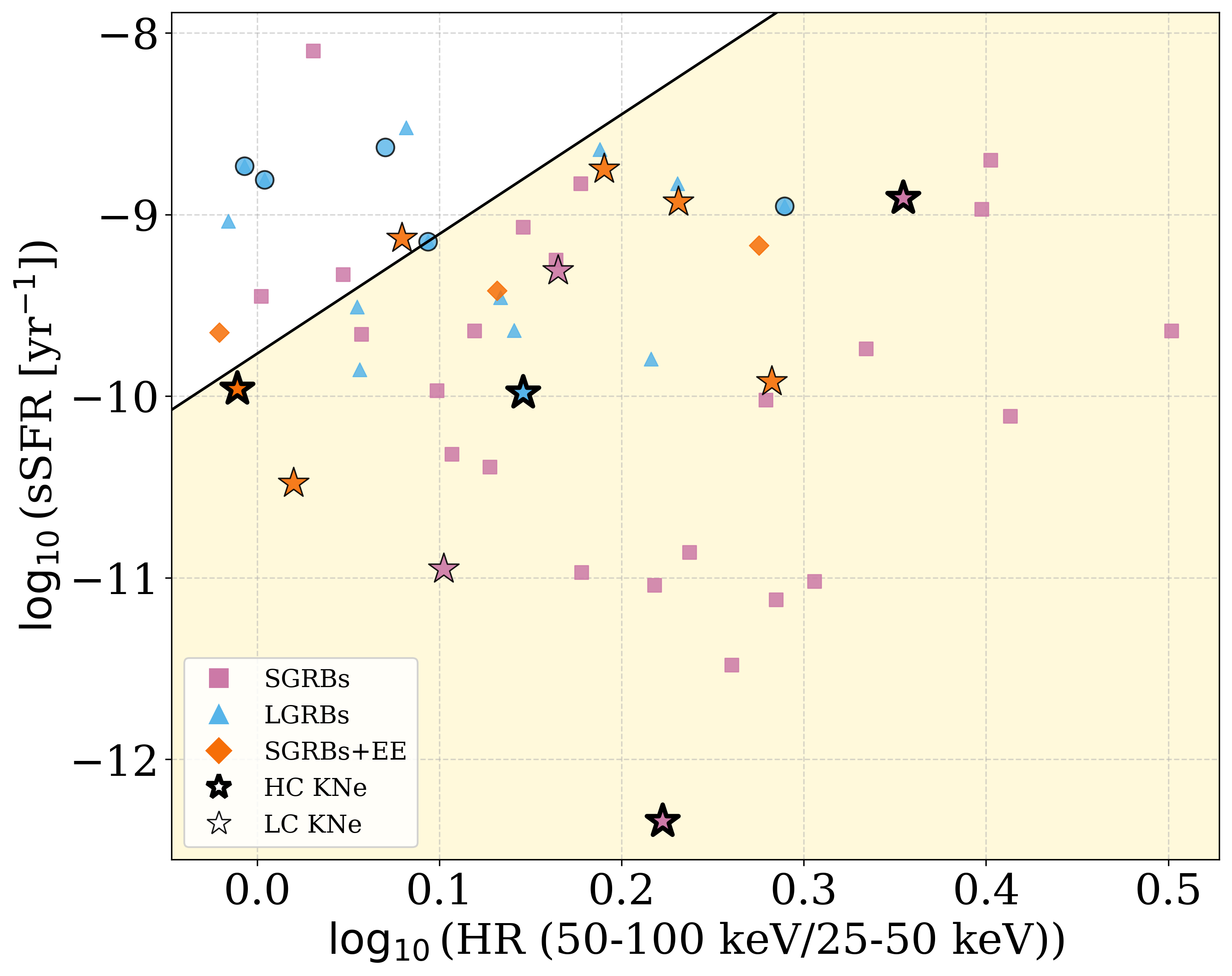}
    \caption{Step 2: $HR_{23}$-sSFR. Shown cuts exclude 10 events from the previous surviving sample of 50, leaving 40 of the original 70.}
  \end{subfigure}
  \caption{$HR_{23}$-SFR then $HR_{23}$-sSFR. Example of a sequence of cuts on host property parameter spaces to effectively reduce the GRB sample to those consistent with KN hosts. In our sample of 70 GRBs with all necessary property information, the applied cuts reduced the sample size by 43\% to a region consistent with the current known KN sample. See Table~\ref{tab:selection_criteria} for the equations of the boundaries.}
  \label{fig:seq_cuts hr-sfr hr-ssfr}
\end{figure*}

\FloatBarrier
\section{Tables}
\label{apx:tables}

Additional tables of statistical results conducted in the work are available in supplementary materials.

\subsection{Kilonova classification}
\begin{table*}[h!]
    \caption{Literature supporting the kilonova (KN) confidence classification for each candidate KN-GRB in this sample. Confidence tiers reflect the number of independent studies, wavelength coverage, and consistency of published interpretations. The population studies \cite{rossi_comparison_2020, rastinejad_probing_2021, Gompertz2018_KNsearch, ascenzi_luminosity_2019, Troja_swift18years}, and \cite{dimple_evidence_2023} were also used as additional evidence across multiple events in this list.
    References listed here are those considered for classifying the KN candidates in this work.}
    \label{tab:kn ref}
    \small
    \setlength{\tabcolsep}{4pt}
    \begin{tabular}{lllll}
    \hline
        GRB & Tier & Representative references & Notes \\
        \hline
        170817A & Diamond & \cite{Abbott_2017, Coulter2017_SwopeDiscovery, Kasen2017_heavyelements} & Joint GW+EM detection and dense multi-wavelength coverage \\
        130603B & Gold & \cite{tanvir_kilonova_2013, berger_r_2013} & Late-time NIR excess independently identified by multiple groups \\
        160821B & Gold & \cite{troja_afterglow_2019, lamb_short_2019, kasliwal_infrared_2017} & Multiple modelling efforts support a faint kilonova \\
        211211A & Gold & \cite{troja_nearby_2022, Rastinejad2022_211211a, yang_long-duration_2022} & Disguised short GRB with extensive multi-wavelength coverage \\
        230307A & Gold & \cite{Levan2024_230307a, yang_lanthanide-rich_2023, rastinejad_uniform_2024} & Nearby LGRB with multi-wavelength observations and spectra \\

        060505 & Silver & \cite{ofek_grb_2007, xu_search_2009, jin_kilonova_2021} & Lacks SN, red excess, but conflicting interpretations \\
        060614 & Silver & \cite{gal-yam_novel_2006, mangano_swift_2007, yang_possible_2015} & SN-less LGRB and possible red excess \\
        150101B & Silver & \cite{troja_luminous_2018, fong_afterglow_2016} & Excess consistent with weak KN \\
        200522A & Silver & \cite{fong_broad-band_2021, oconnor_tale_2021} & Sparse photometric observations that can be fit with KN models \\

        050709 & Bronze & \cite{jin_macronova_2016} & Macronova claim, KN interpretation debated and model-dependent \\
        050724A & Bronze & \cite{gao_searching_2017} & Magnetar-powered merger-nova and KN interpretations \\
        061006 & Bronze & \cite{gao_searching_2017} & Limited optical sampling and red excess model-dependent \\
        070714B & Bronze & \cite{gao_searching_2017} & Magnetar-like behaviour and possible KN interpretation \\
        070809 & Bronze & \cite{jin_kilonova_2019} & Single-epoch optical excess \\
        080905A & Bronze & \cite{Perley2009_080503, gao_searching_2017} & Possible but weak KN evidence \\
        090510 & Bronze & \cite{rueda_grb_2018} & Possible KN-like behaviour from light-curve modelling \\
    \end{tabular}
\end{table*}

\end{document}